\documentclass[aos,preprint]{imsart}

\usepackage{graphicx}
\graphicspath{{Fig/}}
\usepackage{amsthm}
\usepackage{amsmath}
\DeclareMathOperator*{\argmin}{arg\,min}

\theoremstyle{thmstyleone}%
\newtheorem{theorem}{Theorem}
\theoremstyle{thmstyletwo}

\newtheorem{remark}{Remark}
\theoremstyle{thmstylethree}
\newtheorem{definition}{Definition}
\usepackage{amsthm}
\usepackage{amssymb}
\usepackage{dsfont}
\usepackage{booktabs}
\usepackage{array}
\usepackage{caption}
\usepackage{subcaption}
\usepackage{tikz}
\usetikzlibrary{positioning}
\def\bs{\boldsymbol}

\newtheorem{rk}{Remark}
\newtheorem{assumption}{Assumption}
\newtheorem{lemma}{Lemma}

\newcommand{\nc}{\newcommand}
\nc{\dps}{\displaystyle}
\nc{\tr}{\text{tr}}

\usepackage[authoryear]{natbib}
\usepackage{amsmath}
\usepackage[colorlinks,citecolor=blue,urlcolor=blue]{hyperref}

\startlocaldefs

\endlocaldefs

\DeclareUnicodeCharacter{02BC}{\textquoteright}
\begin{document}

\begin{frontmatter}
\pdfsubject{}
\title{Causal Inference on Quantile Dose-response Functions via ReLU Least Squares Weights}
\runtitle{Quantile Dose-response Functions via RELU LS Weights}

\begin{aug}
\author[1]{\fnms{Shuang} \snm{Jiang}},
\author[2]{\fnms{Runze} \snm{Li}},
\author[1]{\fnms{Shujie} \snm{Ma}},
\and
\author[3]{\fnms{Zheng} \snm{Zhang}}

\address[1]{Department of Statistics, University of California-Riverside, Riverside, CA 92525, USA}
\address[2]{Department of Statistics, Penn State University, University Park, PA 16802, USA}
\address[3]{Institute of Statistics \& Big Data, Renmin University of China, Beijing 100872, China}
\end{aug}

\thankstext{m1}{The authors are equal contributors and
are alphabetically ordered.}

\begin{abstract}
This paper proposes a new local ReLU network least squares weighting method to estimate quantile dose-response functions. Unlike the conventional inverse propensity weighting (IPW)  method, we estimate the weighting function involved in the treatment effect estimator directly through local ReLU least squares optimization. The proposed method leverages ReLU networks to alleviate the problem of covariate dimensionality and local kernel smoothing for continuous treatment to accurately estimate the quantile dose-response function.
Our method enjoys computational convenience and scalability. It improves robustness and numerical stability compared to the conventional IPW method. For the ReLU network approximation, we introduce a mixed fractional Sobolev class and show that the two-layer ReLU networks can break the `curse of dimensionality' when the weighting function belongs to this function class.  We establish the convergence rate for the ReLU network estimator and the asymptotic normality of the proposed estimator for the quantile dose-response function. 
The finite-sample performance of the method is illustrated through numerical studies.
\end{abstract}



\end{frontmatter}

\section{Introduction}
The propensity score (PS) \citep{rosenbaum1983central} plays a central role in causal inference in observational studies. Some PS-based methods, such as inverse propensity weighting \citep[IPW;][]{RobinsH2000,Hirano03} and doubly robust \citep[DR;][]{BR05} estimation, have been widely used in causal studies.
We have witnessed flourishing literature on these methods for binary or multiple treatments; see reviews by \cite{lopez2017estimation} and \cite{dingli2018}.

{\color{black}
Quantile treatment effects complement average effects by characterizing distributional heterogeneity. For binary treatments, the conditional quantile treatment effect is the difference between the conditional quantiles of the treated and untreated potential outcomes given covariates. Without assumptions linking ranks across the two potential-outcome distributions, this estimand is a contrast between potential-outcome quantiles, not a quantile of individual treatment effects. Semiparametric estimation and inference for quantile and distributional treatment effects under binary treatments have been studied extensively; see \citet{Firpo2007Efficient}, \citet{donald2014estimation}, and \citet{chernozhukov2013inference}. Recent work has also developed debiased procedures for heterogeneous quantile treatment effects with high-dimensional covariates \citep{giessing2023debiased,Zhong2026DeepOL}.

The framework extends naturally to multi-valued treatments, where identification under unconfoundedness and overlap is based on a generalized propensity score \citep{cattaneo2010efficient}. Continuous treatments arise naturally in applications such as drug dosage, pollution exposure, smoking intensity, and interventions delivered at varying intensities. Their causal effects are commonly characterized by dose--response functions \citep[e.g.,][]{hirano2004propensity,diaz2013,galvao2015uniformly,kennedy2017non,bonvini2022fast,colangelo2022double,huang2023nonparametric}.

While most existing studies focus on mean dose--response functions, quantile dose--response functions provide a distributional perspective on treatment effect heterogeneity. Consider the effect of cumulative smoking exposure on annual medical expenditure \citep{ImaiDyk2004}. Because medical expenditure is highly skewed, a mean analysis cannot determine whether its association with smoking reflects a broad distributional shift or an increase concentrated among individuals with exceptionally high costs. The conditional quantile dose--response function (CQDRF) addresses this limitation by describing how different quantiles of the potential-outcome distribution vary with treatment intensity and across covariate-defined subpopulations.

To apply PS methods in continuous treatment settings, \citet{hirano2004propensity} and \citet{ImaiDyk2004}, among others, proposed the generalized propensity score (GPS), defined as the conditional density of the treatment given covariates. The dose-response function for a continuous treatment can then be estimated by IPW or related methods using the inverse GPS as balancing weights. This approach presents two estimation challenges. First, estimating a conditional density is substantially more challenging than estimating treatment probabilities for binary or multi-valued treatments, especially when the covariate dimension is moderate or high. Second, even if the conditional density can be estimated, its estimated value may be close to zero in some regions, and inverting such small values can produce extreme weights, leading to numerical instability and variance inflation \citep{KS07,zhaoimai2020}. Separately, causal identification requires the positivity condition, which can be more restrictive for continuous treatments, because it requires sufficient support for treatment levels of interest across covariate strata. The proposed method does not remove this fundamental identification requirement; rather, it aims to improve the stability and scalability of estimation when the standard overlap condition is maintained.

In this paper, we propose a local ReLU least squares (LS) weighting approach for estimating quantile dose-response functions, with the aim of improving the stability and robustness of propensity-score-based methods in continuous-treatment settings.} We show that, at the population level, the weighting function, which is the inverse GPS, can be locally identified by its conditional moments given the treatment value. Therein, we propose a new method to estimate the weighting function directly through local ReLU LS optimization.   In the literature, several works have proposed different interesting weighting approaches to improve the robustness of PS methods in continuous treatment settings; see, for example, \cite{fong2018covariate}, \cite{yiu2018covariate}, \cite{ai2018unified}, \cite{wu2022matching}, and \cite{matsushita2023estimating}. They either require specifying a parametric model or can only be applied to a very low-dimensional covariate setting.

Our proposed local ReLU LS weighting approach has several merits.  First, it takes advantage of the strengths of both ReLU networks and local kernel smoothing. At each given value of the continuous treatment, the weighting function is an unknown function of the multivariate baseline covariates. We use two-layer ReLU networks to approximate the unknown function, which can alleviate the so-called `curse of dimensionality' \citep{B61} suffered by conventional nonparametric methods (e.g., local polynomials or linear sieves) while retaining flexibility. ReLU is a widely used activation function in neural network models due to its simplicity and effectiveness in overcoming computational problems encountered by sigmoid and tanh activation functions \citep{Rasamoelina2020}.
Meanwhile, we employ local kernel smoothing for continuous treatment to achieve a precise estimation of the dose-response function and prepare for inference of the treatment effect.
Second, our method improves robustness and numerical stability compared to the conventional IPW method, so it yields a smaller standard error, leading to a more accurate inferential result. Note that a recent work \cite{chen2024causal} used the regular IPW method for discrete treatments with the PS function estimated by logistic regression with neural networks. Third, our method greatly enjoys computational convenience and scalability, which is essential for machine learning algorithms. Our estimated weights are obtained directly from local LS optimization, so it is convenient and scalable to train the parameters in the ReLU networks based on the LS objective function, and it also circumvents taking the inverse of the estimated GPS. However, conventional IPW methods involve conditional density estimation, which is much more computationally challenging than LS estimation; not to mention that the inverse of the estimated GPS can cause numerical instability and inflate the standard error of the resulting treatment effect estimator.

It is known that when the regression function belongs to the conventional H\"{o}lder or Sobolev spaces with a fixed smoothness order, the minimax rate of its nonparametric estimators, including neural network estimators, suffers from the notorious `curse of dimensionality' \citep{Schmidt2020}.
\cite{EMWU2022} have mentioned that identifying a good target function space is crucial for neural network models. In the literature, there is another function class called the Barron class \citep{barron1993universal,klusowski2018approximation,EMWU2022}, which has received considerable attention in the machine learning community. Functions in this class admit a Fourier representation with a bounded moment, so their neural network approximators achieve fast approximation rates in which the exponent term in the polynomial order is no longer affected by the dimension.

The second contribution of this paper is that we introduce a new function class called the ``mixed fractional Sobolev ball'' in which the smoothness of the functions is defined through the fractional derivative, widely used in quantum mechanics and signal processing; see \cite{tseng2000computation}, \cite{herrmann2011fractional} and \cite{bagarello2020fourier}, and show that the two-layer ReLU network approximators for functions in this class have a fast approximation rate that breaks the `curse of dimensionality'.
The newly defined function class is more connected to the conventional Sobolev space typically used for nonparametric regression than the Barron class, and the smoothness space given in \cite{chen2024causal}. Our function class is defined based on the fractional or partial derivatives of functions; it provides a clearer perception of what smoothness conditions a function needs to satisfy so that its neural network approximator can break the `curse of dimensionality'. Interestingly, we find that functions in this mixed fractional Sobolev ball need to be at least $1/2$ order smoother in terms of the fractional derivative in each covariate coordinate than those in the standard Sobolev ball to relieve the `curse of dimensionality'. Moreover, we establish an approximation rate for the two-layer ReLU network approximator when the target function belongs to this mixed fractional Sobolev ball. This rate provides an explicit mathematical expression as a function of the covariate dimension. On the contrary, the rate for the Barron class depends on the spectral norm of the Fourier transform, and it is still unclear how this norm depends on the dimension when the target function belongs to the Barron class. 

Last but not least, we propose a new estimator and conduct causal inference for quantile dose-response functions in observational studies, while most works in the literature focus on the study of the mean dose-response function. Estimating quantile dose-response functions can provide more insight into the effects of treatment doses on different quantiles of the outcome, better helping medical professionals or policymakers make treatment or policy recommendations for different subgroups of subjects.  It also provides a robust tool for causality studies when responses have heavy-tailed distributions; see, for example, \cite{Firpo2007Efficient}, \cite{zhang2018extremal}, \cite{HanKong2019},  \cite{giessing2023debiased} on quantile estimation of treatment effects with categorical treatments or missing data. Our proposed framework can be applied to study both marginal and heterogeneous treatment effects in subpopulations. For heterogeneous treatment effects, we naturally treat the coefficient of each covariate as an unknown function of the treatment dose, referred to as the dose-varying coefficient (dose-VC) function; through its estimator, we can observe how the slope of each covariate changes with the treatment dose. {\color{black}Estimation of these unknown coefficient functions is more challenging than applying conventional nonparametric smoothing methods for VC models \citep[e.g.][]{fan1999statistical,cai2000efficient,kim2007quantile,park2015varying}, since in our setting the potential outcomes appearing in the model are not directly observable. For identification, the reformulated VC model involves an unknown weighting function given by the inverse of GPS. Accordingly, we estimate the coefficient functions using the proposed local ReLU least squares weighting approach.} We show that our proposed estimators for the quantile dose-VC functions and the quantile treatment effects have asymptotic normality for statistical inference. We also propose a multiplier bootstrap method to calculate the confidence bands for the quantile dose-response functions, avoiding the estimation of the asymptotic variance, which is nontrivial in the quantile treatment effect setting.

The rest of the paper is organized as follows. Section \ref{sec:IT} provides the basic framework, including the quantile dose-response functions and the dose-VC functions. Section \ref{sec:estimation} introduces a new identification of the weighting function and our proposed local ReLU LS weighting approach. Section \ref{sec:mixH} presents the new mixed fractional Sobolev ball. Section \ref{sec:asymptotics} studies the large-sample properties, and Section \ref{sec:UI} of the Supplementary Materials \citep{JiangLiMaZhang2026Supplement} provides a multiplier bootstrap method for inference. Sections \ref{simu_study} and \ref{realdata} include the simulation and real data experiments. All technical proofs and additional simulation results are provided in the online Supplementary Materials \citep{JiangLiMaZhang2026Supplement}.

\textbf{Notations.} For a general measure  $\mu(\cdot)$ on $\mathcal{T}\times\mathcal{X}$, we denote the $L^2(\mu)$ norm of an arbitrary function $h(\cdot,\cdot):\mathcal{T}\times\mathcal{X}\to\mathbb{R}$ by $\|h\|_{\mu}:=\{\int_{\mathcal{T}\times\mathcal{X}}|h(t,\bs{x})|^2d\mu(t,\bs{x})\}^{1/2}$. Let $f_{TX}$ (resp. $F_{TX}$) be the joint probability density function (resp. cumulative distribution function) of $(T,\boldsymbol{X})$. Let $f_{X|T}$ (resp. $F_{X|T}$) be the conditional probability density function (resp. conditional cumulative distribution function) of $\bs{X}$ given $T$. For every \emph{fixed} $t\in\mathcal{T}$, let $F_{tX}(\bs{x}):=\int_{-\bs{\infty}}^{\bs{x}}f_{TX}(t,\bs{w})d\bs{w}=\int_{-\bs{\infty}}^{\bs{x}}f_{X|T}(\bs{w}|t)d\bs{w}\cdot f_{T}(t)$. For a generic function $h(\cdot,\cdot):\mathcal{T}\times\mathcal{X}\to \mathbb{R}$, we denote its $L^2(TX)$-norm  by $\|h\|_{F_{TX}}:=\{\int_{\mathcal{T}\times\mathcal{X}} |h(t,\bs{x})|^2dF_{TX}(t,\bs{x})\}^{1/2}$. For a generic function $h(\cdot):\mathcal{X}\to \mathbb{R}$, we define its \emph{partial} $L^2(tX)$-norm  by $\|h\|_{F_{tX}}:=\{\int |h(\bs{x})|^2dF_{tX}(\bs{x})\}^{1/2}$.
\section{Basic Framework \& Estimation Procedure} \label{sec:IT}
Let $T$ denote a continuous treatment variable with support $\mathcal{T}\subset \mathbb{R}$, where $\mathcal{T}$ is a continuum subset and $T$ has a density function $f_{T}(t)$. Let $Y^{\ast}(t)$ denote the potential response when treatment $T=t$ is assigned, and the observed outcome is denoted by $Y=Y^*(T)$. Let $\boldsymbol{X}\in \mathcal{X}\subset \mathbb{R}^{p}$ denote a $p$-dimensional vector of observable covariates, where  $p\in\mathbb{N}$ is the dimension of the covariates $\bs{X}$ that is allowed to grow to infinity, and $\mathcal{X}$ is the support of $\boldsymbol{X}$ that is compact in $\mathbb{R}^p$. Without loss of generality, we assume $\mathcal{X}\equiv [0,1]^p$ throughout this article. The conditional probability density function $f_{Y|X,T}(y|\boldsymbol{x},t)$ is assumed to be continuous. Our goal is to conduct causal inference of conditional quantile treatment effects given the values of a set of covariates $\bs{Z}=(Z_1,...,Z_{d_Z})^{\top}$ of our interest. The covariates $\bs{Z}$ can be a
    known transformation of $\boldsymbol{X}$ such that $\bs{Z}=(Z_1,...,Z_{d_Z})^{\top}=(H_1(\boldsymbol{X}),...,H_{d_Z}(\boldsymbol{X}))^{\top}\in\mathbb{R}^{d_Z}$ , with dimension $d_{Z}< p$
    and support $\mathcal{Z}$. Some examples of the transformation are  $\bs{Z}=(X_{1},...,X_{d_Z})^{\top}$, a subset of $\boldsymbol{X}$, or $%
    \bs{Z}=(\mathds{1}\left( \boldsymbol{X}\in \mathcal{X}_{1}\right),...,\mathds{1}\left( \boldsymbol{X}\in \mathcal{X}_{d_Z}\right))^{\top}
    $, with $\cup _{j=1}^{d_Z}\mathcal{X}_{j}=\mathcal{X}$.
    The covariates
    $\bs{Z}$ shall be used to model the heterogeneity in the treatment effect
    function across subpopulations. Assume that $d_Z$ is a \emph{fixed}  integer. Our studied framework can naturally include the marginal quantile treatment effects as a special case, as discussed below. 

{\color{black}
For any given $\tau\in(0,1)$ and treatment level $t\in\mathcal T$, we define
the $\tau^{th}$ \emph{conditional quantile dose-response function} (CQDRF) of
the potential outcome $Y^*(t)$ given $\bs Z=\bs z$ as
\[
Q_\tau(t,\bs z)
:=
\inf\left\{q\in\mathbb R:
P\{Y^*(t)\le q\mid \bs Z=\bs z\}\ge \tau
\right\}.
\]
Equivalently, the potential outcome can be represented as
\begin{align}\label{model:quantiles}
        Y^*(t)=Q_{\tau}(t,\bs{Z})+\varepsilon_{t},
\end{align}
where $\varepsilon_{t}:=Y^*(t)-Q_{\tau}(t,\bs Z)$
is the treatment-level-specific quantile regression residual. By construction,
the conditional $\tau$th quantile of $\varepsilon_{t}$ given $\bs Z$ is
zero for all $t$. No conditional mean-zero restriction is imposed on
$\varepsilon_{t}$. When $Q_\tau(t,\bs z)$ is differentiable with respect
to $t$, its partial derivative $\partial_t Q_\tau(t,\bs z)$ is referred to as
the $\tau^{th}$ \emph{conditional quantile treatment effect} (CQTE). 

The CQDRF and CQTE provide a distributional perspective on treatment effects across subpopulations characterized by $\bs Z$. In the smoking-expenditure example, mean-based analyses summarize average changes overall or within subgroups defined by covariates such as sex, education, or age, but cannot distinguish between a broad shift in the conditional outcome distribution and changes concentrated among individuals with high costs. By tracing conditional quantiles across treatment intensities, the CQDRF can reveal upper-tail effects and differences across covariate-defined subpopulations. Such heterogeneity is not captured by ATE, CATE, or conditional mean dose-response analyses.

Let $\rho_{\tau}(v):=v\{\tau-\mathds{1}(v\leq 0)\}$ be the check function.
For a fixed $t$, if the conditional $\tau^{th}$ quantile of $Y^*(t)$ given
$\bs Z=\bs z$ is unique for almost every $\bs z$, then $Q_\tau(t,\cdot)$ is the
almost surely unique minimizer of the causal quantile regression objective
\[
Q_{\tau}(t,\cdot)
\in
\argmin_{q(t,\cdot)}
\mathbb{E}\left[
\rho_{\tau}\left\{Y^{\ast }(t)-q(t,\bs{Z})\right\}
\right],
\]
where the minimization is over measurable functions of $\bs Z$ for which the
expectation is well defined. A sufficient condition for uniqueness is that the
conditional distribution function of $Y^*(t)$ given $\bs Z=\bs z$ is strictly
increasing in a neighborhood of $Q_\tau(t,\bs z)$. If uniqueness fails, the
argmin should be interpreted as set-valued, and our notation
$Q_\tau(t,\bs z)$ refers to the lower conditional $\tau$th quantile defined
above.}

 Different from typical quantile regression  \citep{he1996general,he1996bivariate,he1998bivariate,he2023robust,ZhongWang2024}, the potential outcome $Y^*(t)$ in (\ref{model:quantiles}) is inherently unobservable. In observational studies, the dependence between
$T$ and $Y^*(t)$ leads to confounding, so the CQDRF $Q_{\tau}(t,\cdot)$ is not identifiable from the observed data $(T,\bs{X},Y)$ without additional assumptions.  To identify CQDRF $Q_{\tau}(t,\cdot)$, we impose the unconfoundedness condition commonly used in the causal inference literature \citep{hirano2004propensity}.  To make this assumption more plausible, it is preferable to include a rich set of confounders, i.e., the dimension $p$ is typically large.  
    The following assumption comprises the Stable Unit Treatment Value Assumption (SUTVA), positivity, and unconfoundedness, which are commonly imposed for identification (see \cite{imbens2015causal,kennedy2017non}).
    \begin{assumption}\label{as:TYindep}
\textbf{(i) SUTVA.}  
(I) \emph{(Consistency)} If $T=t$, then $Y = Y^*(t)$.  
(II) \emph{(No interference)} For each unit, the outcome depends only on its own treatment and not on the treatments received by other units.

\textbf{(ii) Positivity.}  
The conditional density satisfies
$
f_{T \mid X}(t \mid \boldsymbol{x}) \ge C > 0, 
$
for all $\boldsymbol{x} \in \mathcal{X}$.

\textbf{(iii) Unconfoundedness.}  
    For every $t\in \mathcal{T}$, $T$
    is independent of $Y^{\ast }(t)$ given $\boldsymbol{X}$, i.e., $Y^{\ast }(t)\perp T|\boldsymbol{X}$.
\end{assumption}
{\color{black}
The positivity (or overlap) condition plays a central role in identification and estimation for causal inference with continuous treatments.
It requires that, for each treatment level $t$ and covariate value $\boldsymbol{x}$ in the relevant support, the conditional density  $f_{T\mid X}(t\mid \boldsymbol{x})$  is bounded away from zero. This assumption ensures that all treatment levels of interest are sufficiently represented across covariate strata, thereby enabling the identification of the causal dose-response function; see, e.g., \citet{hirano2004propensity,imbens2015causal,kennedy2017non} for classical formulations in continuous treatment settings.

However, it is well recognized that this condition can be strong in practice, especially when the covariate dimension is moderate or high, or when the treatment assignment mechanism exhibits strong confounding. In such settings, the effective support of the treatment distribution may vary substantially across covariate-defined subpopulations, even when the marginal treatment distribution appears to have adequate support. Near-violations of positivity can then produce large reciprocal-GPS values and highly variable weighting estimators. As discussed by \citet{DDFLS21}, overlap may become increasingly fragile as the dimension of the confounders grows, even under relatively mild dependence structures.

When adequate support is unavailable, one may instead restrict the treatment range or target population, use trimming or overlap-based estimands, or consider stochastic interventions; see, for example, 
\citep{crump2009dealing,diaz2012population,kennedy2019nonparametric,branson2023trimming,schindl2024incremental}. These strategies modify the population, treatment region, or causal estimand rather than solve positivity for the original point-treatment estimand. Accordingly, all causal interpretations in this paper are restricted to populations and treatment regions in which SUTVA, unconfoundedness, and the stated positivity condition hold.
The proposed methodology therefore does not circumvent positivity. Directly estimating the reciprocal GPS changes how the weighting function is estimated; it does not change the identifying assumptions or enlarge the treatment and covariate regions over which causal effects are identified. In particular, if the true conditional density is near zero, the reciprocal GPS remains large regardless of how it is estimated.
}

 Under Assumption \ref{as:TYindep},  for every $t\in\mathcal{T}$, the CQDRF $Q_{\tau}(t,\cdot):\mathbb{R}^{d_Z}\to\mathbb{R}$ can be identified as:
\begin{align}  \label{iden_weighted_q}
    Q_{\tau}(t,\cdot)=\argmin_{q(t,\cdot)}
    \mathbb{E}\left[\pi_t(\boldsymbol{X}) \rho_{\tau}\left( Y-q(t,\boldsymbol{Z})\right)|T=t\right],
\end{align}
where  the weighting function:
$$\pi _{t}(\boldsymbol{X}):=1/f_{T|X}(t|\boldsymbol{X});$$
$f_{T|X}(t|\boldsymbol{X})$ is called the \emph{generalized propensity score} (GPS) in  \citep{hirano2004propensity}, so $\pi_t(\boldsymbol{X})$ is the inverse of GPS. The proof of identification \eqref{iden_weighted_q} is given in Appendix \ref{app:iden_weighted}.

For inference of the CQDRF, the multidimensional covariate $\boldsymbol{Z}$ presents significant challenges. Fully nonparametric approaches, such as linear sieve or kernel regression, suffer from poor performance when
$d_Z>3$ due to the curse of dimensionality. Neural networks, while often providing superior estimation accuracy, complicate statistical inference because of limited interpretability. On the other hand, conventional linear models with interaction terms, given as $Q_{\tau }(t,\bs{z})=a_{\tau ,0}+b_{\tau ,0}\cdot t+\bs{a}_{\tau }^{\top }\bs{z}+\bs{b}_{\tau }^{\top }\bs{z}\cdot t=a_{\tau
,0}+b_{\tau ,0}\cdot t+\sum\nolimits_{j=1}^{d_{Z}}\left( a_{\tau ,j}+b_{\tau
,j}\cdot t\right) z_{j}$, are interpretable but impose restrictive linear dose–response assumptions. To resolve this trade-off, we propose a dose-varying coefficient (dose-VC) semiparametric model that balances robustness and interpretability by allowing each covariate's effect to vary nonlinearly with the treatment dose, while preserving a clear causal interpretation:
    \begin{align}\label{model:VC}
        Q_{\tau}(t,\bs{z})=\bs{a}_{\tau}(t)^{\top}\bs{z}=a_{\tau,1}(t)z_1+\cdots+a_{\tau,d_Z}(t)z_{d_Z},
    \end{align}
    where the coefficients $\bs{a}_{\tau}(\cdot):\mathcal{T}\to \mathbb{R}^{d_Z}$ are called the $\tau^{th}$ \emph{quantile dose-VC functions} (QDVCF). {\color{black}By \eqref{iden_weighted_q} and \eqref{model:VC}, the QDVCF $\bs{a}_{\tau}(\cdot)$ can be identified pointwisely as follows: for every $t\in\mathcal{T}$,
   \begin{align}  \label{iden_weighted}
\bs{a}_{\tau}(t)=\argmin_{\bs{a}\in \mathbb{R}^{d_Z}}	\mathbb{E}\left[\pi_t(\boldsymbol{X}) \rho_{\tau}\left( Y-\bs{a}^{\top}\boldsymbol{Z}\right)|T=t\right].
\end{align} 
 Then CQTE is $\partial_tQ_{\tau}(t,\bs{z})=\bs{b}_{\tau}(t)^{\top}\bs{z}$, where $\bs{b}_{\tau}(t):=\partial_t\bs{a}_{\tau}(t)$.} The goal of this paper is to estimate  the CQDRF $Q_{\tau}(t,\bs{z})$ and CQTE $\partial_{t}Q_{\tau}(t,\bs{z})$ from an independent and identically distributed (i.i.d.) sample $\{\bs{O}_i\}_{i=1}^N:=\{T_i,\boldsymbol{X}_i,Y_i\}_{i=1}^N$ drawn from the joint distribution of $\bs{O}:=(T,\boldsymbol{X},Y)$. 
 
 {\color{black}Based on \eqref{iden_weighted},
 given an estimator of the weighting function $\pi_t(\bs{X})$ (to be constructed later), denoted by $\widehat{\pi}_t(\bs{X})$, we adopt a local linear regression approach \citep{fan1996Local,fan1994robust} to estimate $\bs{a}_{\tau}(\cdot)$. Specifically,  for $t'$ in a neighborhood of $t$, each unknown coefficient function $a_{\tau,j}(\cdot)$ is locally approximated by a linear function: $a_{\tau,j}(t')\approx a_{\tau,j}(t)+a'_{\tau,j}(t)(t'-t):= a+b(t'-t)$. This leads to the following estimator of $\bs{a}_{\tau}(\cdot)$ and its derivative $\bs{b}_{\tau}(\cdot)$: 
  \begin{align}\label{def:estimatorab}
        \{\widehat{\boldsymbol{a}}_{\tau}(t),\widehat{\boldsymbol{b}}_{\tau}(t)\}:=\argmin_{(\boldsymbol{a},\boldsymbol{b})}        \sum\nolimits_{i=1}^N\widehat{\pi}_{t}(\bs{X}_i) \rho_{\tau}\left( Y_i-\{\bs{a}+(T_i-t)\bs{b}\}^{\top}\bs{Z}_{i}\right)\mathcal{K}_h\left(T_i-t\right).
    \end{align}
where $\mathcal{K}_h\left(T-t\right):=\mathcal{K}\left(\{T-t\}/h\right)$, $\mathcal{K}(\cdot)$ is a second-order univariate kernel function. Compared with conventional nonparametric methods for estimating VC models in mean or quantile regression \citep[e.g.][]{hastie1993varying,fan1999statistical,cai2000efficient,kim2007quantile,park2015varying}, estimating the dose‑VC in model (3) is more challenging. This is mainly due to the presence of the unknown weighting function $\pi_t(\bs{X})$ and the possibly high‑dimensional covariates $\bs{X}$, whose dimension may grow with the sample size. If standard nonparametric techniques such as kernel smoothing or linear splines are used to construct $\widehat{\pi}_t$, the resulting estimator would suffer from the curse of dimensionality.}

\subsection{Local ReLU Least Squares Weighting}  \label{sec:estimation}
 One straightforward approach to estimating $\bs{a}_{\tau}(t)$ is based on IPW, i.e.,  first estimating the conditional density function $f_{T|X}(t|\bs{X})$, and then substituting its inverse into  \eqref{iden_weighted}. However, estimating the conditional density function is a challenging problem, especially when the dimension of the covariates $\bs{X}$ is large \citep{efromovich2010dimension}. In addition,  the IPW estimator, even in a simpler circumstance of the binary treatment,  is known to be sensitive to small changes in the denominator, which makes its finite performance poor in practice; see \cite{KS07} and \cite{li2023instability} for discussion. Its performance can be even worse in the continuous treatment setting, which involves the inverse of the estimated conditional density.

 Instead of focusing on GPS $f_{T|X}(t|\bs{X})$, we {\color{black}directly identify} $\pi_t(\bs{X})$, the inverse of GPS, based on {\color{black}minimizing} the local mean squared error.
 For every $t\in\mathcal{T}$ and any function $\pi(\cdot)\in L^2(tX)$, we consider the $L^2(tX)$  distance between $\pi(\cdot)$ and $\pi_t(\cdot)$:
    \begin{align*}
        L_t(\pi):=&\|\pi-\pi_t\|_{F_{tX}}^2=\int_{\mathcal{X}}\{    \pi(\boldsymbol{x})-\pi_t(\boldsymbol{x})\}^2f_{TX}(t,\boldsymbol{x})d\bs{x}\\
        =&\int_{\mathcal{X}}\pi(\boldsymbol{x})^2f_{TX}(t,\boldsymbol{x})d\boldsymbol{x}-2\int_{\mathcal{X}}\pi(\boldsymbol{x})\pi_t(\boldsymbol{x})f_{TX}(t,\boldsymbol{x})d\boldsymbol{x}+\int_{\mathcal{X}}\pi_t^2(\boldsymbol{x})f_{TX}(t,\boldsymbol{x})d\boldsymbol{x}.\notag
    \end{align*}
    It is obvious for every  $t\in\mathcal{T}$:
        $L_t(\pi)\geq 0\ \text{for all}\ \pi(\cdot)\in L^2(tX);     L_t(\pi)=0 \Leftrightarrow \pi(\cdot)=\pi_t(\cdot) \  a.s. $
    Ignoring the last term in $L_t(\pi)$ not involving $\pi(\cdot)$, with a slight abuse of notation,  we have
    \begin{align}
L_t(\pi)= \mathbb{E}\left[\pi(\boldsymbol{X})^2|T=t\right]\cdot f_T(t)-2\cdot \mathbb{E}\left[\pi(\boldsymbol{X})\right] ;\label{def:Lt}
    \end{align}
    \begin{align}\label{def:pit}
    \text{and} \    \pi_t(\cdot)=\arg\min\nolimits_{\pi(\cdot)\in L^2(tX)} L_t(\pi).
    \end{align}

To construct the estimator for $\pi_t(\cdot)$, we consider the two-layer ReLU-type networks defined by
    \begin{align}
        \mathcal{G}(B,&r,p,m)
        =\bigg\{g:g(\boldsymbol{x})=g_0(\boldsymbol{x};\bs{\gamma}_0)+\frac{B}{r}\sum\nolimits_{j=1}^{r} \gamma_j\psi(\bs{\omega}_j^\top \boldsymbol{x}),\ \bs{\omega}_j=(\omega_{j1},...,\omega_{jp})^\top\in\mathbb{R}^{p}, \notag\\ & \qquad \qquad \|\bs{\omega}_{j}\|_2= 1, \ |\gamma_j|\leq 1, \ j\in\{1,...,r\}, \ B\in \mathbb{R}^+   \bigg\},\label{def:Gp}
    \end{align}
    where $\psi(a)=\max\{a,0\}^{m-1}$ is the ReLU-type activation function for $a\in\mathbb{R}$, and $g_0(\boldsymbol{x};\bs{\gamma}_0)$ is a parametric function indexed by an unknown parameter vector $\bs{\gamma}_0$ and its functional form depends on the type of ReLU function. When $m=2$, $\psi(a)=\max\{a,0\}$ is the standard ReLU function and $g_0(\boldsymbol{x};\bs{\gamma}_0)=\bs{\gamma}_0^{\top}\boldsymbol{x}$; when $m=3$, $\psi(a)=\max\{a,0\}^{2}$ is the squared ReLU  function and $g_0(\boldsymbol{x};\bs{\gamma}_0)=\bs{\gamma}_{01}^{\top}\boldsymbol{x}+\boldsymbol{x}^{\top}\bs{\Gamma}_{02}\boldsymbol{x}$, where  $\bs{\gamma}_{0}=\{\bs{\gamma}_{01}^{\top},\bs{\gamma}_{02}^{\top}\}^{\top}$ and $\bs{\gamma}_{02}=\text{vector}(\bs{\Gamma}_{02})$ \citep{klusowski2018approximation}.
 $\mathcal{G}(B,r,p,m)$ is the collection of output functions for ReLU networks with $p$-dimensional input feature $\bs{x}$,  a single hidden layer with $r$ hidden units and an activation function $\psi$, real-valued input-to-hidden unit weights $(\bs{\omega}_j)$ and hidden-to-output weights  $(\gamma_j^*:=B\gamma_j)$. Note that for any outer parameter $\gamma_j^*\in \mathbb{R}$, it can be written as $\gamma_j^*=B\gamma_j$ with $\ |\gamma_j|\leq 1$, and $B$ is a scale factor of all  $\gamma_j^*$'s. Both $r$ and $B$ are allowed to increase with the sample size $N$, which will be discussed in Section \ref{sec:asymptotics}. The ReLU network in (\ref{def:Gp}) comes from the class given in \cite{klusowski2018approximation}, which admits a universal approximation for any function in $L^2(tX)$. The difference is that we change their $L_1$ constraint on the inner parameters $\bs{\alpha}_j$ to a $L_2$ normalization $\|\bs{\omega}_{j}\|_2= 1$. This normalization has been commonly used in semiparametric index models, see \cite{hardle2004nonparametric}.  To facilitate our subsequent statistical applications, we allow $r=r_N$ and $B=B_N$ to depend on the sample size $N$.  We denote the resulting ReLU network space with $r_N$ nodes as
\begin{align}\label{def:GN}
\mathcal{G}_{N}=\mathcal{G}_{r_N}:=\mathcal{G}(B_N,r_N,p,m).
\end{align}

{\color{black}
Based on \eqref{def:Lt} and \eqref{def:pit}, we estimate $\pi_t(\cdot)$ via a local least squares (LS) procedure, where $\pi_t(\cdot)$ is approximated within the ReLU network class $\mathcal{G}_N$. Specifically, let $\mathcal{K}(\cdot)$ be a univariate second-order kernel satisfying Assumption \ref{as:kernel}, and define $\mathcal{K}_{h_0}(T-t):=\mathcal{K}(\{T-t\}/h_0)$. The first term in \eqref{def:Lt} is 
$$\mathbb{E}\left[\pi(\boldsymbol{X})^2|T=t\right]\cdot f_T(t)=\int
\pi(\boldsymbol x)^2\frac{f_{T,X}(t,\boldsymbol x)}{f_T(t)}d\boldsymbol x\cdot f_T(t)=\int
\pi(\boldsymbol x)^2f_{T,X}(t,\boldsymbol x)d\boldsymbol x.$$
As shown in Equation (6.1.15) of \citet{bierens1994nw}, a Nadaraya--Watson kernel estimator of $\int
\pi(\boldsymbol x)^2f_{T,X}(t,\boldsymbol x)d\boldsymbol x$ is $\frac{1}{Nh_0}\sum_{i=1}^N \pi(\boldsymbol{X}_i)^2\mathcal{K}_{h_0}(T_i-t)$. As a result, we define the empirical criterion
\begin{align}\label{def:Lthat}
\widehat{L}_{t,h_0}(\pi):=\frac{1}{N}\sum_{i=1}^N \ell_{t,h_0}(T_i,\boldsymbol{X}_i;\pi) =\frac{1}{Nh_0}\sum_{i=1}^N \pi(\boldsymbol{X}_i)^2\mathcal{K}_{h_0}(T_i-t)
-\frac{2}{N}\sum_{i=1}^N \pi(\boldsymbol{X}_i),
\end{align}
which serves as a kernel-smoothed sample analog of the population criterion $L_t(\pi)$ in \eqref{def:Lt}.
}

Let $\widehat{\pi}_{t,h_0}(\cdot)$ denote the \emph{local ReLU least squares (LS)} estimator of the weighting function $\pi_t(\cdot)$, obtained by optimizing (\ref{def:Lthat}), satisfying:
    \begin{align}\label{def:pithat}
        \widehat{L}_{t,h_0}(\widehat{\pi}_{t,h_0})\leq \inf\nolimits_{\pi\in \mathcal{G}_N} \widehat{L}_{t,h_0}(\pi)+\epsilon_N^2,
    \end{align}
    where $\epsilon_N=o(\{Nh_0\}^{-1/2})$.  The solution obtained in (\ref{def:pithat}) can be a local minimizer with its loss function value not far away from that of the global minimizer. {\color{black}Substituting $\widehat{\pi}_{t}=\widehat{\pi}_{t,h_0}$ into \eqref{def:estimatorab}, we obtain the estimators of $Q_{\tau}(t,\boldsymbol{z})$ and its partial derivative $\partial_{t}Q_{\tau}(t,\boldsymbol{z})$ as}
    \begin{align}\label{def:ghat}
        \widehat{Q}_{\tau}(t,\boldsymbol{z})=\widehat{\boldsymbol{a}}_{\tau}(t)^{\top}\bs{z} \ \text{and} \ \widehat{\partial_t Q}_{\tau}(t,\boldsymbol{z})=\widehat{\boldsymbol{b}}_{\tau}(t)^{\top}\bs{z},
    \end{align}
    where   $\widehat{\boldsymbol{a}}_{\tau}(t)=(\widehat{a}_{1\tau}(t),...,\widehat{a}_{d_Z\tau}(t))^{\top}$, $\widehat{\boldsymbol{b}}_{\tau}(t)=(\widehat{b}_{1\tau}(t),...,\widehat{b}_{d_Z\tau}(t))^{\top}$, and
    \begin{align}\label{def:abhat}
        \{\widehat{\boldsymbol{a}}_{\tau}(t),\widehat{\boldsymbol{b}}_{\tau}(t)\}:=\arg\min_{(\boldsymbol{a},\boldsymbol{b})}
        \sum _{i=1}^N\widehat{\pi}_{t,h_0}(\bs{X}_i) \rho_{\tau}\left( Y_i-\{\bs{a}+(T_i-t)\bs{b}\}^{\top}\bs{Z}_{i}\right)\mathcal{K}_h\left(T_i-t\right).
    \end{align}
    The bandwidth $h$ can be different from $h_0$. We call $\widehat{Q}_{\tau}(t,\boldsymbol{z})$ and $\widehat{\partial_t Q}_{\tau}(t,\boldsymbol{z})$  the local ReLU LS weighting (LReLU-LSW) estimators of CQDRF and CQTE, respectively.  {\color{black}Although the true CQDRF $Q_{\tau}(t,\bs{z})$ is, by definition, non‑decreasing in $\tau$, the estimator $\widehat{Q}_\tau(t,\bs{z})$ may exhibit quantile crossing or non‑monotonicity unless explicit constraints are imposed. While existing techniques (e.g., \citet{bondell2010noncrossing}) can mitigate this issue, our current focus is on inference at a single quantile level. Enforcing monotonicity, through constrained optimization, rearrangement methods, or monotone parameterizations, remains an important direction for future research.
  \begin{rk}
The positivity condition on the true GPS, imposed in Assumption \ref{as:TYindep}(ii), is a fundamental requirement for identification and valid causal inference. Our proposed method is not intended to circumvent it, which remains necessary for identifying causal effects. Rather, the motivation for direct reciprocal-GPS estimation is to reduce the numerical instability and variance inflation that commonly arise in practice when the GPS is first estimated and then inverted. 
In the simulations of Section \ref{simu_study}, Figure \ref{fig:fig4} shows that LReLU-LSW achieves lower log-MSE and variability than conventional IPW and other alternatives, suggesting improved finite-sample stability under positivity.
  \end{rk}

\begin{rk}
We use a two-layer ReLU network to estimate $\pi_t(\cdot)$ because it aligns with our approximation theory, which provides explicit convergence rates for the local least-squares estimator of the reciprocal GPS under mixed fractional Sobolev smoothness. Moreover, because localization yields an effective sample size of order $Nh_0$, this simple architecture also facilitates stable implementation and tractable asymptotic analysis.


This choice does not preclude the use of deeper architectures. When the target function exhibits a compositional or hierarchical structure, deep neural networks can provide more efficient approximations by exploiting the underlying compositional structure \citep{Schmidt2020}. The framework of \citet{Schmidt2020} assumes that the component functions belong to standard Sobolev classes. An interesting direction for future research is to replace these Sobolev classes with mixed fractional Sobolev classes for the component functions. Such an extension could leverage both compositional structure and mixed smoothness, potentially yielding improved approximation properties in high-dimensional settings. We leave this interesting yet technically challenging extension for future research. 
\end{rk}
\begin{rk}
    To address the curse of dimensionality in nonparametric estimation, we adopt a new approach. While \cite{Schmidt2020} proposed a low-dimensional structural function class using compositional structures, our method eliminates this structural requirement. Instead, in the next section, we enhance the smoothness of the standard Sobolev class by introducing a function class called the mixed fractional Sobolev ball that can be effectively approximated by two-layer neural networks without incurring the ``curse of dimensionality". This construction offers both theoretical robustness and practical computational efficiency.  
\end{rk}
}

 \subsection{Mixed Fractional Sobolev Ball}\label{sec:mixH}
For a nonnegative integer $m\in\mathbb{N}$, let $\mathcal{W}^{m}(\mathcal{X})$ be the  regular Sobolev ball of order $m$ defined by
        \begin{align}\label{def:W^m}
            \mathcal{W}^{m}(\mathcal{X}):=\bigg\{f\in L^2(\mathcal{X}):   \sup_{\{\forall\bs{\alpha}\in \mathbb{N}^p:|\bs{\alpha}|_{1}\leq m\}} \int_{\mathcal{X}} \left|D^{\bs{\alpha}}f(\bs{x})\right|^2d\bs{x}\leq 1  \bigg\},
        \end{align}
where $|\bs{\alpha}|_1:=\sum_{j=1}^p|\alpha_j|$ is the $\ell^1$-norm of the integer vector $\bs{\alpha}=(\alpha_1,...,\alpha_p)\in \mathbb{N}^p$. It is known that the minimax rate of any nonparametric estimators, including neural network estimators, for the regression function in $\mathcal{W}^{m}(\mathcal{X})$ is of $N^{-m/(p+2m)}$ \citep{stone1982}, which suffers from the `curse of dimensionality' when $p$ is large. Thus, identifying a ``good" target function space is crucial for machine learning algorithms  \citep{EMWU2022}, as they can handle high-dimensional data better than conventional nonparametric smoothing methods, such as splines and local kernels.

Notably, the Barron-type functions have received considerable attention and can potentially alleviate the curse of dimensionality.  Since \(f\) is defined on the bounded domain
\(\mathcal X=[0,1]^p\), following
\citet[Remark~4]{klusowski2018approximation}, its Fourier-analytic quantities
are understood in terms of an extension of \(f\) to \(\mathbb R^p\).
For notational simplicity, we use \(f\) to denote both the function on
\(\mathcal X\) and its extension whenever no confusion arises.
 \cite{klusowski2018approximation} consider
the Fourier transform
    \begin{align}\label{def:ftilde}
        \widetilde{f}(\bs{a}):=\frac{1}{(2\pi)^{p}}\int_{\mathbb{R}^{p}}\exp\left(-i \bs{a}^\top \bs{x} \right)f(\bs{x})d\bs{x},
    \end{align}
for $\bs{a}=(a_1,...,a_p)^{\top}\in\mathbb{R}^p$. If $\widetilde{f}$ is integrable, i.e., $\int_{\mathbb{R}^p}|\widetilde{f}(\bs{a})|d\bs{a}<\infty $, by Fourier
inversion theorem, the function $f(\cdot)$ can be written as the inverse transform of its Fourier function:
\begin{equation}\label{def:ffourier}
f(\bs{x})=\int_{\mathbb{R}^p} \exp\left(i \bs{a}^\top \bs{x} \right)\widetilde{f}(\bs{a}) d\bs{a} .
\end{equation}
Define the $m^{th}$ Fourier moment of $f(x)$ as
\begin{equation}\label{def:vfm}
v_{f,m}:=\int_{\mathbb{R}^p} |\bs{a}|_1^m|\widetilde{f}(\bs{a})|d\bs{a},
\end{equation}
where $|\bs{a}|_1:=\sum_{i=1}^p|a_i|$ and $m\in\mathbb{N}$. Theorems 2 and 3 in \cite{klusowski2018approximation} state that if $f$ admits the representation in (\ref{def:ffourier}) and $v_{f,m}<\infty$, there is a two-layer ReLU-type network approximator given in (\ref{def:Gp}) with $B\leq 2 v_{f,m}$ satisfying
    \begin{align}\label{rate:ReLU}
        \inf_{g\in  \mathcal{G}(B,r,p,m)}\|f-g\|_{\mu}\leq \text{const}\times v_{f,m}\cdot r^{-\frac{1}{2}-\frac{1}{p}},
    \end{align}
 for $m=2,3.$ We see that the term $r^{-\frac{1}{2}-\frac{1}{p}}$ in (\ref{rate:ReLU}) is not affected by the dimensionality problem anymore, as $r^{-\frac{1}{2}-\frac{1}{p}}\leq r^{-\frac{1}{2}}$ no matter how large $p$ is. To have the nice approximation rate given in  (\ref{rate:ReLU}), the target function needs to have a bounded Fourier norm, i.e., $v_{f,m}<\infty$. In nonparametric regression literature, the regression function is often assumed to satisfy a smoothness condition as it is easier to check in practice. We are curious about what kind of smooth functions can have a bounded Fourier norm, which still remains an unclear question, so their ReLU network approximator can have the approximation rate given in  (\ref{rate:ReLU}).

 To answer this question, we propose a smooth class called the “mixed fractional Sobolev ball” that is defined through the fractional derivative. We show that functions in this class have a bounded Fourier norm and derive an explicit bound for the Fourier norm in terms of the covariate dimension. More importantly, the mixed fractional Sobolev ball is closely related to the regular Sobolev ball (\ref{def:W^m}) used in nonparametric regression. We show that functions in the fractional Sobolev ball need to be slightly smoother in each coordinate than functions in the regular Sobolev ball to break the curse of dimensionality.

      One reason we use fractional derivatives in the definition of the mixed fractional Sobolev ball is that we only require functions in this class to be $\delta$ smoother in each coordinate than functions in the regular Sobolev ball, for
      $\delta \in (0,1)$, which does not need to be a positive integer. Note that the definition of fractional derivative is not unique. In this article, we adopt the fractional derivative defined by using the Fourier transform, which aligns with the Fourier-analytic notion of Barron-type functions. This definition is also widely used in quantum mechanics and signal processing; see \cite{tseng2000computation,bagarello2020fourier}. We elaborate its definition as follows.
{\color{black}\begin{definition}[Fractional derivative]
If $\int_{\mathbb{R}^p}|\widetilde{f}(\boldsymbol{a})|d\boldsymbol{a}<\infty$, then $f$ admits the Fourier representation
$
f(\boldsymbol{x})=\int_{\mathbb{R}^p} e^{i\boldsymbol{a}^\top \boldsymbol{x}} \widetilde{f}(\boldsymbol{a}) d\boldsymbol{a}.
$
For a fractional multi-index $\boldsymbol{s}=(s_1,\ldots,s_p)\in[0,\infty)^p$, the fractional derivative of $f$ is defined as
\[
D^{\boldsymbol{s}} f(\boldsymbol{x})
:=
\int_{\mathbb{R}^p}
e^{i\boldsymbol{a}^\top \boldsymbol{x}}
\prod_{k=1}^p (i a_k)^{s_k}
\, \widetilde{f}(\boldsymbol{a}) \, d\boldsymbol{a},\]
whenever the integral exists.  In particular, if $\bs{s} =(s_1,...,s_p)\in\mathbb{N}^p$ is a vector of nonnegative integers, the fractional derivative reduces to the classic derivative, i.e.,
$D^{\bs{s}}f(\bs{x})=\frac{\partial^{|\bs{s}|_1}}{\partial x_1^{s_1}\cdots \partial x_p^{s_p}}f(\bs{x}),$
    where $|\bs{s}|_1:=\sum_{j=1}^p|s_j|$ is the $\ell^1$-norm of $\bs{s}$.
\end{definition}}

   
Being motivated by the application of sparse grids in dealing with high-dimensional partial differential equations (PDEs) \citep{bungartz2004sparse}, we first introduce a mixed fractional ball using the fractional derivative.
For a constant $\delta\in  [0,1]$, let $\mathcal{H}_{mix}^{\delta}(\mathcal{X})$ be  the  mixed fractional ball of order $\delta$ defined by
        \begin{align*}
            \mathcal{H}_{mix}^{\delta}(\mathcal{X}):=\bigg\{f\in L^2(\mathcal{X}):   \sup_{\{\forall\bs{\beta}\in [0,1]^p:|\bs{\beta}|_{\infty}\leq \delta\}} \int_{\mathcal{X}} \left|D^{\bs{\beta}}f(\bs{x})\right|^2d\bs{x}\leq 1  \bigg\},
        \end{align*}
        where  $|\bs{\beta}|_{\infty}:=\max\{\beta_1,...,\beta_p\}$ is the  $\ell^{\infty}$-norm of the fractional vector $\bs{\beta}=(\beta_1,...,\beta_p)\in [0,1]^p$.
The upper bound ``$1$" used in the definition of $\mathcal{H}_{mix}^{\delta}(\mathcal{X})$ is only for notational simplicity, and it can be replaced by any finite positive constant.  In particular,  when $\delta=0$, then $\mathcal{H}_{mix}^{0}(\mathcal{X})=\{f\in L^2(\mathcal{X}): \int_{\mathcal{X}} \left|f(\bs{x})\right|^2d\bs{x}\leq 1\}$ is the unit ball in $L^2(\mathcal{X})$ space; {\color{black}when $\delta=1$, the class $\mathcal{H}_{mix}^{1}(\mathcal{X})$
consists of functions whose mixed derivatives of order at most one in each coordinate are square-integrable, i.e., $\mathcal{H}_{mix}^{1}(\mathcal{X})
=
\{
f \in L^2(\mathcal{X}) :
\int_{\mathcal{X}} |D^{\boldsymbol{\beta}} f(\boldsymbol{x})|^2 d\boldsymbol{x} \le 1,
\ \forall \boldsymbol{\beta} \in [0,1]^p
\}$.}

Similar to the definition of the fractional Sobolev space   \citep[Eq. (2.10)]{di2012hitchhiker}, we define the mixed fractional Sobolev ball given as follows.

 \begin{definition}[Mixed  Fractional Sobolev Ball]
For a nonnegative integer $m\in\mathbb{N}$ and a fractional constant $\delta\in [0,1]$,  define the  mixed  fractional Sobolev ball
of order $(m,\delta)$ by
\begin{align}\label{def:W_mix}
        \mathcal{W}_{mix}^{m,\delta}(\mathcal{X}):=\left\{ f\in  L^2(\mathcal{X}): D^{\bs{\alpha}} f\in     \mathcal{H}_{mix}^{\delta}(\mathcal{X}) \ \text{for any} \  \bs{\alpha}\in \mathbb{N}^p \ s.t. \  |\bs{\alpha}|_1\leq m \right\}.
  \end{align}
 \end{definition}

\begin{rk}
In the definition of the mixed fractional Sobolev ball given above, $\delta$ can take any value between 0 and 1. When $\delta=0$, the fractional Sobolev ball $\mathcal{W}_{mix}^{m,0}(\mathcal{X})$ corresponds to the regular
Sobolev ball $\mathcal{W}^{m}$, {\color{black}given as
\begin{equation*}
\mathcal{W}^{m}(\mathcal{X}):=\left\{ f\in L^{2}(\mathcal{X}):\int_{\mathcal{%
X}}\left\vert D^{\boldsymbol{\alpha }}f(\boldsymbol{x})\right\vert ^{2}d%
\boldsymbol{x}\leq 1\ \text{for any}\ \boldsymbol{\alpha }\in \mathbb{N}%
^{p}\ s.t.\ |\boldsymbol{\alpha }|_{1}\leq m\right\} .
\end{equation*}%
When the regression function $f\in \mathcal{W}^{m}(\mathcal{X})$, the minimax rate for any nonparametric estimators, including neural network estimators, is of order $N^{-m/(p+2m)}$ and suffers from the `curse of dimensionality' when $m$ is a fixed integer.
}
In Theorem \ref{thm:vfm_finite}, we will show that when $\delta=1/2+\epsilon$ for an arbitrarily small $\epsilon>0$, the two-layer ReLU network approximator has a fast approximation rate that breaks the `curse of dimensionality'.
\end{rk}

\begin{theorem}\label{thm:vfm_finite}
Let $\mu(\cdot)$ be a general measure on $\mathcal{X}$ that has bounded density with respect to the Lebesgue measure, and $M(\epsilon):= 2\cdot \left\{\int_{0}^{+\infty} \frac{1}{1+|a|^{1+2\epsilon}} da\right\}^{1/2}$ is a universal constant larger than 1. Given any function $f\in \mathcal{W}^{m,1/2+\epsilon}_{mix}(\mathcal{X})$ for 
an arbitrary small $\epsilon>0$, we have  for $m=2,3$,
            $$\inf\nolimits_{g\in   \mathcal{G}(B,r,p,m)}\left\|f-g\right\|_{\mu}\leq \text{const}\times v_{f,m}\cdot r^{-\frac{1}{2}-\frac{1}{p}} \ \text{and} \ v_{f,m}\leq const \times   \{M(\epsilon)\}^{p},$$ where
            $v_{f,m}$ is the $m^{th}$ Fourier moment of $f(\cdot)$ given in (\ref{def:vfm}) and $B\leq 2v_{f,m}$.
    \end{theorem}
  The proof of Theorem \ref{thm:vfm_finite} is given in Appendix \ref{appendix_ANN_approx}. We verify that for any $f\in \mathcal{W}^{m,1/2+\epsilon}_{mix}(\mathcal{X})$, its Fourier norm satisfies $v_{f,m}<\infty$ and derive the growth rate of $v_{f,m}$ with the dimension $p$.
 Theorem \ref{thm:vfm_finite} shows that when the target function  $f\in \mathcal{W}^{m,1/2+\epsilon}_{mix}(\mathcal{X})$, the two-layer ReLU-type networks have an approximation rate that can go to zero as the dimension $p$ goes to infinity with a slow order, since the term $r^{-\frac{1}{2}-\frac{1}{p}}$ would become $r^{-\frac{1}{2}}$ as $p$ increases. However, when the function $f\in \mathcal{W}^{m}(\mathcal{X})$, the nonparametric minimax rate is $N^{-m/(2m+p)}$. This rate deteriorates sharply as $p$ increases. We see that to alleviate the dimensionality problem by ReLU-type networks, we have to consider a smaller function class in which the functions are at least 1/2 order smoother in each covariate coordinate in the sense of the fractional derivative than the functions in the regular Sobolev ball $\mathcal{W}^{m}(\mathcal{X})$.

{\color{black}
\begin{rk}
[Intuition on alleviating the curse of dimensionality]
We provide additional intuition for the weaker dependence on the covariate dimension in Theorem \ref{thm:vfm_finite}. Classical local polynomial, spline, and kernel methods effectively discretize the full $p$-dimensional domain, causing their approximation rates to deteriorate rapidly with $p$.

Theorem \ref{thm:vfm_finite} instead relies on Barron-type ridge approximation \citep{barron1993universal}. Functions with an integrable Fourier transform and a finite Barron-type Fourier moment admit a representation of the form
\[
f(x) \approx \int a(\omega)\,\sigma(\omega^\top x)\,d\omega.
\]
Approximating this integral by a finite sum produces a network of ridge functions and avoids a tensor-product approximation of the input space. Its complexity is therefore governed primarily by the number of hidden units and the Fourier moment. The mixed fractional Sobolev condition ensures sufficient Fourier decay for the Fourier moment to be finite, thereby connecting derivative-based smoothness with neural-network approximation.
\end{rk}
}

\begin{rk}
It is noteworthy that \citet[Remark 15 on page 941]{barron1993universal} and \citet[Section 7.1]{lee1996agnostic} have shown that if the regression function belongs to the regular Sobolev ball of order $m+1+\lfloor p/2 \rfloor$, then the function satisfies $v_{f,m}<\infty$. Functions in this class can have partial derivatives up to $m+1+\lfloor p/2 \rfloor$ order with respect to each coordinate. We can see that  for a fixed $p\in\mathbb{N}$, by taking $\epsilon\in(0,1/p)$, our proposed mixed fractional Sobolev ball $\mathcal{W}_{mix}^{m,1/2+\epsilon}(\mathcal{X})$  is much broader than the regular Sobolev ball $\mathcal{W}^{m+1+\lfloor p/2 \rfloor}(\mathcal{X})$ provided in  \cite{barron1993universal} and \cite{lee1996agnostic}; indeed, we have the following inclusion relation:
\begin{align*}
    &\mathcal{W}^{m+1+\lfloor p/2 \rfloor}(\mathcal{X})\subset \mathcal{W}_{mix}^{m,1/2+\epsilon}(\mathcal{X}) \subset \mathcal{W}^{m}(\mathcal{X}), \quad \text{for} \ \epsilon\in(0,1/p).
\end{align*}
Note that if the regression function $f \in \mathcal{W}^{m}(\mathcal{X})$, no nonparametric estimator, including neural network estimators, can avoid the curse of dimensionality. To break the curse of dimensionality, the flexibility of functional space needs to be sacrificed. We show that our proposed mixed fractional Sobolev ball $\mathcal{W}_{mix}^{m,1/2+\epsilon}(\mathcal{X})$ is much larger than $\mathcal{W}^{m+1+\lfloor p/2 \rfloor}(\mathcal{X})$ given in \cite{barron1993universal} and \cite{lee1996agnostic}.
\end{rk}

\begin{rk}
Compositional models given in \cite{Schmidt2020} represent $f$ as $f=g_q\circ\cdots\circ g_0$, where each component $g_{ij}$ is $t_i$-variate with H\"older smoothness $\beta_i$, yielding the componentwise rate $n^{-\beta_i/(2\beta_i+t_i)}$ . In this paper, we introduce a new smoothness function class for $f(\cdot)$ and establish the convergence rate of its ReLU estimator. A natural extension would combine these approaches by adopting the compositional framework of \citet{Schmidt2020,zhong2022deep} and assuming that each $g_{ij}$ belongs to a mixed fractional Sobolev ball considered in this paper. This formulation would allow $t_i$ to diverge with the sample size and could extend our theory to deeper architectures. We leave this direction for future research.
\end{rk}

\begin{rk}
Section B in the Supplementary Materials \citep{JiangLiMaZhang2026Supplement} provides several examples of popularly used structural
nonparametric functions that belong to the mixed fractional
Sobolev ball $\mathcal{W}_{mix}^{m,\delta }(\mathcal{X})$ defined in (\ref%
{def:W_mix}).
\end{rk}

\section{Statistical Inference} \label{sec:inference}

    \subsection{Large Sample Properties}\label{sec:asymptotics}

    We introduce some conditions to establish the convergence rate of the proposed local ReLU LS estimated weights $\widehat{\pi}_{t,h_0}$.

 \begin{assumption}\label{as:parameter} (i) For every fixed $t\in\mathcal{T}$, we assume that $\pi_t(\cdot)\in \mathcal{W}_{mix}^{m,1/2+\epsilon}(\mathcal{X})$ for $\epsilon>0$ and $m=2,3$; {\color{black}(ii) the probability density function $f_T(t)$ is twice differentiable.}
    \end{assumption}
    \begin{assumption}\label{as:kernel}

        The function $\mathcal{K}(\cdot)$ is a second-order kernel that is a nonnegative symmetric probability density function around zero satisfying: (i) $\int \mathcal{K}(u)du=1$; (ii) $\int u^2\mathcal{K}(u)du=\kappa_{21}\in (0,\infty)$; (iii) $\int \mathcal{K}^2(u)du=\kappa_{02}<\infty$, where {\color{black} $\kappa_{ij}:=\int u^i \mathcal{K}^j(u)du$}.
    \end{assumption}
    \begin{assumption} \label{as:rate_rp}
As \(N\to\infty\), the following conditions hold. (i)  The bandwidth \(h_0\) and the number of hidden units \(r_N\) satisfy $h_0\to0,Nh_0\to \infty,r_N\to \infty$  together with $v_{\pi_t,m}\cdot r_N^{-1/2-1/p}\to 0$. Moreover, the bound on the hidden-to-output weights in
    \eqref{def:Gp} satisfies
        $B_N\le 2v_{\pi_t,m}$. (ii)  The covariate dimension \(p=p_N\in\mathbb N\) is allowed to diverge
    with \(N\), subject to $p\leq d_N\cdot\left(\log \{Nh_0\}\right)^{1/2}$, where $d_N\to 0$ at an arbitrarily slow rate. (iii) The number of hidden units \(r_N\in\mathbb N\) satisfies
        \begin{align*}
            C_1\cdot \{Nh_0\}^{\frac{p+1}{2(p+2)}}\leq r_N \leq C_2\cdot (\log N)^{-\frac{3}{2}}\cdot \{Nh_0\}^{\frac{1}{2}},
        \end{align*}
        where  $C_1$ and $C_2$ are two positive constants. In addition, $\{Nh_0\}^{1/4}\cdot h_0^2\to 0$.
    \end{assumption}



     Assumption \ref{as:parameter} is a smoothness condition imposed on $\pi_t(\cdot)$, as discussed in detail in Section \ref{sec:mixH}.   {\color{black}Requiring the reciprocal GPS to belong to a mixed fractional Sobolev ball serves as a technical smoothness condition that enables a rigorous theoretical analysis of the estimator’s convergence behavior. It does not impose any additional structural assumptions on the weight function beyond what is necessary for its nonparametric estimation.}  Assumption \ref{as:kernel} is a typical condition on the local kernels \citep{fan1996Local}.
    Assumption \ref{as:rate_rp} allows $p\rightarrow \infty $ as $N\rightarrow \infty $, while it imposes restrictions on the growth rate of the covariate dimension and that of the number of hidden units to ensure that the $L^2(dF_{tX})$-convergence rate of estimated stabilized weights attains $o_P(\{Nh_0\}^{-1/4})$, which is needed to establish the asymptotic normality for the proposed LReLU-LSW estimators $\widehat{Q}_{\tau}(t,\bs{z})$ and $\widehat{\partial_tQ}_{\tau}(t,\bs{z})$ \citep{chen2003estimation}.  
 Moreover, in the ReLU network given in (\ref{def:Gp}), we allow the scaling parameter $B=B_N$ to depend on the sample size $N$. 
The following result establishes the convergence rate of  ${\pi}_t(\cdot)$.

    \begin{theorem}\label{thm:rate_ANN} Suppose  Assumptions \ref{as:parameter}, \ref{as:kernel}, and \ref{as:rate_rp} (i-ii) hold. Then for every $t\in\mathcal{T}$,
        \begin{align*}
            \|\widehat{\pi}_{t,h_0}-\pi_t\|_{F_{tX}}=O_P\left(\left\{v_{\pi_t,m}\cdot r_N^{-\frac{1}{2}-\frac{1}{p}}+h_0^2\right\}+\sqrt{\frac{r_N\cdot p\cdot \log N}{Nh_0}}\right),
        \end{align*}
        where the constants hiding inside $O_P$ and $o_P$ do not depend on
        $p$ and $N$. In addition, if Assumption \ref{as:rate_rp} (iii) holds, the right-hand side is further of order $\|\widehat{\pi}_{t,h_0}-\pi_t\|_{F_{tX}}=o_P(\{Nh_0\}^{-1/4})$.
    \end{theorem}
The proof of Theorem \ref{thm:rate_ANN} is provided in Supplement E \citep{JiangLiMaZhang2026Supplement}. {\color{black}
The theorem shows that the convergence rate is jointly determined by the number of hidden units $r_N$ and the effective sample size $Nh_0$. Increasing $r_N$ reduces the network approximation error but increases the stochastic estimation error, creating an approximation–estimation trade-off. The admissible range in Assumption \ref{as:rate_rp} allows $ r_N$ to grow polynomially with $ Nh_0$, up to logarithmic factors, while ensuring that both error terms vanish asymptotically.}     Theorem \ref{thm:rate_ANN} shows that when the weighting function belongs to the fractional Sobolev ball, the $M$-estimates based on the two-layer ReLU networks circumvent the curse of dimensionality and achieve a desirable rate for establishing the asymptotic normality of plug-in estimators. 

\begin{rk}\label{rk:rate} Theorem \ref{thm:rate_ANN} establishes the convergence rate of the two-layer ReLU network estimator $\widehat{\pi}_{t,h_0}$ to the target function $\pi_t$ when $\pi_t \in \mathcal{W}_{mix}^{m,1/2+\epsilon}(\mathcal{X})$. Importantly, this rate permits the covariate dimension $p$ to grow with the sample size $N$; thereby breaking the classical “curse of dimensionality.”
In contrast, if $\pi_t$ lies in the standard Sobolev ball $\mathcal{W}^{m}(\mathcal{X})$, the minimax rate for nonparametric estimators, including neural network estimators, is of order $O\left(N^{-m/(2m+p)}\right)$, which deteriorates rapidly as $p$ increases. In such settings, achieving meaningful convergence requires treating $p$ as fixed, often with $p\leq 3$.

Although ReLU networks can mitigate the curse of dimensionality for targets in mixed fractional Sobolev balls, dimension reduction remains common when $p$ is large. Popular approaches include feature embeddings and principal component analysis (PCA).  In our numerical studies, we use PCA for simplicity and feed the resulting scores into the neural network. The number of retained PCA scores defines the effective input dimension and may increase with $N$.  
\end{rk}


Let $\mathcal{E}_{t}(\bs{X}):=\mathbb{E}[\rho_{\tau}'(Y-\bs{a}_{\tau}^{\top}(t)\bs{Z})|\boldsymbol{X},T=t]=\tau-F_{Y|\bs{X},T}(\bs{a}_{\tau}^{\top}(t)\bs{Z}|\bs{X},t)$. Let $\overline{\pi}(\pi,\epsilon_N):=(1-\epsilon_N)\cdot \pi+\epsilon_N\cdot \{\mathcal{E}_{t}+\pi_t\}$ be a local alternative value around $\pi(\cdot)$, {\color{black}where $\epsilon_N=o(\{Nh_0\}^{-1/2})$ is defined in \eqref{def:pithat}}. The Gateaux derivative of $\ell_{t,h_0}(T,\boldsymbol{X};\pi)[\cdot]$ is given as
\begin{align*}
        \frac{\partial}{\partial\pi}\ell_{t,h_0}(T,\boldsymbol{X};\pi)[u]:=&\lim_{s\to 0}\{\ell_{t,h_0}(T,\boldsymbol{X};\pi+s\cdot u)-\ell_{t,h_0}(T,\boldsymbol{X};\pi)\}/{s}\\
        =&2\cdot    \pi (\boldsymbol{X})\cdot u(\boldsymbol{X})\mathcal{K}_{h_0}\left(T-t\right)/h_0-2\cdot  u (\boldsymbol{X}), \ \text{for any}\ u\in L^2(tX).
    \end{align*}    
    \begin{assumption}\label{as:parameter_beta}
    {\color{black}The function $\mathcal{E}_{t}(\cdot)$  belongs to $\mathcal{W}_{mix}^{m,1/2+\epsilon}(\mathcal{X})$ for $\epsilon>0$ and $m=2,3$.}
    \end{assumption}
    \begin{assumption}\label{as:app_error} We assume the following conditions:
        \begin{align*}
            \sup_{\{\pi\in \mathcal{G}_N:\|\pi-\pi_t\|_{F_{tX}}\leq \delta_N\} }\|\text{Proj}_{\mathcal{G}_{N}}\overline{\pi}({\pi},\epsilon_N)-\overline{\pi}({\pi},\epsilon_N) \|_{F_{tX}} =O\left(\epsilon_N^2/\delta_N\right);
        \end{align*}
        \begin{align*}
            \sup_{\{\pi\in \mathcal{G}_N:\|\pi-\pi_t\|_{F_{tX}}\leq \delta_N\} }\frac{1}{N}\sum_{i=1}^N     \frac{\partial}{\partial \pi}\ell_{t,h_0}(T_i,\boldsymbol{X}_{i};\pi_t)[\overline{\pi}({\pi},\epsilon_N)-\text{Proj}_{\mathcal{G}_{N}}\overline{\pi}({\pi},\epsilon_N)]=O_P(\epsilon_N^2),
        \end{align*}
        where $\text{Proj}_{\mathcal{G}_N}\overline{\pi}(\pi,\epsilon_N)$ denotes the projection of $\overline{\pi}(\pi,\epsilon_N)$ on the ReLU network space $\mathcal{G}_N$ with respect to the norm $\|\cdot\|_{F_{tX}}$.
    \end{assumption}

 Assumption \ref{as:parameter_beta} is a smoothness condition for approximation. {\color{black}Assumption \ref{as:app_error} requires that the deviation between a point slightly outside the ReLU network space and its projection back into that space remains controlled. This type of condition is standard in sieve estimation theory; see, e.g., Condition (C) in \citet{shen1997methods} and Condition (B.3) in \citet{chen1998sieve}. We refer readers to \citet{chen1998sieve} for a discussion of its validity in linear, nonlinear, and neural network sieve spaces. Its role is to enable us to asymptotically characterize the key term $\mathbb{E}[\{\widehat{\pi}_{t,h_0}(\bs{X})-\pi_{t}(\bs{X})\}\mathcal{E}_{t} (\boldsymbol{X})\bs{Z}|T=t] \cdot f_T(t)$ as a sum of i.i.d. random variables; see Lemma 1 of the Supplemental Material \citep{JiangLiMaZhang2026Supplement}. This decomposition is the central step in deriving the asymptotic distributions of $\widehat{Q}_{\tau}(t,\bs{z})$ and $\widehat{\partial_tQ}_{\tau}(t,\bs{z})$. Further analysis of the necessity of Assumption \ref{as:app_error}, along with a discussion of a possible alternative condition, is provided in Remark 1 (following the proof of Lemma 1) and in the Supplemental Material \citep{JiangLiMaZhang2026Supplement}.}

We introduce sufficient conditions and additional notation to establish the asymptotic normality of the estimators $\widehat{Q}_{\tau}(t,\bs{z})$ and $\widehat{\partial_tQ}_{\tau}(t,\bs{z})$.  Define
     $\widetilde{\phi}_{\tau}(\boldsymbol{c}|t) := \mathbb{E}\{ \pi_t(\boldsymbol{X})\rho_{\tau}(Y-\boldsymbol{c}^{\top}\boldsymbol{Z})|T=t\}$
    and
        $\bs{H}_{\tau}(t):=\text{Hess}\widetilde{\phi}_{\tau}\left(\boldsymbol{a}_{\tau}(t)\big|t\right)f_T(t)$,
    where Hess is the Hessian matrix of $\widetilde{\phi}_{\tau}(\boldsymbol{c}|t)$ with respect to $\boldsymbol{c}$. {\color{black}The Hessian matrix $\bs{H}_{\tau}(t)$ is assumed to be positive definite.}

{\color{black}
\begin{assumption}\label{as:undersmoothing}
   We assume that (i)  $h\to0$ as $N\to \infty$, $Nh\to \infty$; (ii) $\sqrt{N(h\wedge h_0)}\cdot\{h^2+h_0^2\}\to 0$.
\end{assumption}}

\begin{theorem}\label{thm:ahat-a_IF}
        Under Assumptions \ref{as:TYindep}-\ref{as:undersmoothing},  for every  $t\in\mathcal{T}$ and $\bs{z}\in\mathcal{Z}$, the Bahadur representations for the estimators $\widehat{Q}_{\tau}(t,\bs{z})$ and $\widehat{\partial_tQ}_{\tau}(t,\bs{z})$  are given by
        {\small\begin{align*}
            &\sqrt{N(h\wedge h_0)}\left\{\widehat{Q}_{\tau}(t,\bs{z})-Q_{\tau}(t,\bs{z})\right\}\\
            =&\sqrt{N(h\wedge h_0)}\cdot \bs{z}^{\top}\bs{H}_{\tau}(t)^{-1}\cdot \frac{1}{N}\sum\nolimits_{i=1}^N\left\{\psi_{0,t,h}(\bs{O}_i)-\phi_{0,t,h_0}(\bs{O}_i)\right\}+o_P(1);\\
            &\sqrt{N(h\wedge h_0)^3} \left\{\widehat{\partial_tQ}_{\tau}(t,\bs{z})-\partial_tQ_{\tau}(t,\bs{z})\right\}\\
            =&\sqrt{N(h\wedge h_0)^3}\cdot \bs{z}^{\top}\{\bs{H}_{\tau}(t)\cdot \kappa_{21}\}^{-1}\cdot \frac{1}{N}\sum_{i=1}^N\left\{\psi_{1,t,h}(\bs{O}_i)-\phi_{1,t,h_0}(\bs{O}_i)\right\}+ o_P(1),
        \end{align*}}
        where   
\begin{align*}
  & \psi_{0,t,h}(\bs{O})=\pi_t(\boldsymbol{X})\bs{Z}\rho_{\tau}^{\prime}\left(Y - \{\boldsymbol{a}_{\tau}(t)+\boldsymbol{b}_{\tau}(t)(T-t)\}^{\top} \boldsymbol{Z}\right)\mathcal{K}_h\left(T-t\right)/h,\\
   &\phi_{0,t,h_0}(\bs{O})=\pi_t(\boldsymbol{X})\bs{Z}\mathcal{E}_t(\bs{X})\mathcal{K}_{h_0}\left(T-t\right)/h_0; \\
       &\psi_{1,t,h}(\bs{O})= \pi_t(\boldsymbol{X})\bs{Z}\rho_{\tau}^{\prime}\left(Y - \{\boldsymbol{a}_{\tau}(t)+\boldsymbol{b}_{\tau}(t)(T-t)\}^{\top} \boldsymbol{Z}\right)\left(T-t\right)\mathcal{K}_h\left(T-t\right)/h^3,\\
       &\phi_{1,t,h_0}(\bs{O})=\kappa_{21}\cdot  \pi_t(\boldsymbol{X})\bs{Z}\mathcal{E}_t(\bs{X})\mathcal{K}'_{h_0}\left(T-t\right)/h_0^2.
\end{align*}                     
    \end{theorem}
    The proof of Theorem \ref{thm:ahat-a_IF} is relegated to Appendix \ref{proof_thm:ahat-a_IF}. {\color{black}It should be noted that both terms $\psi_{0,t,h}(\bs{O})-\phi_{0,t,h_0}(\bs{O})$ and $\psi_{1,t,h}(\bs{O})-\phi_{1,t,h_0}(\bs{O})$ have non-zero means and therefore introduce bias terms. These biases are of order $O(h^2+h_0^2)$; see Remark 2 in Appendix F of the Supplemental Material \citep{JiangLiMaZhang2026Supplement} for details. However, directly removing them in practice is challenging due to their complicated forms. For this reason, we impose the undersmoothing condition in Assumption \ref{as:undersmoothing} (ii) to ensure that these bias terms are asymptotically negligible, and adopt undersmoothing in practical inference.

A consistent estimator for the asymptotic variance is needed for statistical inference for $Q_{\tau}(t,\bs{z})$ and $\partial_tQ_{\tau}(t,\bs{z})$. In the existing literature, this variance is typically estimated nonparametrically using the sample variance of the estimated influence function. Such an approach requires estimating several additional components, including the conditional expectation $\mathcal{E}_t(\bs{X})$ given $\bs{X}$ and $t$, as well as the inverse Hessian matrix $\bs{H}_{\tau}(t)^{-1}$. In our setting, these quantities involve multiple unknown functions, which makes direct variance estimation particularly challenging and may lead to poor performance.} Therefore, we propose a multiplier bootstrap method to construct confidence bands for $Q_{\tau}(t,\bs{z})$ and $\partial_tQ_{\tau}(t,\bs{z})$ over $(t,\bs{z})\in\mathcal{T}\times\mathcal{Z}$.  The procedure for the bootstrap method and the associated theory are provided in Appendix I of the online Supplementary Materials \citep{JiangLiMaZhang2026Supplement}.

{\color{black}
\begin{rk}\label{rmk:bandwidth}
The selection of tuning parameters plays a central role in nonparametric and machine learning estimation. Our method involves three such parameters: $h_0$, $r_N$, and $h$. The first two, $h_0$ and $r_N$, are used to estimate the inverse propensity score $\pi_t(X)$, while $h$ is used to estimate the CQDRF. For a given $h_0$, the number of hidden nodes in the ReLU network $r_N$ is chosen within $C_1\{N h_0\}^{(p+1)/[2(p+2)]} \le r_N \le C_2 \{N h_0\}^{1/2}$, for constants $C_1, C_2 > 0$, using K-fold cross-validation (CV) by minimizing the criterion in~\eqref{def:Lthat}.  The proposed LReLU–LSW estimator has an asymptotic standard deviation of order $\{N(h\wedge h_0)\}^{-1/2}$, and bias of order $h^2 + h_0^2$. By the standard bias–variance tradeoff, the optimal orders of $h_0$ and $h$ are both $N^{-1/5}$. To ensure asymptotically negligible bias, as required by Assumption~\ref{as:undersmoothing}, slight undersmoothing is necessary. Following \citet[Chapter~5]{wasserman2006all}, we take  $h_0=N^{-\vartheta} h_0^{*}$ and $h=N^{-\vartheta} h^{*}$ for a small $\vartheta > 0$, where $h_0^{*}$ and $h^{*}$ are the optimal kernel bandwidths minimizing~\eqref{def:Lthat} and~\eqref{def:abhat}, respectively, over $(c_0 N^{-1/5}, C_0 N^{-1/5})$ for constants $c_0, C_0 > 0$. This type of undersmoothing is often used to achieve negligible bias in nonparametric smoothing. In particular, \citet[Chapter~5]{wasserman2006all} recommends $\vartheta = 1/3 - 1/5 \approx 0.13$, which minimizes coverage error for local linear estimators. In both simulations and real data applications, the proposed LReLU–LSW estimator is insensitive to small changes around this value; we therefore set $\vartheta = 0.1$ for all numerical results. We use $K=10$, $(c_0,C_0)=(0.1,1)$, and  $(C_1,C_2)=(0.1,1)$ in our numerical experiments, which produce stable and reliable performance. 
\end{rk}
}
 
\vspace{-0.5cm}
\section{Simulation Studies}\label{simu_study}

In this section, we conduct simulation studies to evaluate the finite-sample performance of the proposed method.

\subsection{Simulation settings}\label{simu_set}

We generate the responses from the dose-VC model:
    $Y_{i}=\beta _{0}(T_{i})+\sum\nolimits_{j=1}^{p}\beta_{j}(T_{i})X_{ij}+\epsilon _{i},$
for $i=1,...,N$, where $\beta _{j}\left( \cdot \right) $ are nonlinear
functions given in Models 1 and 2, with some of the functional forms
motivated by our real data application.
We generate the treatment variables from the nonlinear model: $T_i = 1/(1+\exp(-T_i^*))$, where $T_{i}^{\ast }$, for $1\leq i\leq N$, are independently generated from $%
\mathcal{N}(\mu _{_{\boldsymbol{X}_{i}}},\sigma^2 _{\boldsymbol{X}_{i}})$ but
truncated between 1.5 standard deviations from its mean, in which both the
mean and variance depend on the covariates $\boldsymbol{X}_{i}$ through
the nonlinear functions:
\begin{equation*}
    \mu _{_{\boldsymbol{X}_{i}}}=0.4(\frac{1}{1+\exp \{-(X_{i1}+X_{i2})\}}-\frac{1}{%
        1+2c_{p}|(\sum_{j=3}^{2\lceil p/3\rceil }X_{ij})(\sum_{j=2\lceil p/3\rceil
            +1}^{p}X_{ij})|}),
\end{equation*}%
$\sigma _{\boldsymbol{X}_{i}}=0.5+\frac{0.2}{1+\exp \{-X_{i1}\}}$, and $\lceil
a\rceil $ \ is the smallest integer greater than or equal to $a$.  The covariates are generated from  $\boldsymbol{X}_{i}\overset{i.i.d.}{\sim }\mathcal{N}(%
\boldsymbol{0},\boldsymbol{\Sigma })$ with $\boldsymbol{\Sigma }%
=\{0.2^{|j-j^{^{\prime }}|}\},j,j^{^{\prime }}=1,\cdots ,p.$ Let $N=1000,2000,4000$ and $p=5,10,100$.

\textbf{Model 1}: We consider continuous covariates $\boldsymbol{Z_i}$ which are used to model the heterogeneity in the treatment-effect function across subpopulations by letting $\boldsymbol{Z_i}=(X_{i1},X_{i2})^\top$.  The dose-VC functions are constructed as follows: $\beta_0(t) = t^2$; $\beta_1(t)  = \sin(2t)-0.5t$; $\beta_2(t)  = \cos(2t)+1.2t$; $\beta_j(t)  = c_p\log(t+1)$ when $j = 3,\cdots, \lceil p/3\rceil+1$; $\beta_j (t)= -c_pt^2$ when $j =\lceil p/3\rceil+2,\cdots, 2\lceil p/3\rceil$; $\beta_j(t) = 0.2c_p$ when $j = 2\lceil p/3\rceil+1,\cdots,p$. We specify $c_p = 1,\frac{1}{2},$ and $\frac{1}{5}$ for $p = 5,10,$ and $100$, respectively. The random errors are generated from $\epsilon _{i}\overset{i.i.d.}{\sim }\mathcal{N}(0,1)$ for $i=1,...,N.$


\textbf{Model 2}: We consider a discrete variable $Z_i$ by letting $Z_i = \mathbf{1}(X_{i1}>q)$ which is a binary variable, where $q$ is the 0.488 quantile of the distribution of $X_{i1}$. We choose the 0.488 quantile according to the proportion of females in our real data, in which the binary variable for Sex is used as one of the confounders. The varying coefficients are $\beta_0(t) = t^2$; $\beta_1(t) = 0.1\sin(4.5(t-0.8))-0.25$; $\beta_2(t) = \cos(2t)+1.2t$; $\beta_j(t) = c_p\log(t+1)$ when $j = 3,\cdots, \lceil p/3\rceil+1$; $\beta_j(t) = -c_pt^2$ when $j = \lceil p/3\rceil+2,\cdots, 2\lceil p/3\rceil$; $\beta_j(t) = 0.2c_p$ when $j = 2\lceil p/3\rceil+1,\cdots,p$. The random errors are generated from $\epsilon _{i}\overset{i.i.d.}{\sim }\mathcal{N}(0,1)$ and $\epsilon _{i}\overset{i.i.d.}{\sim }\text{Laplace}(0,1)$, respectively, for $i=1,...,N.$

The coefficient functions for $\boldsymbol{Z}$ in Models 1 and 2 mimic the nonlinear patterns estimated from the real data. Figure S1 in Section J of the Supplemental Materials \citep{JiangLiMaZhang2026Supplement} compares the B-spline estimates (upper panel) with the simulated functions $\beta_j(\cdot)$, $j=1,2$ (lower panel). See Section \ref{realdata} for details of the real data application.

\subsection{Simulation results}\label{simu_result}
We evaluate the numerical performance of our local ReLU LS estimator of the balancing weight $\pi_t(\cdot)$ given in (\ref{def:pithat}) and the performance of our LReLU-LSW estimator of the $\tau^{th}$ CQDRF $Q_\tau(\cdot)$ given in (\ref{def:abhat}) by reporting the average value of the bias$^2$ (Bias$^2$), empirical variance (Var) and the mean squared error (MSE) defined as follows and calculated based on $n_{rep}=300$ simulation replicates. We use the two-layer ReLU networks given in (\ref{def:Gp}) with $m=2$ to approximate  $\pi_t(\cdot)$. {\color{black}{The tuning parameters $h_0, r_N$ and $h$ are selected according to Remark \ref{rmk:bandwidth}.}}


We evaluate the estimated functions based on the same test set $(t_i^*,x_i^*) ( 1\leq i\leq m )$ with $m=200$ data points generated from the distribution in Section \ref{simu_set}. Let $\hat{f}^{k}(t_i^*,x_i^*)$ be the estimate of the target function $f(t_i^*,x_i^*)$ obtained from the $k^{th}$ simulation replicate, where $f(\cdot)$ can be the balancing weight $\pi_t(\cdot)$ or the $\tau^{th}$ CQDRF $Q_\tau(\cdot)$. 
\setlength\extrarowheight{1pt}
\begin{table}[!htbp]
    \scriptsize
 \caption{Bias$^2$, Var and MSE values for the local ReLU LS estimates of $\pi_t(\cdot)$ in Model 1.}
    \label{Tab:tab1}
    \begin{tabular}{llllllllll}
        \toprule
        & \multicolumn{3}{c}{p = 5}      & \multicolumn{3}{c}{p = 10}     & \multicolumn{3}{c}{p = 100}    \\\cline{2-10}
        & N = 1000 & N = 2000 & N = 4000 & N = 1000 & N = 2000 & N = 4000 & N = 1000 & N = 2000 & N = 4000 \\\hline
        Bias$^2$         & 0.0166   & 0.0135   & 0.0121   & 0.0254   & 0.0143   & 0.0109   &0.0527    & 0.0346 &0.0268  \\
        Var              & 0.0180   & 0.0094   & 0.0061   & 0.0411   & 0.0171   & 0.0102   &0.0593    & 0.0281 & 0.0168  \\
        MSE              & 0.0346   & 0.0230   & 0.0183   & 0.0667   & 0.0314   & 0.0211   &0.1120    & 0.0626 & 0.0436  \\
        \bottomrule
    \end{tabular}
\end{table}

Table \ref{Tab:tab1} reports the Bias$^2$, variance (Var), and mean squared error (MSE) of the local ReLU LS estimator of the balancing weight $\pi_t(\cdot)$ in Model 1 over 300 replications; their definitions are given in (S73) of the Supplementary Materials \citep{JiangLiMaZhang2026Supplement}. 
For $p=100$, we use the leading $20$ principal components as network inputs.
We observe that the Bias$^2$, Var, and MSE values decrease as the sample size increases; this corroborates asymptotic results. Those values increase as the dimension $p$ increases. In each setting, the Bias$^2$ and Var values are similar to each other, or on the same scale, indicating that the local ReLU LS estimator has an optimal fitting result.

The proposed LReLU-LSW estimator directly minimizes a least-squares objective and is therefore more numerically stable than IPW, whose reciprocal-GPS weights can become extremely large when the estimated GPS approaches zero.

We compare our proposed estimator with four other estimators: two IPW estimators and two stabilized weighting estimators. For the two IPW estimators, we estimate the conditional density of the treatment variable using the Nadaraya–Watson (NW) kernel estimator \citep{holmes2012} and the Mixture Density Network (MDN) estimator \citep{Bishop1994MDN}, respectively, which we refer to as IPW\_Kernel and IPW\_MDN. The former is a conventional nonparametric approach to conditional density estimation, whereas the latter is a popularly used neural network–based method. For the MDN estimator, we model the conditional density as a mixture of 
$K$ Gaussian components, where the mixture weights, component means, and variances are modeled as functions of the covariates and approximated using two-layer ReLU networks. The model parameters are estimated by minimizing the negative log-likelihood. 
The tuning parameters for both approaches, including the bandwidth for NW and the number of mixture components and hidden nodes for MDN, are selected via 10-fold cross-validation by maximizing the log-likelihood. For the two stabilized weighting methods, we consider (i) the parametric covariate balancing generalized propensity score (CBGPS) estimator proposed in \citet{fan2021optimal}, which assumes a normal linear model for the conditional density of the treatment, and (ii) the nonparametric covariate balancing estimator proposed in \citet{ai2018unified}, referred to as ALZ. Following the simulation design in \citet{ai2018unified}, we adopt additive polynomial basis functions of the covariates up to second order. Note that the conventional sieve-type multivariate basis suffers from the ``curse of dimensionality”, so the additive specification considered in \citet{ai2018unified} is commonly used in numerical analysis to achieve dimension reduction \citep{stone1985}.

\begin{figure}[!htbp]
    \scriptsize
    \centering
    \includegraphics[scale = 0.45]{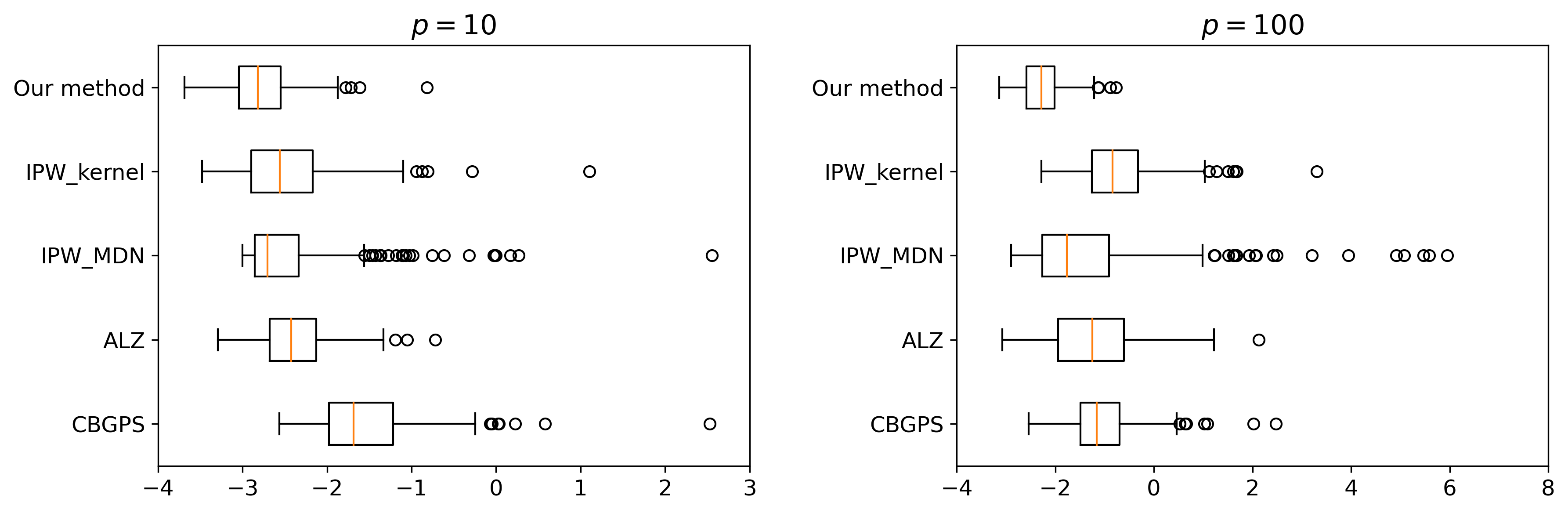}

    \caption{\textit{\small Boxplots of the log MSEs of the estimates for $\pi_t(\boldsymbol{X})$ by our method and four other methods in Model 1 with $N = 1000$ and $p=10,100$.}}
    \label{fig:fig4}
\end{figure}

Figure \ref{fig:fig4} reports the logarithm of the MSE values for estimating the inverse weighting function $\pi_t(\cdot)$ under Model 1 with $N=1000$ and $p=10, 100$, based on $n_{\text{rep}} = 300$ simulation replicates. Across both moderate and high-dimensional settings ($p=10$ and $p=100$), our method consistently yields smaller log-MSE values and reduced variability compared with the competing approaches. This indicates that our estimator provides a more stable and accurate estimate of $\pi_t(\cdot)$.

Next, we evaluate the performance of our proposed LReLU-LSW estimator for the $\tau^{th}$ CQDRF $Q_\tau(\cdot)$. Figure  S2 and Figure S3 in Section J of the Supplementary Materials \citep{JiangLiMaZhang2026Supplement} plot the sample mean curve (blue dashed lines) and the true curve (red solid lines) of the $\tau^{th}$ CQDRF at the quantile levels $\tau=0.25,0.5$ versus the treatment letting the covariate values be fixed at their sample means for Model 1 and the binary covariate
$Z = 1$ for Model 2, respectively, as well as the  95\% pointwise empirical confidence intervals based on $n_{rep}=300$ simulation replicates with $p=5,10$ and $N=1000,2000,4000$. In general, we see that the estimated curves are close to the true curves. Moreover, the standard errors become smaller (i.e., the confidence intervals become narrower) as the sample size increases. The estimator performs well for $p=5,10$ and for both normal and Laplace errors.

{\color{black}{Table \ref{Tab: tab2} and Table S1 in Section J of the Supplementary Materials \citep{JiangLiMaZhang2026Supplement} report the Bias$^2$, Var, and MSE values of the LReLU-LSW estimates of the $\tau^{th}$ CQDRF $Q_\tau(\cdot)$ and the empirical coverage rates (cover\_rate) of the confidence bands for the true CQDRF at 95\% nominal confidence level for Models 1 and 2 at the quantile levels $\tau=0.25 (Q_1), 0.5 (Q_2), 0.75 (Q_3)$. The empirical coverage rates are obtained based on $n_{rep}=200$ simulation replicates. The confidence bands are constructed over $100$ grid points using the multiplier bootstrap method given in Section I with $400$ bootstrap replicates. We see that for all cases, the Bias$^2$ values are small compared to the Var values, indicating that the bias is asymptotically negligible. Moreover, the Var and MSE values decrease as the sample size increases, which corroborates our asymptotic results for the LReLU-LSW estimator. The empirical cover rates are close to the nominal level $0.95$ for $p=5,10$. For $p=100$, the empirical coverage rate is smaller than $0.95$ at the quantile level $\tau=0.75 (Q_3)$ because our asymptotic results hold when the dimension $p$ increases with the sample size $N$ in a logarithmic order in theory. However, when $p=100$, our LReLU-LSW estimator has a reasonable performance after performing a dimension reduction (PCA) on the covariates. A dimension reduction procedure is often performed beforehand for machine learning algorithms. Table S1 in Section J of the Supplementary Materials \citep{JiangLiMaZhang2026Supplement} shows that our LReLU-LSW estimator performs well for both normal (light-tailed) and Laplace (heavy-tailed) distributions of the random errors.  }}

\begin{table}[!htbp]
    \scriptsize
        \caption{The Bias$^2$, Var, and MSE values of the LReLU-LSW estimates of the $\tau^{th}$ CQDRF $Q_\tau(\cdot)$ and the empirical coverage rates (cover\_rate) at 95\% confidence level for Model 1. }
    \label{Tab: tab2}
    \setlength{\tabcolsep}{5.6pt}
    \begin{minipage}{0.99\textwidth}
        \centering
 \begin{tabular}{lcccccccccccccccc}
        \toprule
        & \multicolumn{3}{c}{$Q_1$}   && \multicolumn{3}{c}{$Q_2$}   && \multicolumn{3}{c}{$Q_3$}   \\ \cline{2-4} \cline{6-8} \cline{10-12}
        & p = 5 & p = 10 & p = 100 && p = 5 & p = 10 & p = 100 && p = 5 & p = 10 & p = 100 \\ \hline
        N = 1000                &       &        &         &&       &        &         &&       &        &         \\ \hline
        Bias$^2$($\times 10^{-2}$) &0.0583 &0.0643  &0.1026   &&0.0491 &0.0523  &0.0765   &&0.0831 &0.0870  &0.1523       \\
        Var($\times 10^{-2}$)   &1.1618 &1.3302  &1.6761   &&1.0125 &1.1703  &1.2986&&1.1919 &1.3617  &1.5435 \\
        MSE($\times 10^{-2}$)   &1.2201 &1.3944  &1.7787   &&1.0616 &1.1950  &1.3751&&1.2750 &1.4487  &1.6958 \\
        cover\_rate             &0.9600 &0.9750  &0.9550   &&0.9550 &0.9600  &0.9700&&0.9450 &0.9450  &0.9300  \\ \hline
        N  = 2000               &       &        &         &&       &        &         &&       &        &         \\ \hline
        Bias$^2$($\times 10^{-2}$) &0.0172 &0.0257  &0.0336   &&0.0089 &0.0125  &0.0334   &&0.0131 &0.0408  &0.0629         \\
        Var($\times 10^{-2}$)   &0.7890 &0.7893  &0.9337   &&0.7364 &0.7648  &0.8157   &&0.7611 &0.8243  &0.8968         \\
        MSE($\times 10^{-2}$)   &0.8062 &0.8149  &0.9673   &&0.7453 &0.7773  &0.8491   &&0.7742 &0.8652  &0.9597         \\
        cover\_rate             &0.9650 &0.9400  &0.9550   &&0.9450 &0.9400  &0.9300   &&0.9550 &0.9500  &0.9350        \\ \hline
        N  = 4000               &       &        &         &&       &        &         &&       &        &         \\ \hline
        Bias$^2$($\times 10^{-2}$) &0.0064 &0.0101  &0.0298   &&0.0071 &0.0104  &0.0293   &&0.0134 &0.0230  &0.0447      \\
        Var($\times 10^{-2}$)   &0.4358 &0.4390  &0.4901   &&0.3693 &0.3737  &0.4152   &&0.4225 &0.4394  &0.5096         \\
        MSE($\times 10^{-2}$)   &0.4421 &0.4490  &0.5199   &&0.3764 &0.3841  &0.4445   &&0.4360 &0.4624  &0.5544         \\
        cover\_rate             &0.9400 &0.9550  &0.9550   &&0.9500 &0.9450  &0.9450   &&0.9450 &0.9450  &0.9050        \\ \bottomrule
    \end{tabular}
    \end{minipage}

\end{table}
{\color{black}{We next compare our proposed LReLU-LSW estimator with four other estimators, where the balancing weights are estimated using IPW\_Kernel, IPW\_MDN, ALZ, and CBGPS, respectively, under Model 1 with $N=1000$. Due to space limitations, the numerical results are relegated to the Supplement \citep{JiangLiMaZhang2026Supplement}. Table S2 in Appendix J of the Supplement \citep{JiangLiMaZhang2026Supplement} reports the Bias$^2$, Var, and MSE of the estimators at the quantile levels $\tau=0.25 (Q_1), 0.5 (Q_2), 0.75 (Q_3)$ for $p=5,10,100$, as well as the empirical coverage rate (cover\_rate) of the $95\%$ confidence bands. Across all settings, our LReLU-LSW estimator consistently achieves the lowest MSE compared to the competing approaches. When $p=5$, the IPW\_Kernel estimator has slightly smaller Bias$^2$ than our method, which is expected since the GPS is estimated nonparametrically in this case. However, even in this low-dimensional setting, our LReLU-LSW estimator exhibits substantially smaller variance than the IPW\_Kernel and IPW\_MDN estimators, resulting in a lower overall MSE. The CBGPS estimator, being fully parametric, achieves relatively small variance when $p=5$, but its Bias$^2$ and MSE remain larger than those of our method.
 As the covariate dimension increases to $p = 10$ and $p = 100$, the differences become more pronounced. The LReLU-LSW estimator consistently achieves both lower Bias$^2$ and variance across all quantile levels compared to the four competing estimators, indicating that it effectively stabilizes inverse weighting in moderate and large dimensional covariate spaces. In contrast, the ALZ estimator exhibits noticeably increasing variance as $p$ grows, indicating that the sieve-based approach in ALZ still suffers from dimensionality issues, even with the use of an additive structure. The empirical coverage results follow a similar pattern. For $p = 10$ and $p = 100$, 
the competing estimators exhibit noticeable under-coverage, while the LReLU-LSW estimator maintains coverage levels close to the nominal value across all quantiles. Overall, these results demonstrate that our method provides more accurate point estimation and more reliable interval estimation.
}}

\section{Real Data Analysis}\label{realdata}

We apply the proposed method to analyze the data given in \cite{Johnson2003} obtained from the National Medical Care Utilization and Expenditure Survey (NMES). The data is available at \href{https://imai.fas.harvard.edu/research/pscore.html}{https://imai.fas.harvard.edu/research/pscore.html}. {\color{black}{According to \cite{ImaiDyk2004}, we use the logarithm of annual medical expenditure (TOTALEXP), log(TOTALEXP), as the outcome variable $Y$, and the logarithm of \textit{packyear}, log(\textit{packyear}), as the treatment variable $T$. The variable \textit{packyear} is defined as \textit{packyear} $=\frac{\text{number of cigarettes per day}}{20}\times$(number of years smoked).
Here, \textit{packyear} serves as a scalar summary of cumulative smoking exposure. Under this working definition of treatment, potential outcomes are indexed by total cumulative exposure without distinguishing the timing or pattern of smoking that produced a given exposure level. Thus, different smoking histories that yield the same \textit{packyear} value are treated as representing the same treatment level. This assumption does not imply that individuals with the same \textit{packyear} value have identical potential outcomes. We refer to \citet{ImaiDyk2004} for further discussion of the use of $\log(\textit{packyear})$ as a continuous treatment in causal analyses. 
After excluding the variables with excessive missing values, we use the following variables as the covariates $\boldsymbol{X}$ in our analysis: Lastage (age at the time of the survey), Agesmoke (the age when the individual started smoking), Sex (coded as 1 for male and 0 for female), Race (categorized as white, black, or other), Marital (marital status: classified as married, widowed, divorced, separated, or never married), Education (education level: college graduate, some college, high school graduate, or other), SREGION (census region: Northeast, Midwest, South, or West), POVSTALB (poverty status: poor, near poor, low income, middle income, or high income), and Beltuse (seat belt usage: rarely, sometimes, always/almost always). All the categorical variables are coded as dummy variables with one category as the reference group in the numerical analysis. Our analysis focuses on the individuals who reported positive medical expenditures (TOTALEXP $>$ 0) and at least light smokers (\textit{packyear} $\geq$ 1) \citep{Rey-Brandariz2023}. After filtering the data according to this criterion, we have 7887 subjects in our analysis. We also normalize the values of the two continuous variables, Lastage and Agesmoke, between 0 and 1 by linearly rescaling their values. }}

Before estimating CQDRF, we conduct a preliminary analysis by fitting a linear model for the outcome: $Y\sim T,\boldsymbol{X}$ and a linear model for the treatment: $T\sim \boldsymbol{X}$ to assess the effects of covariates on both the outcome and the treatment. To save space, the numerical results and their discussion are deferred to Table S4 in Section L of the Supplementary Materials \citep{JiangLiMaZhang2026Supplement}. Based on this analysis, we retain all covariates in the subsequent data analysis.

\begin{figure}[!htbp]
    \scriptsize
    \centering
            \begin{tikzpicture}
                \node (img1)  {\includegraphics[width=8cm,height = 5.5cm]{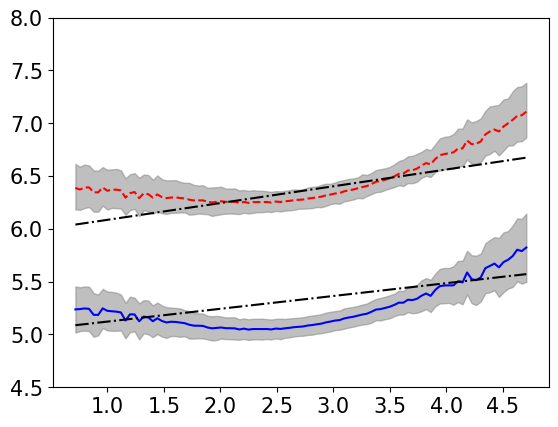}};
                \node[below=of img1, node distance=0cm, xshift=0.2cm, yshift=1.2cm] {T};
                \node[left=of img1, node distance=0cm, rotate=90, anchor=center,yshift=-1cm] {$Q_\tau(t)$};
            \end{tikzpicture}

    \caption{\textit{\small The estimates of the $\tau^{th}$ quantile dose response functions $Q_{\tau}(t)$ at the quantile levels $\tau = 0.25 (\text{solid line}),0.5 (\text{dashed line})$ with 95\% bootstrap confidence bands, and the estimated $\tau^{th}$ quantile dose response obtained by fitting a linear quantile regression (dash-dotted line).}}
    \label{fig:fig6}
\end{figure}

Next, we apply the proposed LReLU-LSW method to estimate $Q_\tau(\cdot)$ at $100$ equally spaced points in $(T_{\min}+h,T_{\max}-h)$. Following Remark \ref{rmk:bandwidth}, we select $h_0$, $r_N$, and $h$ using 20-fold cross-validation, with the same undersmoothing strategy as in the simulations.
Figure \ref{fig:fig6} presents the estimates of $Q_\tau(t)=\alpha_\tau(t)$ at $\tau=0.25$ and $0.5$, their $95\%$ bootstrap confidence bands, and the fitted linear models $Q_\tau(t)=\beta_0+\beta_1t$. The estimates generally increase with $\log(\textit{packyear})$, but their deviation from the linear fits indicates nonlinearity. They are relatively flat or slightly decreasing at low treatment levels and increase steadily beyond approximately $2.5$.
Table \ref{Tab: tab5} shows that Sex and Education are associated with both $\log(\textit{packyear})$ and medical expenses, potentially explaining the slight decline at low treatment levels. We therefore examine heterogeneous quantile treatment effects on $\log(\mathrm{TOTALEXP})$ across Sex and Education subgroups.

\begin{figure}[!htbp]
    \tiny
    \centering
    \includegraphics[scale = 0.42]{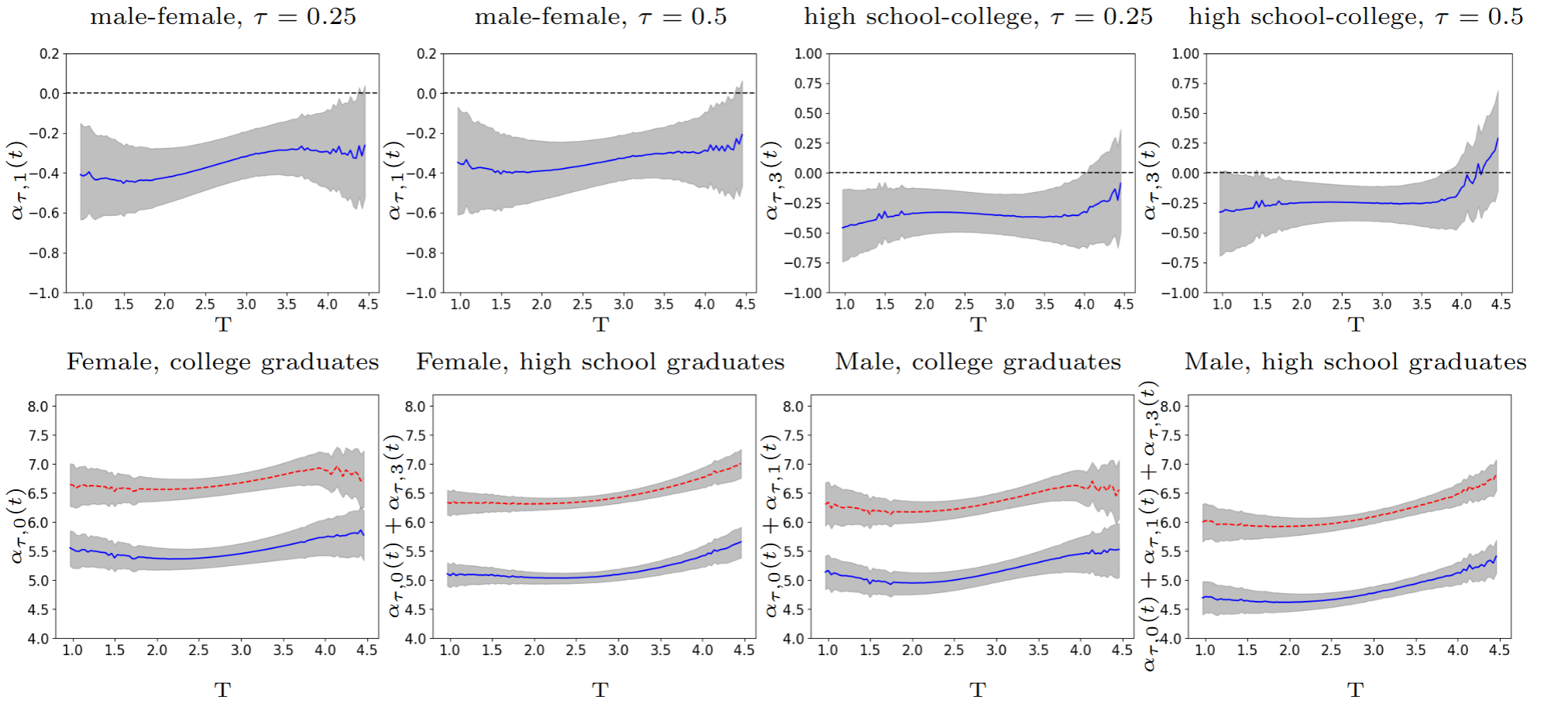}

    \caption{\textit{\small The upper panel shows the estimated dose-VC functions $\alpha_{\tau,1} (t)$ and $\alpha_{\tau,3} (t)$ at quantile levels $\tau = 0.25,0.5$ with 95\% bootstrap confidence bands for NMES data; the lower panel shows the estimated $\tau^{th}$ CQDRF $Q_\tau(t|z)$ at  $\tau = 0.25(\text{blue line}),0.5(\text{red line})$ and the 95\% bootstrap confidence bands given Sex and Education fixed in different categories.}}
    \label{fig:fig7}
\end{figure}

In the following, we obtain the estimated CQDRF $Q_\tau(t,\boldsymbol{Z})$ using our LReLU-LSW method, where $Z_1=$ Sex (Male=1; Female=0), $Z_2= \mathds{1}(\text{Education = `some college'})$, $Z_3= \mathds{1}$(\text{Education =} `high school'), and $Z_4 = \mathds{1}(\text{Education = `others'})$. We are interested in studying how Sex and Education can affect the treatment effect of log(\textit{packyear}) on annual medical expenses. Our model can be written as $Q_\tau(t,\boldsymbol{Z}) = \alpha_{\tau,0}(t)+\sum_{j = 1}^4\alpha_{\tau,j}(t)\cdot Z_j$. We study CQDRF $Q_\tau(t,\boldsymbol{Z})$ for different values of $Z_j$'s. We consider the following four scenarios. Let $Z_2=Z_4=0$. When $Z_1=0 \text{ and }Z_3=0$, $Q_\tau(t,\boldsymbol{Z}) = \alpha_{\tau,0}(t)$ for female and college graduates; when $Z_1=1 \text{ and }Z_3=0$, $Q_\tau(t,\boldsymbol{Z}) = \alpha_{\tau,0}(t)+\alpha_{\tau,1}(t)$ for male and college graduates; when $Z_1=0\text{ and }Z_3=1$,  $Q_\tau(t,\boldsymbol{Z}) = \alpha_{\tau,0}(t)+\alpha_{\tau,3}(t)$ for female and high school graduates; when $Z_1=1\text{ and }Z_3=1$, $Q_\tau(t,\boldsymbol{Z}) = \alpha_{\tau,0}(t)+\alpha_{\tau,1}(t)+\alpha_{\tau,3}(t)$ for male and high school graduates. Thus, the coefficients $\alpha_{\tau,1}(t)$ and $\alpha_{\tau,3}(t)$ measure the difference of CQDRF between males and females and between high school and college graduates, respectively. The upper panel of Figure \ref{fig:fig7} shows the estimates of the coefficient functions $\alpha_{\tau,1}(t)$ and $\alpha_{\tau,3}(t)$, and the associated $95\%$ confidence bands at quantiles $\tau=0.25,0.5$. The coefficient $\alpha_{\tau,1}(t)$ measures the difference in CQDRF between males and females. We see that the estimated $\alpha_{\tau,1}(t)$ has negative values at both $\tau = 0.25$ and $0.5$, and the ``0" line is not covered by the $95\%$ confidence band. Then we can conclude that in general, men spend less on annual medical bills than women at the quantiles $\tau=0.25,0.5$. The estimated coefficient $\alpha_{\tau,1}(t)$ also shows a nonlinear increasing trend and its value is getting closer to zero as the log(\textit{packyear}) value increases, implying that the difference of the medical expenses between males and females becomes smaller as the log(\textit{packyear})  value increases. This interesting nonlinear pattern is not observed from the results fitting a parametric linear model. The coefficient $\alpha_{\tau,3}(t)$ measures the difference in CQDRF between high school and college graduates. We see that when the log(\textit{packyear}) value is smaller than 4.0, the estimated $\alpha_{\tau,3}(t)$ and its  95\% confidence band have values below 0, indicating that people with high school degrees spend less on medical bills than those with college degrees when log(\textit{packyear})$<$4.0. However, the estimated $\alpha_{\tau,3}(t)$ has a sharp increase when log(\textit{packyear})$>$4.0, and its value or the upper confidence band value surpasses 0, suggesting that the high school graduates would spend more on medical bills than the college graduates when the log(\textit{packyear}) value becomes large.

Next, we obtain the estimated $\tau^{th}$ CQDRF for the four scenarios discussed above when the variables Sex and Education are fixed in different categories. The lower panel of Figure \ref{fig:fig7} shows the estimated $\tau^{th}$ CQDRFs, and their bootstrap confidence bands at the $95\%$ confidence level. Overall, the estimated CQDRF shows an increasing trend with the treatment value in every subgroup.
At both quantiles $\tau = 0.25$ and $\tau = 0.5$, men spend less money on medical care than women when Education is fixed in a given category. In each Sex group, when $T<4$, college graduates spend more money on medical care than high school graduates. However, when T is very large, the medical expenditure of high school graduates has a sharp increase, so its value can exceed that of college graduates. This may be because, at young ages, people with college degrees may invest more money in their healthcare than people with high school degrees. As a result, they are at lower risk for health problems when the log(\textit{packyear}) value is large. As log(\textit{packyear}) exceeds a certain threshold value, the health condition of high school graduates is worse than that of college graduates, so they have to spend more money on medical bills to take care of their health problems.

\section{Discussion}
{\color{black} This paper develops a framework for causal inference on quantile dose-response functions with continuous treatments and growing-dimensional covariates. Conditional on the stated identification, functional-regularity, and growth conditions, the proposed local ReLU least squares procedure directly estimates the reciprocal GPS and supports inference for quantile dose-response functions and their derivatives. Under a mixed fractional Sobolev smoothness condition, we establish convergence rates for the ReLU estimator of the weighting function and asymptotic normality for the estimated quantile dose–response function. Numerical studies further demonstrate the favorable finite-sample performance of the proposed method.

The proposed method addresses two estimation challenges that are distinct from relaxing the positivity condition. 
ReLU approximation mitigates the curse of dimensionality, while direct estimation avoids instability from inverting small density estimates. However, it neither weakens positivity nor identifies effects in unsupported regions. Thus, CQDRFs and CQTEs have a causal interpretation only where the identification assumptions and adequate conditional support hold.
Within such regions, continuous-treatment analysis preserves information about graded exposures and can reveal nonlinearities, thresholds, and distributional heterogeneity that categorization or mean effects may obscure.}

Several directions merit future investigation, including enforcing noncrossing quantile dose–response curves, extending the framework to deeper or compositional ReLU architectures and general empirical risk minimization problems, and accommodating clustered, longitudinal, or network-dependent data with interference.

\clearpage
\begingroup
\pdfbookmark[0]{Supplementary Materials}{suppl-title}
\markboth{Supplementary Materials}{Supplementary Materials}
\begin{center}
{\large\bfseries Supplementary Materials for ``Causal Inference on Quantile Dose-response Functions via ReLU Least Squares Weights''\par}
\end{center}

\setcounter{equation}{0}
\def\theHequation{supp.\arabic{equation}}
\setcounter{table}{0}
\def\theHtable{supp.\arabic{table}}
\setcounter{figure}{0}
\def\theHfigure{supp.\arabic{figure}}
\setcounter{theorem}{0}
\def\theHtheorem{supp.\arabic{theorem}}
\setcounter{remark}{0}
\def\theHremark{supp.\arabic{remark}}
\setcounter{assumption}{0}
\def\theHassumption{supp.\arabic{assumption}}
\setcounter{lemma}{0}
\def\theHlemma{supp.\arabic{lemma}}

This document contains the Appendix that provides the procedure and theory of multiplier bootstrap inference, the
technical proofs for the main theorems, and additional numerical results.
Section \ref{sec:notations} introduces the notation. Section \ref{app:Examples} provides several examples of popularly used structural
nonparametric functions that belong to the mixed fractional
Sobolev ball. Section \ref{app:iden_weighted} presents the proof of equation \eqref{iden_weighted} in the article. Sections \ref{appendix_ANN_approx},  \ref{app:rate_ANN} and \ref{proof_thm:ahat-a_IF} provide the technical proofs for Theorems \ref{thm:vfm_finite}, \ref{thm:rate_ANN} and \ref{thm:ahat-a_IF}.
Section \ref{lowerbound} provides lower bounds for the proposed local
ReLU least-squares estimator \(\widehat\pi_{t,h_0}\).
Section \ref{sec:key_lemmas} derives several key lemmas used in the proofs of the main theorems. Section \ref{sec:UI} provides a multiplier bootstrap method to construct confidence bands for the conditional quantile dose-response function. Section \ref{sec:additional_result} contains additional simulation results. Section \ref{sec:sim2add_result} evaluates the proposed balancing-weight estimator as the covariate dimension increases. 
Section \ref{sec:realadd_result} presents additional numerical results from real data analysis.

\appendix
\def\theHsection{supp.\Alph{section}}
\def\theHsubsection{\theHsection.\arabic{subsection}}
\def\theHsubsubsection{\theHsubsection.\arabic{subsubsection}}

\renewcommand{\theequation}{S\arabic{equation}}
\renewcommand{\theremark}{S\arabic{remark}}
\renewcommand{\thetheorem}{S\arabic{theorem}}
\renewcommand{\theassumption}{S\arabic{assumption}}

\section{Notation}\label{sec:notations}
We use the $L^2(\mu)$ \emph{bracketing number} to measure the size of a functional class for a given measure $\mu(\cdot)$. Let $\mathcal{H}=\{h(\eta,\cdot):\eta\in \Xi \}$ be a class of measurable functions indexed by $\Xi$, such that $\int h(\eta,\bs{x})^2d\mu(\bs{x})<\infty$ for all $\eta\in \Xi$. Let $\mathbb{H}$ be the completion of $\mathcal{H}$ under $\|\cdot\|_{\mu}$. For any $\epsilon>0$, if there exists $S(\epsilon,\|\cdot\|_{\mu},n)=\{h_1^l,h_1^u,...,h_n^l,h_n^u\}\subset \mathbb{H}$ such that $\max_{1\leq j\leq n}\|h_j^u-h_j^l\|_{\mu}\leq \epsilon$, and if for any $h\in \mathcal{H}$, there exists a $j\in\{1,...,n\}$ with $h_j^l\leq h\leq h_j^u$ $\mu$-a.e., then $$N_{[\ ]}(\epsilon,\mathcal{H},\|\cdot\|_{\mu}):=\min\{n:S(\epsilon,\|\cdot\|_{\mu},n) \}$$
is defined as the $L^2(\mu)$ bracketing number of the space $\mathcal{H}$. Given a collection $\mathcal{F}$ of measurable functions $f:\mathcal{T}\times\mathcal{X}\to\mathbb{R}$. The  $\mathcal{F}$-indexed \emph{empirical process} is defined by
\begin{align*}
    f\to \mathbb{G}_N f:=\frac{1}{\sqrt{N}}\sum_{i=1}^N\left\{f(T_i,\bs{X}_i)-\mathbb{E}[f(T_i,\bs{X}_i)]\right\}.
\end{align*}
Let $\|\mathbb{G}_N\|_{\mathcal{F}}:=\sup_{f\in\mathcal{F}}|\mathbb{G}_N f|$ and  $\mathbb{E}^*[\cdot]$ denote the expectation taken with respect to the outer measure $\mathbb{P}^*$.

\section{Examples of structural
nonparametric functions belonging to $\mathcal{W}_{mix}^{m,\delta }(\mathcal{X})$ }\label{app:Examples}

{\color{black}
\textbf{Specific Examples:} We provide several examples of popularly used structural nonparametric 
 functions that belong to the mixed fractional
Sobolev ball $\mathcal{W}_{mix}^{m,\delta }(\mathcal{X})$ defined in (\ref%
{def:W_mix}), although the target functions $f(\cdot)$ in  $\mathcal{W}_{mix}^{m,\delta }(\mathcal{X})$ do not need to have a prespecified structure. Let $\delta =1$ for simplifying the illustration.

\begin{itemize}
\item \textbf{Nonparametric additive model} \citep{stone1985}: $f_{0}(\boldsymbol{x})=\sum_{k=1}^{p}f_{k}(x_{k})$, where each $f_{k}(\cdot )$ is
an unknown but smooth function of the $k^{th}$ covariate. If each $f_{k}\in
\mathcal{W}^{m+1}(\mathcal{X}_{k})$, then the target function $f_{0}\in
\mathcal{W}_{mix}^{m,1}(\mathcal{X})$.

\item \textbf{Functional ANOVA model} \citep{stone1994}: $f_{0}(\boldsymbol{x})=\sum_{k=1}^{p}f_{k}(x_{k})+\sum_{k\neq k^{\prime }}f_{kk^{\prime
}}(x_{k},x_{k^{\prime }})$, where $f_{k}(\cdot )$ are unknown functions for
the main effects and $f_{kk^{\prime }}$ are unknown functions for the
second-order interaction effects. When the univariate functions $f_{k}$ and
the bivariate functions $f_{kk^{\prime }}$ satisfy that $f_{k}\in \mathcal{W}^{m+1}(\mathcal{X}_{k})$ and $\int_{\mathcal{X}_{k}\cup \mathcal{X}_{k^{\prime }}}\left\vert D^{\boldsymbol{\beta +\alpha }}f_{kk^{\prime
}}(x_{k},x_{k^{\prime }})\right\vert ^{2}dx_{k}dx_{k^{\prime }}\leq 1$ for $|\boldsymbol{\beta }|_{\infty }\leq 1$ and $|\boldsymbol{\alpha }|_{1}=m$,
where $\boldsymbol{\beta }=(\beta _{1},\beta _{2})^{\top }$ and $\boldsymbol{\alpha }=(\alpha _{1},\alpha _{2})^{\top }$, then $f_{0}\in \mathcal{W}_{mix}^{m,1}(\mathcal{X})$.
 For example, let $m=1$, then each $f_{kk^{\prime
}}$ needs to satisfy that the integral of the squared values of the partial
derivatives $\partial _{x}{\boldsymbol\partial} _{\boldsymbol{x}_{s}}f_{kk^{\prime
}}(x_{k},x_{k^{\prime }})$ are bounded by 1, for $x=x_{k}$ or $x_{k^{\prime
}}$, and $\boldsymbol{x}_{s}$ being any subset of $(x_{k},x_{k^{\prime }})^{\top }$, so $\boldsymbol{x}_{s}=\varnothing $, $x_{k}$, $x_{k^{\prime }}$, or $(x_{k},x_{k^{\prime }})^{\top }$, where $\boldsymbol{\partial }_{\boldsymbol{z}}=\partial
_{z_{1}}\partial _{z_{2}}\cdots \partial _{z_{t}}$ for a vector $\boldsymbol{z}=(z_{1},...,z_{t})^{\top }$.

\item \textbf{Functional ANOVA model with high-order interaction
effects. }The mixed fractional Sobolev  ball can also cover the functional
ANOVA model $f_{0}\left( \cdot \right) $ including higher-order interaction
effects with an arbitrary order $t\leq p$: $f_{k_{1},...,k_{t}}(x_{k_{1}},...,x_{k_{t}})$. Similarly, let $m=1$, if each
$t$-dimensional function $f_{k_{1},...,k_{t}}$ satisfies that the integral
of the squared value of the partial derivatives $\partial _{x^{\prime }}{\boldsymbol\partial} _{\boldsymbol{x}_{s}}f_{k_{1},...,k_{t}}(x_{k_{1}},...,x_{k_{t}})$
are bounded by 1, for $x^{\prime }=x_{k_{1}},...,$ or $x_{k_{t}}$, and $\boldsymbol{x}_{s}$ being an arbitrary subset of the vector $(x_{k_{1}},...,x_{k_{t}})^{\top }$, then $f_{0}\in \mathcal{W}_{mix}^{m,1}(%
\mathcal{X})$. Note that when the $t$-dimensional function $f_{k_{1},...,k_{t}}$ is assumed to belong to the regular Sobolev or H\"{o}lder ball such that $f_{k_{1},...,k_{t}}\in \mathcal{W}^{m}(\mathcal{X})$,
then the minimax rate for any nonparametric estimator of $f_{k_{1},...,k_{t}}
$ is $N^{-m/(2m+t)}$. We see that this rate can deteriorate sharply when $t>3
$ and $m$ are fixed, so in the literature, the conventional nonparametric
regression methods fail to handle high-order interaction effects. However,
when we assume that  $f_{0}\in \mathcal{W}_{mix}^{m,1}(\mathcal{X})$, we
show that the convergence rate of the ReLU network estimator is improved to  $%
O(v_{f,m}\cdot r_N^{-1/2-1/p})$, which no longer suffers from the ``curse of dimensionality''.

\item \textbf{Sparse tensor decomposition model} \citep{Schmidt2020}: $f_{0}(\boldsymbol{x})=\sum\limits_{\ell =1}^{L}a_{\ell }\prod\limits_{k=1}^{p}f_{k\ell }(x_{k})$
for fixed $L$, real coefficients $a_{\ell }$ and univariate functions $f_{k\ell }$. If each function $f_{k\ell }\in \mathcal{W}^{m+1}(\mathcal{X}_{k})$, then the target function $f_{0}\in \mathcal{W}_{mix}^{m,1}(\mathcal{X})$.
\end{itemize}
}

\section{Proof of (\ref{iden_weighted})}\label{app:iden_weighted}

For every  $t\in\mathcal{T}$, the coefficients $\bs{a}_{\tau}(t)$ in model (\ref{model:VC}) can be pointwisely written as \newline $\bs{a}_{\tau}(t)=\arg \min_{\bs{a}}\mathbb{E}\left[ \rho_{\tau}\left( Y^{\ast }(t)-\bs{a}^{\top}\bs{Z}\right)\right]$. Then by Assumption \ref{as:TYindep} and the tower property of conditional expectation,
 $\bs{a}_{\tau}(t)$ can be further identified pointwisely as: 
    $\bs{a}_{\tau}(t)
    =\arg \min_{\bs{a}}
    \mathbb{E}\left(\mathbb{E}\left[\rho_{\tau}\left(Y^*(t)-\bs{a}^{\top}\bs{Z}\right)\big|\bs{X}\right]\right)
    =\arg \min_{\bs{a}}
    \mathbb{E}\left(\mathbb{E}\left[\rho_{\tau}\left(Y^*(t)-\bs{a}^{\top}\bs{Z}\right)\big|\bs{X},T=t\right]\right)$. It can be further written as
\begin{align*}
    \bs{a}_{\tau}(t)
    =& \arg \min_{\bs{a}}
    \mathbb{E}\left(\mathbb{E}\left[\rho_{\tau}\left(Y-\bs{a}^{\top}\bs{Z}\right)\big|\bs{X},T=t\right]\right)\\
    =&\arg \min_{\bs{a}}\int  \rho_{\tau}\left(y-\bs{a}^{\top}\bs{z}\right)\cdot f_{Y|X,T}(y|\bs{x},t)\cdot f_{X}(\bs{x})dyd\bs{x}\\
    =&\arg \min_{\bs{a}}\int \rho_{\tau}\left(y-\bs{a}^{\top}\bs{z}\right)\cdot \frac{f_{X}(\bs{x})}{f_{X,T}(\bs{x},t)}\cdot f_{Y,X,T}(y,\bs{x},t)dyd\bs{x}\\
    =&\arg \min_{\bs{a}}\int  \pi_t(\bs{x}) \rho_{\tau}\left(y-\bs{a}^{\top}\bs{z}\right)\cdot f_{Y,X|T}(y,\bs{x}|t)dyd\bs{x} \cdot f_T(t)\\
    =&\arg \min_{\bs{a}} \mathbb{E}\left[\pi_t(\bs{X}) \rho_{\tau}\left(Y-\bs{a}^{\top}\bs{Z}\right)\bigg|T=t\right].
\end{align*}

\section{Proof of Theorem \ref{thm:vfm_finite}}\label{appendix_ANN_approx}
Let \(0<\epsilon<1/2\) and set $\delta=\frac12+\epsilon$.
For any
\(f\in\mathcal W_{\mathrm{mix}}^{m,\delta}(\mathcal X)\),
let \(F\) denote an admissible compactly supported extension of \(f\)
to \(\mathbb R^p\) satisfying
$\sup_{\substack{|\bs\gamma|_1\le m,
                 \bs\beta\in[0,\delta]^p}}
\left\|
D^{\bs\gamma+\bs\beta}F
\right\|_{L^2(\mathbb R^p)}
\le1.$
For notational simplicity, we continue to write \(f\) for this extension. Since \(f\in L^2(\mathbb R^p)\) and has compact support,
the Cauchy--Schwarz inequality gives
$\|f\|_{L^1(\mathbb R^p)}
\le
|\operatorname{supp}(f)|^{1/2}
\|f\|_{L^2(\mathbb R^p)}
<\infty$.
Hence
\[
\widetilde f(\bs t)
=
\frac{1}{(2\pi)^p}
\int_{\mathbb R^p}
e^{-i\bs t^\top\bs x}
f(\bs x)\,d\bs x
\]
is well defined and bounded.

We next prove $v_{f,m}=\int_{\mathbb{R}^p} |\boldsymbol{t}|^m_1 \cdot |\widetilde{f}(\boldsymbol{t})|d\boldsymbol{t}<\infty$ and show it increases exponentially as the dimension $p$ goes to infinity.  By the Cauchy–Schwarz inequality, we bound $v_{f,m}$ as follows:
\begin{align*}
    &v_{f,m}=\int_{\mathbb{R}^p} |\boldsymbol{t}|^m_1 \cdot |\widetilde{f}(\boldsymbol{t})|d\boldsymbol{t}\\
    =&\int_{\mathbb{R}^p} \frac{1}{\prod_{k=1}^p\{1+|t_k|^{1+2\epsilon}\}^{1/2}} \cdot |\bs{t}|_1^m\cdot \prod_{k=1}^p\left\{1+|t_k|^{1+2\epsilon}\right\}^{1/2}\cdot |\widetilde{f}(\boldsymbol{t})|d\boldsymbol{t}\\
    \leq & \left\{ \int_{\mathbb{R}^p}  \prod_{k=1}^p\frac{1}{1+|t_k|^{1+2\epsilon}} d\boldsymbol{t} \right\}^{1/2} \cdot  \left\{\int_{\mathbb{R}^p}|\bs{t}|_1^{2m}\cdot \prod_{k=1}^p \left\{1+|t_k|^{1+2\epsilon}\right\}\cdot |\widetilde{f}(\boldsymbol{t})|^2d\boldsymbol{t}\right\}^{1/2}\\
    =& a_p\cdot b_p,
\end{align*}
where $\bs{t}=(t_1,...,t_p)^{\top}\in\mathbb{R}^p$ and
\begin{align*}
    &a_p:=\left\{ \int_{\mathbb{R}^p}  \prod_{k=1}^p\frac{1}{1+|t_k|^{1+2\epsilon}} d\boldsymbol{t} \right\}^{1/2}= \left\{\prod_{k=1}^p \int_{-\infty}^{+\infty}  \frac{1}{1+|t_k|^{1+2\epsilon}} dt_k \right\}^{1/2} , \\
    &b_p:=   \left\{\int_{\mathbb{R}^p}|\bs{t}|_1^{2m}\cdot \prod_{k=1}^p \{1+|t_k|^{1+2\epsilon}\}\cdot |\widetilde{f}(\boldsymbol{t})|^2d\boldsymbol{t}\right\}^{1/2}.
\end{align*}

For the term $a_p$, we have
\begin{align*}
    a_p^2=\prod_{k=1}^p\int_{-\infty}^{+\infty} \frac{1}{1+|t_k|^{1+2\epsilon}} dt_k=  \left(\int_{-\infty}^{+\infty} \frac{1}{1+|a|^{1+2\epsilon}} da\right)^p=M_{\epsilon}^p,
\end{align*}
where $$M_{\epsilon}=\int_{-\infty}^{+\infty} \frac{1}{1+|a|^{1+2\epsilon}} da<\infty.$$
Note that $M_{\epsilon}>1$ because
\begin{align*}
    M_{\epsilon}=&2\int_{0}^{+\infty} \frac{1}{1+a^{1+2\epsilon}} da=
    2\int_{0}^{1} \frac{1}{1+a^{1+2\epsilon}} da+2\int_{1}^{+\infty} \frac{1}{1+a^{1+2\epsilon}} da\\
    \geq&2\int_{0}^{1} \frac{1}{2} da+2\int_{1}^{+\infty} \frac{1}{2a^{1+2\epsilon}} da=1+\frac{1}{2\epsilon}.
\end{align*}

For the term $b_p$, we have
\begin{align*}
    b_p^2=&\int\left(\sum_{i=1}^p|t_i|\right)^{2m}\cdot \prod_{k=1}^p \{1+|t_k|^{1+2\epsilon}\}\cdot |\widetilde{f}(\boldsymbol{t})|^2d\boldsymbol{t}\\
    \leq&p^{2m-1}\cdot \sum_{j=1}^p\int|t_j|^{2m}\cdot \prod_{k=1}^p \{1+|t_k|^{1+2\epsilon}\}\cdot |\widetilde{f}(\boldsymbol{t})|^2d\boldsymbol{t}
    \\[-0.25em]
&\quad
\left(
\text{by }
\left(\sum_{i=1}^p |t_i|\right)^{2m}
\leq
p^{2m-1}\sum_{i=1}^p |t_i|^{2m}
\right)
    \\
    =&p^{2m-1}\cdot \sum_{j=1}^p\int|t_j|^{2m}\cdot \sum_{\alpha_p=0}^1\cdots \sum_{\alpha_1=0}^1|t_p|^{(1+2\epsilon)\cdot \alpha_1}\cdots |t_1|^{(1+2\epsilon)\cdot \alpha_p}\cdot |\widetilde{f}(\boldsymbol{t})|^2d\boldsymbol{t}\\
    =&p^{2m-1}\cdot \sum_{\alpha_p=0}^1\cdots \sum_{\alpha_1=0}^1\left\{ \sum_{j=1}^p\int|t_j|^{2m}\cdot |t_p|^{(1+2\epsilon)\cdot \alpha_1}\cdots |t_1|^{(1+2\epsilon)\cdot \alpha_p}\cdot |\widetilde{f}(\boldsymbol{t})|^2d\boldsymbol{t}\right\}\\
    =&p^{2m-1}\cdot \sum_{\alpha_p=0}^1\cdots \sum_{\alpha_1=0}^1\left\{\sum_{j=1}^p\int|t_j|^{2m}\cdot \prod_{k=1}^p |t_k|^{(1+2\epsilon)\cdot \alpha_k}\cdot |\widetilde{f}(\boldsymbol{t})|^2d\boldsymbol{t}\right\}\\
    =&p^{2m-1}\cdot \sum_{\alpha_p=0}^1\cdots \sum_{\alpha_1=0}^1\left\{\sum_{j=1}^p\int \left\{|t_j|^{m}\cdot \prod_{k=1}^p |t_k|^{(1/2+\epsilon)\cdot \alpha_k}\cdot |\widetilde{f}(\boldsymbol{t})|\right\}^2d\boldsymbol{t}\right\}.
  \end{align*}

By the  differentiation property of
Fourier transform and Parseval's identity, we further have
  \begin{align*}
    b_p^2=&p^{2m-1}\cdot \sum_{\alpha_p=0}^1\cdots \sum_{\alpha_1=0}^1\left\{\sum_{j=1}^p\int |\widetilde{D^{\bs{\alpha}\cdot (1/2+\epsilon)}\partial^m_{x_j}f}(\boldsymbol{t})|^2d\boldsymbol{t}\right\} \\
    =&p^{2m-1}\cdot \sum_{\alpha_p=0}^1\cdots \sum_{\alpha_1=0}^1\left\{\sum_{j=1}^p\int |{D^{\bs{\alpha}\cdot (1/2+\epsilon)}\partial^m_{x_j}f}(\boldsymbol{x})|^2d\boldsymbol{x} \right\}  \\
    \leq & p^{2m-1}\cdot 2^p\cdot p =2^p\cdot p^{2m},
\end{align*}
where $\bs{\alpha}=(\alpha_1,...,\alpha_p)^{\top}\in \{0,1\}^p$, $\bs{\alpha}\cdot (1/2+\epsilon)=(\alpha_1\cdot (1/2+\epsilon),...,\alpha_p\cdot (1/2+\epsilon))^{\top}\in \{0,1/2+\epsilon\}^p$,
    $D^{\bs{s}}f(\bs{x})$ is the fractional derivative of order $\bs{s}=(s_1,...,s_p)^\top \in [0,1]^p$, and the last inequality holds because $f(\cdot)\in\mathcal{W}_{mix}^{m,1/2+\epsilon}(\mathcal{X})$ implies
\begin{align*}
    \sup_{j\in \{1,...,p\}}\int |{D^{\bs{1}\cdot (1/2+\epsilon)}\partial^m_{x_j}f}(\boldsymbol{x})|^2d\boldsymbol{x} \leq 1.
\end{align*}
Therefore,
\begin{align}\label{eq:v<Mp}
    v_{f,m}\leq M_{\epsilon}^{p/2}\cdot 2^{p/2}\cdot p^{m}\lesssim M^p,
\end{align}
where $M=M(\epsilon)>1$ is a universal constant given by
\begin{align*}
    M:= \left\{\int_{-\infty}^{+\infty} \frac{2}{1+|a|^{1+2\epsilon}} da\right\}^{1/2}= 2\cdot \left\{\int_{0}^{+\infty} \frac{1}{1+|a|^{1+2\epsilon}} da\right\}^{1/2}<\infty.
\end{align*}
Note that $v_{f,m}<\infty$ implies  $\widetilde{f}(\cdot)\in L^1(\mathbb{R}^p)$, then $f(\cdot)$ admits the inversion Fourier representation:
\begin{align}\label{eq:fIF}
    f(\bs{x})=\int_{\mathbb{R}^{p}}\exp\left(i \bs{t}^\top \bs{x} \right)\widetilde{f}(\bs{t})d\bs{t}.
\end{align}
By \eqref{eq:v<Mp}, \eqref{eq:fIF} and \cite{klusowski2018approximation}, we can conclude Theorem \ref{thm:vfm_finite}.

\section{Proof of Theorem \ref{thm:rate_ANN}}\label{app:rate_ANN}
Recall the ReLU neural network: \begin{align*}
    \mathcal{G}_N=\bigg\{&g:g(\bs{x})=g_0(\bs{x};\bs{\gamma}^{\top}_0)+\frac{B_N}{r_N}\sum_{j=1}^{r_N} \gamma_j\psi(\bs{\omega}_j^\top \bs{x}),\  \bs{\omega}_j=(\omega_{j1},...,\omega_{jp})^\top\in\mathbb{R}^p, \\
&\  \|\bs{\omega}_{j}\|_2= 1,  \ |\gamma_j|\leq 1   \bigg\}.
\end{align*}
By definition,
\begin{align*}
    \widehat{L}_{t,h_0}(\widehat{\pi}_{t,h_0})\leq  \inf_{\pi\in\mathcal{G}_N} \widehat{L}_{t,h_0}({\pi})+\epsilon_N^2\ \text{and}   \  {\pi}_t=\arg\inf_{\pi\in L^2(tX)}L_t(\pi),
\end{align*}
where $\epsilon_N=o(\{Nh_0\}^{-1/2})$,
\begin{align*}
    &\widehat{L}_{t,h_0}(\pi)=\frac{1}{N}\sum_{i=1}^N\ell_{t,h_0}(T_i,\bs{X}_i;\pi),\quad \ell_{t,h_0}(T,\bs{X};\pi)=\pi(\bs{X})^2\mathcal{K}_{h_0}(T-t)/h_0-2\cdot \pi(\bs{X}),\\
    &{L}_{t}(\pi)= \mathbb{E}[\pi(\bs{X})^2|T=t]\cdot f_T(t)-2\cdot \mathbb{E}[\pi(\bs{X})].
\end{align*}
By the consistency of sieve extremum estimation  \citep[Theorem 3.1]{chen2007large}, we have $\|\widehat{\pi}_{t,h_0}-\pi_t\|_{\infty}=o_P(1)$ for each fixed $t\in\mathcal{T}$. Let ${\pi}_{t,N}:=\text{Proj}_{\mathcal{G}_N}\pi_t$ be the projection of ${\pi}_t$ onto $\mathcal{G}_N$ with respect to $\|\cdot\|_{F_{tX}}$.

Under Assumption \ref{as:TYindep} (ii), there exist positive constants  $\overline{C}$ and $\underline{C}$  such that  $0<\underline{C}\leq \pi_t(\bs{x})\leq \overline{C}<\infty$ holds uniformly over $\bs{x}\in\mathcal{X}$. Define the \emph{bounded} neural network class: $$\widetilde{\mathcal{G}}_N:=\mathcal{G}_N\cap \left\{g:  \frac{1}{2}\cdot \underline{C} \leq g(\bs{x})\leq 2\cdot\overline{C},\  \forall \bs{x}\in\mathcal{X}\right\}.$$
Elements of $\widetilde{G}_N$ are uniformly bounded, and $\|\widehat{\pi}_{t,h_0}-\pi_t\|_{\infty}=o_P(1)$ implies  $$\widehat{\pi}_{t,h_0}\in \widetilde{G}_N \quad   \text{with probability approaching to one}.$$
By the triangle inequality:
\begin{align}\label{eq:pihat-pit}
    \|\widehat{\pi}_{t,h_0}-\pi_t\|_{F_{tX}}\leq \|\widehat{\pi}_{t,h_0}-\pi_{t,N}\|_{F_{tX}}+\|\pi_{t,N}-\pi_t\|_{F_{tX}}.
\end{align}
 Since $\pi_t\in\mathcal{W}_{mix}^{m,1/2+\epsilon}(\mathcal{X})$ by Assumption \ref{as:parameter} and Theorem \ref{thm:vfm_finite}, we have the approximation error bound:
\begin{align}\label{eq:app}
    \|\pi_t-\pi_{t,N}\|_{F_{tX}}  \leq \text{const} \times v_{\pi_t,m}\cdot r_N^{-\frac{1}{2}-\frac{1}{p}}.
\end{align}

Next, we bound $\|\widehat{\pi}_{t,h_0}-\pi_{t,N}\|_{F_{tX}}$ using the empirical process theory of \citet[Theorem 3.4.1 and Lemma 3.4.2]{van1996weak}.  Define  
\begin{align*}
    \mathcal{L}_{N,\delta}:=\left\{ \ell_{t,h_0}(T,\bs{X};\pi)-\ell_{t,h_0}(T,\bs{X};\pi_{t,N}): \|\pi-\pi_{t,N}\|_{F_{tX}}\leq \delta, \ \pi\in \widetilde{\mathcal{G}}_N \right\},
\end{align*}
with envelope function $L_{N,\delta}(T,\bs{X})$.  Note that
\begin{align*}
    \sup_{\left\{\|\pi-\pi_{t,N}\|_{F_{tX}}\leq \delta, \ \pi\in \widetilde{\mathcal{G}}_N\right\}}\mathbb{E}\left[\left\{\ell_{t,h_0}(T,\bs{X};\pi)-\ell_{t,h_0}(T,\bs{X};\pi_{t,N})\right\}^2\right]\lesssim \frac{\delta^2}{h_0},
\end{align*}
and $\sup_{(t,\bs{x})\in\mathcal{T}\times\mathcal{X}}|L_{N,\delta}(t,\bs{x})|\lesssim \frac{1}{h_0}.$
By \citet[Lemma 3. 4. 2]{van1996weak}:
\begin{align}
\mathbb{E}^*
\bigl[\|\mathbb{G}_N\|_{\mathcal{L}_{N,\delta}}\bigr]
&=
\mathbb{E}^*\Bigg[
\sup_{\substack{
\|\pi-\pi_{t,N}\|_{F_{tX}}\leq\delta\\
\pi\in\widetilde{\mathcal{G}}_N}}
\sqrt{N}\,
\left|
\begin{aligned}
&\{\widehat{L}_{t,h_0}(\pi)-L_t(\pi)\}\\
&\quad-
\{\widehat{L}_{t,h_0}(\pi_{t,N})-L_t(\pi_{t,N})\}
\end{aligned}
\right|
\Bigg]
\notag\\
&\leq
\mathbb{E}^*\Bigg[
\sup_{\substack{
\|\pi-\pi_{t,N}\|_{F_{tX}}\leq\delta\\
\pi\in\widetilde{\mathcal{G}}_N}}
\sqrt{N}\,
\left|
\begin{aligned}
&\{\widehat{L}_{t,h_0}(\pi)
-\mathbb{E}[\widehat{L}_{t,h_0}(\pi)]\}\\
&\quad-
\{\widehat{L}_{t,h_0}(\pi_{t,N})
-\mathbb{E}[\widehat{L}_{t,h_0}(\pi_{t,N})]\}
\end{aligned}
\right|
\Bigg]
\notag\\
&\quad+
\sup_{\substack{
\|\pi-\pi_{t,N}\|_{F_{tX}}\leq\delta\\
\pi\in\widetilde{\mathcal{G}}_N}}
\sqrt{N}\,
\left|
\begin{aligned}
&\{\mathbb{E}[\widehat{L}_{t,h_0}(\pi)]-L_t(\pi)\}\\
&\quad-
\{\mathbb{E}[\widehat{L}_{t,h_0}(\pi_{t,N})]
-L_t(\pi_{t,N})\}
\end{aligned}
\right|
\notag\\
&\lesssim
J_{[\ ]}
\left(
\frac{\delta}{\sqrt{h_0}},
\mathcal{L}_{N,\delta},
\|\cdot\|_{F_{TX}}
\right)
\notag\\[-0.25em]
&\quad\times
\Bigg\{
1+
\frac{
J_{[\ ]}
\left(
\frac{\delta}{\sqrt{h_0}},
\mathcal{L}_{N,\delta},
\|\cdot\|_{F_{TX}}
\right)
}{
(\delta^2/h_0)\sqrt{N}
}
\times
\sup_{(t,\bs{x})\in\mathcal{T}\times\mathcal{X}}
|L_{N,\delta}(t,\bs{x})|
\Bigg\}
+\sqrt{N}\,h_0^2\delta
\notag\\
&\lesssim
J_{[\ ]}
\left(
\frac{\delta}{\sqrt{h_0}},
\mathcal{L}_{N,\delta},
\|\cdot\|_{F_{TX}}
\right)
+\sqrt{N}\,h_0^2\delta,
\label{eq:E[GN_LN]}
\end{align}
where $$J_{[\ ]}(\delta/\sqrt{h_0},\mathcal{L}_{N,\delta},\|\cdot\|_{F_{TX}}):=\int_0^{\delta/\sqrt{h_0}}\sqrt{1+\log N_{[\ ]}(\varepsilon,\mathcal{L}_{N,\delta},\|\cdot\|_{F_{TX}}) }d\varepsilon$$ and the last inequality holds by choosing $\delta$  such that $$\frac{J_{[\ ]}(\delta/\sqrt{h_0},\mathcal{L}_{N,\delta},\|\cdot\|_{F_{TX}})}{\delta^2}\lesssim \sqrt{N}\quad   (\text{see}\  \eqref{def:delta_N}). $$
{\color{black}
We next bound $J_{[\ ]}(\delta/\sqrt{h_0},\mathcal{L}_{N,\delta},\|\cdot\|_{F_{TX}})$.  By definition, for any suitable function $\pi(\cdot)$, we have
\begin{align*}
    &\|\ell_{t,h_0}(\cdot;\pi)-\ell_{t,h_0}(\cdot;\pi_{t,N})\|_{F_{TX}}\\
    =&\left\|\{\pi(\boldsymbol{X})-\pi_{t,N}(\boldsymbol{X})\}\{\pi(\boldsymbol{X})+\pi_{t,N}(\boldsymbol{X})\}\mathcal{K}_{h_0}\left(T-t\right)/h_0-2\{\pi(\boldsymbol{X})-\pi_{t,N}(\boldsymbol{X})\}\right\|_{F_{TX}},
\end{align*}
which implies that
\begin{align}
   &  \frac{1}{h_0}\left\|\{\pi(\boldsymbol{X})-\pi_{t,N}(\boldsymbol{X})\}\{\pi(\boldsymbol{X})+\pi_{t,N}(\boldsymbol{X})\}\mathcal{K}_{h_0}\left(T-t\right)\right\|_{F_{TX}}-2\left\|\pi(\boldsymbol{X})-\pi_{t,N}(\boldsymbol{X})\right\|_{F_{TX}} \notag \\
    &\leq \|\ell_{t,h_0}(\cdot;\pi)-\ell_{t,h_0}(\cdot;\pi_{t,N})\|_{F_{TX}} \notag  \\
    &\leq \frac{1}{h_0}\left\|\{\pi(\boldsymbol{X})-\pi_{t,N}(\boldsymbol{X})\}\{\pi(\boldsymbol{X})+\pi_{t,N}(\boldsymbol{X})\}\mathcal{K}_{h_0}\left(T-t\right)\right\|_{F_{TX}}+2\left\|\pi(\boldsymbol{X})-\pi_{t,N}(\boldsymbol{X})\right\|_{F_{TX}}. \label{ineq:ell}
\end{align}
Note that for any $\pi\in\widetilde{\mathcal{G}}_{N}$ that is uniformly bounded, i.e. $0<\underline{C}/2\leq \pi(\boldsymbol{X})\leq 2\cdot \overline{C}<\infty$, then we have
\begin{align}
     &\frac{1}{h_0}\left\|\{\pi(\boldsymbol{X})-\pi_{t,N}(\boldsymbol{X})\}\{\pi(\boldsymbol{X})+\pi_{t,N}(\boldsymbol{X})\}\mathcal{K}_{h_0}\left(T-t\right)\right\|_{F_{TX}} \notag \\
     =& \frac{1}{h_0}\cdot \mathbb{E}\left[\{\pi(\boldsymbol{X})-\pi_{t,N}(\boldsymbol{X})\}^2\{\pi(\boldsymbol{X})+\pi_{t,N}(\boldsymbol{X})\}^2\mathcal{K}^2_{h_0}\left(T-t\right)\right]^{1/2} \notag \\
     \asymp & \frac{1}{h_0}\cdot \mathbb{E}\left[\{\pi(\boldsymbol{X})-\pi_{t,N}(\boldsymbol{X})\}^2\mathcal{K}^2_{h_0}\left(T-t\right)\right]^{1/2} \notag \\
      = & \frac{1}{\sqrt{h_0}}\cdot \left(\kappa_{02}^{1/2}\cdot f_T(t)^{1/2}\cdot \mathbb{E}\left[\{\pi(\boldsymbol{X})-\pi_{t,N}(\boldsymbol{X})\}^2|T=t\right]^{1/2}+o(1)\right) \notag \\
      \asymp & \frac{1}{\sqrt{h_0}}\cdot \left\|\pi-\pi_{t,N}\right\|_{F_{tX}}, \label{ineq:ell_1}
\end{align}
where the second equality holds by noting the following result:
\begin{align*}
    &\mathbb{E}\left[\{\pi(\boldsymbol{X})-\pi_{t,N}(\boldsymbol{X})\}^2\mathcal{K}^2_{h_0}\left(T-t\right)\right]\\
    =&\int\int \{\pi(\boldsymbol{x})-\pi_{t,N}(\boldsymbol{x})\}^2\mathcal{K}^2\left(\frac{s-t}{h_0}\right)f_{T,X}(s,\boldsymbol{x})dsd\boldsymbol{x}\\
    =&h_0\cdot  \int\int \{\pi(\boldsymbol{x})-\pi_{t,N}(\boldsymbol{x})\}^2\mathcal{K}^2\left(u\right)f_{T,X}(t+u\cdot h_0,\boldsymbol{x})dud\boldsymbol{x}\\
     =&h_0\cdot  \int\int \{\pi(\boldsymbol{x})-\pi_{t,N}(\boldsymbol{x})\}^2\mathcal{K}^2\left(u\right)\left\{f_{T,X}(t,\boldsymbol{x})+u\cdot \partial_tf_{T,X}(t,\boldsymbol{x})\cdot h_0+O(h_0^2)\right\}dud\boldsymbol{x}\\
     =&h_0\cdot \kappa_{02}\cdot f_T(t)\cdot  \mathbb{E}\left[\{\pi(\boldsymbol{X})-\pi_{t,N}(\boldsymbol{X})\}^2|T=t\right]+O(h_0^3),
\end{align*}
where $ \kappa_{02}=\int \mathcal{K}^2\left(u\right)du$. 

Note that
\begin{align*}
 &\left\|\pi(\boldsymbol{X})-\pi_{t,N}(\boldsymbol{X})\right\|_{F_{TX}}= \mathbb{E}\left[\{\pi(\boldsymbol{X})-\pi_{t,N}(\boldsymbol{X})\}^2\right]^{1/2}\\
 =&\left\{ \int \{\pi(\boldsymbol{x})-\pi_{t,N}(\boldsymbol{x})\}^2f_{X|T}(\boldsymbol{x}|t)\cdot \frac{f_{T}(t)}{f_{T|X}(t|\boldsymbol{x})}d\boldsymbol{x}\right\}^{1/2}\\
 \asymp &  \left\|\pi-\pi_{t,N}\right\|_{F_{tX}},  
\end{align*}
where the asymptotic equivalence $``\asymp"$ holds in light of $0<\underline{C}\leq f_{T}(t)/f_{T|X}(t|\boldsymbol{x})\leq \overline{C}<\infty$ uniformly over $\boldsymbol{x}\in\mathcal{X}$. Thus, for any $\pi\in\widetilde{\mathcal{G}}_{N}$ and $h_0>0$ small enough, we have
\begin{align*}
    \|\ell_{t,h_0}(\cdot;\pi)-\ell_{t,h_0}(\cdot;\pi_{t,N})\|_{F_{TX}}\asymp \frac{1}{\sqrt{h_0}} \left\|\pi-\pi_{t,N}\right\|_{F_{tX}}.
\end{align*}
Then 
\begin{align}\label{eq:NL=NG}
    N_{[\ ]}(\varepsilon,\mathcal{L}_{N,\delta},\|\cdot\|_{F_{TX}})\lesssim N_{[\ ]}(\sqrt{h_0}\varepsilon,\widetilde{\mathcal{G}}_{N,\delta},\|\cdot\|_{F_{tX}}),
\end{align}}
where
\begin{align*}
    \widetilde{\mathcal{G}}_{N,\delta}:=\{\pi-\pi_{t,N}:\|\pi-\pi_{t,N}\|_{F_{tX}}\leq \delta, \ \pi\in \widetilde{\mathcal{G}}_N \}.
\end{align*}
By Equation (E.8) in the supplementary material of \citet{chen2024causal}, we have
\begin{align} \label{eq:Hbound1}
   \log N_{[\ ]}(\varepsilon,\widetilde{\mathcal{G}}_{N,\delta},\|\cdot\|_{F_{tX}})\lesssim  r_N(p+1)\log \left(\frac{B_N\cdot(p+1)}{\varepsilon}\right).
\end{align}
By \eqref{eq:Hbound1},  we have an upper bound for $J_{[\ ]}\left(\delta/\sqrt{h_0},\mathcal{L}_{N,\delta},\|\cdot\|_{F_{TX}}\right)$:
\begin{align}
    &J_{[\ ]}\left(\delta/\sqrt{h_0},\mathcal{L}_{N,\delta},\|\cdot\|_{F_{TX}}\right) \notag\\
    \lesssim&\int_0^{\delta/\sqrt{h_0}}\sqrt{1+\log N_{[\ ]}(\sqrt{h_0}\varepsilon,\widetilde{\mathcal{G}}_{N,\delta},\|\cdot\|_{F_{tX}}) }d\varepsilon \notag\\
    \lesssim &\int_{0}^{\delta/\sqrt{h_0}}  \left\{r_N\cdot (p+1)\cdot \log \left(\frac{ B_N\cdot (p+1)}{\sqrt{h_0}\varepsilon}\right)\right\}^{1/2}d\varepsilon\notag \\
    \lesssim &\frac{\delta}{\sqrt{h_0}} \left\{r_N(p+1)\log \left(B_N\cdot(p+1)\right)\right\}^{1/2}. \label{eq:J<bound}
\end{align}
Combining \eqref{eq:E[GN_LN]} and \eqref{eq:J<bound}, we have
\begin{align}\label{eq:E|G|}
    \mathbb{E}^*[\|\mathbb{G}_N\|_{\mathcal{L}_{N,\delta}}]\lesssim \left( \left\{r_N(p+1)\log \left(B_N\cdot(p+1)\right)\right\}^{1/2}\cdot \frac{1}{\sqrt{h_0}} +\sqrt{N}h_0^2\right) \delta.
\end{align}
Then in light of \citet[Theorem 3. 4. 1]{van1996weak} and \eqref{eq:E|G|}, the convergence rate $\|\widehat{\pi}_{t,h_0}-\pi_{t,N}\|_{F_{tX}}$ is given by
\begin{align}\label{def:delta_N}
    &\|\widehat{\pi}_{t,h_0}-\pi_{t,N}\|_{F_{tX}}=\inf\left\{\delta>0:  \frac{1}{\delta^2}\cdot \mathbb{E}^*[\|\mathbb{G}_N\|_{\mathcal{L}_{N,\delta}}]\lesssim \sqrt{N}\right\} \notag\\
    =&\text{const}\times \left\{ \sqrt{\frac{ r_N\cdot (p+1)\cdot \log(B_N\cdot  (p+1))}{Nh_0}} + h_0^2 \right\}  \notag \\
    \leq & \text{const}\times \left\{\sqrt{\frac{r_N\cdot p\cdot \log (N\cdot B_N)}{Nh_0}}+h_0^2\right\}\notag \\
    \leq & \text{const}\times \left\{ \sqrt{\frac{ r_N\cdot p\cdot (\log N+\log 2v_{\pi_t,m} )}{Nh_0}}+h_0^2\right\}  \notag\\
    \leq & \text{const}\times\left\{ \sqrt{\frac{ r_N\cdot p\cdot (\log N+p )}{Nh_0}}+h_0^2\right\} \leq \text{const}\times\left\{ \sqrt{\frac{ r_N\cdot p\cdot \log N }{Nh_0}}+h_0^2\right\},
\end{align}
where the second inequality holds by the assumption that $B_N\leq 2v_{\pi_t,m}$,  the third inequality holds by Theorem \ref{thm:vfm_finite}, and the last inequality holds by noting $p\leq C_0\cdot \sqrt{\log N}$. Therefore, combining \eqref{eq:pihat-pit}, \eqref{eq:app}, and \eqref{def:delta_N}, we  obtain the desired result:
\begin{align*}
    \|\widehat{\pi}_{t,h_0}-\pi_t\|_{F_{tX}}=O_P\left(\left\{v_{\pi_t,m}\cdot r_N^{-\frac{1}{2}-\frac{1}{p}}+h_0^2\right\}+\sqrt{\frac{r_N\cdot p\cdot \log N}{Nh_0}}\right).
\end{align*}

To ensure  $\|\widehat{\pi}_{t,h_0}-\pi_{t}\|_{F_{tX}}=o_P(\{N{h}_0\}^{-1/4})$,  we need to choose $p$ and $r_N$ such that
\begin{align}\label{eq:rate-variance}
    &\sqrt{\frac{ r_N\cdot p\cdot \log N}{Nh_0}}=o\left(\{N{h}_0\}^{-1/4}\right),\\
    &v_{\pi_t,m}\cdot r_N^{-\frac{1}{2}-\frac{1}{p}}=O\left( M^p\cdot r_N^{-\frac{1}{2}-\frac{1}{p}}\right)=o\left(\{Nh_0\}^{-1/4}\right). \label{eq:rate-bias}\\
    &h_0^2=o(\{Nh_0\}^{-1/4}) \label{eq:rate-bias_kernel}.
\end{align}
\eqref{eq:rate-bias_kernel} is included in Assumption \ref{as:rate_rp} (iii). We next show Assumption \ref{as:rate_rp} (ii-iii) implies   \eqref{eq:rate-variance} and \eqref{eq:rate-bias}.  Assumption \ref{as:rate_rp} (ii) states that
\begin{align}\label{eq:rate_rp}
    p\leq d_N\cdot\left\{\log (Nh_0)\right\}^{\frac{1}{2}}\ \text{and} \  C_1\cdot \{Nh_0\}^{\frac{p+1}{2(p+2)}}\leq r_N \leq C_2\cdot  \{\log N\}^{-\frac{3}{2}}\cdot \{Nh_0\}^{\frac{1}{2}},
\end{align}
where $d_N\to 0$ can be arbitrarily slow, and $C_1$ and $C_2$ are two positive constants.  Since
\begin{align*}
    \sqrt{\frac{r_N\cdot p\cdot \log N}{Nh_0}}=\{Nh_0\}^{-1/4}\cdot  \{Nh_0\}^{-1/4}\cdot r_N^{1/2}\cdot p^{1/2}\cdot \{\log N\}^{1/2},
\end{align*}
then  \eqref{eq:rate-variance} holds in light of the following fact:
\begin{align*}
    & \{Nh_0\}^{-1/4}\cdot  r_{N}^{1/2}\cdot p^{1/2}\cdot \{\log N\}^{1/2}\rightarrow 0\\
    \Leftarrow & -\frac{1}{4}\log Nh_0+\frac{1}{2}\log r_{N}+\frac{1}{4}\cdot \log\log (Nh_0)+\frac{\log d_{N}}{2}+\frac{1}{2}\log \log N\rightarrow -\infty  \\
    \Leftarrow & -\frac{1}{4}\log Nh_0+\frac{1}{4}\log Nh_0-\frac{3}{4}\log \log N+\frac{1}{2}\log C_2+\frac{3}{4}\cdot \log \log N+\frac{1}{2}\log d_{N}\rightarrow -\infty  \\
    \Leftrightarrow & \frac{1}{2}\log d_{N}+\frac{1}{2}\log C_2\rightarrow -\infty ,
\end{align*}%
where the last convergence holds since $d_{N}\rightarrow 0$.

Note that
\begin{align*}
    M^p\cdot r_N^{-\frac{1}{2}-\frac{1}{p}}= M^p\cdot O\left(\{Nh_0\}^{-\frac{p+1}{4p}}\right)=&O\left(\{Nh_0\}^{-\frac{1}{4}}\cdot   M^p\cdot \{Nh_0\}^{-\frac{1}{4p}}\right),
\end{align*}
then \eqref{eq:rate-bias} holds in light of the following fact:
\begin{align*}
    & M^p\cdot \{Nh_0\}^{-\frac{1}{4p}}\to 0\\
    \Leftrightarrow& p\cdot \log M-\frac{1}{4p}\log \{Nh_0\}\to -\infty\\
    \Leftarrow&\left\{d_N\cdot \log M-\frac{1}{4d_N}\right\}\left(\log \{Nh_0\}\right)^{\frac{1}{2}}  \to -\infty,
\end{align*}
where the last convergence holds since $d_N\to 0$.

Therefore, with the rates of $r_N$ and $p$ given in \eqref{eq:rate_rp}, we have     \begin{align*}
    &\|\widehat{\pi}_{t,h_0}-\pi_t\|_{F_{tX}}=O_P\left(\left\{v_{\pi_t,m}\cdot r_N^{-\frac{1}{2}-\frac{1}{p}}+h_0^2\right\}+\sqrt{\frac{r_N\cdot p\cdot \log N}{Nh_0}}\right)=o_P\left(\{Nh_0\}^{-1/4}\right),
\end{align*}
where the constants hiding inside $O_P$ and $o_P$ do not depend on
$p$ and $N$.

{\color{black}
\begin{remark}\label{rk:pirate}
Note that $\widehat{\pi}_{t,h_0}-\pi_t$ can be decomposed into two components 
\begin{align*}
\widehat{\pi}_{t,h_0}-\pi_t=  \underbrace{\{\pi_{t,N}-\pi_t\}}_{Approximation\ error}+\underbrace{\{\widehat{\pi}_{t,h_0}-\pi_{t,N}\}}_{Estimation\ error},
\end{align*}
where $\pi_{t,N}:=\text{Proj}_{\mathcal{G}_N}\pi_t$ denotes the projection of $\pi_t$ on $\mathcal{G}_N$ with respect to the norm $\|\cdot\|_{F_{tX}}$.  The approximation error, measured by $\|\pi_{t,N}-\pi_t\|_{F_{tX}}$, is of order $O(v_{\pi_t,m}\cdot r_N^{-\frac{1}{2}-\frac{1}{p}}+h_0^2)$. Here, $v_{\pi_t,m}\cdot r_N^{-\frac{1}{2}}$ captures the approximation error from neural networks, while $h_0^2$ stems from the univariate kernel smoothing $\mathcal{K}_{h_0}(\cdot)$. Notably, the approximation error remains dimension-free  as $r_N^{-\frac{1}{2}-\frac{1}{p}}\leq r_N^{-\frac{1}{2}}$ holds regardless of how large $p$ becomes. The estimation error, given by $\sqrt{r_N\cdot p\cdot \log N/\{Nh_0\}}$. Under Assumption \ref{as:rate_rp}, the convergence rate can be controlled at the rate  $o_P(\{Nh_0\}^{-1/4})$, which enables the Bahadur representation for $\mathbb{E}\left[\{\widehat{\pi}_{t,h_0}(\bs{X})-\pi_{t}(\bs{X})\}\mathcal{E}_{t} (\boldsymbol{X})\bs{Z}|T=t\right]\cdot f_T(t)$ to be established in Lemma \ref{lemma_Epihat-pi}. This representation is further essential for deriving the asymptotic normality of $\widehat{Q}_{\tau}(t,\boldsymbol{z})$ and $\partial_t\widehat{Q}_{\tau}(t,\boldsymbol{z})$. 

\citet[Theorem 4]{klusowski2018approximation} established lower bounds for approximating functions with finite  $v_{f,m}<\infty$, showing that the approximation error lower bounds are nearly optimal, up to logarithmic factors. By adapting the arguments used in \citet[Theorem 3.2]{zhong2022deep} to derive lower bounds for estimation variance, we expect that analogous lower bounds for the estimation error of our estimators can also be obtained. It is worth noting that the primary focus of this paper is causal inference for the target parameters $Q_{\tau}(t,\boldsymbol{z})$ and $\partial_tQ_{\tau}(t,\boldsymbol{z})$. For this purpose, it suffices to establish an upper bound for the two-layer ReLU network estimator $\widehat{\pi}_{t,h_0}$ in Theorem \ref{thm:rate_ANN}, which is then used to derive the asymptotic properties of the estimators of $Q_{\tau}(t,\boldsymbol{z})$ and $\partial_tQ_{\tau}(t,\boldsymbol{z})$ for statistical inference. A detailed development of the corresponding lower bounds is therefore not pursued here and is left for future research.
\end{remark}}

\newpage
\section{Lower Bound Analysis}\label{lowerbound}
To further clarify the optimality of the convergence rate in
Theorem~\ref{thm:rate_ANN}, we derive lower bounds for the proposed local
ReLU least-squares estimator \(\widehat\pi_{t,h_0}\) defined in
\eqref{def:pithat}. 
\begin{theorem}
\label{thm:mixed_sobolev_lower} Let $\delta=1/2+\epsilon$ for $\epsilon>0$.
Suppose that \(t\) is an interior point of the support of \(T\),
\(\mathcal X=[0,1]^p\), and the density of \(X\) is bounded away from zero
and infinity. Suppose also that \(f_{T|X}(s|x)\) is bounded away from zero
and infinity for \(s\) in a neighborhood of \(t\), and is twice continuously
differentiable in \(s\), uniformly in \(x\), $\left\|\partial_t^2f_{T|X}(t|\cdot)
        \right\|_{F_{tX}}>0$ and $||
\mathbb E(\widehat\pi_{t,h_0})
-
\pi_{t,h_0}^{\circ}
||_{F_{tX}}=o(h_0^2)$.
We assume $r_Np
        \le
        c
        (Nh_0)^{
        p/\{2(m+p\delta)+p\}}$
for a sufficiently small constant \(c>0\) and $B_N\le (r_Np)^{C_B}$
for some fixed constant \(C_B>0\), then
\[
\begin{aligned}
&
\sup_{\pi_t\in
\mathcal W_{\mathrm{mix}}^{m,\delta}([0,1]^p)}
\left\{
\mathbb E
\left\|
\widehat\pi_{t,h_0}-\pi_t
\right\|_{F_{tX}}^2
\right\}^{1/2}
\\
&\qquad\gtrsim
h_0^2
\ \vee\
(Nh_0)^{-1/2}\vee\
\left\{
r_Np\log(r_Np)
\right\}^{-\delta-m/p}
\ \vee\
\sqrt{\frac{r_Np}{Nh_0}}.
\end{aligned}
\]
The four terms represent, respectively, the kernel smoothing bias, the basic
local stochastic variation, the finite-network approximation bias, and the
neural-network stochastic variation.
\end{theorem}
\begin{proof}  We prove the four lower-bound components separately. Throughout the proof, \(c,C>0\) denote constants that may change from line
to line but do not depend on \(N\), \(h_0\), or \(r_N\). Note that
        $dF_{tX}(x)
        =
        f_{T|X}(t|x)f_{X}(x)\,dx,$
the assumed upper and lower bounds on \(f_{T|X}(t|x)\) and \(f_{X}(x)\)
imply that
\begin{align}
        c\|q\|_{F_X}^2
        \le
        \|q\|_{F_{tX}}^2
        \le
        C\|q\|_{F_X}^2
\label{A.1}
\end{align}
for every square-integrable \(q(\cdot)\), uniformly over all models constructed
below.

\paragraph*{Step 1: kernel smoothing bias} Let
\[
        \pi_{t,h_0}^{\circ}
        :=
        \arg\min_{\pi}
        \mathbb E\{\widehat L_{t,h_0}(\pi)\}
\]
be the population minimizer of the second-order kernel-smoothed criterion.  For every fixed function \(\pi\),
\begin{align}\label{A.2}
\mathbb E\{\widehat L_{t,h_0}(\pi)\}
={}&
\mathbb E\left[
\frac1{h_0}\pi(X)^2
\mathcal K\left(\frac{T-t}{h_0}\right)
\right]
-
2\mathbb E\{\pi(X)\}.
\end{align}
The first expectation equals
\[
\begin{aligned}
&\frac1{h_0}
\int_{[0,1]^p}
\int_{\mathcal T}
\pi(x)^2
\mathcal K\left(\frac{s-t}{h_0}\right)
f_{T|X}(s|x)f_X(x)\,ds\,dx.
\end{aligned}
\]
Using $s=t+h_0u$ and $ds=h_0du$, we obtain
\begin{align*}
\mathbb E\left[
\frac1{h_0}\pi(X)^2
\mathcal K\left(\frac{T-t}{h_0}\right)
\right]=
\int_{[0,1]^p}
\pi(x)^2f_X(x)
\left\{
\int
\mathcal K(u)f_{T|X}(t+h_0u|x)\,du
\right\}dx.
\end{align*}
Substituting the above expression into \eqref{A.2} gives
\[
\begin{aligned}
\mathbb E\{\widehat L_{t,h_0}(\pi)\}
=
\int_{[0,1]^p}
f_X(x)
\left[
\pi(x)^2
\left\{
\int
\mathcal K(u)f_{T|X}(t+h_0u|x)\,du
\right\}
-
2\pi(x)
\right]dx.
\end{aligned}
\tag{A.4}
\]
For every fixed \(x\), the expression in square brackets is strictly convex
in \(\pi(x)\). Its derivative is
\[
        2\pi(x)
        \int
        \mathcal K(u)f_{T|X}(t+h_0u|x)\,du
        -
        2.
\]
Consequently,
\[
        \pi_{t,h_0}^{\circ}(x):=
        \arg\min_{\pi}
        \mathbb E\{\widehat L_{t,h_0}(\pi)\}
        =
        \left\{
        \int
        \mathcal K(u)f_{T|X}(t+h_0u|x)\,du
        \right\}^{-1}.
\]
Since \(\mathcal K\) is a symmetric second-order kernel,
\[
        \int\mathcal K(u)\,du=1,
        \qquad
        \int u\mathcal K(u)\,du=0,
        \qquad
        \int u^2\mathcal K(u)\,du=\kappa_{21}.
\]
Taylor's theorem gives
\begin{align}\label{A.6}
f_{T|X}(t+h_0u|x)
={}&
f_{T|X}(t|x)
+
h_0u\,\partial_tf_{T|X}(t|x)
\\
&+
\frac{h_0^2u^2}{2}
\partial_t^2f_{T|X}(t|x)
+
h_0^2u^2R_{h_0}(u,x), \notag 
\end{align}
where the uniform differentiability condition implies $\sup_x
        \int
        u^2|\mathcal K(u)|
        |R_{h_0}(u,x)|\,du
        =
        o(1)$.
Integrating \eqref{A.6} against \(\mathcal K\) and using its moment
conditions yields
\[
\int
\mathcal K(u)f_{T|X}(t+h_0u|x)\,du
={}
f_{T|X}(t|x)
+
\frac{\kappa_{21}h_0^2}{2}
\partial_t^2f_{T|X}(t|x)
+
o(h_0^2),
\]
uniformly in \(x\). Since $\pi_t(x)=f^{-1}_{T|X}(t|x)$ and the identity  $a^{-1}-b^{-1} =
        -(a-b)/ab$,
we have
\[
\pi_{t,h_0}^{\circ}(x)-\pi_t(x)
={}
-\frac{
\frac{\kappa_{21}h_0^2}{2}
\partial_t^2f_{T|X}(t|x)
+
o(h_0^2)
}{
f_{T|X}(t|x)
\int
\mathcal K(u)f_{T|X}(t+h_0u|x)\,du
}.
\]
Both denominator factors are uniformly bounded away from zero. Hence
\[
\frac{
\|\pi_{t,h_0}^{\circ}-\pi_t\|_{F_{tX}}
}{h_0^2}
\longrightarrow
\frac{|\kappa_{21}|}{2}
\left\|
\frac{\partial_t^2f_{T|X}(t|\cdot)}
     {f_{T|X}(t|\cdot)^2}
\right\|_{F_{tX}}
>0.
\]
Therefore,
\begin{align}\label{A.11}
        \|\pi_{t,h_0}^{\circ}-\pi_t\|_{F_{tX}}
        \ge
        c h_0^2
\end{align}
for all sufficiently small \(h_0\). By Jensen's
inequality and the reverse triangle inequality, we have
\[
\begin{aligned}
\left\{
\mathbb E
\|\widehat\pi_{t,h_0}-\pi_t\|_{F_{tX}}^2
\right\}^{1/2}
&\ge
\left\|
\mathbb E(\widehat\pi_{t,h_0})-\pi_t
\right\|_{F_{tX}}\geq \|\pi_{t,h_0}^{\circ}-\pi_t\|_{F_{tX}}-
\left\|
\mathbb E(\widehat\pi_{t,h_0})
-
\pi_{t,h_0}^{\circ}
\right\|_{F_{tX}}.
\end{aligned}
\]
The centering condition $\left\|
\mathbb E(\widehat\pi_{t,h_0})
-
\pi_{t,h_0}^{\circ}
\right\|_{F_{tX}}=o(h_0^2)$ and \eqref{A.11} imply
\begin{align}
        \left\{
        \mathbb E
        \|\widehat\pi_{t,h_0}-\pi_t\|_{F_{tX}}^2
        \right\}^{1/2}
        \ge
        c h_0^2.
\label{A.12}
\end{align}

\paragraph*{Step 2: kernel stochastic variation}

We use Le Cam's two-point method; see \citet{lecam1973} and
\citet[Theorem~2.2]{tsybakov2009}. Choose a positive function
\(\pi_t^0\) in the interior of
\(\mathcal W_{\mathrm{mix}}^{m,\delta}([0,1]^p)\), and choose a bounded
smooth function \(\varphi(\cdot)\) satisfying
        $\|\varphi\|_{F_{X}}=1$
such that
\[
       \pi_{t,\eta}:= \pi_t^0+\eta\varphi
        \in
        \mathcal W_{\mathrm{mix}}^{m,\delta}([0,1]^p)
\]
for all sufficiently small \(|\eta|\).  Because \(\pi_t^0\) is bounded away from zero and \(\varphi\) is bounded,
\(\pi_{t,\eta}\) remains uniformly bounded away from zero and infinity for
sufficiently small \(|\eta|\).

Choose a baseline conditional density \(f_0(s|x)\) satisfying
\[
        f_0(t|x)=\frac1{\pi_t^0(x)}.
\]
Let \(\chi\) be a smooth function such that
\[
        \operatorname{supp}(\chi)\subset[-1,1],
        \qquad
        \chi(0)=1,
        \qquad
        \int\chi(u)\,du=0,
\]
and define
\[
        \chi_{h_0,t}(s)
        =
        \chi\left(\frac{s-t}{h_0}\right).
\]
Set
\[
        \Delta_\eta(x)
        =
        \frac1{\pi_{t,\eta}(x)}
        -
        \frac1{\pi_t^0(x)}
\]
and
\begin{align}
        f_\eta(s|x)
        =
        f_0(s|x)
        +
        \Delta_\eta(x)\chi_{h_0,t}(s).
\label{A.14}
\end{align}
Since
\[
        \int\chi_{h_0,t}(s)\,ds
        =
        h_0\int\chi(u)\,du
        =
        0,
\]
we have
\[
        \int f_\eta(s|x)\,ds=1.
\]
Moreover,
\[
\begin{aligned}
|\Delta_\eta(x)|
=
\left|
\frac1{\pi_t^0(x)+\eta\varphi(x)}
-
\frac1{\pi_t^0(x)}
\right|
=
\frac{
|\eta|\,|\varphi(x)|
}{
\pi_t^0(x)
\{\pi_t^0(x)+\eta\varphi(x)\}
}\le
C|\eta|\,|\varphi(x)|.
\end{aligned}
\]
Thus \(f_\eta(\cdot|x)\) remains positive for sufficiently small
\(|\eta|\). Finally,
\[
        f_\eta(t|x)
        =
        f_0(t|x)+\Delta_\eta(x)
        =
        \frac1{\pi_{t,\eta}(x)}.
\]
Hence the reciprocal GPS under \(\mathbb{P}_\eta\) is exactly \(\pi_{t,\eta}\). For two values \(\eta,\eta'\),
\[
KL(\mathbb{P}_\eta,\mathbb{P}_{\eta'})
=
\int\int
f_\eta(s|x)
\log
\frac{f_\eta(s|x)}
     {f_{\eta'}(s|x)}
\,ds\,dF_X(x).
\]
Using \(\log z\le z-1\),
\[
\begin{aligned}
f_\eta\log\frac{f_\eta}{f_{\eta'}}
&\le
(f_\eta-f_{\eta'})
+
\frac{(f_\eta-f_{\eta'})^2}{f_{\eta'}}.
\end{aligned}
\]
For each \(x\), the first term integrates to zero because both conditional
densities integrate to one. Since \(f_{\eta'}\) is bounded away from zero on
the perturbation region,
\begin{align}
        KL(\mathbb{P}_\eta,\mathbb{P}_{\eta'})
        \le
        C
        \int\int
        \{f_\eta(s|x)-f_{\eta'}(s|x)\}^2
        \,ds\,dF_X(x).
\label{A.15}
\end{align}
Note 
\[
        f_\eta-f_{\eta'}
        =
        (\Delta_\eta-\Delta_{\eta'})
        \chi_{h_0,t}, \quad 
        \int\chi_{h_0,t}(s)^2\,ds
        =
        h_0\int\chi(u)^2\,du,           
\]
and
\[
\left|\Delta_\eta(x)-\Delta_{\eta'}(x)\right|
=
\left|\frac{
(\eta'-\eta)\varphi(x)
}{
\{\pi_t^0(x)+\eta\varphi(x)\}
\{\pi_t^0(x)+\eta'\varphi(x)\}
}\right| \le
        C|\eta-\eta'|\,|\varphi(x)|.
\]
Combining these relations with \eqref{A.15} yields
\[
        KL(\mathbb{P}_\eta,\mathbb{P}_{\eta'})
        \le
        C h_0(\eta-\eta')^2.
\]
For \(N\) independent observations,
\[
        KL(\mathbb{P}_\eta^{(N)},\mathbb{P}_{\eta'}^{(N)})
        =
        N\times  KL(\mathbb{P}_\eta,\mathbb{P}_{\eta'})
        \le
        C Nh_0(\eta-\eta')^2.
\]
Take
\[
        \eta_0=0,
        \qquad
        \eta_1=\rho(Nh_0)^{-1/2},
\]
where \(\rho>0\) is sufficiently small. Then
\[
        KL(\mathbb{P}_{\eta_1}^{(N)},\mathbb{P}_{\eta_0}^{(N)})
        \le
        C\rho^2.
\]
Pinsker's inequality gives
\[
        \|\mathbb{P}_{\eta_1}^{(N)}-\mathbb{P}_{\eta_0}^{(N)}\|_{\rm TV}
        \le
        \frac12
\]
for sufficiently small \(\rho\).

On the other hand, $\pi_{t,\eta_1}-\pi_{t,\eta_0}
        =
        \eta_1\varphi$,
so
\begin{align}
        \|\pi_{t,\eta_1}-\pi_{t,\eta_0}\|_{F_{X}}=|\eta_1|\cdot \|\varphi\|_{F_X}=|\eta_1|.
\label{A.19}
\end{align}
Define
\[
        A
        =
        \left\{
        \|\widetilde\pi_t-\pi_{t,\eta_0}\|_{F_X}
        \ge
        \eta_1/2
        \right\}.
\]
On \(A\), the error under \(\mathbb{P}_{\eta_0}\) is at least \(\eta_1/2\). On \(A^c\),
the triangle inequality gives
\[
        \|\widetilde\pi_t-\pi_{t,\eta_1}\|_{F_X}
        \ge
        \eta_1/2.
\]
Therefore,
\[
\begin{aligned}
&
\max_{j=0,1}
\mathbb E_{\eta_j}
\|\widetilde\pi_t-\pi_{t,\eta_j}\|_{F_X}^2
\\
&\quad\ge
\frac{\eta_1^2}{8}
\left\{
\mathbb{P}_{\eta_0}^{(N)}(A)
+
\mathbb{P}_{\eta_1}^{(N)}(A^c)
\right\}
\\
&\quad\ge
\frac{\eta_1^2}{8}
\left\{
1-
\|\mathbb{P}_{\eta_1}^{(N)}-\mathbb{P}_{\eta_0}^{(N)}\|_{\rm TV}
\right\}
\\
&\quad\ge
\frac{\eta_1^2}{16}.
\end{aligned}
\]
With \eqref{A.1}, we conclude that
\begin{align}
\inf_{\widetilde\pi_t}
\max_{j=0,1}
\left\{
\mathbb E_{\eta_j}
\|\widetilde\pi_t-\pi_{t,\eta_j}\|_{F_{tX}}^2
\right\}^{1/2}
\gtrsim
(Nh_0)^{-1/2}.
\label{A.20}
\end{align}
This applies, in particular, to \(\widehat\pi_{t,h_0}\).

\paragraph*{Step 3: finite-network approximation bias.}

The proof follows the packing-versus-covering strategy of
\citet[Theorem~4]{klusowski2018approximation}. Their argument compares a
large packing of a ReLU ridge convex-hull class with a covering of a finite
ridge-combination class. Since our target class is instead the mixed
fractional Sobolev ball, we replace their trigonometric ridge packing by a
tensor-product wavelet packing that satisfies the mixed fractional
smoothness constraints. We then derive an explicit covering-number bound for
the neural-network sieve \(\mathcal G(B_N,r_N,p,m)\).

\emph{Construction of a packing in the mixed fractional Sobolev ball.}
Let \(\psi\) be a compactly supported univariate mother wavelet with
regularity strictly greater than \(m+\delta\) and at least three vanishing
moments, that is, $\int u^q\psi(u)\,du=0$, $q=0,1,2.$
Consider the associated boundary-corrected tensor-product orthonormal
wavelet basis on \([0,1]^p\). At resolution level \(J\), let
\(\Lambda_J\subset\mathbb Z^p\) index a collection of interior
tensor-product detail wavelets of the form
\[
        \psi_{J k}(x)
        =
        2^{Jp/2}
        \prod_{\ell=1}^p
        \psi(2^Jx_\ell-k_\ell),
        \qquad
         k=(k_1,\ldots,k_p)\in\Lambda_J.
\]
Since these wavelets are supported away from the boundary, their number is
of the same order as the total number of dyadic cells at level \(J\);
hence
\begin{equation}
        c2^{Jp}
        \le
        |\Lambda_J|
        \le
        C2^{Jp}.
\label{eq:wavelet_cardinality}
\end{equation}
Moreover, the tensor-product structure together with the three vanishing
moments implies that, for every multi-index \(\bs\nu\) with
\(|\bs\nu|_1\le2\),
\[
        \int_{[0,1]^p}
         x^{\bs\nu}
        \psi_{J k}( x)d x
        =0.
\]
Thus each selected wavelet is orthogonal to every multivariate polynomial
of total degree at most two. This property will allow the orthogonal
projection onto the span of
\(\{\psi_{J k}: k\in\Lambda_J\}\)
to eliminate the polynomial component \(g_0\) of the ReLU sieve.

For every \(|\bs\alpha|_1\le m\) and
\(\bs\beta\in[0,\delta]^p\), the scaling property of the wavelets gives
\[
        \left\|
        D^{\bs\alpha+\bs\beta}\psi_{Jk}
        \right\|_{L^2}
        \le
        C
        2^{J(|\bs\alpha|_1+|\bs\beta|_1)}.
\]
Indeed, for an interior wavelet, $\psi_{Jk}(x)
        =
        2^{Jp/2}\psi(2^Jx-k)$,
and differentiation of order
\(\bs\alpha+\bs\beta\), with fractional derivatives interpreted through
the Fourier transform, introduces the factor
$2^{J(|\bs\alpha|_1+|\bs\beta|_1)}.$
At a fixed resolution level, the differentiated wavelets form a stable
Riesz system. Consequently, for every coefficient vector
\((c_k:k\in\Lambda_J)\),
\begin{align}
\left\|
D^{\bs\alpha+\bs\beta}
\sum_{k\in\Lambda_J}c_k\psi_{Jk}
\right\|_{L^2}^2\le
C
2^{2J(|\bs\alpha|_1+|\bs\beta|_1)}
\sum_{k\in\Lambda_J}c_k^2\le
C
2^{2J(m+p\delta)}
\sum_{k\in\Lambda_J}c_k^2,
\label{eq:wavelet_derivative_bound}
\end{align}
where the last inequality follows from $|\bs\alpha|_1\le m$ and $|\bs\beta|_1
        =
        \sum_{\ell=1}^p\beta_\ell
        \le p\delta.$

Choose a fixed positive low-resolution function \(\pi_t^0\) in the interior
of
\(\mathcal W_{\mathrm{mix}}^{m,\delta}([0,1]^p)\), whose mixed fractional
Sobolev norm is strictly smaller than one. We may choose \(\pi_t^0\) in a
fixed coarse scaling space, so that it is orthogonal to the wavelet detail
space at all sufficiently large \(J\). Let
\begin{equation}
        b_J
        =
        c_0
        2^{-J\{m+p\delta+p/2\}},
\label{eq:wavelet_amplitude}
\end{equation}
where \(c_0>0\) is sufficiently small. For  $\theta
        =
        (\theta_k:k\in\Lambda_J)
        \in
        \{0,1\}^{|\Lambda_J|}$,
define
\begin{equation}
        \pi_{t,\theta}
        =
        \pi_t^0
        +
        b_J
        \sum_{k\in\Lambda_J}
        \theta_k\psi_{Jk}.
\label{eq:wavelet_alternatives}
\end{equation}
We first verify that these functions belong to the mixed fractional Sobolev
ball. By \eqref{eq:wavelet_derivative_bound},
\[
\begin{aligned}
\sup_{\substack{|\bs\alpha|_1\le m,  \   \bs\beta\in[0,\delta]^p}}
\left\|
D^{\bs\alpha+\bs\beta}
(\pi_{t,\theta}-\pi_t^0)
\right\|_{L^2}^2\le
C b_J^2
2^{2J(m+p\delta)}
\sum_{k\in\Lambda_J}\theta_k^2
\le
C b_J^2
2^{2J(m+p\delta)}
|\Lambda_J|.
\end{aligned}
\]
Using \eqref{eq:wavelet_cardinality} and
\eqref{eq:wavelet_amplitude},
\[
\begin{aligned}
b_J^2
2^{2J(m+p\delta)}
|\Lambda_J|
\le
C c_0^2
2^{-2J\{m+p\delta+p/2\}}
2^{2J(m+p\delta)}
2^{Jp}=
C c_0^2.
\end{aligned}
\]
Since \(\pi_t^0\) lies in the interior of the ball, taking \(c_0\)
sufficiently small gives
\begin{equation}
        \pi_{t,\theta}
        \in
        \mathcal W_{\mathrm{mix}}^{m,\delta}([0,1]^p)
        \qquad
        \text{for every }\theta.
\label{eq:mixed_membership}
\end{equation}

We also verify positivity. At a fixed resolution, only a uniformly bounded
number of selected wavelets overlap at any point, and $\|\psi_{Jk}\|_\infty
        \le
        C2^{Jp/2}$. Therefore,
\[
\begin{aligned}
\|\pi_{t,\theta}-\pi_t^0\|_\infty
\le
C b_J2^{Jp/2}=
C c_0 2^{-J(m+p\delta)}.
\end{aligned}
\]
Thus, after taking \(c_0\) sufficiently small, all the functions
\(\pi_{t,\theta}\) are uniformly bounded away from zero.

\emph{Separation and packing cardinality.} By the Varshamov--Gilbert bound
\citep[Lemma~2.9]{tsybakov2009}, there exists a subset $\Theta_J
        \subset
        \{0,1\}^{|\Lambda_J|}$
such that
\begin{equation}
        \log|\Theta_J|
        \ge
        c|\Lambda_J|
        \ge
        c2^{Jp},
\label{eq:packing_cardinality}
\end{equation}
and
\begin{equation}
        d_H(\theta,\theta')
        \ge
        c|\Lambda_J|,
        \qquad
        \theta,\theta'\in\Theta_J,\quad
        \theta\ne\theta'.
\label{eq:hamming_separation}
\end{equation}
Because the wavelets are orthonormal,
\[
\begin{aligned}
\left\|\pi_{t,\theta}-\pi_{t,\theta'}\right\|_{L^2}^2
=
b_J^2
\left\|
\sum_{k\in\Lambda_J}
(\theta_k-\theta_k')\psi_{Jk}
\right\|_{L^2}^2=
b_J^2
\sum_{k\in\Lambda_J}
(\theta_k-\theta_k')^2
=
b_J^2d_H(\theta,\theta').
\end{aligned}
\]
Using \eqref{eq:hamming_separation},
\eqref{eq:wavelet_cardinality}, and
\eqref{eq:wavelet_amplitude},
\[
\begin{aligned}
\|\pi_{t,\theta}-\pi_{t,\theta'}\|_{L^2}^2
\ge
c b_J^2|\Lambda_J|\ge
c
2^{-2J\{m+p\delta+p/2\}}
2^{Jp}=
c2^{-2J(m+p\delta)}.
\end{aligned}
\]
Hence
\begin{equation}
        \|\pi_{t,\theta}-\pi_{t,\theta'}\|_{L^2}
        \ge
        c2^{-J(m+p\delta)}
        \qquad
        (\theta\ne\theta').
\label{eq:packing_separation}
\end{equation}
Thus, the target class contains at least
\(\exp(c2^{Jp})\) functions separated at scale
\(2^{-J(m+p\delta)}\).

\emph{Covering number of the finite neural-network class.} Write the ridge part of
\(g\in\mathcal G(B_N,r_N,p,m)\) as
\begin{equation}
        R_g(x)
        =
        \frac{B_N}{r_N}
        \sum_{j=1}^{r_N}
        \gamma_j
        \psi(\bs\omega_j^\top x),
        \qquad
        |\gamma_j|\le1,
        \qquad
        \|\bs\omega_j\|_2=1.
\label{eq:ridge_network}
\end{equation}
For \(x\in[0,1]^p\),
\[
        |\bs\omega_j^\top x|
        \le
        \|\bs\omega_j\|_2\|x\|_2
        \le
        \sqrt p.
\]
For \(m=2,3\), the activation  $\psi(z)=(z)_+^{m-1}$
therefore satisfies, on \([-\sqrt p,\sqrt p]\),
\begin{equation}
        |\psi(z)|\le p,
        \qquad
        |\psi(z)-\psi(z')|
        \le
        2\sqrt p\,|z-z'|.
\label{eq:activation_bounds}
\end{equation}
Consider two networks whose parameters satisfy
\[
        |\gamma_j-\gamma_j'|\le u,
        \qquad
        \|\bs\omega_j-\bs\omega_j'\|_2\le u,
        \qquad
        j=1,\ldots,r_N.
\]
By \eqref{eq:ridge_network} and
\eqref{eq:activation_bounds},
\[
\begin{aligned}
\|R_g-R_{g'}\|_\infty
&\le
\frac{B_N}{r_N}
\sum_{j=1}^{r_N}
\bigg[
|\gamma_j-\gamma_j'|
|\psi(\bs\omega_j^\top x)|+
|\gamma_j'|
\left|
\psi(\bs\omega_j^\top x)
-
\psi({\bs\omega_j'}^\top x)
\right|
\bigg]
\\
&\le
\frac{B_N}{r_N}
\sum_{j=1}^{r_N}
\left[
pu
+
2\sqrt p\,
|(\bs\omega_j-\bs\omega_j')^\top x|
\right].
\end{aligned}
\]
Since
\[
        |(\bs\omega_j-\bs\omega_j')^\top x|
        \le
        \|\bs\omega_j-\bs\omega_j'\|_2\|x\|_2
        \le
        u\sqrt p,
\]
we obtain
\begin{align}\label{*}
\|R_g-R_{g'}\|_\infty
\le
\frac{B_N}{r_N}
\sum_{j=1}^{r_N}
\{pu+2pu\}\le
3B_Npu.
\end{align}
The interval \([-1,1]\) has a \(u\)-net with at most \(C/u\) points.
The unit sphere in \(\mathbb R^p\) has a Euclidean \(u\)-net with at most
\((C/u)^p\) points. Consequently, for each hidden unit, the pair
\((\gamma_j,\bs\omega_j)\) can be covered by at most
    $\left(C/u\right)^{p+1}$
grid points. For all \(r_N\) units, the number of parameter-grid points is
at most $\left(C/u\right)^{r_N(p+1)}$.
Taking $u=\eta/(3B_Np)$
in \eqref{*}, we obtain
\begin{equation}
\log
N\left(
\eta,
\{R_g:g\in\mathcal G(B_N,r_N,p,m)\},
\|\cdot\|_\infty
\right)
\le
C r_Np
\log\left(
\frac{CB_Np}{\eta}
\right).
\label{eq:network_covering}
\end{equation}
Let \(P_J\) denote the \(L^2\)-orthogonal projection onto $\operatorname{span}
        \{\psi_{Jk}:k\in\Lambda_J\}$. Because the wavelets have at least three vanishing moments, $P_Jg_0=0$
for the linear \(g_0\) used when \(m=2\), and for the linear-quadratic
\(g_0\) used when \(m=3\). Moreover, \(P_J\pi_t^0=0\) by the choice of the
low-resolution baseline. Since an orthogonal projection is an \(L^2\)-contraction,
\eqref{eq:network_covering} implies
\begin{equation}
\log
N\left(
\eta,
P_J\mathcal G(B_N,r_N,p,m),
L^2
\right)
\le
C r_Np
\log\left(
\frac{CB_Np}{\eta}
\right).
\label{eq:projected_covering}
\end{equation}

\emph{Packing-versus-covering contradiction.} Let
\begin{equation}
        \eta_J
        =
        c_1
        2^{-J(m+p\delta)},
\label{eq:eta_J}
\end{equation}
where \(c_1>0\) is sufficiently small that the pairwise distance in
\eqref{eq:packing_separation} is at least \(8\eta_J\). Suppose, contrary to the claim, that
\begin{equation}
\sup_{\theta\in\Theta_J}
\inf_{g\in\mathcal G(B_N,r_N,p,m)}
\|\pi_{t,\theta}-g\|_{L^2}
<
\eta_J.
\label{eq:contrary_approximation}
\end{equation}
For every \(\theta\in\Theta_J\), choose \(g_\theta\) such that $\|\pi_{t,\theta}-g_\theta\|_{L^2}<\eta_J$.
Applying \(P_J\) and using contraction,  $\|P_J\pi_{t,\theta}-P_Jg_\theta\|_{L^2}
        <
        \eta_J$.
Take an \(\eta_J\)-net of
\(P_J\mathcal G(B_N,r_N,p,m)\). For each \(\theta\), choose a net point
\(q_\theta\) satisfying $\|P_Jg_\theta-q_\theta\|_{L^2}\le\eta_J$.
Then
\begin{equation}
        \|P_J\pi_{t,\theta}-q_\theta\|_{L^2}
        \le
        2\eta_J.
\label{eq:target_to_net}
\end{equation}
If two distinct parameters \(\theta,\theta'\) corresponded to the same net
point, \(q_\theta=q_{\theta'}\), then
\[
\begin{aligned}
\|\pi_{t,\theta}-\pi_{t,\theta'}\|_{L^2}
=
\|P_J\pi_{t,\theta}-P_J\pi_{t,\theta'}\|_{L^2}
\le
\|P_J\pi_{t,\theta}-q_\theta\|_{L^2}
+
\|q_{\theta'}-P_J\pi_{t,\theta'}\|_{L^2}
\le
4\eta_J,
\end{aligned}
\]
where the equality follows because
\(\pi_{t,\theta}-\pi_{t,\theta'}\) lies in the selected wavelet detail
space. This contradicts the lower separation \(8\eta_J\). Hence the map $\theta\longmapsto q_\theta$
is injective. Therefore,
\begin{equation}
        |\Theta_J|
        \le
        N\left(
        \eta_J,
        P_J\mathcal G(B_N,r_N,p,m),
        L^2
        \right).
\label{eq:packing_le_covering}
\end{equation}
Taking logarithms and applying
\eqref{eq:packing_cardinality},
\eqref{eq:projected_covering}, and
\eqref{eq:eta_J}, we obtain
\begin{align}\label{**}
c2^{Jp}
\le
C r_Np
\log\left(
\frac{CB_Np}{\eta_J}
\right)=
C r_Np
\left[
\log(CB_Np)
+
J(m+p\delta)
+
O(1)
\right].
\end{align}

Choose \(J\) so that
\begin{equation}
        2^{Jp}
        \asymp
        A r_Np
        \log\{e+B_Nr_Np\},
\label{eq:choice_J}
\end{equation}
where \(A>0\) is a sufficiently large constant. Then $J(m+p\delta)
        \le
        C\log\{e+B_Nr_Np\}$.
Thus the right-hand side of \eqref{**} is bounded by  $C r_Np\log\{e+B_Nr_Np\}$,
whereas its left-hand side is of order
\[
        A r_Np\log\{e+B_Nr_Np\}.
\]
Taking \(A\) sufficiently large gives a contradiction.

It follows that
\[
\begin{aligned}
&
\sup_{\pi_t\in
\mathcal W_{\mathrm{mix}}^{m,\delta}([0,1]^p)}
\inf_{g\in\mathcal G(B_N,r_N,p,m)}
\|\pi_t-g\|_{L^2}
\\
&\qquad\gtrsim
2^{-J(m+p\delta)}=
(2^{Jp})^{-(m+p\delta)/p}
\gtrsim
\left[
r_Np\log\{e+B_Nr_Np\}
\right]^{-(m+p\delta)/p}.
\end{aligned}
\label{eq:mixed_approximation_lower}
\]
If $B_N\le(r_Np)^{C_B}$
for a fixed constant \(C_B\), then $\log\{e+B_Nr_Np\}
        \asymp
        \log(r_Np)$,
and hence
\begin{equation}
\sup_{\pi_t\in
\mathcal W_{\mathrm{mix}}^{m,\delta}([0,1]^p)}
\inf_{g\in\mathcal G(B_N,r_N,p,m)}
\|\pi_t-g\|_{L^2}
\gtrsim
\{r_Np\log(r_Np)\}^{-(m+p\delta)/p}.
\label{eq:mixed_approximation_lower_simplified}
\end{equation}

\emph{From approximation error to estimation risk.} Every target in the packing can be embedded into an admissible
conditional-treatment model. Choose a baseline conditional density
\(f_0(s|x)\) satisfying
\[
        f_0(t|x)=\frac1{\pi_t^0(x)}.
\]
Let \(\bar\chi\) be a fixed smooth function satisfying
\[
        \bar\chi(0)=1,
        \qquad
        \int\bar\chi(u)\,du=0,
\]
with support contained in a neighborhood of zero. Define
\[
\begin{aligned}
f_\theta(s|x)
=
f_0(s|x)
+
\left\{
\frac1{\pi_{t,\theta}(x)}
-
\frac1{\pi_t^0(x)}
\right\}
\bar\chi(s-t).
\end{aligned}
\]
Since $\int\bar\chi(s-t)\,ds=0$,
each \(f_\theta(\cdot|x)\) integrates to one. Moreover,
\eqref{eq:wavelet_alternatives} and the sup-norm bound imply that the
perturbation is uniformly small. Therefore, for sufficiently small \(c_0\), $f_\theta(s|x)>0$
uniformly in \(s,x,\theta\). Finally, $f_\theta(t|x)
        =1/\pi_{t,\theta}(x).$
Thus each \(\pi_{t,\theta}\) is the reciprocal GPS of an admissible
distribution.

Because $\widehat\pi_{t,h_0}
        \in
        \mathcal G(B_N,r_N,p,m)$
for every realization of the sample, we have, pathwise,
\[
        \|\widehat\pi_{t,h_0}-\pi_t\|_{F_{tX}}
        \ge
        \inf_{g\in\mathcal G(B_N,r_N,p,m)}
        \|g-\pi_t\|_{F_{tX}}.
\]
The boundedness of \(f_X\) and \(f_{T|X}(t|x)\) implies uniform equivalence
between the ordinary \(L^2\)-norm and the \(L^2(F_{tX})\)-norm. Therefore,
taking expectations and then the supremum over the target class gives
\[
\begin{aligned}
\sup_{\pi_t\in
\mathcal W_{\mathrm{mix}}^{m,\delta}([0,1]^p)}
\left\{
\mathbb E
\|\widehat\pi_{t,h_0}-\pi_t\|_{F_{tX}}^2
\right\}^{1/2}\gtrsim
\left[
r_Np\log\{e+B_Nr_Np\}
\right]^{-(m+p\delta)/p}.
\end{aligned}
\]
Under \(B_N\le(r_Np)^{C_B}\), this becomes
\begin{align}\label{A.40}
\sup_{\pi_t\in
\mathcal W_{\mathrm{mix}}^{m,\delta}([0,1]^p)}
\left\{
\mathbb E
\|\widehat\pi_{t,h_0}-\pi_t\|_{F_{tX}}^2
\right\}^{1/2}\gtrsim
\{r_Np\log(r_Np)\}^{-(m+p\delta)/p}.
\end{align}
This proves the finite-network approximation-bias component.

\paragraph*{Step 4: neural-network stochastic variation.}

We use the finite-packing and multiple-testing argument of
\citet{zhong2022deep}. Let $d_N=\lfloor c_2r_Np\rfloor$,
where \(c_2>0\) is sufficiently small. Choose \(J\) such that
\begin{align*}
        2^{Jp}\asymp d_N
\end{align*}
and select \(d_N\) wavelets $\psi_{J1},\ldots,\psi_{Jd_N}$
from the family used in Step 3. Set
\begin{align*}
        a_N
        =
        \rho(Nh_0)^{-1/2},
\end{align*}
where \(\rho>0\) will be chosen sufficiently small. For
\(\theta\in\{0,1\}^{d_N}\), define
\begin{align}
        \pi_{t,\theta}
        =
        \pi_t^0
        +
        a_N
        \sum_{j=1}^{d_N}
        \theta_j\psi_{Jj}.
\label{A.44}
\end{align}

We first verify that all these alternatives belong to the mixed fractional
Sobolev ball. By \eqref{eq:wavelet_derivative_bound},
\begin{align}\label{A.45}
\sup_{\substack{|\bs\alpha|_1\le m\\
                 \bs\beta\in[0,\delta]^p}}
\left\|
D^{\bs\alpha+\bs\beta}
(\pi_{t,\theta}-\pi_t^0)
\right\|_{L^2}^2\le
C a_N^2
2^{2J(m+p\delta)}
d_N.
\end{align}
Since \(2^{Jp}\asymp d_N\), we have $2^{2J(m+p\delta)}
        \asymp
        d_N^{2(m+p\delta)/p}$.
Therefore,
\begin{align}\label{A.46}
C a_N^2
2^{2J(m+p\delta)}
d_N
\le
C\rho^2
\frac{
d_N^{1+2(m+p\delta)/p}
}{
Nh_0
}.
\end{align}
The condition
\[
        r_Np
        \le
        c(Nh_0)^{p/\{2(m+p\delta)+p\}}
\]
and \(d_N\asymp r_Np\) imply
\[
        d_N^{1+2(m+p\delta)/p}
        \le
        C Nh_0.
\]
Taking \(c_2\) and \(\rho\) sufficiently small makes the right-hand side of
\eqref{A.46} smaller than the available radius of the ball. Hence
\begin{align}
        \pi_{t,\theta}
        \in
        \mathcal W_{\mathrm{mix}}^{m,\delta}([0,1]^p).
\label{A.47}
\end{align}
The fixed-level wavelet localization also gives
\begin{align}\label{A.48}
\|\pi_{t,\theta}-\pi_t^0\|_\infty
\le
C a_N2^{Jp/2}
\le
C\rho
\sqrt{\frac{d_N}{Nh_0}},
\end{align}
which is uniformly small. Thus all targets remain positive.

By the Varshamov--Gilbert bound
\citep[Lemma~2.9]{tsybakov2009}, there exist
\[
        \theta^{(0)},\theta^{(1)},\ldots,\theta^{(M)}
        \in\{0,1\}^{d_N},
        \qquad
        \theta^{(0)}=0,
\]
such that
\[
        \log M\ge cd_N \quad
\text{and} \quad
        d_H\{\theta^{(j)},\theta^{(k)}\}
        \ge
        cd_N,
        \quad
        j\ne k.
\]
Let $$\pi_{t,j}
        :=
        \pi_{t,\theta^{(j)}}.$$
By orthonormality,
\begin{align}\label{A.51}
\|\pi_{t,j}-\pi_{t,k}\|_{L^2}^2=
a_N^2
d_H\{\theta^{(j)},\theta^{(k)}\}\ge
ca_N^2d_N.
\end{align}
The same separation holds, up to constants, in the relevant
\(F_{tX}\)-norms by \eqref{A.1}.

We embed these alternatives into localized conditional-density models.
Choose a baseline density \(f_0(s|x)\) satisfying $f_0(t|x)=1/\pi_t^0(x)$.
For \(j=0,\ldots,M\), define
\[
        \Delta_j(x)
        =
        \frac1{\pi_{t,j}(x)}
        -
        \frac1{\pi_t^0(x)}
\]
and
\begin{align*}
        f_j(s|x)
        =
        f_0(s|x)
        +
        \Delta_j(x)\chi_{h_0,t}(s).
\end{align*}
The normalization and positivity calculations from Step 2 give $$\int f_j(s|x)\,ds=1 \quad \text{and} \quad f_j(t|x)=\frac1{\pi_{t,j}(x)}.$$ The integrated chi-squared calculation in Step 2 yields
\begin{align*}
KL(\mathbb{P}_j,\mathbb{P}_0)
\le
Ch_0
\|\Delta_j-\Delta_0\|_{F_X}^2
\le
Ch_0
\|\pi_{t,j}-\pi_t^0\|_{L^2}^2
\le
Ch_0a_N^2d_N.
\end{align*}
For \(N\) independent observations,
\begin{align*}
KL(\mathbb{P}_j^{(N)},\mathbb{P}_0^{(N)})
=
N\times KL(\mathbb{P}_j,\mathbb{P}_0)
\le
CNh_0a_N^2d_N
=
C\rho^2d_N.
\end{align*}
Since \(\log M\ge cd_N\), taking \(\rho\) sufficiently small gives
\begin{align}
        \frac1M
        \sum_{j=1}^M
        KL(\mathbb{P}_j^{(N)},\mathbb{P}_0^{(N)})
        \le
        \alpha\log M
\label{A.56}
\end{align}
for some sufficiently small \(\alpha\in(0,1/8)\).

The separation condition \eqref{A.51} and KL bound \eqref{A.56} satisfy
the assumptions of the multiple-testing inequality in
\citet[Theorem~2.5]{tsybakov2009}. Therefore, there exist constants
\(c,c'>0\) such that
\[
\inf_{\widetilde\pi_t}
\sup_{0\le j\le M}
\mathbb{P}_j
\left\{
\|\widetilde\pi_t-\pi_{t,j}\|_{L^2}
\ge
ca_N\sqrt{d_N}
\right\}
\ge
c'.
\]
It follows that
\[
\begin{aligned}
\inf_{\widetilde\pi_t}
\sup_{0\le j\le M}
\mathbb E_j
\|\widetilde\pi_t-\pi_{t,j}\|_{L^2}^2\ge
ca_N^2d_N.
\end{aligned}
\]
Using \(a_N^2=\rho^2/(Nh_0)\) and \(d_N\asymp r_Np\), we obtain
\begin{align}\label{A.59}
\inf_{\widetilde\pi_t}
\sup_{0\le j\le M}
\left\{
\mathbb E_j
\|\widetilde\pi_t-\pi_{t,j}\|_{F_{tX}}^2
\right\}^{1/2}\gtrsim
\sqrt{\frac{r_Np}{Nh_0}}.
\end{align}
This applies, in particular, to
\(\widehat\pi_{t,h_0}\).

Finally, \eqref{A.12}, \eqref{A.20}, \eqref{A.40}, and
\eqref{A.59} prove the asserted lower bound.
\end{proof}

The kernel smoothing bias is sharp for the proposed second-order criterion.
The stochastic upper and lower bounds agree up to the factor
\(\sqrt{\log N}\). The approximation lower bound further shows that the
leading dimension-free \(r_N^{-1/2}\) behavior cannot generally be improved:
its exponent is \(1/2+\epsilon+m/p\), while the upper approximation exponent
is \(1/2+1/p\). Thus, for arbitrarily small \(\epsilon>0\) and increasing
\(p\), the two bounds have the same leading \(r_N^{-1/2}\) behavior.
Consequently, the proposed estimator is componentwise nearly optimal; when
the finite-network approximation error is not the dominant component, its
overall rate is nearly optimal up to a logarithmic factor.

\newpage
\section{Key Lemmas} \label{sec:key_lemmas}

\subsection{Lemma \ref{lemma_Epihat-pi}}
Let $\overline{\pi}(\pi,\epsilon_N):=(1-\epsilon_N)\cdot \pi+\epsilon_N\cdot \{\mathcal{E}_{t}+\pi_t\}$ be a local perturbation around $\pi\in\mathcal{G}_N$, where $\epsilon_N=o(\{Nh_0\}^{-1/2})$ and
\begin{align*}
    \mathcal{E}_{t}(\boldsymbol{X}):=  \mathbb{E}\left[\rho_{\tau}^{\prime}\left(Y -\boldsymbol{a}^{\top}_{\tau}(t) \boldsymbol{Z}\right)\bigg|T=t,\bs{X}\right]=\tau-F_{Y|X,T}(\boldsymbol{a}^{\top}_{\tau}(t) \boldsymbol{Z}|\boldsymbol{X},t).
\end{align*}
Note that $\mathbb{E}[\pi_t(\bs{X})\mathcal{E}_{t}(\boldsymbol{X})\boldsymbol{Z}|T=t]\cdot f_T(t)=\mathbb{E}[\mathcal{E}_{t}(\boldsymbol{X})\boldsymbol{Z}]=0$. {\color{black}Under Assumptions \ref{as:TYindep}-\ref{as:app_error}, we can derive the following key lemma that asymptotically characterizes $\mathbb{E}[\{\widehat{\pi}_{t,h_0}(\bs{X})-\pi_{t}(\bs{X})\}\mathcal{E}_{t} (\boldsymbol{X})\bs{Z}|T=t]\cdot f_T(t)$ as a sum of independent and identically distributed (i.i.d.) random variables. This result is crucial for establishing the asymptotic distributions of both $\widehat{Q}_{\tau}(t,\bs{z})$ and  $\widehat{\partial_tQ}_{\tau}(t,\bs{z})$.}
\begin{lemma}\label{lemma_Epihat-pi}
    Under Assumptions \ref{as:TYindep}-\ref{as:app_error}, we have
    \begin{align*}
        &\mathbb{E}\left[\{\widehat{\pi}_{t,h_0}(\bs{X})-\pi_{t}(\bs{X})\}\mathcal{E}_{t}(\boldsymbol{X})\bs{Z}|T=t\right]\cdot f_T(t)\\
        &=- \frac{1}{Nh_0}\sum_{i=1}^N\pi_t(\boldsymbol{X}_i)\mathcal{E}_{t}(\boldsymbol{X}_i)\bs{Z}_i\mathcal{K}_{h_0}\left(T_i-t\right)+o_P\left(\frac{1}{\sqrt{Nh_0}}\right).
    \end{align*}
\end{lemma}
\begin{proof}
For any  $\pi\in\mathcal{G}_{N}$,
    \begin{align*}
        &\widehat{L}_{t,h_0}(\pi)-   \widehat{L}_{t,h_0}(\pi_t) \\
        &=\frac{1}{Nh_0}\sum_{i=1}^N \left\{\pi(\bs{X}_i)^2-\pi_t(\bs{X}_i)^2\right\}\mathcal{K}_{h_0}(T_i-t)-\frac{2}{N}\sum_{i=1}^N \left\{\pi(\bs{X}_i)-\pi_t(\bs{X}_i)\right\}\\
        =&  \frac{2}{Nh_0}\sum_{i=1}^N\pi_t(\bs{X}_i)\{\pi(\boldsymbol{X}_i)-\pi_t(\boldsymbol{X}_i)\}\mathcal{K}_{h_0}(T_i-t)\\
        &+\frac{1}{Nh_0}\sum_{i=1}^N \{\pi(\boldsymbol{X}_i)-\pi_t(\boldsymbol{X}_i)\}^2\mathcal{K}_{h_0}(T_i-t)-\frac{2}{N}\sum_{i=1}^N \left\{\pi(\bs{X}_i)-\pi_t(\bs{X}_i)\right\}.
    \end{align*}
    By \eqref{def:pithat} and $\text{Proj}_{\mathcal{G}_N}\overline{\pi}(\widehat{\pi}_{t,h_0},\epsilon_N)\in\mathcal{G}_N$, we have $$\widehat{L}_{t,h_0}(\widehat{\pi}_{t,h_0})\leq \widehat{L}_{t,h_0}\left(\text{Proj}_{\mathcal{G}_N}\overline{\pi}(\widehat{\pi}_{t,h_0},\epsilon_N)\right)+O(\epsilon_N^2),$$
    which implies
    \begin{align}
        &-O(\epsilon_N^2)\leq  \Bigg\{\frac{2}{Nh_0}\sum_{i=1}^N \pi_t(\bs{X}_i)\{\text{Proj}_{\mathcal{G}_N}\overline{\pi}(\widehat{\pi}_{t,h_0},\epsilon_N)(\boldsymbol{X}_i)-\widehat{\pi}_{t,h_0}(\boldsymbol{X}_i)\}\mathcal{K}_{h_0}(T_i-t) \label{eq:I} \\
        &\qquad\qquad\qquad-\frac{2}{N}\sum_{i=1}^N \left\{\text{Proj}_{\mathcal{G}_N}\overline{\pi}(\widehat{\pi}_{t,h_0},\epsilon_N)(\boldsymbol{X}_i)- \widehat{\pi}_{t,h_0}(\bs{X}_i)\right\}\Bigg\} \notag\\ &+\frac{1}{Nh_0}\sum_{i=1}^N\left[\left\{\text{Proj}_{\mathcal{G}_N}\overline{\pi}(\widehat{\pi}_{t,h_0},\epsilon_N)(\boldsymbol{X}_i)-\pi_t(\boldsymbol{X}_i)\right\}^2- \{\widehat{\pi}_{t,h_0}(\boldsymbol{X}_i)-\pi_t(\boldsymbol{X}_i)\}^2\right]\mathcal{K}_{h_0}(T_i-t). \label{eq:II}
    \end{align}
    For the term \eqref{eq:I}, by Assumption \ref{as:app_error}, we have
    \begin{align*}
        \eqref{eq:I}=&\Bigg[\frac{2}{Nh_0}\sum_{i=1}^N\pi_t(\bs{X}_i)\{\overline{\pi}(\widehat{\pi}_{t,h_0},\epsilon_N)(\boldsymbol{X}_i)-\widehat{\pi}_{t,h_0}(\boldsymbol{X}_i)\}\mathcal{K}_{h_0}(T_i-t) \\
        &\qquad-\frac{2}{N}\sum_{i=1}^N \left\{\overline{\pi}(\widehat{\pi}_{t,h_0},\epsilon_N)(\boldsymbol{X}_i)- \widehat{\pi}_{t,h_0}(\bs{X}_i)\right\}\Bigg]\\
        &+\Bigg[\frac{2}{Nh_0}\sum_{i=1}^N \pi_t(\bs{X}_i)\{\text{Proj}_{\mathcal{G}_N}\overline{\pi}(\widehat{\pi}_{t,h_0},\epsilon_N)(\boldsymbol{X}_i)-\overline{\pi}(\widehat{\pi},\epsilon_N)(\boldsymbol{X}_i)\}\mathcal{K}_{h_0}(T_i-t) \\
        &\qquad-\frac{2}{N}\sum_{i=1}^N \left\{\text{Proj}_{\mathcal{G}_N}\overline{\pi}(\widehat{\pi}_{t,h_0},\epsilon_N)(\boldsymbol{X}_i)- \overline{\pi}(\widehat{\pi}_{t,h_0},\epsilon_N)(\boldsymbol{X}_i)\right\}\Bigg]\\
        =&\frac{2}{Nh_0}\sum_{i=1}^N \pi_t(\bs{X}_i)\{\overline{\pi}(\widehat{\pi}_{t,h_0},\epsilon_N)(\boldsymbol{X}_i)-\widehat{\pi}_{t,h_0}(\boldsymbol{X}_i)\}\mathcal{K}_{h_0}(T_i-t) \\
        &-\frac{2}{N}\sum_{i=1}^N \left\{\overline{\pi}(\widehat{\pi}_{t,h_0},\epsilon_N)(\boldsymbol{X}_i)- \widehat{\pi}_{t,h_0}(\bs{X}_i)\right\}+O_P(\epsilon_N^2).
    \end{align*}
Then
\begin{align*}
        \eqref{eq:I}
        =&-\epsilon_N\cdot \frac{2}{Nh_0}\sum_{i=1}^N\pi_t(\bs{X}_i)\{\widehat{\pi}_{t,h_0}(\boldsymbol{X}_i)-\pi_t(\boldsymbol{X}_i)\}\mathcal{K}_{h_0}(T_i-t)\\
        &+\epsilon_N\cdot \frac{2}{Nh_0}\sum_{i=1}^N\pi_t(\bs{X}_i)\mathcal{E}_t(\boldsymbol{X}_i)\mathcal{K}_{h_0}(T_i-t)\\
        &+\epsilon_N\cdot\frac{2}{N}\sum_{i=1}^N \left\{ \widehat{\pi}_{t,h_0}(\bs{X}_i)-\pi_t(\bs{X}_i)\right\}\\
        &-\epsilon_N\cdot\frac{2}{N}\sum_{i=1}^N \mathcal{E}_t(\bs{X}_i)+O_P(\epsilon_N^2)\\
        =&\epsilon_N\cdot \frac{2}{Nh_0}\sum_{i=1}^N \pi_t(\bs{X}_i)\mathcal{E}_t(\boldsymbol{X}_i)\mathcal{K}_{h_0}(T_i-t)-\epsilon_N\cdot\frac{2}{N}\sum_{i=1}^N \mathcal{E}_t(\boldsymbol{X}_i)+O_P(\epsilon_N^2),
    \end{align*}
where the second equality holds by Theorem \ref{thm:rate_ANN} and the following stochastic equicontinuity result that will be proved in Section \ref{proof:eq:equicon}:
    \begin{align}
        &\sup_{\{\pi\in\widetilde{\mathcal{G}}_N:\|\pi-\pi_t\|_{F_{tX}}\leq \delta_N \}}\Bigg(\frac{1}{Nh_0}\sum_{i=1}^N \pi_t(\bs{X}_i)\{\pi(\boldsymbol{X}_i)-\pi_t(\boldsymbol{X}_i)\}\mathcal{K}_{h_0}(T_i-t)  \label{eq:equicon} \\
        &\qquad\qquad\qquad-\frac{1}{N}\sum_{i=1}^N\left\{ \pi(\bs{X}_i)-\pi_t(\bs{X}_i)\right\}\Bigg)=o_P(\{Nh_0\}^{-1/2}).\notag
    \end{align}

    For the term \eqref{eq:II}, note that
    \begin{align*}
        &\left\{\text{Proj}_{\mathcal{G}_N}\overline{\pi}(\widehat{\pi}_{t,h_0},\epsilon_N)-\pi_t\right\}^2- \{\widehat{\pi}_{t,h_0}-\pi_t\}^2\\
        =&\left\{\text{Proj}_{\mathcal{G}_N}\overline{\pi}(\widehat{\pi}_{t,h_0},\epsilon_N)-\overline{\pi}(\widehat{\pi}_{t,h_0},\epsilon_N)+\overline{\pi}(\widehat{\pi}_{t,h_0},\epsilon_N)-\pi_t\right\}^2- \{\widehat{\pi}_{t,h_0}-\pi_t\}^2\\
        =&\left\{\left[\text{Proj}_{\mathcal{G}_N}\overline{\pi}(\widehat{\pi}_{t,h_0},\epsilon_N)-\overline{\pi}(\widehat{\pi}_{t,h_0},\epsilon_N)\right]+(1-\epsilon_N)(\widehat{\pi}_{t,h_0}-\pi_t)+\epsilon_N\cdot \mathcal{E}_t\right\}^2- \{\widehat{\pi}_{t,h_0}-\pi_t\}^2\\
        =&\left\{\text{Proj}_{\mathcal{G}_N}\overline{\pi}(\widehat{\pi}_{t,h_0},\epsilon_N)-\overline{\pi}(\widehat{\pi}_{t,h_0},\epsilon_N)\right\}^2+[(1-\epsilon_N)^2-1]\cdot (\widehat{\pi}_{t,h_0}-\pi_t)^2+\epsilon_N^2\cdot |\mathcal{E}_t|^2\\
        &+2\cdot(1-\epsilon_N)\cdot  \left\{\text{Proj}_{\mathcal{G}_N}\overline{\pi}(\widehat{\pi}_{t,h_0},\epsilon_N)-\overline{\pi}(\widehat{\pi}_{t,h_0},\epsilon_N)\right\}(\widehat{\pi}_{t,h_0}-\pi_t)\\
        &+2\cdot \epsilon_N\cdot  \left\{\text{Proj}_{\mathcal{G}_N}\overline{\pi}(\widehat{\pi}_{t,h_0},\epsilon_N)-\overline{\pi}(\widehat{\pi}_{t,h_0},\epsilon_N)\right\}\cdot  \mathcal{E}_t\\
        &+2\cdot \epsilon_N(1-\epsilon_N)\cdot  (\widehat{\pi}_{t,h_0}-\pi_t)\cdot \mathcal{E}_t\\
        \leq &  \left\{\text{Proj}_{\mathcal{G}_N}\overline{\pi}(\widehat{\pi}_{t,h_0},\epsilon_N)-\overline{\pi}(\widehat{\pi}_{t,h_0},\epsilon_N)\right\}^2+\epsilon_N^2\cdot |\mathcal{E}_t|^2\\
        &+2\cdot(1-\epsilon_N)\cdot  \left\{\text{Proj}_{\mathcal{G}_N}\overline{\pi}(\widehat{\pi}_{t,h_0},\epsilon_N)-\overline{\pi}(\widehat{\pi}_{t,h_0},\epsilon_N)\right\}(\widehat{\pi}_{t,h_0}-\pi_t)\\
        &+2\cdot \epsilon_N\cdot  \left\{\text{Proj}_{\mathcal{G}_N}\overline{\pi}(\widehat{\pi}_{t,h_0},\epsilon_N)-\overline{\pi}(\widehat{\pi}_{t,h_0},\epsilon_N)\right\}\cdot  \mathcal{E}_t\\
        &+2\cdot \epsilon_N(1-\epsilon_N)\cdot  (\widehat{\pi}_{t,h_0}-\pi_t)\cdot \mathcal{E}_t.
    \end{align*}
Then we have
    \begin{align*}
        &\eqref{eq:II}\\=&\frac{1}{Nh_0}\sum_{i=1}^N \left[\left\{\text{Proj}_{\mathcal{G}_N}\overline{\pi}(\widehat{\pi}_{t,h_0},\epsilon_N)(\boldsymbol{X}_i)-\pi_t(\boldsymbol{X}_i)\right\}^2- \{\widehat{\pi}_{t,h_0}(\boldsymbol{X}_i)-\pi_t(\boldsymbol{X}_i)\}^2\right] \mathcal{K}_{h_0}(T_i-t) \notag\\
        \leq &\frac{1}{Nh_0}\sum_{i=1}^N   \left\{\text{Proj}_{\mathcal{G}_N}\overline{\pi}(\widehat{\pi}_{t,h_0},\epsilon_N)(\bs{X}_i)-\overline{\pi}(\widehat{\pi}_{t,h_0},\epsilon_N)(\bs{X}_i)\right\}^2\mathcal{K}_{h_0}(T_i-t) \\
        &+\epsilon_N^2\cdot \frac{1}{Nh_0}\sum_{i=1}^N  |\mathcal{E}_t(\bs{X}_i)|^2\mathcal{K}_{h_0}(T_i-t) \\
        &+(1-\epsilon_N)\cdot \frac{2}{Nh_0}\sum_{i=1}^N  \left\{\text{Proj}_{\mathcal{G}_N}\overline{\pi}(\widehat{\pi}_{t,h_0},\epsilon_N)(\bs{X}_i)-\overline{\pi}(\widehat{\pi}_{t,h_0},\epsilon_N)(\bs{X}_i)\right\}\\
& \qquad \qquad \qquad \qquad  \times \{\widehat{\pi}_{t,h_0}(\bs{X}_i)-\pi_t(\bs{X}_i)\}\mathcal{K}_{h_0}(T_i-t) \\
        &+\epsilon_N\cdot  \frac{2}{Nh_0}\sum_{i=1}^N \left\{\text{Proj}_{\mathcal{G}_N}\overline{\pi}(\widehat{\pi}_{t,h_0},\epsilon_N)(\bs{X}_i)-\overline{\pi}(\widehat{\pi}_{t,h_0},\epsilon_N)(\bs{X}_i)\right\}\cdot  \mathcal{E}_t(\bs{X}_i) \mathcal{K}_{h_0}(T_i-t) \\
        &+  \epsilon_N(1-\epsilon_N)\cdot \frac{2}{Nh_0}\sum_{i=1}^N   (\widehat{\pi}_{t,h_0}(\bs{X}_i)-\pi_t(\bs{X}_i)) \mathcal{E}_t(\bs{X}_i) \mathcal{K}_{h_0}(T_i-t)\\
        \leq & \epsilon_N(1-\epsilon_N)\cdot \frac{2}{Nh_0}\sum_{i=1}^N   (\widehat{\pi}_{t,h_0}(\bs{X}_i)-\pi_t(\bs{X}_i)) \mathcal{E}_t(\bs{X}_i) \mathcal{K}_{h_0}(T_i-t) +O_P(\epsilon_N^2)\\
        =&2\epsilon_N(1-\epsilon_N)\cdot\mathbb{E}\left[(\widehat{\pi}_{t,h_0}(\bs{X})-\pi_t(\bs{X}))\mathcal{E}_t(\bs{X})|T=t\right]\cdot f_T(t)\left\{1+ O(h_0^2)\right\}+O_P(\epsilon_N^2),
    \end{align*}
    where the second inequality holds by noting the following three results:
    \begin{align*}
        &\frac{1}{Nh_0}\sum_{i=1}^N    \left\{\text{Proj}_{\mathcal{G}_N}\overline{\pi}(\widehat{\pi}_{t,h_0},\epsilon_N)(\bs{X}_i)-\overline{\pi}(\widehat{\pi}_{t,h_0},\epsilon_N)(\bs{X}_i)\right\}^2\mathcal{K}_{h_0}(T_i-t)\\
   =&   \|\text{Proj}_{\mathcal{G}_N}\overline{\pi}(\widehat{\pi}_{t,h_0},\epsilon_N)-\overline{\pi}(\widehat{\pi}_{t,h_0},\epsilon_N)\|_{F_{tX}}^2\cdot \{1+O(h_0^2)\}+o_P(\{Nh_0\}^{-1/2})\\
  \leq &    \sup_{\{\pi\in \mathcal{G}_N:\|\pi-\pi_t\|_{F_{tX}}\leq \delta_N\} } \|\text{Proj}_{\mathcal{G}_N}\overline{\pi}(\pi,\epsilon_N)-\overline{\pi}(\pi,\epsilon_N)\|_{F_{tX}}^2\cdot \{1+O(h_0^2)\}+o_P(\{Nh_0\}^{-1/2})\\ =&O_P\left(\frac{\epsilon_N^4}{\delta_N^2}\right)+o_P(\{Nh_0\}^{-1/2})=O_P\left(\epsilon_N^2\right) \ (\text{by Assumption \ref{as:app_error}})
    \end{align*}
    with $\delta_N\asymp\{Nh_0\}^{-1/4}$, and
    \begin{align*}
        &\frac{1}{Nh_0}\sum_{i=1}^N  \left\{\text{Proj}_{\mathcal{G}_N}\overline{\pi}(\widehat{\pi}_{t,h_0},\epsilon_N)(\bs{X}_i)-\overline{\pi}(\widehat{\pi}_{t,h_0},\epsilon_N)(\bs{X}_i)\right\}\{\widehat{\pi}_{t,h_0}(\bs{X}_i)-\pi_t(\bs{X}_i)\}\mathcal{K}_{h_0}(T_i-t)\\
        \leq&\left[\frac{1}{Nh_0}\sum_{i=1}^N  \left\{\text{Proj}_{\mathcal{G}_N}\overline{\pi}(\widehat{\pi}_{t,h_0},\epsilon_N)(\bs{X}_i)-\overline{\pi}(\widehat{\pi}_{t,h_0},\epsilon_N)(\bs{X}_i)\right\}^2\mathcal{K}_{h_0}(T_i-t)\right]^{1/2}\\
        &\times \left[\frac{1}{Nh_0}\sum_{i=1}^N \{\widehat{\pi}_{t,h_0}(\bs{X}_i)-\pi_t(\bs{X}_i)\}^2\mathcal{K}_{h_0}(T_i-t)\right]^{1/2} \\
        \leq & O_P\left(\frac{\epsilon_N^2}{\delta_N}\right)\cdot O_P(\delta_N)=O_P\left(\epsilon_N^2\right), \ (\text{by Assumption \ref{as:app_error} and Theorem \ref{thm:rate_ANN}})
    \end{align*}
    and
    \begin{align*}
        &\frac{1}{Nh_0}\sum_{i=1}^N \left\{\text{Proj}_{\mathcal{G}_N}\overline{\pi}(\widehat{\pi}_{t,h_0},\epsilon_N)(\bs{X}_i)-\overline{\pi}(\widehat{\pi}_{t,h_0},\epsilon_N)(\bs{X}_i)\right\}\cdot  \mathcal{E}_t(\bs{X}_i) \mathcal{K}_{h_0}(T_i-t)\\
        =&\mathbb{E}\left[\left\{\text{Proj}_{\mathcal{G}_N}\overline{\pi}(\widehat{\pi}_{t,h_0},\epsilon_N)(\bs{X})-\overline{\pi}(\widehat{\pi}_{t,h_0},\epsilon_N)(\bs{X})\right\}\cdot  \mathcal{E}_t(\bs{X})| T=t\right]\cdot f_T(t)\cdot \{1+O(h_0^2)\}\\&+o_P(\{Nh_0\}^{-1/2})\\
        \leq& \|\text{Proj}_{\mathcal{G}_N}\overline{\pi}(\widehat{\pi}_{t,h_0},\epsilon_N)-\overline{\pi}(\widehat{\pi}_{t,h_0},\epsilon_N)\|_{F_{tX}}\cdot \|\mathcal{E}_t\|_{F_{tX}} +o_P(\{Nh_0\}^{-1/2})\\
        \leq & O\left(\frac{\epsilon_N^2}{\delta_N}\right)+o_P(\{Nh_0\}^{-1/2})=O_P\left(\epsilon_N\right).
    \end{align*}
    Finally,
    \begin{align*}
        -O_P(\epsilon_N^2)\leq & 2\epsilon_N(1-\epsilon_N)\cdot \mathbb{E}\left[(\widehat{\pi}_{t,h_0}(\bs{X})-\pi_t(\bs{X}))\mathcal{E}_t(\bs{X}) |T=t\right]\cdot f_T(t)\\
        &+\epsilon_N\cdot \frac{2}{Nh_0}\sum_{i=1}^N \pi_t(\bs{X}_i)\mathcal{E}_t(\boldsymbol{X}_i)\mathcal{K}_{h_0}(T_i-t)-\epsilon_N\cdot\frac{2}{N}\sum_{i=1}^N \mathcal{E}_t(\boldsymbol{X}_i).
    \end{align*}
    Replacing $\mathcal{E}_t(\cdot)$  by $-\mathcal{E}_t(\cdot)$, noting that $\mathbb{E}[\mathcal{E}_t(\bs{X})]=0$ and $\epsilon_N=o(\{Nh_0\}^{-1/2})$, we can conclude that
    \begin{align*}
        & \mathbb{E}\left[(\widehat{\pi}_{t,h_0}(\bs{X})-\pi_t(\bs{X}))\mathcal{E}_t(\bs{X})\bs{Z}|T=t\right]\cdot f_T(t)\\
        =&-\frac{1}{Nh_0}\sum_{i=1}^N \pi_t(\bs{X}_i)\mathcal{E}_t(\boldsymbol{X}_i)\bs{Z}_i\mathcal{K}_{h_0}(T_i-t)+\frac{1}{N}\sum_{i=1}^N \mathcal{E}_t(\boldsymbol{X}_i)+O_P(\epsilon_N)\\
        =&-\frac{1}{Nh_0}\sum_{i=1}^N \pi_t(\bs{X}_i)\mathcal{E}_t(\boldsymbol{X}_i)\bs{Z}_i\mathcal{K}_{h_0}(T_i-t)+O_P(N^{-1/2})+O_P(\epsilon_N)\\
        =&-\frac{1}{Nh_0}\sum_{i=1}^N \pi_t(\bs{X}_i)\mathcal{E}_t(\boldsymbol{X}_i)\bs{Z}_i\mathcal{K}_{h_0}(T_i-t)+O_P(\epsilon_N)    .
    \end{align*}

\end{proof}

{\color{black}
\begin{remark}
    A key step in establishing Lemma \ref{lemma_Epihat-pi} is to show that the Gâteaux derivative of the optimization criterion $\widehat{L}_{t,h_0}(\cdot)$ along the direction $\mathcal{E}_{t}-(\widehat{\pi}_{t,h_0}-\pi_t)=\{\overline{\pi}(\widehat{\pi}_{t,h_0},\epsilon_N)-\widehat{\pi}_{t,h_0}\}/\epsilon_N$ at $\widehat{\pi}_{t,h_0}$ is asymptotically negligible; that is,
\begin{align}\label{eq:firstorder}
&\frac{\partial}{\partial \pi}\widehat{L}_{t,h_0}(\widehat{\pi}_{t,h_0})[\mathcal{E}_{t}-\{\widehat{\pi}_{t,h_0}-\pi_t\}] \notag \\
=&\frac{\widehat{L}_{t,h_0}(\overline{\pi}(\widehat{\pi}_{t,h_0},\epsilon_N))-\widehat{L}_{t,h_0}(\widehat{\pi}_{t,h_0})}{\epsilon_N}+ O(\epsilon_N)=o_P\left(\frac{1}{\sqrt{Nh_0}}\right),    
\end{align}
 as $N \rightarrow \infty$. Conditions of the form \eqref{eq:firstorder} are typically required to establish asymptotic normality when nuisance functions are estimated using neural networks or sieve-type bases; see, for example, a similar condition in Section 6.5 of \cite{zhong2022deep} (specifically, $\dot\ell_{n,g}(\hat{\theta},\hat{\mathrm{g}},\mathbf{g})=0$ for all $\mathbf{g}\in(\overline{\mathbb{T}}_{\mathrm{g}_0})^p$ used in the proof of Theorem 3.4). To derive equation \eqref{eq:firstorder}, Assumptions \ref{as:parameter_beta} and \ref{as:app_error} are primitive conditions ensuring that the perturbation $\overline{\pi}(\widehat{\pi}_{t,h_0},\epsilon_N)$ and its network projection $\text{Proj}_{\mathcal{G}_N}\overline{\pi}(\widehat{\pi}_{t,h_0},\epsilon_N)\in\mathcal{G}_N$ are sufficiently close. Combined with the definition of $\widehat{\pi}_{t,h_0}\in\mathcal{G}_N$ in \eqref{def:pithat}, these assumptions imply
\[
\widehat{L}_{t,h_0}(\widehat{\pi}_{t,h_0})
\le \widehat{L}_{t,h_0}\!\left(\overline{\pi}(\widehat{\pi}_{t,h_0},\epsilon_N)\right)+\epsilon_N^2,
\]
which in turn  yields \eqref{eq:firstorder}.

If we impose a stronger optimization requirement than that in \eqref{def:pithat}, namely 
      $ \widehat{L}_{t,h_0}(\widehat{\pi}_{t,h_0})\leq \inf_{\pi\in \mathcal{G}_{2r_{N}}} \widehat{L}_{t,h_0}(\pi)+\epsilon_N^2$, where $\mathcal{G}_{2r_N}:=\mathcal{G}(B_N,2r_N,p,m)$ denotes the neural networks with $2r_N$ nodes,
we can also derive the required first order condition \eqref{eq:firstorder} and establish Lemma \ref{lemma_Epihat-pi} without relying on Assumption \ref{as:app_error}. Under Assumption \ref{as:parameter_beta}, the linear perturbation $\overline{\pi}(\widehat{\pi}_{t,h_0},\epsilon_N)$ can be well approximated by $\overline{\pi}(\widehat{\pi}_{t,h_0},\epsilon_N)\approx (1-\epsilon_N)\cdot\widehat{\pi}_{t,h_0}+\epsilon_N \cdot \text{Proj}_{\mathcal{G}_N}(\mathcal{E}_t+\pi_t)$. It is important to note that the expression $(1-\epsilon_N)\cdot\widehat{\pi}_{t,h_0}+\epsilon_N \cdot \text{Proj}_{\mathcal{G}_N}(\mathcal{E}_t+\pi_t)$ may not lie within the neural network space $\mathcal{G}_N=\mathcal{G}(B_N,r_N,p,m)$ with $r_N$ nodes due to the nonlinear structure of the neural network space $\mathcal{G}_N$. Instead, it belongs to the larger neural network space $\mathcal{G}_{2r_N}$ with $2r_N$ nodes. Therefore, based on this stronger optimization condition, we can establish that
 $ \widehat{L}_{t,h_0}(\widehat{\pi}_{t,h_0})\leq  \widehat{L}_{t,h_0}(\overline{\pi}(\widehat{\pi}_{t,h_0},\epsilon_N))+\epsilon_N^2$, which allows us to derive the first-order condition  \eqref{eq:firstorder} and establish Lemma \ref{lemma_Epihat-pi} without the need for Assumption \ref{as:app_error}.
\end{remark}
}


\subsection{Proof of \eqref{eq:equicon}}\label{proof:eq:equicon}
Lemma \ref{lemma:several_results} is a stochastic equicontinuity result \eqref{eq:equicon} used in the proof of Lemma \ref{lemma_Epihat-pi}.
\begin{lemma}\label{lemma:several_results}
    Under Assumption \ref{as:rate_rp} and $\delta_N\asymp \{Nh_0\}^{-1/4}$,  we have
    \begin{align*}
        \sup_{\{\pi\in \widetilde{\mathcal{G}}_N:\|\pi-\pi_t\|_{F_{tX}}\leq \delta_N\}} \frac{1}{N}\sum_{i=1}^N\frac{\partial}{\partial\pi}\ell_{t,h_0}(T_{i},\boldsymbol{X}_{i};\pi_t)[\pi(\boldsymbol{X}_{i})-\pi_t(\boldsymbol{X}_{i})]=o_P\left(\{Nh_0\}^{-1/2}\right).
    \end{align*}
\end{lemma}
\begin{proof}
    Let
    \begin{align*}
        \widetilde{\mathcal{L}}_{\delta_N}:=&\left\{\frac{\partial}{\partial\pi}\ell_{t,h_0}(T,\boldsymbol{X};\pi_t)[\pi(\boldsymbol{X})-\pi_t(\boldsymbol{X})]:\pi\in\widetilde{\mathcal{G}}_N,\|\pi-\pi_t\|_{F_{tX}}\leq \delta_N \right\}\\
        =&\Bigg\{2\pi_t(\bs{X})[\pi(\boldsymbol{X})-\pi_t(\boldsymbol{X})]\mathcal{K}_{h_0}(T-t)/h_0-2\cdot[\pi(\boldsymbol{X})-\pi_t(\boldsymbol{X})]:   \\     &\pi\in\widetilde{\mathcal{G}}_N,\|\pi-\pi_t\|_{F_{tX}}\leq \delta_N \Bigg\}.
    \end{align*}   
 Similar to \eqref{eq:NL=NG}, we have
\begin{align*}
    \log N_{[\ ]}(\epsilon,\widetilde{\mathcal{L}}_{\delta_N},\|\cdot\|_{F_{tX}}) \asymp    \log N_{[\ ]}(\sqrt{h_0}\cdot \epsilon,\widetilde{\mathcal{G}}_{N},\|\cdot\|_{F_{tX}}).
\end{align*}
    Note that
    \begin{align}
        &   \sup_{\{\pi\in \widetilde{\mathcal{G}}_N:\|\pi-\pi_t\|_{F_{tX}}\leq \delta_N\}}\frac{1}{N}\sum_{i=1}^N\frac{\partial}{\partial\pi}\ell_{t,h_0}(T_{i},\boldsymbol{X}_{i};\pi_t)[\pi(\boldsymbol{X}_{i})-\pi_t(\boldsymbol{X}_{i})]\notag\\
        \leq &  \sup_{\{\pi\in \widetilde{\mathcal{G}}_N:\|\pi-\pi_t\|_{F_{tX}}\leq \delta_N\}}\frac{1}{\sqrt{N}} \mathbb{G}_N\left(\frac{\partial}{\partial\pi}\ell_{t,h_0}(T_{i},\boldsymbol{X}_{i};\pi_t)[\pi(\boldsymbol{X}_{i})-\pi_t(\boldsymbol{X}_{i})]\right)\notag\\
        &+  \sup_{\{\pi\in \widetilde{\mathcal{G}}_N:\|\pi-\pi_t\|_{F_{tX}}\leq \delta_N\}}  \mathbb{E}\left[\frac{\partial}{\partial\pi}\ell_{t,h_0}(T_{i},\boldsymbol{X}_{i};\pi_t)[\pi(\boldsymbol{X}_{i})-\pi_t(\boldsymbol{X}_{i})]\right] \notag\\
        \leq & \frac{1}{\sqrt{N}}\|\mathbb{G}_N\|_{\widetilde{\mathcal{L}}_{\delta_N}}+h_0^2\cdot O(\delta_N)= \frac{1}{\sqrt{N}}\|\mathbb{G}_N\|_{\widetilde{\mathcal{L}}_{\delta_N}}+o\left(\{Nh_0\}^{-1/2}\right). \label{eq:partialpi-mean}
    \end{align}
    We next compute the probability order of $\|\mathbb{G}_N\|_{\widetilde{\mathcal{L}}_{\delta_N}}$.       By \eqref{eq:Hbound1} and Assumption \ref{as:rate_rp}, we have
    \begin{align*}
        \log N_{[\ ]}&(\epsilon,\widetilde{\mathcal{G}}_N,\|\cdot\|_{F_{tX}})\leq  \log N_{[\  ]}(\epsilon,\mathcal{G}_N,\|\cdot\|_{F_{tX}})\\
        \leq & \text{const}\times r_N(p+1)\log \left(\frac{B_N\cdot(p+1)}{\epsilon}\right)\\
        \leq &\text{const} \times d_N\times \{Nh_0\}^{\frac{1}{2}}\cdot \{\log (Nh_0)\}^{-1}\left[\{\log (Nh_0)\}^{\frac{1}{2}} +\log \left(\frac{1}{\epsilon}\right)\right]\\
        =&\text{const}\times d_N\times \left[ \{Nh_0\}^{\frac{1}{2}}\cdot \{\log (Nh_0) \}^{-1/2}+\{Nh_0\}^{\frac{1}{2}}\cdot\{\log (Nh_0)\}^{-1}\cdot\log \left(\frac{1}{\epsilon}\right)\right].
    \end{align*}
    Note that the envelope function of $\widetilde{\mathcal{L}}_{\delta_N}$ is bounded by   $C\cdot h_0^{-1}$ for a universal constant $C>0$, and $\mathbb{E}[f(T,\bs{X})^2]\lesssim \delta_N^2/h_0$ for every $f\in\widetilde{\mathcal{L}}_{\delta_N}$.    Then
    \begin{align*}
        \widetilde{J}_{[\ ]}(\delta_N/\sqrt{h_0})   =&\int_0^{\delta_N/\sqrt{h_0}}\sqrt{1+\log N_{[\ ]}(\epsilon,\widetilde{\mathcal{L}}_{\delta_N},\|\cdot\|_{F_{tX}})}d\epsilon\\
        =&\int_0^{\delta_N/\sqrt{h_0}}\sqrt{1+\log N_{[\ ]}(\epsilon\cdot \sqrt{h_0},\widetilde{\mathcal{G}}_{\delta_N},\|\cdot\|_{F_{tX}})}d\epsilon\\
        \lesssim&\frac{\delta_N}{\sqrt{h_0}}\cdot  \sqrt{d_N}\times   \{Nh_0\}^{\frac{1}{4}}\cdot \{\log (Nh_0) \}^{-1/4}
        \lesssim   o\left(\frac{1}{\sqrt{h_0}}\right)\cdot \delta_N\cdot \{Nh_0\}^{\frac{1}{4}}\\
        =&o\left(\frac{1}{\sqrt{h_0}}\right),
    \end{align*}
    where the last equality holds by assumption that $\delta_N \asymp \{Nh_0\}^{-1/4}$.
 Then by \citet[Lemma 3.4.2]{van1996weak}, we have
    \begin{align*}
        \mathbb{E}\left[\|\mathbb{G}_N\|_{\mathcal{L}_{\delta_N}}\right]\lesssim \widetilde{J}(\delta_N/\sqrt{h_0})\left(1+\frac{\widetilde{J}(\delta_N/\sqrt{h_0})}{\sqrt{N}\delta_N^2/h_0}\cdot \frac{C}{h_0}\right)\lesssim  o\left(h_0^{-1/2}\right),
    \end{align*}
    which implies that $\|\mathbb{G}_N\|_{\mathcal{L}_{\delta_N}}=o_P(h_0^{-1/2})$ by Markov inequality. In light of \eqref{eq:partialpi-mean}, we can conclude the desired result.

\end{proof}

\subsection{Lemma \ref{lemma_pi_IF}}
\begin{lemma}\label{lemma_pi_IF}
    Under Assumptions \ref{as:TYindep}-\ref{as:undersmoothing}, we have
    \begin{align*}
        &\sqrt{Nh\wedge h_0}\cdot \frac{1}{Nh}\sum_{i=1}^N \widehat{\pi}_{t,h_0}(\boldsymbol{X}_i)\rho_{\tau}^{\prime}\left(Y_i - \left\{\boldsymbol{a}_{\tau}(t) + \boldsymbol{b}_{\tau}(t)(T_i-t)\right\}^{\top}\cdot \boldsymbol{Z}_i\right)\boldsymbol{Z}_i\mathcal{K}\left(\frac{T_i-t}{h}\right)\\
        =&\sqrt{Nh\wedge h_0}\cdot \frac{1}{Nh}\sum_{i=1}^N \pi_t(\boldsymbol{X}_i)\rho_{\tau}^{\prime}\left(Y_i - \left\{\boldsymbol{a}(t) + \boldsymbol{b}(t)(T_i-t)\right\}^{\top}\cdot \boldsymbol{Z}_i\right)\boldsymbol{Z}_i\cdot\mathcal{K}\left(\frac{T_i-t}{h}\right) \\
        &-\sqrt{Nh\wedge h_0}\cdot \frac{1}{Nh_0}\sum_{i=1}^N \pi_t(\boldsymbol{X}_i)\mathcal{E}_t(\bs{X}_i)\boldsymbol{Z}_i\cdot\mathcal{K}\left(\frac{T_i-t}{h_0}\right) + o_P(1),
    \end{align*}
    and\begin{align*}
&\sqrt{N(h\wedge h_0)^3}\,
\frac{1}{Nh^3}
\sum_{i=1}^N
\widehat{\pi}_{t,h_0}(\boldsymbol{X}_i)
\\[-0.25em]
&\qquad\times
\rho_{\tau}^{\prime}
\left(
Y_i-
\left\{
\boldsymbol{a}_{\tau}(t)
+\boldsymbol{b}_{\tau}(t)(T_i-t)
\right\}^{\top}
\boldsymbol{Z}_i
\right)
\boldsymbol{Z}_i(T_i-t)
\mathcal{K}\left(\frac{T_i-t}{h}\right)
\\
={}&
\sqrt{N(h\wedge h_0)^3}\,
\frac{1}{Nh^3}
\sum_{i=1}^N
\pi_t(\boldsymbol{X}_i)
\\[-0.25em]
&\qquad\times
\rho_{\tau}^{\prime}
\left(
Y_i-
\left\{
\boldsymbol{a}(t)
+\boldsymbol{b}(t)(T_i-t)
\right\}^{\top}
\boldsymbol{Z}_i
\right)
\boldsymbol{Z}_i(T_i-t)
\mathcal{K}\left(\frac{T_i-t}{h}\right)
\\
&\quad-
\sqrt{N(h\wedge h_0)^3}\,
\frac{\kappa_{21}}{Nh_0^2}
\sum_{i=1}^N
\pi_t(\boldsymbol{X}_i)
\mathcal{E}_t(\boldsymbol{X}_i)
\boldsymbol{Z}_i
\mathcal{K}^{\prime}
\left(\frac{T_i-t}{h_0}\right)
+o_P(1).
\end{align*}
\end{lemma}
\begin{proof}
    We establish the first result. Note that
    \begin{align*}
&\sqrt{N(h\wedge h_0)}\,
\frac{1}{Nh}
\sum_{i=1}^N
\widehat{\pi}_{t,h_0}(\boldsymbol{X}_i)
\\[-0.25em]
&\qquad\times
\rho_{\tau}^{\prime}
\left(
Y_i-
\left\{
\boldsymbol{a}_{\tau}(t)
+\boldsymbol{b}_{\tau}(t)(T_i-t)
\right\}^{\top}
\boldsymbol{Z}_i
\right)
\boldsymbol{Z}_i
\mathcal{K}\left(\frac{T_i-t}{h}\right)
\\
={}&
\sqrt{N(h\wedge h_0)}\,
\frac{1}{Nh}
\sum_{i=1}^N
\pi_t(\boldsymbol{X}_i)
\\[-0.25em]
&\qquad\times
\rho_{\tau}^{\prime}
\left(
Y_i-
\left\{
\boldsymbol{a}_{\tau}(t)
+\boldsymbol{b}_{\tau}(t)(T_i-t)
\right\}^{\top}
\boldsymbol{Z}_i
\right)
\boldsymbol{Z}_i
\mathcal{K}\left(\frac{T_i-t}{h}\right)
\\
&\quad+
\sqrt{N(h\wedge h_0)}\,\frac{1}{h}
\mathbb{E}\Bigg[
\left\{
\widehat{\pi}_{t,h_0}(\boldsymbol{X}_i)
-\pi_t(\boldsymbol{X}_i)
\right\}
\\[-0.25em]
&\hspace{8em}\times
\rho_{\tau}^{\prime}
\left(
Y_i-
\left\{
\boldsymbol{a}_{\tau}(t)
+\boldsymbol{b}_{\tau}(t)(T_i-t)
\right\}^{\top}
\boldsymbol{Z}_i
\right)
\boldsymbol{Z}_i
\mathcal{K}\left(\frac{T_i-t}{h}\right)
\Bigg]
\\
&\quad+
\sqrt{N(h\wedge h_0)}\,
\frac{1}{Nh}
\sum_{i=1}^N
\Bigg[
\left\{
\widehat{\pi}_{t,h_0}(\boldsymbol{X}_i)
-\pi_t(\boldsymbol{X}_i)
\right\}
\\[-0.25em]
&\hspace{8em}\times
\rho_{\tau}^{\prime}
\left(
Y_i-
\left\{
\boldsymbol{a}_{\tau}(t)
+\boldsymbol{b}_{\tau}(t)(T_i-t)
\right\}^{\top}
\boldsymbol{Z}_i
\right)
\boldsymbol{Z}_i
\mathcal{K}\left(\frac{T_i-t}{h}\right)
\\
&\hspace{4em}-
\mathbb{E}\Bigg[
\left\{
\widehat{\pi}_{t,h_0}(\boldsymbol{X}_i)
-\pi_t(\boldsymbol{X}_i)
\right\}
\\[-0.25em]
&\hspace{8em}\times
\rho_{\tau}^{\prime}
\left(
Y_i-
\left\{
\boldsymbol{a}_{\tau}(t)
+\boldsymbol{b}_{\tau}(t)(T_i-t)
\right\}^{\top}
\boldsymbol{Z}_i
\right)
\boldsymbol{Z}_i
\mathcal{K}\left(\frac{T_i-t}{h}\right)
\Bigg]
\Bigg].
\end{align*}
Using a similar argument for proving Lemma  \ref{lemma:several_results}, we can establish the following stochastic equicontinuity result:
    \begin{align*}
    &\frac{1}{Nh}\sum_{i=1}^N\Bigg\{ \{\widehat{\pi}_{t,h_0}(\boldsymbol{X}_i)-{\pi}_t(\boldsymbol{X}_i)\}\rho_{\tau}^{\prime}\left(Y_i - \left\{\boldsymbol{a}_{\tau}(t) + \boldsymbol{b}_{\tau}(t)(T_i-t)\right\}^{\top}\cdot \boldsymbol{Z}_i\right)\boldsymbol{Z}_i\mathcal{K}\left(\frac{T_i-t}{h}\right)\\
    &-\mathbb{E}\left[\{\widehat{\pi}_{t,h_0}(\boldsymbol{X}_i)-{\pi}_t(\boldsymbol{X}_i)\}\rho_{\tau}^{\prime}\left(Y_i - \left\{\boldsymbol{a}_{\tau}(t) + \boldsymbol{b}_{\tau}(t)(T_i-t)\right\}^{\top}\cdot \boldsymbol{Z}_i\right)\boldsymbol{Z}_i\mathcal{K}\left(\frac{T_i-t}{h}\right)\right]\Bigg\}\\
        &=o_P(\{Nh\}^{-1/2}).
    \end{align*}
Note that $\rho_{\tau}'(v)=\tau-\mathds{1}(v\leq 0)$, we have
\begin{align*}
    &\frac{1}{h}\cdot\mathbb{E}\left[\{\widehat{\pi}_{t,h_0}(\boldsymbol{X})-{\pi}_t(\boldsymbol{X})\}\rho_{\tau}^{\prime}\left(Y -\left\{\boldsymbol{a}_{\tau}(t) + \boldsymbol{b}_{\tau}(t)(T-t)\right\}^{\top}\cdot \boldsymbol{Z}\right)\boldsymbol{Z}\mathcal{K}\left(\frac{T-t}{h}\right)\right]\\
    =&\frac{1}{h} \int \{\widehat{\pi}_{t,h_0}(\boldsymbol{x})-{\pi}_t(\boldsymbol{x})\}\cdot \mathbb{E}\left[\rho_{\tau}^{\prime}\left(Y - \left\{\boldsymbol{a}_{\tau}(t) + \boldsymbol{b}_{\tau}(t)(T-t)\right\}^{\top}\cdot \boldsymbol{Z}\right)\boldsymbol{Z}\bigg|\boldsymbol{X}=\boldsymbol{x},T=s\right]\\
    &\quad \times \mathcal{K}\left(\frac{s-t}{h}\right)f_{X,T}(\bs{x},s)d\bs{x}ds\\
    =&\frac{1}{h} \int\{\widehat{\pi}_{t,h_0}(\boldsymbol{x})-{\pi}_t(\boldsymbol{x})\}\left\{\tau-F_{Y|X,T}\left(\left\{\boldsymbol{a}_{\tau}(t) + \boldsymbol{b}_{\tau}(t)(s-t)\right\}^{\top}\cdot \boldsymbol{z}\bigg|\bs{x},s\right)\right\}\boldsymbol{z}\\
    &\quad \times \mathcal{K}\left(\frac{s-t}{h}\right)f_{X,T}(\bs{x},s)dyd\bs{x}ds\\
    =&\int\{\widehat{\pi}_{t,h_0}(\boldsymbol{x})-{\pi}_t(\boldsymbol{x})\}\left\{\tau-F_{Y|X,T}\left(\left\{\boldsymbol{a}_{\tau}(t) +  \boldsymbol{b}_{\tau}(t)\cdot (hu)\right\}^{\top}\cdot \boldsymbol{z}\bigg|\bs{x},t+hu\right)\right\}\boldsymbol{z}\\
    &\quad \times \mathcal{K}\left(u\right)f_{X,T}(\bs{x},t+hu)d\bs{x}du\\
    =&\int\{\widehat{\pi}_{t,h_0}(\boldsymbol{x})-{\pi}_t(\boldsymbol{x})\}\left\{\tau-F_{Y|X,T}\left(\boldsymbol{a}^{\top}_{\tau}(t)\boldsymbol{z}\bigg|\bs{x},t\right)\right\}\boldsymbol{z} f_{X,T}(\bs{x},t)d\bs{x}\\&+ O(h^2)\cdot O_P(\{Nh_0\}^{-1/4})\\
    =&\mathbb{E}\left[ \{\widehat{\pi}_{t,h_0}(\boldsymbol{X})-{\pi}_t(\boldsymbol{X})\}\mathcal{E}_t(\bs{X})\boldsymbol{Z}|T=t\right]\cdot f_T(t) \\&+ o_P(\{N(h_0\wedge h)\}^{-1/2}) \quad  (\text{by Assumption \ref{as:undersmoothing}}) \\
    =&- \frac{1}{Nh_0}\sum_{i=1}^N\pi_t(\boldsymbol{X}_i)\mathcal{E}_{t}(\boldsymbol{X}_i)\bs{Z}_i\mathcal{K}_{h_0}\left(T_i-t\right)+o_P\left(\frac{1}{\sqrt{N(h_0\wedge h)}}\right). \quad  (\text{by Lemma \ref{lemma_Epihat-pi}})
\end{align*}

We establish the second result.  Note that {\small
\begin{align*}
&\sqrt{N(h\wedge h_0)^3}\,
\frac{1}{Nh^3}
\sum_{i=1}^N
\widehat{\pi}_{t,h_0}(\boldsymbol{X}_i)
\\[-0.25em]
&\qquad\times
\rho_{\tau}^{\prime}
\left(
Y_i-
\left\{
\boldsymbol{a}_{\tau}(t)
+\boldsymbol{b}_{\tau}(t)(T_i-t)
\right\}^{\top}
\boldsymbol{Z}_i
\right)
\boldsymbol{Z}_i(T_i-t)
\mathcal{K}\left(\frac{T_i-t}{h}\right)
\\
={}&
\sqrt{N(h\wedge h_0)^3}\,
\frac{1}{Nh^3}
\sum_{i=1}^N
\pi_t(\boldsymbol{X}_i)
\\[-0.25em]
&\qquad\times
\rho_{\tau}^{\prime}
\left(
Y_i-
\left\{
\boldsymbol{a}_{\tau}(t)
+\boldsymbol{b}_{\tau}(t)(T_i-t)
\right\}^{\top}
\boldsymbol{Z}_i
\right)
\boldsymbol{Z}_i(T_i-t)
\mathcal{K}\left(\frac{T_i-t}{h}\right)
\\
&\quad+
\frac{\sqrt{N(h\wedge h_0)^3}}{h^3}
\mathbb{E}\Bigg[
\left\{
\widehat{\pi}_{t,h_0}(\boldsymbol{X}_i)
-\pi_t(\boldsymbol{X}_i)
\right\}
\\[-0.25em]
&\hspace{8em}\times
\rho_{\tau}^{\prime}
\left(
Y_i-
\left\{
\boldsymbol{a}_{\tau}(t)
+\boldsymbol{b}_{\tau}(t)(T_i-t)
\right\}^{\top}
\boldsymbol{Z}_i
\right)
\boldsymbol{Z}_i(T_i-t)
\mathcal{K}\left(\frac{T_i-t}{h}\right)
\Bigg]
\\
&\quad+
\frac{\sqrt{N(h\wedge h_0)^3}}{Nh^3}
\sum_{i=1}^N
\Bigg\{
\left\{
\widehat{\pi}_{t,h_0}(\boldsymbol{X}_i)
-\pi_t(\boldsymbol{X}_i)
\right\}
\\[-0.25em]
&\hspace{8em}\times
\rho_{\tau}^{\prime}
\left(
Y_i-
\left\{
\boldsymbol{a}_{\tau}(t)
+\boldsymbol{b}_{\tau}(t)(T_i-t)
\right\}^{\top}
\boldsymbol{Z}_i
\right)
\boldsymbol{Z}_i(T_i-t)
\mathcal{K}\left(\frac{T_i-t}{h}\right)
\\
&\hspace{4em}-
\mathbb{E}\Bigg[
\left\{
\widehat{\pi}_{t,h_0}(\boldsymbol{X}_i)
-\pi_t(\boldsymbol{X}_i)
\right\}
\\[-0.25em]
&\hspace{8em}\times
\rho_{\tau}^{\prime}
\left(
Y_i-
\left\{
\boldsymbol{a}_{\tau}(t)
+\boldsymbol{b}_{\tau}(t)(T_i-t)
\right\}^{\top}
\boldsymbol{Z}_i
\right)
\boldsymbol{Z}_i(T_i-t)
\mathcal{K}\left(\frac{T_i-t}{h}\right)
\Bigg]
\Bigg\}.
\end{align*}
}
Using a similar argument for proving Lemma  \ref{lemma:several_results}, we have the following stochastic equicontinuity result:
\begin{align*}
&\frac{1}{Nh^3}
\sum_{i=1}^N
\Bigg\{
\left\{
\widehat{\pi}_{t,h_0}(\boldsymbol{X}_i)
-\pi_t(\boldsymbol{X}_i)
\right\}
\\[-0.25em]
&\qquad\times
\rho_{\tau}^{\prime}
\left(
Y_i-
\left\{
\boldsymbol{a}_{\tau}(t)
+\boldsymbol{b}_{\tau}(t)(T_i-t)
\right\}^{\top}
\boldsymbol{Z}_i
\right)
\boldsymbol{Z}_i(T_i-t)
\mathcal{K}\left(\frac{T_i-t}{h}\right)
\\
&\qquad-
\mathbb{E}\Bigg[
\left\{
\widehat{\pi}_{t,h_0}(\boldsymbol{X}_i)
-\pi_t(\boldsymbol{X}_i)
\right\}
\\[-0.25em]
&\hspace{8em}\times
\rho_{\tau}^{\prime}
\left(
Y_i-
\left\{
\boldsymbol{a}_{\tau}(t)
+\boldsymbol{b}_{\tau}(t)(T_i-t)
\right\}^{\top}
\boldsymbol{Z}_i
\right)
\boldsymbol{Z}_i(T_i-t)
\mathcal{K}\left(\frac{T_i-t}{h}\right)
\Bigg]
\Bigg\}
\\
&=o_P\bigl((Nh^3)^{-1/2}\bigr).
\end{align*}
Note that 
\begin{align*}
    &\frac{1}{h^3}\cdot \mathbb{E}\left[\{\widehat{\pi}_{t,h_0}(\boldsymbol{X})-{\pi}_t(\boldsymbol{X})\}\rho_{\tau}^{\prime}\left(Y - \left\{\boldsymbol{a}_{\tau}(t) + \boldsymbol{b}_{\tau}(t)(T-t)\right\}^{\top}\cdot \boldsymbol{Z}\right)\boldsymbol{Z}(T-t)\mathcal{K}\left(\frac{T-t}{h}\right)\right]\\
=&\frac{1}{h^3} \int \mathbb{E}\left[\{\widehat{\pi}_{t,h_0}(\boldsymbol{X})-{\pi}_t(\boldsymbol{X})\}\rho_{\tau}^{\prime}\left(Y - \left\{\boldsymbol{a}_{\tau}(t) + \boldsymbol{b}_{\tau}(t)(T-t)\right\}^{\top}\cdot \boldsymbol{Z}_i\right)\boldsymbol{Z}\bigg|T=s\right]\\
&\quad \times (s-t)\mathcal{K}\left(\frac{s-t}{h}\right)f_{X,T}(\bs{x},s)d\bs{x}ds\\
=&\frac{1}{h}   \int \{\widehat{\pi}_{t,h_0}(\boldsymbol{x})-{\pi}_t(\boldsymbol{x})\}\left\{\tau-F_{Y|X,T}\left(\left\{\boldsymbol{a}_{\tau}(t) +  \boldsymbol{b}_{\tau}(t)\cdot (hu)\right\}^{\top}\cdot \boldsymbol{z}\bigg|\bs{x},t+hu\right)\right\}\\
&\quad \times u \mathcal{K}\left(u\right)f_{X,T}(\bs{x},t+h\cdot u)d\bs{x}du\\
=&\frac{1}{h}   \int \bigg\{ \mathbb{E}[ \{\widehat{\pi}_{t,h_0}(\boldsymbol{X})-{\pi}_t(\boldsymbol{X})\}\mathcal{E}_t(\bs{X})\boldsymbol{Z}|T=t]\\
&\qquad+uh\cdot \partial_s\mathbb{E}[ \{\widehat{\pi}_{t,h_0}(\boldsymbol{X})-{\pi}_t(\boldsymbol{X})\}\mathcal{E}_t(\bs{X})\boldsymbol{Z}|T=s]\bigg|_{s=t}\bigg\}\\
&\quad \times  u \mathcal{K}\left(u\right)\left\{f_{X,T}(\bs{x},t)+uh\cdot \partial_sf_{X,T}(\bs{x},s)|_{s=t}\right\}d\bs{x}du+ O(h^2)\cdot O_P(\{Nh_0\}^{-1/4})\\
=&\kappa_{21}\cdot  \partial_t\left(\mathbb{E}\left[\{\widehat{\pi}_{t,h_0}(\boldsymbol{X})-{\pi}_t(\boldsymbol{X})\}\mathcal{E}_t(\bs{X})\boldsymbol{Z}\Big|T=t\right]\cdot f_T(t)\right)+O(h^2)\cdot O_P(\{Nh_0\}^{-1/4})\\
=&-\frac{\kappa_{21}}{Nh_0^2}\sum_{i=1}^N\pi_t(\boldsymbol{X}_i)\mathcal{E}_t(\bs{X}_i)\boldsymbol{Z}_i\cdot\mathcal{K}'\left(\frac{T_i-t}{h_0}\right)+o_P\left(\frac{1}{\sqrt{N(h_0\wedge h)^3}}\right),
\end{align*}
where the last equality holds by Lemma \ref{lemma_Epihat-pi} and Assumption \ref{as:undersmoothing}. Hence, we can obtain the second result.
\end{proof}

\section{Proof of Theorem \ref{thm:ahat-a_IF}} \label{proof_thm:ahat-a_IF}

The quantile loss $\rho_{\tau}(v) = v\{\tau - \mathds{1}(v \leq 0)\}$ is not twice differentiable, so the standard Delta method does not apply directly. We instead employ the \emph{nearness of arg mins} argument of \cite{hjort2011asymptotics}. Without loss of generality, we assume $h_0 = \tilde{c} \cdot h$ for some $\tilde{c} > 1$, so that $h \wedge h_0 = h$.

Define
\begin{align*}
    &\widehat{\bs{\theta}}(t): = \sqrt{Nh}\cdot\left(\{\widehat{\boldsymbol{a}}_{\tau}(t) - \boldsymbol{a}_{\tau}(t)\}^{\top},h\cdot \{\widehat{\boldsymbol{b}}_{\tau}(t)-\boldsymbol{b}_{\tau}(t)\}^{\top}\right)^{\top}, \\
    &\bs{\theta}_0(t):=\sqrt{Nh}\cdot\left({\boldsymbol{a}}_{\tau}(t)^{\top},h\cdot \boldsymbol{b}_{\tau}(t)^{\top}\right)^{\top},\ \bs{S}_i(t):=\left(\boldsymbol{Z}_i^{\top},\boldsymbol{Z}^{\top}_i\cdot (T_i-t)/h\right)^{\top}.
\end{align*}
Then
\begin{align*}
    &\left\{\widehat{\boldsymbol{a}}_{\tau}(t)+\widehat{\boldsymbol{b}}_{\tau}(t)(T_i-t)\right\}^{\top}\boldsymbol{Z}_i=\frac{(\widehat{\bs{\theta}}(t)+\bs{\theta}_0(t))^{\top}\bs{S}_i(t)}{\sqrt{Nh}},\\  &\left\{\boldsymbol{a}_{\tau}(t)+\boldsymbol{b}_{\tau}(t)(T_i-t)\right\}^{\top}\boldsymbol{Z}_i=\frac{\bs{\theta}_0(t)^{\top}\bs{S}_i(t)}{\sqrt{Nh}}.
\end{align*}
Define
\begin{align*}
    G_{t}(\bs{\theta};\widehat{\pi}_{t,h_0}):=\sum_{i=1}^N  \widehat{\pi}_{t,h_0}(\boldsymbol{X}_i)\rho_{\tau}\left(Y_i-\frac{(\bs{\theta} + \bs{\theta}_0(t))^{\top}\bs{S}_i(t)}{\sqrt{Nh}}\right )\mathcal{K}_{h}(T_i-t),
\end{align*}
where $\mathcal{K}_{h}(T_i-t):=\mathcal{K}(\{T_i-t\}/h)$.
By definition, 
\begin{align*}
    &\widehat{\bs{\theta}}(t):=\arg\min_{\bs{\theta}\in \mathbb{R}^{2d_Z}} \left\{G_{t}\left(\bs{\theta};\widehat{\pi}_{t,h_0}\right)-G_{t}(\boldsymbol{0};\widehat{\pi}_{t,h_0}) \right\}\\
    =&\arg\min_{\bs{\theta}}\sum_{i=1}^N\widehat{\pi}_{t,h_0}(\boldsymbol{X}_i)\left\{\rho_{\tau}\left(Y_i-\frac{(\bs{\theta}+\bs{\theta}_0(t))^{\top}\bs{S}_i(t)}{\sqrt{Nh}}\right)-\rho_{\tau}\left(Y_i-\frac{\bs{\theta}_0^{\top}(t)\bs{S}_i(t)}{\sqrt{Nh}}\right)\right\}\\&\times\mathcal{K}_{h}(T_i-t)\\
    =&\arg\min_{\bs{\theta}}\Bigg[-\frac{1}{\sqrt{Nh}}\sum_{i=1}^N\widehat{\pi}_{t,h_0}(\boldsymbol{X}_i)\rho_{\tau}'\left(Y_i-\frac{\bs{\theta}_0^{\top}(t)\bs{S}_i(t)}{\sqrt{Nh}}\right)\bs{\theta}^{\top}\bs{S}_i(t)\cdot \mathcal{K}_{h}(T_i-t)\\
    &\qquad\qquad+\sum_{i=1}^N\widehat{\pi}_{t,h_0}(\boldsymbol{X}_i) \bigg\{\rho_{\tau}\left(Y_i-\frac{(\bs{\theta} + \bs{\theta}_0(t))^{\top}\bs{S}_i(t)}{\sqrt{Nh}}\right)-\rho_{\tau}\left(Y_i-\frac{\bs{\theta}_0^{\top}(t)\bs{S}_i(t)}{\sqrt{Nh}}\right)\\ &\qquad\qquad\qquad\qquad\qquad\qquad+   \rho_{\tau}'\left(Y_i-\frac{\bs{\theta}_0^{\top}(t)\bs{S}_i(t)}{\sqrt{Nh}}\right)\frac{\bs{\theta}^{\top}\bs{S}_i(t)}{\sqrt{Nh}}\bigg\}\mathcal{K}_{h}(T_i-t)\Bigg].
\end{align*}
Define the  following functions:
\begin{align*}
    R_i(\bs{\theta},t):&=\rho_{\tau}\left(Y_i-\frac{(\bs{\theta} + \bs{\theta}_0(t))^{\top}\bs{S}_i(t)}{\sqrt{Nh}}\right)-\rho_{\tau}\left(Y_i-\frac{\bs{\theta}_0^{\top}(t)\bs{S}_i(t)}{\sqrt{Nh}}\right) \\&+\rho_{\tau}'\left(Y_i-\frac{\bs{\theta}_0^{\top}(t)\bs{S}_i(t)}{\sqrt{Nh}}\right)\frac{\bs{\theta}^{\top}\bs{S}_i(t)}{\sqrt{Nh}}
\end{align*}
and
\begin{align*}
    F_t(\bs{\theta};\widehat{\pi}_{t,h_0})
    :=&G_{t}(\bs{\theta};\widehat{\pi}_{t,h_0})-G_{t}(\boldsymbol{0};\widehat{\pi}_{t,h_0})\\
    =&-\frac{1}{\sqrt{Nh}}\sum_{i=1}^N\widehat{\pi}_{t,h_0}(\boldsymbol{X}_i)\rho_{\tau}'\left(Y_i-\frac{\bs{\theta}_0^{\top}(t)\bs{S}_i(t)}{\sqrt{Nh}}\right)\bs{\theta}^{\top}\bs{S}_i(t)\cdot \mathcal{K}_{h}(T_i-t)\\
    +&\sum_{i=1}^N\widehat{\pi}_{t,h_0}(\boldsymbol{X}_i)R_i(\bs{\theta},t)\mathcal{K}_{h}(T_i-t).
\end{align*}
Then $$\widehat{\bs{\theta}}(t)=\arg\min_{\bs{\theta}\in \mathbb{R}^2} F_t(\bs{\theta};\widehat{\pi}_{t,h_0}).$$ In addition, we  define the following quadratic function:
$$\widetilde{F}_{t}(\bs{\theta}) := -\bs{\theta}^{\top} U_N(t) + \frac{1}{2}\bs{\theta}^{\top}V(t)\bs{\theta},$$
where $U_N (t)= (U_{N,1}(t),U_{N,2}(t))^{\top}$ with
\begin{align*}
    &U_{N,1} =\frac{1}{\sqrt{N h}}\sum_{i=1}^{N}\pi_t(\bs{X}_i) \rho_{\tau}'\left(Y_i-\{\bs{a}_{\tau}(t)+\bs{b}_{\tau}(t)(T_i-t)\}^{\top}\bs{Z}_i\right)\bs{Z}_i \cdot \mathcal{K}_{h}(T_i-t)\\
    &\qquad\qquad  -\frac{\tilde{c}^{-1/2}}{\sqrt{N h_0}}\sum_{i=1}^{N}\pi_t(\bs{X}_i) \mathcal{E}_t(\bs{X}_i)\bs{Z}_i \cdot \mathcal{K}_{h_0}(T_i-t),\\
    &U_{N,2} =\frac{1}{\sqrt{N h^3}}\sum_{i=1}^{N}\pi_t(\bs{X}_i) \rho_{\tau}'\left(Y_i-\{\bs{a}_{\tau}(t)+\bs{b}_{\tau}(t)(T_i-t)\}^{\top}(t)\bs{Z}_i\right)\\
    &\qquad\qquad \times\bs{Z}_i(T_i-t) \cdot \mathcal{K}_{h}(T_i-t)\\
    &\qquad\qquad -\kappa_{21}\cdot \frac{\tilde{c}^{-3/2}}{\sqrt{N h_0}}\sum_{i=1}^{N}\pi_t(\bs{X}_i) \mathcal{E}_t(\bs{X}_i)\bs{Z}_i \cdot \mathcal{K}'_{h_0}(T_i-t),\\
    &V(t):= \begin{pmatrix} \bs{H}_{\tau}(t) & 0_{d_Z\times d_Z} \\ 0_{d_Z\times d_Z} & \kappa_{21}\cdot \bs{H}_{\tau}(t) \end{pmatrix}.
\end{align*}
Note that $\widetilde{F}_{t}(\bs{\theta})$  no longer depend on $\widehat{\pi}_{t,h_0}$ any more, and its minimizer is given by
\begin{align*}
\widetilde{\bs{\theta}}(t)
&:=
\arg\min_{\bs{\theta}}
\widetilde{F}_t(\bs{\theta})
=
V(t)^{-1}U_N(t)
\\
&=
\begin{pmatrix}
\displaystyle
\bs{H}_{\tau}(t)^{-1}
\left[
\begin{aligned}
&\frac{1}{\sqrt{Nh}}
\sum_{i=1}^N
\pi_t(\bs{X}_i)
\rho_{\tau}^{\prime}
\left(
Y_i-
\left\{
\bs{a}_{\tau}(t)
+\bs{b}_{\tau}(t)(T_i-t)
\right\}^{\top}
\bs{Z}_i
\right)
\\[-0.25em]
&\hspace{4em}\times
\bs{Z}_i\,
\mathcal{K}_h(T_i-t)
\\
&\quad-
\frac{\widetilde{c}^{-1/2}}{\sqrt{Nh_0}}
\sum_{i=1}^N
\pi_t(\bs{X}_i)
\mathcal{E}_t(\bs{X}_i)
\bs{Z}_i\,
\mathcal{K}_{h_0}(T_i-t)
\end{aligned}
\right]
\\[6mm]
\displaystyle
\left\{
\bs{H}_{\tau}(t)\kappa_{21}
\right\}^{-1}
\left[
\begin{aligned}
&\frac{1}{\sqrt{Nh^3}}
\sum_{i=1}^N
\pi_t(\bs{X}_i)
\rho_{\tau}^{\prime}
\left(
Y_i-
\left\{
\bs{a}_{\tau}(t)
+\bs{b}_{\tau}(t)(T_i-t)
\right\}^{\top}
\bs{Z}_i
\right)
\\[-0.25em]
&\hspace{4em}\times
\bs{Z}_i(T_i-t)\,
\mathcal{K}_h(T_i-t)
\\
&\quad-
\kappa_{21}
\frac{\widetilde{c}^{-3/2}}{\sqrt{Nh_0}}
\sum_{i=1}^N
\pi_t(\bs{X}_i)
\mathcal{E}_t(\bs{X}_i)
\bs{Z}_i\,
\mathcal{K}_{h_0}^{\prime}(T_i-t)
\end{aligned}
\right]
\end{pmatrix}.
\end{align*}

We complete the proof via the following steps:
\begin{itemize}
    \item Step I: for every fixed $\bs{\theta}$, showing $\xi_t(\bs{\theta},\widehat{\pi}_{t,h_0}):=\widetilde{F}_{t}(\bs{\theta})-F_{t}(\bs{\theta};\widehat{\pi}_{t,h_0})=o_P(1)$;
    \item Step II: showing that $\widehat{\bs{\theta}}(t)-\widetilde{\bs{\theta}}(t)=o_P(1)$;
    \item Step III: obtaining desired results:
    \begin{align*}
&\begin{pmatrix}
\sqrt{Nh}\,
\left\{
\widehat{Q}_{\tau}(t,\bs{z})
-Q_{\tau}(t,\bs{z})
\right\}
\\[3mm]
\sqrt{Nh^3}\,
\left\{
\widehat{\partial_t Q}_{\tau}(t,\bs{z})
-\partial_t Q_{\tau}(t,\bs{z})
\right\}
\end{pmatrix}\\
=&
\begin{pmatrix}
\displaystyle
\bs{z}^{\top}\bs{H}_{\tau}(t)^{-1}
\left[
\begin{aligned}
&\frac{1}{\sqrt{Nh}}
\sum_{i=1}^N
\pi_t(\bs{X}_i)
\rho_{\tau}^{\prime}
\left(
Y_i-
\left\{
\bs{a}_{\tau}(t)
+\bs{b}_{\tau}(t)(T_i-t)
\right\}^{\top}
\bs{Z}_i
\right)
\\[-0.25em]
&\hspace{4em}\times
\bs{Z}_i\,
\mathcal{K}_h(T_i-t)
\\
&\quad-
\frac{\widetilde{c}^{-1/2}}{\sqrt{Nh_0}}
\sum_{i=1}^N
\pi_t(\bs{X}_i)
\mathcal{E}_t(\bs{X}_i)
\bs{Z}_i\,
\mathcal{K}_{h_0}(T_i-t)
\end{aligned}
\right]
\\[7mm]
\displaystyle
\bs{z}^{\top}
\left\{
\bs{H}_{\tau}(t)\kappa_{21}
\right\}^{-1}
\left[
\begin{aligned}
&\frac{1}{\sqrt{Nh^3}}
\sum_{i=1}^N
\pi_t(\bs{X}_i)
\rho_{\tau}^{\prime}
\left(
Y_i-
\left\{
\bs{a}_{\tau}(t)
+\bs{b}_{\tau}(t)(T_i-t)
\right\}^{\top}
\bs{Z}_i
\right)
\\[-0.25em]
&\hspace{4em}\times
\bs{Z}_i(T_i-t)\,
\mathcal{K}_h(T_i-t)
\\
&\quad-
\kappa_{21}
\frac{\widetilde{c}^{-3/2}}{\sqrt{Nh_0}}
\sum_{i=1}^N
\pi_t(\bs{X}_i)
\mathcal{E}_t(\bs{X}_i)
\bs{Z}_i\,
\mathcal{K}_{h_0}^{\prime}(T_i-t)
\end{aligned}
\right]
\end{pmatrix}\\
&\quad+o_P(1).
\end{align*}
\end{itemize}
We begin to prove Step I by showing that $\widetilde{F}_t(\bs{\theta})$ is a quadratic approximation to the objective function $F_{t}(\bs{\theta};\widehat{\pi}_{t,h_0})$. Note that $\bs{\theta}=(\bs{\theta}_a^{\top},\bs{\theta}_b^{\top})^{\top}$, we have
\begin{align*}
    &|\xi_t(\bs{\theta},\widehat{\pi}_{t,h_0})|=\left|\widetilde{F}_{t}(\bs{\theta})-F_{t}(\bs{\theta};\widehat{\pi}_{t,h_0})\right|\\
    \le & \left|\frac{1}{\sqrt{Nh}}\sum_{i=1}^N \widehat{\pi}_{t,h_0}(\boldsymbol{X}_i)\rho_{\tau}'\left(Y_i-\frac{\bs{\theta}_0(t)^{\top}\bs{S}_i}{\sqrt{Nh}}\right)\bs{\theta}^{\top}\bs{S}_i\mathcal{K}_{h}(T_i-t) - \bs{\theta}^{\top}U_N(t) \right|\\
    &+\left|\frac{1}{2}\bs{\theta}^{\top}V(t)\bs{\theta}- \sum_{i=1}^N\widehat{\pi}_{t,h_0}(\boldsymbol{X}_i)R_i(\bs{\theta},t)\mathcal{K}_{h}(T_i-t) \right|\\
    \leq &\|\bs{\theta}_a\|\cdot  \bigg\|\frac{1}{\sqrt{Nh}}\sum_{i=1}^N\widehat{\pi}_{t,h_0}(\boldsymbol{X}_i)\rho_{\tau}^{\prime}\left(Y_i - \left\{\boldsymbol{a}(t) + \boldsymbol{b}(t)(T_i-t)\right\}^{\top}\cdot \boldsymbol{Z}_i\right)\boldsymbol{Z}_i \mathcal{K}_{h}(T_i-t)\\
    &\qquad-\frac{1}{\sqrt{N h}}\sum_{i=1}^{N} \pi_t(\bs{X}_i)\rho'_{\tau}\left(Y_i-\{\bs{a}_{\tau}(t)+\bs{b}_{\tau}(t)(T_i-t)\}^{\top}\bs{Z}_i\right)\bs{Z}_i \cdot \mathcal{K}_{h}(T_i-t)\\
    &\qquad+\frac{\tilde{c}^{-1/2}}{\sqrt{N h_0}}\sum_{i=1}^{N} \pi_t(\bs{X}_i)\mathcal{E}_t(\bs{X}_i)\bs{Z}_i \cdot \mathcal{K}_{h_0}(T_i-t)\bigg\|\\
    &+\|\bs{\theta}_b\|\cdot \bigg\|    \frac{1}{\sqrt{Nh^3}}\sum_{i=1}^N\widehat{\pi}_{t,h_0}(\boldsymbol{X}_i)\rho_{\tau}^{\prime}\left(Y_i - \left\{\boldsymbol{a}(t) + \boldsymbol{b}(t)(T_i-t)\right\}^{\top}\cdot \boldsymbol{Z}_i\right)\\
   &\qquad \times \boldsymbol{Z}_i (T_i-t)\mathcal{K}_{h}(T_i-t)\\
    &\qquad-\frac{1}{\sqrt{N h^3}}\sum_{i=1}^{N}\pi_t(\bs{X}_i) \rho'_{\tau}\left(Y_i - \left\{\boldsymbol{a}(t) + \boldsymbol{b}(t)(T_i-t)\right\}^{\top}\cdot \boldsymbol{Z}_i\right)\\
    &\qquad\times\bs{Z}_i(T_i-t) \cdot \mathcal{K}_{h}(T_i-t)+\kappa_{21}\cdot \frac{\tilde{c}^{-3/2}}{\sqrt{N h_0}}\sum_{i=1}^{N}\pi_t(\bs{X}_i) \mathcal{E}_t(\bs{X}_i)\bs{Z}_i \mathcal{K}'_{h_0}(T_i-t)\Bigg\|\\
   &\qquad +\left|\frac{1}{2}\bs{\theta}^{\top}V(t)\bs{\theta}- \sum_{i=1}^N  \widehat{\pi}_{t,h_0}(\boldsymbol{X}_i)R_i(\bs{\theta},t)\mathcal{K}_{h}(T_i-t) \right|\\
   & = \|\bs{\theta}_a\|\cdot\left\|\xi_{1,N}\right\|+\|\bs{\theta}_b\|\cdot\left\|\xi_{2,N}\right\|+\left|\xi_{3,N}\right|,
\end{align*}
where the definitions of $\xi_{1N}$, $\xi_{2N}$ and $\xi_{3N}$ are obvious.  Hence, Step I holds if we can prove that for every fixed $\bs{\theta}=(\bs{\theta}_a^{\top},\bs{\theta}_b^{\top})^{\top}$, the following result holds:
\begin{align}\label{eq:xi123}
    \xi_{1,N}=o_P(1),\
    \xi_{2,N}=o_P(1),\ \xi_{3,N}=o_P(1).
\end{align}
By Lemma \ref{lemma_pi_IF}, we have $   \xi_{1,N}=o_P(1)$ and $\xi_{2,N}=o_P(1)$. We  next prove $\xi_{3,N}=o_P(1)$. Note that
\begin{align}
    |\xi_{3,N}|
    \leq& \left|\sum_{i=1}^N\left\{\widehat{\pi}_{t,h_0}(\boldsymbol{X}_i)-\pi_{t}(\boldsymbol{X}_i)\right\}R_i(\bs{\theta},t)\mathcal{K}_{h}(T_i-t)\right| \label{eq:xi_3_1}\\
    &+\bigg|\sum_{i=1}^N\pi_{t}(\boldsymbol{X}_i)R_i(\bs{\theta},t)\mathcal{K}_{h}(T_i-t)-N\cdot \mathbb{E}\left[\pi_{t}(\boldsymbol{X}_i)R_i(\bs{\theta},t)\mathcal{K}_{h}(T_i-t)\right]\bigg| \label{eq:xi_3_2}\\
    &+\Bigg|N\cdot \mathbb{E}\left[\pi_{t}(\boldsymbol{X}_i)R_i(\bs{\theta},t)\mathcal{K}_{h}(T_i-t)\right] - \frac{1}{2}\bs{\theta}^{\top}V(t)\bs{\theta}\Bigg|.\label{eq:xi_3_3}
\end{align}
For \eqref{eq:xi_3_1}, we have
\begin{align}
    \eqref{eq:xi_3_1}&=\left|\sum_{i=1}^N\left\{\widehat{\pi}_{t,h_0}(\boldsymbol{X}_i)-\pi_{t}(\boldsymbol{X}_i)\right\}R_i(\bs{\theta},t)\mathcal{K}_{h}(T_i-t)\right|\notag\\
    &\le \sum_{i=1}^N |R_i(\bs{\theta},t)\mathcal{K}_{h}(T_i-t)| \cdot \sup_{\boldsymbol{x}\in\mathcal{X}}|\widehat{\pi}_{t,h_0}(\boldsymbol{x}) - \pi_t(\boldsymbol{x})|\notag\\
    & = \sum_{i=1}^N |R_i(\bs{\theta},t)\mathcal{K}_{h}(T_i-t)| \cdot {o_P(1)}\notag\\
    & = \sum_{i=1}^N R_i(\bs{\theta},t)\mathcal{K}_{h}(T_i-t) \cdot {o_P(1)},
    \label{eq:xi_3_1_1}
\end{align}
where  the second equality follows from the convexity of $\rho_{\tau}(\cdot)$, which implies $R_i(\bs{\theta},t)\ge 0$ almost surely. We decompose \eqref{eq:xi_3_1_1} as follows:
\begin{align}
    \eqref{eq:xi_3_1_1} =& \sum_{i=1}^N \Big[ R_i(\bs{\theta},t)\mathcal{K}_{h}(T_i-t) - \mathbb{E}\{R_i(\bs{\theta},t)\mathcal{K}_{h}(T_i-t)\}\Big]\cdot {o_P(1)}\label{eq:xi_3_1_variance} \\
    +& N \cdot \mathbb{E}\{R_i(\bs{\theta},t)\mathcal{K}_{h}(T_i-t)\}\cdot {o_P(1)}.\label{eq:xi_3_1_mean}
\end{align}
Next, we compute the first and second moments of $R_i(\bs{\theta},t)\mathcal{K}_{h}(T_i-t)$. Let  $\phi(\boldsymbol{c}|t) := \mathbb{E}\{\rho_{\tau}(Y-\boldsymbol{c}^{\top}\boldsymbol{Z})|T=t\}$, we have
\begin{align*}
    &\mathbb{E}\left[ R_i(\bs{\theta},t)|T_i\right]\\
     =& \mathbb{E}\left[\rho_{\tau}\left(Y_i-\frac{(\bs{\theta} + \bs{\theta}_0(t))^{\top}\bs{S}_i}{\sqrt{Nh}}\right)-\rho_{\tau}\left(Y_i-\frac{\bs{\theta}_0^{\top}(t)\bs{S}_i}{\sqrt{Nh}}\right) +\rho_{\tau}'\left(Y_i-\frac{\bs{\theta}_0^{\top}(t)\bs{S}_i}{\sqrt{Nh}}\right)\frac{\bs{\theta}^{\top}\bs{S}_i}{\sqrt{Nh}}\bigg| T_i\right]\\
    =& \phi\left(\frac{\bs{\theta}_a}{\sqrt{Nh}}+\frac{\bs{\theta}_b}{\sqrt{Nh^3}}(T_i-t)+\boldsymbol{a}_{\tau}(t)+\boldsymbol{b}_{\tau}(t)(T_i-t)\Big|T_i\right) - \phi\left(\boldsymbol{a}_{\tau}(t)+\boldsymbol{b}_{\tau}(t)(T_i-t)|T_i\right)\\
    &- \{\nabla \phi(\boldsymbol{a}_{\tau}(t)+\boldsymbol{b}_{\tau}(t)(T_i-t))\}^{\top}\cdot \left(\frac{\bs{\theta}_a}{\sqrt{Nh}}+ \frac{\bs{\theta}_b}{\sqrt{Nh^3}}(T_i-t)\right),
\end{align*}
where the last equality holds because of
\begin{align*}
    \frac{\partial}{\partial c_j} \phi(\boldsymbol{c}|T) &= \frac{\partial}{\partial c_j} \mathbb{E}\left\{ \rho_{\tau}(Y-\boldsymbol{c}^{\top}\boldsymbol{Z})|T\right\} \\ &= \mathbb{E}\left\{ \frac{\partial}{\partial c_j}\rho_{\tau}(Y-\boldsymbol{c}^{\top}\boldsymbol{Z})|T\right\} = \mathbb{E}\left\{ -\rho_{\tau}^{\prime}(Y-\boldsymbol{c}^{\top}\boldsymbol{Z})Z_j|T\right\},
\end{align*}
where $\bs{c}=(c_1,...,c_{d_Z})^{\top}$. The first  moment of $R_i(\bs{\theta},t)\mathcal{K}_{h}(T_i-t)$ is given by
\begin{align*}
\mathbb{E}\left[
R_i(\bs{\theta},t)\mathcal{K}_h(T_i-t)
\right]
&=
\mathbb{E}\left[
\mathbb{E}\left\{
R_i(\bs{\theta},t)\mid T_i
\right\}
\mathcal{K}_h(T_i-t)
\right]
\\
&\lesssim
\frac{1}{2N}\,
\mathbb{E}\Bigg[
\left(
\bs{\theta}_a
+\bs{\theta}_b\frac{T-t}{h}
\right)^{\top}
\\[-0.25em]
&\hspace{5em}\times
\operatorname{Hess}\phi
\left(
\boldsymbol{a}_{\tau}(t)
+\boldsymbol{b}_{\tau}(t)(T-t)
\,\big|\,T
\right)
\left(
\bs{\theta}_a
+\bs{\theta}_b\frac{T-t}{h}
\right)
\\[-0.25em]
&\hspace{5em}\times
\frac{1}{h}\mathcal{K}_h(T-t)
\Bigg]
\\
&=
O\left(\frac{1}{N}\right).
\end{align*}
where the second equality holds by the smoothness of $\phi(\cdot|T)$ and the last equality follows from the fact that for any integer $j\ge0$,
\begin{align*}
    &\mathbb{E}\left[\text{Hess}{\phi}\left(\boldsymbol{a}_{\tau}(t)+\boldsymbol{b}_{\tau}(t)(T-t)\bigg| T \right) \left(\frac{T-t}{h}\right)^j\frac{1}{h}\mathcal{K}_{h}(T-t) \right]\\
    =&\int \text{Hess}{\phi}\left(\boldsymbol{a}_{\tau}(t)+\boldsymbol{b}_{\tau}(t)(\widetilde{t}-t)\bigg| \widetilde{t} \right)f_{T}(\widetilde{t}) \left(\frac{\widetilde{t}-t}{h}\right)^j \frac{1}{h} \mathcal{K}_{h}(\widetilde{t}-t)d\widetilde{t}\\
    =&\int \text{Hess}{\phi}\left(\boldsymbol{a}_{\tau}(t)+\boldsymbol{b}_{\tau}(t)\cdot h\cdot \widetilde{t}\bigg| t + h\widetilde{t}  \right)f_{T}(t + h\widetilde{t}) \widetilde{t}^j \mathcal{K}(\widetilde{t})d\widetilde{t}\\
   \lesssim& \text{Hess}{\phi}\left(\boldsymbol{a}_{\tau}(t)\bigg| t  \right)f_{T}(t) \int  \widetilde{t}^j \mathcal{K}(\widetilde{t})d\widetilde{t}.
\end{align*}
The second moment of $R_i(\bs{\theta},t)\mathcal{K}_{h}(T_i-t)$ is given by
\begin{align*}
&\mathbb{E}\left[
R_i(\bs{\theta},t)^2
\mathcal{K}_h^2(T_i-t)
\right]
\\
={}&
\mathbb{E}\Bigg[
\mathbb{E}\Bigg[
\left\{
\begin{aligned}
&
\rho_{\tau}
\left(
Y-
\frac{
\{\bs{\theta}+\bs{\theta}_0(t)\}^{\top}
\bs{S}(t)
}{
\sqrt{Nh}
}
\right)
-
\rho_{\tau}
\left(
Y-
\frac{
\bs{\theta}_0(t)^{\top}\bs{S}(t)
}{
\sqrt{Nh}
}
\right)
\\
&\quad+
\rho_{\tau}^{\prime}
\left(
Y-
\frac{
\bs{\theta}_0(t)^{\top}\bs{S}(t)
}{
\sqrt{Nh}
}
\right)
\frac{
\bs{\theta}^{\top}\bs{S}(t)
}{
\sqrt{Nh}
}
\end{aligned}
\right\}^{2}
\,\Bigg|\,T
\Bigg]
\mathcal{K}_h^2(T-t)
\Bigg]
\\
={}&
O\left(
\mathbb{E}\left[
\frac{
\{\bs{\theta}^{\top}\bs{S}(t)\}^{4}
}{
N^2h^2
}
\mathcal{K}_h^2(T-t)
\right]
\right)
\\
={}&
O\left(\frac{1}{N^2h}\right).
\end{align*}
With these results, we have
$$\eqref{eq:xi_3_1_variance} = O\left(N\cdot\frac{1}{N^2h}\right)\cdot o_P(1) = o_P(1)$$
and
$$\eqref{eq:xi_3_1_mean} = O\left(N\cdot \frac{1}{N}\right)\cdot o_P(1)=o_P(1).$$

For \eqref{eq:xi_3_2}, repeating the arguments using in controlling term \eqref{eq:xi_3_1_variance}, we have
\begin{align*}
    \eqref{eq:xi_3_2}= O\left(N\cdot\frac{1}{N^2h}\right)\cdot o_P(1) = o_P(1)
\end{align*}
For \eqref{eq:xi_3_3}, let $\widetilde{\phi}(\boldsymbol{c}|t) := \mathbb{E}\{ \pi_t(\boldsymbol{X})\rho_{\tau}(Y-\boldsymbol{c}^{\top}\boldsymbol{Z})|T=t\}$, we have{\small
\begin{align}
&N\,
\mathbb{E}\left[
\pi_t(\boldsymbol{X}_i)
R_i(\bs{\theta},t)
\mathcal{K}_h(T_i-t)
\right]
\notag\\
={}&
N\,
\mathbb{E}\left[
\mathbb{E}\left[
\pi_t(\boldsymbol{X}_i)
R_i(\bs{\theta},t)
\,\big|\,T_i
\right]
\mathcal{K}_h(T_i-t)
\right]
\notag\\
\lesssim{}&
\frac{1}{2}\,
\mathbb{E}\Bigg[
\left(
\bs{\theta}_a
+\bs{\theta}_b\frac{T-t}{h}
\right)^{\top}
\operatorname{Hess}\widetilde{\phi}
\left(
\boldsymbol{a}_{\tau}(t)
+\boldsymbol{b}_{\tau}(t)(T-t)
\,\big|\,T
\right)
\notag\\[-0.25em]
&\hspace{6em}\times
\left(
\bs{\theta}_a
+\bs{\theta}_b\frac{T-t}{h}
\right)
\frac{1}{h}\mathcal{K}_h(T-t)
\Bigg]
\notag\\
={}&
\frac{1}{2h}\,
\bs{\theta}^{\top}
\mathbb{E}\Bigg[
\begin{aligned}
&
\left(
I_{d_Z\times d_Z},
\frac{T-t}{h}I_{d_Z\times d_Z}
\right)^{\top}
\operatorname{Hess}\widetilde{\phi}
\left(
\boldsymbol{a}_{\tau}(t)
+\boldsymbol{b}_{\tau}(t)(T-t)
\,\big|\,T
\right)
\\[-0.25em]
&\qquad\times
\left(
I_{d_Z\times d_Z},
\frac{T-t}{h}I_{d_Z\times d_Z}
\right)
\mathcal{K}_h(T-t)
\end{aligned}
\Bigg]
\bs{\theta}.
\label{term:quad}
\end{align}
}
We have that for $j=0,1,2,$
\begin{align*}
&\mathbb{E}\left[\text{Hess}\widetilde{\phi}\left(\boldsymbol{a}_{\tau}(t)+\boldsymbol{b}_{\tau}(t)(T-t)\bigg| T \right) \left(\frac{T-t}{h}\right)^j\frac{1}{h}\mathcal{K}_{h}(T-t) \right]\\
    =&\int \text{Hess}\widetilde{\phi}\left(\boldsymbol{a}_{\tau}(t)+\boldsymbol{b}_{\tau}(t)(\widetilde{t}-t)\bigg| \widetilde{t} \right)f_{T}(\widetilde{t}) \left(\frac{\widetilde{t}-t}{h}\right)^j \frac{1}{h} \mathcal{K}_{h}(\widetilde{t}-t)d\widetilde{t}\\
    =&\int \text{Hess}\widetilde{\phi}\left(\boldsymbol{a}_{\tau}(t)+\boldsymbol{b}_{\tau}(t)\cdot h\cdot \widetilde{t}\bigg| t + h\widetilde{t}  \right)f_{T}(t + h\widetilde{t}) \widetilde{t}^j K(\widetilde{t})d\widetilde{t}\\
    \lesssim & \text{Hess}\widetilde{\phi}\left(\boldsymbol{a}_{\tau}(t)\bigg| t  \right)f_{T}(t) \int  \widetilde{t}^j \mathcal{K}(\widetilde{t})d\widetilde{t}.
\end{align*}
Hence, we have
\begin{align*}
    \eqref{term:quad} = \frac{1}{2}\cdot\bs{\theta}^{\top} V(t) \bs{\theta} + o(1)
\end{align*}
which implies $\eqref{eq:xi_3_3}=o(1)$ .
So for every fixed $\bs{\theta}$,
\begin{align}\label{eq:Qtilde-Q}
    \xi_t(\bs{\theta},\widehat{\pi}_{t,h_0})=\widetilde{F}_{t}(\bs{\theta})-F_{t}(\bs{\theta};\widehat{\pi}_{t,h_0})=o_P(1),
\end{align}
and the proof of Step I is completed.

Next, we show that for each $\varepsilon>0$
\begin{align}\label{eq:Puhat-utilde>e}
    &\mathbb{P}\left(\|\widehat{\bs{\theta}}(t)-\widetilde{\bs{\theta}}(t)\|
    \geq\varepsilon\right)\\
    \leq& \mathbb{P}\Bigg(\sup_{\|\bs{\theta}-\widetilde{\bs{\theta}}(t)\|
        \leq\varepsilon}|   \xi_{t}(\bs{\theta};\widehat{\pi}_{t,h_0})|\geq  \frac{1}{4}\cdot \|\text{Hess}\widetilde{\phi}(\boldsymbol{a}_{\tau}(t)|t)f_T(t)\| \cdot (\kappa_{21} \land 1) \cdot \varepsilon^2 \Bigg)=o(1). \notag
\end{align}
Note that $G_{t}(\bs{\theta};\widehat{\pi}_{t,h_0})$ is convex in $\bs{\theta}$ for every fixed $N$. As a result, $F_t(\bs{\theta};\widehat{\pi}_{t,h_0})$ is convex in $\bs{\theta}$ for every fixed $N$. In light of the convexity of $F_{t}(\bs{\theta};\widehat{\pi}_{t,h_0})$, for any fixed $d>\epsilon$ and fixed $t\in\mathcal{T}$, we have that for any $\bs{\theta}$ such that $\|\bs{\theta}-\widetilde{\bs{\theta}}(t)\|=d$,
\begin{align*}
    \left(1-\frac{\varepsilon}{d}\right)\cdot F_{t}(\widetilde{\bs{\theta}}(t);\widehat{\pi}_{t,h_0})+\frac{\varepsilon}{d}\cdot F_{t}(\bs{\theta};\widehat{\pi}_{t,h_0})\geq F_{t}\left(\widetilde{\bs{\theta}}(t) - \frac{\varepsilon}{d}(\widetilde{\bs{\theta}}(t)-\bs{\theta});\widehat{\pi}_{t,h_0}\right).
\end{align*}
Then we have that
\begin{align*}
    &\frac{\varepsilon}{d}\left( F_{t}(\bs{\theta};\widehat{\pi}_{t,h_0})-F_{t}(\widetilde{\bs{\theta}}(t);\widehat{\pi}_{t,h_0})\right)\\
    \geq& \widetilde{F}_{t}\left(\widetilde{\bs{\theta}}(t) - \frac{\varepsilon}{d}(\widetilde{\bs{\theta}}(t)-\bs{\theta})\right)-\xi_t\left(\widetilde{\bs{\theta}}(t) - \frac{\varepsilon}{d}(\widetilde{\bs{\theta}}(t)-\bs{\theta});\widehat{\pi}_{t,h_0}\right)-\left\{\widetilde{F}_{t}(\widetilde{\bs{\theta}}(t))-\xi_t(\widetilde{\bs{\theta}}(t);\widehat{\pi}_{t,h_0})\right\}\\
    \geq &-\left|\xi_{t}\left(
    \widetilde{\bs{\theta}}(t) - \frac{\varepsilon}{d}(\widetilde{\bs{\theta}}(t)-\bs{\theta});\widehat{\pi}_{t,h_0}\right)\right| - |\xi_{t}(\widetilde{\bs{\theta}}(t);\widehat{\pi}_{t,h_0})|+\inf_{\|\bs{\theta}-\widetilde{\bs{\theta}}(t)\|=\varepsilon} \left(\widetilde{F}_{t}(\bs{\theta})-\widetilde{F}_{t}(\widetilde{\bs{\theta}}(t))\right)\\
    \ge & -2 \sup_{\|\bs{\theta}-\widetilde{\bs{\theta}}(t)\|\le \varepsilon}\left|\xi_{t}(\bs{\theta};\widehat{\pi}_{t,h_0})\right|+\inf_{\|\bs{\theta}-\widetilde{\bs{\theta}}(t)\|=\varepsilon} \left(\widetilde{F}_{t}(\bs{\theta})-\widetilde{F}_{t}(\widetilde{\bs{\theta}}(t))\right),
\end{align*}
where the second inequality holds because $\|\bs{\theta} - \widetilde{\bs{\theta}}(t)\| = d$.
Recall that $\widetilde{\bs{\theta}}(t)$ is the minimizer of the quadratic function $\widetilde{H}_{N,h}(\bs{\theta},t)$, we have
\begin{align*}
    \inf_{\|\bs{\theta}-\widetilde{\bs{\theta}}(t)\|=\varepsilon} \left(\widetilde{F}_{t}(\bs{\theta})-\widetilde{F}_{t}(\widetilde{\bs{\theta}}(t))\right) = \frac{1}{2}\cdot \|\text{Hess}\widetilde{\phi}(\boldsymbol{a}_{\tau}(t)|t)f_T(t)\| \cdot (\kappa_{21} \land 1) \cdot \varepsilon^2
\end{align*}
Therefore, if
\begin{align*}
    \sup_{\|\bs{\theta}-\widetilde{\bs{\theta}}(t)\|\le \varepsilon}\left|\xi_{t}(\bs{\theta};\widehat{\pi}_{t,h_0})\right| \le  \frac{1}{4}\cdot \|\text{Hess}\widetilde{\phi}(\boldsymbol{a}_{\tau}(t)|t)f_T(t)\| \cdot (\kappa_{21} \land 1) \cdot \varepsilon^2
\end{align*}
then for any $t$ and $\bs{\theta}$ such that $\|\bs{\theta}-\widetilde{\bs{\theta}}(t)\|>\varepsilon$, we have
\begin{align*}
    F_{t}(\bs{\theta};\widehat{\pi}_{t,h_0}) > F_{t}\left(\widetilde{\bs{\theta}}(t);\widehat{\pi}_{t,h_0}\right).
\end{align*}
Recall that $\widehat{\bs{\theta}}(t)$ is the minimizer of $F_{t}(\bs{\theta};\widehat{\pi}_{t,h_0})$, hence for any $t\in\mathcal{T}$ we have $\|\widehat{\bs{\theta}}(t) - \widetilde{\bs{\theta}}(t)\|\le\varepsilon$, i.e. the inequality part of \eqref{eq:Puhat-utilde>e} holds.  For the equality part of \eqref{eq:Puhat-utilde>e}, since $\{\bs{\theta}:\|\bs{\theta} - \widetilde{\bs{\theta}}(t)\|\le d \}$ is compact in $\mathbb{R}^{2d_Z}$, by \cite{hjort2011asymptotics}, we have $\sup_{\bs{\theta}:\|\bs{\theta} - \widetilde{\bs{\theta}}(t)\|\le \varepsilon }|\xi_{t}(\bs{\theta};\widehat{\pi}_{t,h_0})|=o_P(1)$, which gives that for each $\varepsilon>0$,
\begin{align*}
    \mathbb{P}\Bigg(&\sup_{\{\bs{\theta}:\|\bs{\theta} - \widetilde{\bs{\theta}}(t)\|\le d\}}|\xi_{t}(\bs{\theta};\widehat{\pi}_{t,h_0})|\geq \frac{1}{4}\cdot \|\text{Hess}\widetilde{\phi}(\boldsymbol{a}_{\tau}(t))f_{T}(t)\| \cdot (\kappa_{21} \land 1) \cdot \varepsilon^2\Bigg)=o(1),
\end{align*}
Hence, \eqref{eq:Puhat-utilde>e} holds and the proof of Step II is done.   Step III immediately follows from Step II.

{\color{black}
\begin{remark} [Discussion on the asymptotic result] The validity of the asymptotic results relies on the following two conditions: (i) the estimator of the nuisance function must converge at a rate no slower than $o_P(\{Nh_0\}^{-1/4})$, as satisfied by the estimator $\widehat{\pi}_{t,h_0}$ provided in Theorem 2; and (ii) an asymptotic representation must be established for the term $\sqrt{Nh_0}\cdot\mathbb{E}[\{\widehat{\pi}_{t,h_0}(\bs{X})-\pi_{t}(\bs{X})\}\mathcal{E}_{t} (\boldsymbol{X})\bs{Z}|T=t]$, which asymptotically behaves as a sum of independent and identically distributed (i.i.d.) random variables, as established in Lemma \ref{lemma_Epihat-pi}.

To ensure property (i), we propose estimating the nuisance function $\pi_t$  using ReLU networks and introducing a general smoothness class (referred to as the mixed fractional Sobolev ball). This class can be viewed as a refinement of the regular Sobolev ball and is tailored to match the approximation properties of ReLU networks. This approach enables the approximation bias of $\pi_t$  within this class to circumvent the curse of dimensionality, thereby ensuring property (i) is met. In addressing property (ii), we additionally rely on the estimation result (i) and analyze the approximation capability and complexity of the neural network basis specified in Assumption \ref{as:app_error}.

These properties are analogous to the general theory for statistical inference in semiparametric models when nuisance functions are approximated using sieve basis functions, as outlined in \citet[Theorem 2, Conditions (2.4) and (2.6)]{chen2003estimation}. In this framework, a finite-dimensional parameter $\theta_0$ is estimated from an identified semiparametric model $M(\theta_0,\theta,h_0(\cdot))=0$, where $h_0\in\mathcal{H}$ is the true unknown infinite-dimensional nuisance parameter. The estimator $\widehat{\theta}$ approximately solves the sample minimization problem: $\min_{\theta}\|M_n(\theta,\widehat{h})\|$, where $\widehat{h}$ is an initial nonparametric estimator for $h_0$. The pathwise derivative of $M(\theta,h(\cdot))$ at $h_0$ along the direction $h-h_0$ is denoted by $\Gamma_2(\theta,h_0)[h-h_0]$. \citet[Theorem 2]{chen2003estimation}
provides general sufficient conditions for the asymptotic normality of $\widehat{\theta}$, with the key Conditions (2.4) and (2.6) stated as follows:
\begin{quote}
  Theorem 2: Suppose that $\theta_0\in\Theta_{\delta}$ satisfies $M(\theta_0,h_0)=0$, that $\widehat{\theta}-\theta_0=o_P(1)$, and that: [...] (2.4) $\widehat{h}\in\mathcal{H}$ with probability tending to one; and $\|\widehat{h}-h_0\|_{\mathcal{H}}=o_P(n^{-1/4})$. [...]. (2.6) For some finite matrix $V_1$, $\sqrt{n}\{M_n(\theta_0,h_0)+\Gamma_2(\theta_0,h_0)[\widehat{h}-h_0]\}\Rightarrow\mathcal{N}[0,V_1]$. Then $\sqrt{n}(\widehat{\theta}-\theta_0)\Rightarrow\mathcal{N}(0,\Omega),....$
\end{quote}
\end{remark}

\begin{remark}
 In the above proof, we  showed that
 \begin{align}
    &\widehat{Q}_{\tau}(t,\bs{z})-Q_{\tau}(t,\bs{z})\notag \\
  =& \bs{z}^{\top}\bs{H}_{\tau}(t)^{-1}\cdot \frac{1}{Nh}\sum_{i=1}^N\psi_{0,t,h}(\bs{O}_i) \label{eq:bias1}\\
   &-\bs{z}^{\top}\bs{H}_{\tau}(t)^{-1}\cdot \frac{1}{Nh_0}\sum_{i=1}^N\phi_{0,t,h_0}(\bs{O}_i) \label{eq:bias2}\\
   &+o_P\left(\frac{1}{\sqrt{Nh}}\right)+o_P\left(\frac{1}{\sqrt{Nh_0}}\right). \notag 
\end{align}
It should be noted that both terms \eqref{eq:bias1} and \eqref{eq:bias2} have non‑zero means and therefore introduce bias terms $\beta_{h}(t,\bs{z}):= \bs{z}^{\top}\bs{H}_{\tau}(t)^{-1}\cdot  \mathbb{E}\left[\psi_{0,t,h}(\bs{O})\right]$ and $\alpha_{h_0}(t,\bs{z}):= -\bs{z}^{\top}\bs{H}_{\tau}(t)^{-1}\cdot  \mathbb{E}\left[\phi_{0,t,h_0}(\bs{O})\right]$. Specifically, by \citet[Theorem 1]{fan1994robust},  the bias induced by \eqref{eq:bias1} satisfies
\begin{align*}
 \beta_{h}(t,\bs{z})=\partial_{t}^2Q_{\tau}(t,\bs{z})\cdot \int u^2\mathcal{K}(u)du\cdot\frac{h^2}{2}+o(h^2),
\end{align*}
which is of order $O(h^2)$. Similarly, the bias from \eqref{eq:bias2}, denoted by $\alpha_{h_0}(t,\bs{z})$, is of order $O(h_0^2)$. In particular, if we take $h=h_0\asymp N^{-1/5}$ and do not impose the undersmoothing condition in Assumption \ref{as:undersmoothing} (ii), the bias terms must be accounted for explicitly. In that case, we can state the asymptotic result as $\sqrt{Nh}\{\widehat{Q}_{\tau}(t,\bs{z})-Q_{\tau}(t,\bs{z})-\alpha_{h_{0}}(t,\bs{z})-\beta_h(t,\bs{z})\}$
converging in distribution to a normal distribution. The resulting $N^{2/5}$-convergence rate aligns with the known rate for estimating average dose‑response functions; see \citet[Theorem 1]{kennedy2017non}. In practice, however, directly removing the biases $\alpha_{h_{0}}(t,\bs{z})$ and $\beta_h(t,\bs{z})$ is challenging due to their complicated forms. For this reason, we insist the undersmoothing condition in Assumption \ref{as:undersmoothing} (ii) to ensure that these bias terms are asymptotically negligible, and we employ undersmoothing in practical inference.
\end{remark}  
\begin{remark}
   While Theorem 3 is established pointwise for each $(t,z)\in\mathcal{T}\times\mathcal{Z}$, the result can indeed be strengthened to hold uniformly over this domain. For $z$, the argument is parametric, and uniform convergence follows directly.  For  $t\in\mathcal{T}$, where $\mathcal{T}$ is compact and $t$ enters the analysis through kernel smoothing, the uniform result can be obtained by applying a standard argument from the kernel regression literature under suitably strengthened assumptions; for example, see Section 5 of the supplementary materials of \cite{colangelo2022double}.
\end{remark}

}

\newpage
\section{Inference Based on the Multiplier Bootstrap}\label{sec:UI}

Inspired by \cite{makosorok2005bootstrap} and \cite{chernozhukov2014anti}, this section provides a multiplier bootstrap method to conduct statistical inference for $Q_{\tau}(t,\bs{z})$ and $\partial_tQ_{\tau}(t,\bs{z})$ over $(t,\bs{z})\in\mathcal{T}\times\mathcal{Z}$. We impose the following assumption:

    \begin{assumption}\label{as:xi}
        The random variable $\xi$ is positive and independent of $(T,\boldsymbol{X},Y)$ with  $\mathbb{E}[\xi]=1$ and $Var(\xi)=1$, and its distribution has sub-exponential tails.
    \end{assumption}

    The bootstrap is implemented as follows:

    1. Draw an i.i.d. sequence $\{\xi_i\}_{i=1}^N$  from the distribution of $\xi$.

    2. Choose the number of bootstrap replications $B$, e.g., $B=500$. For $b=1,...,B$, compute
        \begin{align*}
            \widehat{Q}_{\tau}^{(b)}(t,\boldsymbol{z})=\left\{\widehat{\boldsymbol{a}}^{(b)}_{\tau}(t)\right\}^{\top} \bs{z} \ \text{and} \ \widehat{\partial_tQ}_{\tau}^{(b)}(t,\boldsymbol{z})=\left\{\widehat{\boldsymbol{b}}^{(b)}_{\tau}(t)\right\}^{\top} \bs{z},  \text{for every} \ (t,\bs{z})\in\mathcal{T}\times \mathcal{Z},  \text{ where}
        \end{align*}
        \begin{align*}
            \{\widehat{\boldsymbol{a}}^{(b)}_{\tau}(t),\widehat{\boldsymbol{b}}_{\tau}^{(b)}(t)\}:=\arg\min_{(\boldsymbol{a},\boldsymbol{b})}
            \sum_{i=1}^N\xi_i\cdot \widehat{\pi}_{t,h_0}^{(b)}(\bs{X}_i) \rho_{\tau}\left( Y_i-\{\bs{a}+(T_i-t)\bs{b}\}^{\top}\bs{Z}_{i}\right)\mathcal{K}_h\left(T_i-t\right).
        \end{align*}   
        \begin{theorem}\label{thm:ahat-a_IF_boot}
        Under Assumptions of \ref{as:TYindep}-\ref{as:undersmoothing} from the main text and Assumption \ref{as:xi} in Appendix \ref{sec:UI},  for every  $t\in\mathcal{T}$ and $\bs{z}\in\mathcal{Z}$, we have
        \begin{align*}
            &\sqrt{Nh\wedge h_0}\left\{\widehat{Q}^{(b)}_{\tau}(t,\bs{z})-\widehat{Q}_{\tau}(t,\bs{z})\right\}\\
            =&\sqrt{Nh\wedge h_0}\cdot \bs{z}^{\top}\bs{H}_{\tau}(t)^{-1}\cdot \frac{1}{N}\sum_{i=1}^N\{\xi_i-1\}\left\{\psi_{0,t,h}(\bs{O}_i)+\phi_{0,t,h_0}(\bs{O}_i)\right\}+o_P(1),
        \end{align*}
        and
        \begin{align*}
            &\sqrt{N(h\wedge h_0)^3} \left\{\widehat{\partial_tQ}^{(b)}_{\tau}(t,\bs{z})-\widehat{\partial_tQ}_{\tau}(t,\bs{z})\right\}\\
            =&\sqrt{N(h\wedge h_0)^3}\cdot \bs{z}^{\top}\{\bs{H}_{\tau}(t)\cdot \kappa_{21}\}^{-1}\cdot \frac{1}{N}\sum_{i=1}^N\{\xi_i-1\}\left\{\psi_{1,t,h}(\bs{O}_i)+\phi_{1,t,h_0}(\bs{O}_i)\right\}+ o_P(1).
        \end{align*}
Hence,  conditional on the data $\{T_{i},\boldsymbol{X}_{i},Y_i\}_{i=1}^N$, $\sqrt{Nh\wedge h_0}\{\widehat{Q}^{(b)}_{\tau}(t,\bs{z})-\widehat{Q}_{\tau}(t,\bs{z})\}$ (resp. $\sqrt{N(h\wedge h_0)^3}$ $\{\widehat{\partial_tQ}^{(b)}_{\tau}(t,\bs{z})-\widehat{\partial_tQ}_{\tau}(t,\bs{z})\}$) is asymptotically the same limiting distribution as that of $\sqrt{Nh\wedge h_0}\{\widehat{Q}_{\tau}(t,\bs{z})-Q_{\tau}(t,\bs{z})\}$ (resp. $\sqrt{N(h\wedge h_0)^3}\{\widehat{\partial_tQ}_{\tau}(t,\bs{z})-\partial_tQ_{\tau}(t,\bs{z})\}$).
    \end{theorem}
The proof of Theorem \ref{thm:ahat-a_IF_boot} is relegated to Appendix \ref{app:boot}.

    Let $\widehat{\sigma}_{0,N}(t,\bs{z})=\left[
z^\top
\widehat H_\tau(t)^{-1}
\widehat\Omega_{0,N}(t)
\widehat H_\tau(t)^{-1}
z
\right]^{1/2}, 
$
where $\widehat H_\tau(t)$ and $\widehat\Omega_{0,N}(t)$ are consistent plug-in  estimators of $H_\tau(t)$ and $\Omega_{0,N}(t)=Var\{\psi_{0,t,h}(\bs{O})-\phi_{0,t,h_0}(\bs{O})\}$, respectively. 
   The statistical inference of $Q_{\tau}(t,\bs{z})$ can be implemented in the
    same manner.  
    We propose the following algorithm.

    \noindent\textbf{Uniform Confidence Band Implementation Procedure}

    1. Compute $\widehat{Q}^{(b)}_{\tau}(t,\bs{z})$ and $\widehat{\sigma}_{0,N}(t,\bs{z})$ for a suitably fine grid over $\mathcal{T}\times\mathcal{Z}$.

    2. Compute  $\widehat{Q}^{(b)}_{\tau}(t,\bs{z})$ over the same grid for $b = 1,..., B$ while generating a new set of i.i.d.  random variables $\{\xi_i^{(b)}\}_{i=1}^N\sim \xi$ in each step $b$.

    3.  Compute
 $M_b^{2-sided}:=\sup_{(t,\bs{z})\in\mathcal{T}\times \mathcal{Z}}\frac{\sqrt{Nh\wedge h_0}\cdot|\widehat{Q}^{(b)}_{\tau}(t,\bs{z})-\widehat{Q}_{\tau}(t,\bs{z})|}{\widehat{\sigma}_{0,N}(t,\bs{z})}$ for $b = 1,..., B$,
        where the supremum is approximated by the maximum over the chosen grid point.

        4. Given a confidence level $1-\alpha$, find the empirical $1-\alpha$ quantile of the sets of the numbers 
  $\{M_b^{2-sided}:b=1,...,B\}$, which is denoted by  
 $\widehat{C}_{\alpha}^{2-sided}$.

    5. The two-sided uniform confidence bands are constructed as
        \begin{align*}
   &I_{2}:=\left\{\left(\widehat{Q}_{\tau}(t,\bs{z})-\widehat{C}_{\alpha}^{2-sided}\frac{\widehat{\sigma}_{0,N}(t,\bs{z})}{\sqrt{Nh\wedge h_0}},\widehat{Q}_{\tau}(t,\bs{z})+\widehat{C}_{\alpha}^{2-sided}\frac{\widehat{\sigma}_{0,N}(t,\bs{z})}{\sqrt{Nh\wedge h_0}}\right):(t,\bs{z})\in\mathcal{T}\times\mathcal{Z}\right\}.
        \end{align*}

\subsection{Proof of Theorem \ref{thm:ahat-a_IF_boot}}\label{app:boot}
We prove the result for $\widehat{Q}^{(b)}_{\tau}(t,\bs{z})$, and a similar argument can be applied to obtain the result for $\widehat{\partial_tQ}^{(b)}_{\tau}(t,\bs{z})$. We repeat the proofs of the consistency
and the convergence rates of Theorem \ref{thm:rate_ANN}, except using $\xi_{i}\ell_{t,h_0}(T_{i},\boldsymbol{X}_{i};\pi(\cdot))$
instead of $\ell_{t,h_0}(T_{i},\boldsymbol{X}_{i};\pi(\cdot))$. We can show that
the weighted bootstrap estimators $\|\widehat{\pi}^{(b)}_{t,h_0}-{\pi}_t\|_{F_{tX}}=o_P(\{Nh_0\}^{-1/4})$   with probability approaching one. We shall conclude the proof in two steps.
\begin{itemize}
    \item STEP 1: We first derive the asymptotic representation of $\mathbb{E}[\{\widehat{\pi}^{(b)}_{t,h_0}(\boldsymbol{X})-\pi_{t}(\boldsymbol{X})\}\mathcal{E}_t(\boldsymbol{X})\bs{Z}|T=t]\cdot f_T(t)$ by mimicking the proof of Lemma \ref{lemma_Epihat-pi}. Then we further repeat the proof of Theorem \ref{thm:ahat-a_IF}, and obtain:
    \begin{align}\label{eq:betahat*-beta*}
            &\sqrt{Nh\wedge h_0}\left\{\widehat{Q}^{(b)}_{\tau}(t,\bs{z})-{Q}_{\tau}(t,\bs{z})\right\}\\
            =&\sqrt{Nh\wedge h_0}\cdot \bs{z}^{\top}\bs{H}_{\tau}(t)^{-1}\cdot \frac{1}{N}\sum_{i=1}^N\xi_i\left\{\psi_{0,t,h}(\bs{O}_i)+\phi_{0,t,h_0}(\bs{O}_i)\right\}+o_P(1). \notag
    \end{align}
    \item STEP 2: Subtracting the representation of $\sqrt{Nh\wedge h_0}\{\widehat{Q}_{\tau}(t,\bs{z})-{Q}_{\tau}(t,\bs{z})\}$ in Theorem \ref{thm:ahat-a_IF} from \eqref{eq:betahat*-beta*}, we obtain the desired result
    \begin{align*}
        &\sqrt{Nh\wedge h_0}\left\{\widehat{Q}^{(b)}_{\tau}(t,\bs{z})-\widehat{Q}_{\tau}(t,\bs{z})\right\}\\
            =&\sqrt{Nh\wedge h_0}\cdot \bs{z}^{\top}\bs{H}_{\tau}(t)^{-1}\cdot \frac{1}{N}\sum_{i=1}^N\{\xi_i-1\}\left\{\psi_{0,t,h}(\bs{O}_i)+\phi_{0,t,h_0}(\bs{O}_i)\right\}+o_P(1).
    \end{align*}
    Given that $\mathbb{E}(\xi_{i})=1$, $Var(\xi_{i}-1)=Var(\xi_{i})=1$ and that $\{\xi_{i}\}_{i=1}^n$ is independent of $\{T_{i},\boldsymbol{X}_{i},Y_i\}_{i=1}^N$, it follows that, conditional on the data $\{T_{i},\boldsymbol{X}_{i},Y_i\}_{i=1}^N$, \\$\sqrt{Nh\wedge h_0}\{\widehat{Q}^{(b)}_{\tau}(t,\bs{z})-\widehat{Q}_{\tau}(t,\bs{z})\}$ is asymptotically the same limiting distribution as that of $\sqrt{Nh\wedge h_0}\{\widehat{Q}_{\tau}(t,\bs{z})-Q_{\tau}(t,\bs{z})\}$.
\end{itemize}

\clearpage

\renewcommand{\thetable}{S\arabic{table}}
\renewcommand{\thefigure}{S\arabic{figure}}
\section{Additional Simulation Results}\label{sec:additional_result}


This section provides additional numerical results for Model 1 and Model 2 in the simulation section (Section \ref{simu_study}).
\begin{itemize}
   \item The upper panel of     Figure \ref{fig:fig1} shows the plots of the estimated coefficient functions in the preliminary analysis of the real data example; The lower panel of Figure \ref{fig:fig1} shows the plots of the simulated coefficients for $\boldsymbol{Z}$ in Models $1$ and $2$.
    \item Figure \ref{fig:fig2} and Figure \ref{fig:fig3} show the sample mean curves (blue dashed lines) and the true curves (red solid lines) of the $\tau^{th}$ CQDRF at $\tau=0.25,0.5$ versus the treatment when the covariate values are fixed at their sample means, and the 95\% pointwise empirical confidence intervals in Models 1 and 2, respectively.
    \item Table \ref{Tab: tab4}  shows the Bias$^2$, Var, and MSE values of the LReLU-LSW estimates of the $\tau^{th}$ CQDRF $Q_\tau(\cdot)$ and the empirical coverage rates (cover\_rate) at 95\% confidence level for Model 2.
    \item Table \ref{Tab: tab3} reports the Bias$^2$, Var, and MSE of the estimators at the quantile levels $\tau=0.25 (Q_1), 0.5 (Q_2), 0.75 (Q_3)$ for $p=5,10,100$, as well as the empirical coverage rate (cover\_rate) of the $95\%$ confidence bands for the four methods: LReLU-LSW, IPW\_kernel, IPW\_MDN, ALZ and CBGPS.
\end{itemize}




\captionsetup{justification=centering, labelfont=bf}
\begin{figure}[!htbp]
    \tiny
    \centering
    \includegraphics[height=7cm,width=14.5cm]{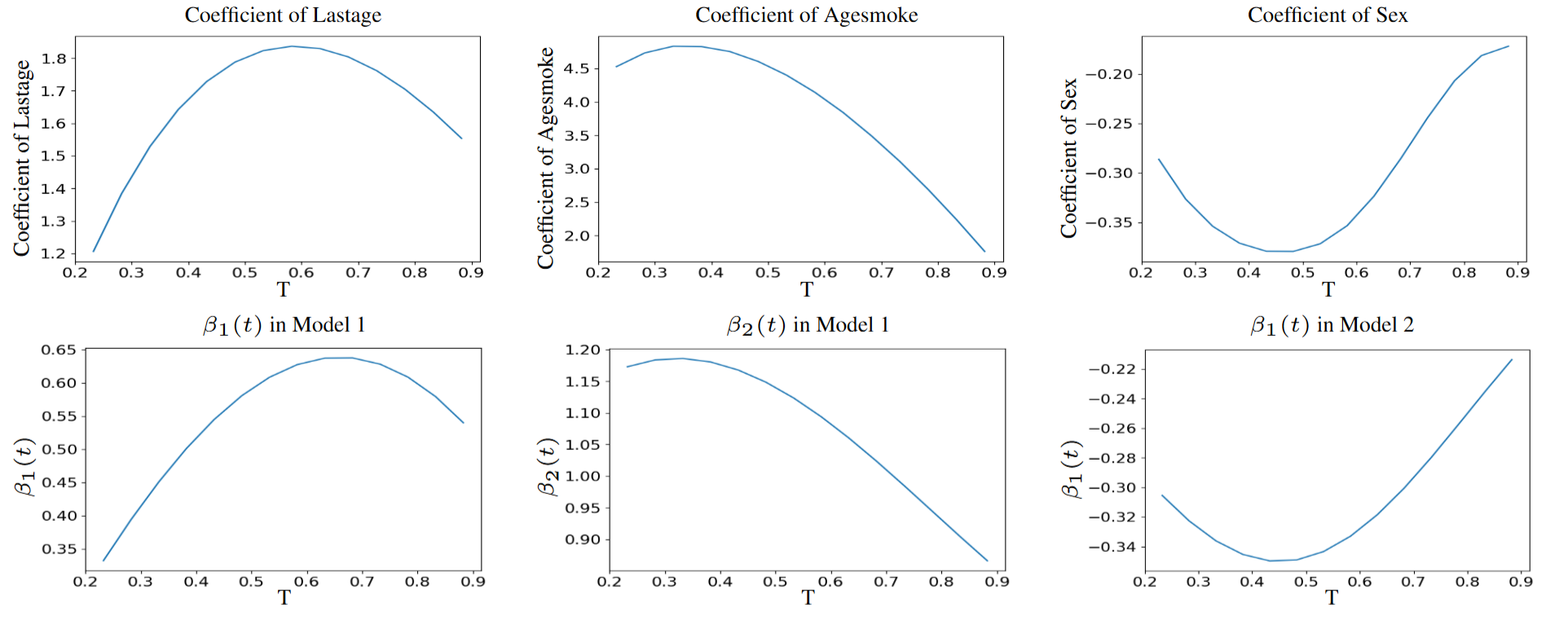}

    \caption{\textit{\small Upper panel: plots of the estimated coefficient functions in the preliminary analysis of the real data example; lower panel: plots of the simulated coefficients for $\boldsymbol{Z}$ in Models $1$ and $2$. } }
    \label{fig:fig1}
\end{figure}

\begin{figure}[!htbp]
    \scriptsize
    \centering
    \includegraphics[scale = 0.5]{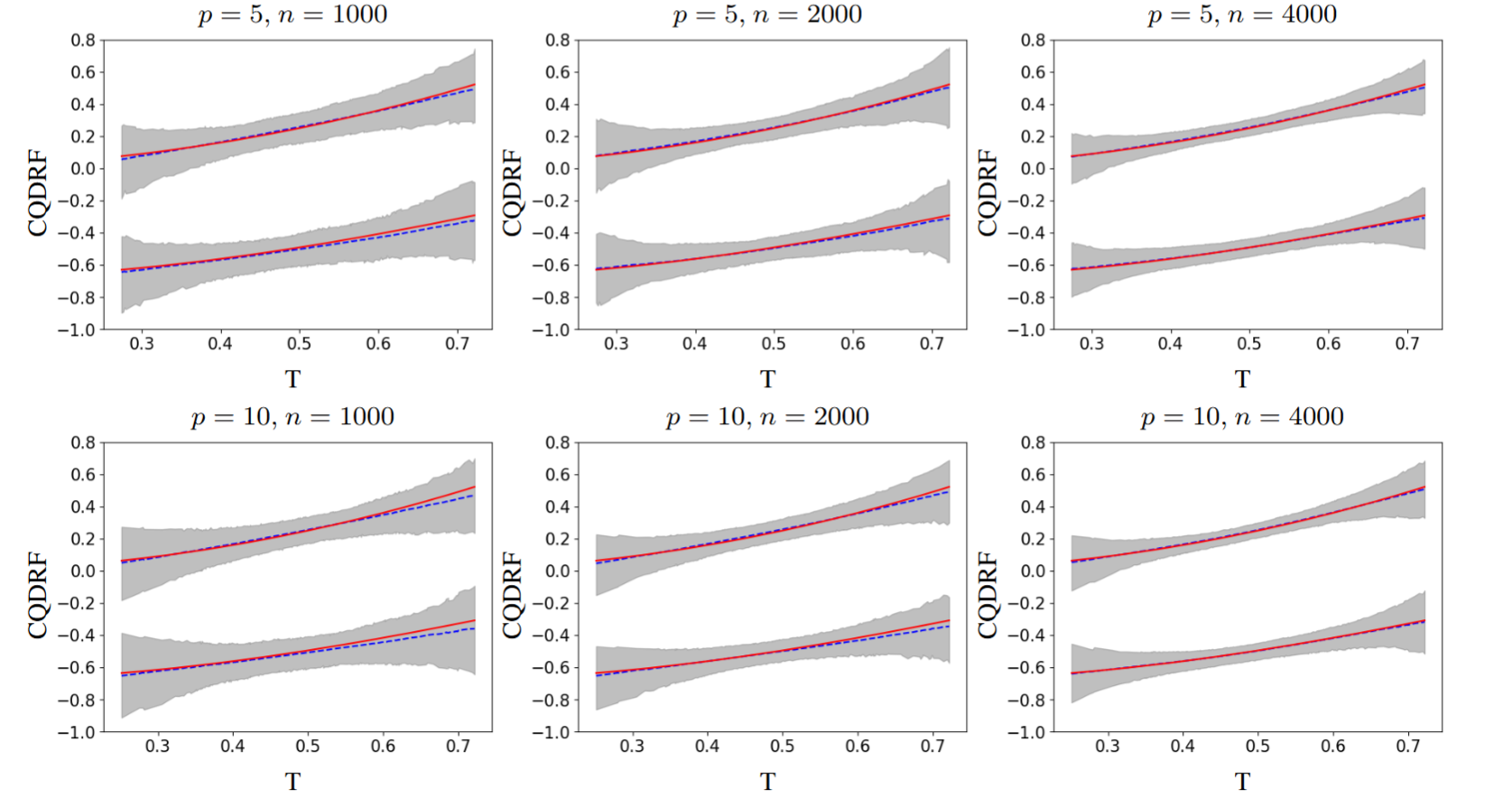}
    \caption{\textit{\small The sample mean curves (blue dashed lines) and the true curves (red solid lines) of the $\tau^{th}$ CQDRF at $\tau=0.25,0.5$ versus the treatment when the covariate values are fixed at their sample means, as well as the  95\% pointwise empirical confidence intervals in Model 1.}}
    \label{fig:fig2}
\end{figure}

\begin{figure}[!htbp]
    \scriptsize
    \centering
        \includegraphics[scale = 0.55]{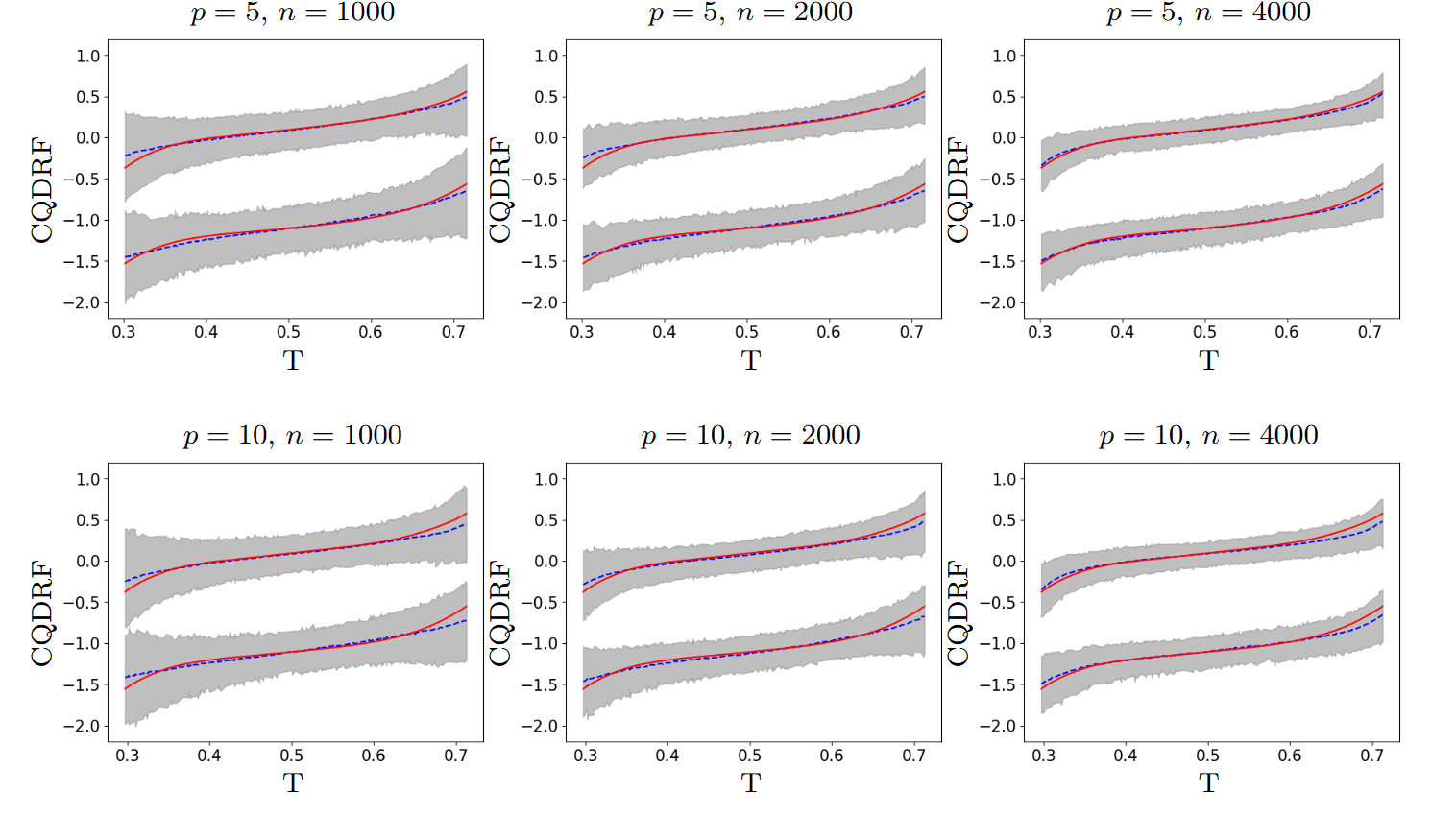}
    \caption{\textit{\small The sample mean curves (blue dashed lines) and the true curves (red solid lines) of the $\tau^{th}$ CQDRF at the quantile levels $\tau=0.25,0.5$ versus the treatment for
            the binary covariate $Z=1$, and 95\% pointwise empirical confidence intervals for Model 2 with the Laplace errors. }}
    \label{fig:fig3}
\end{figure}

\begin{table}[!htbp]
    \scriptsize
 \caption{\small The Bias$^2$, Var, and MSE values of the LReLU-LSW estimates of the $\tau^{th}$ CQDRF $Q_\tau(\cdot)$ and the empirical coverage rates (cover\_rate) at 95\% confidence level for the Laplace and Normal errors in Model 2.  }
    \label{Tab: tab4}
    \setlength\tabcolsep{3pt}
    \centering
    \begin{tabular}{lcccccccccccccccccccccc}
        \toprule
        & \multicolumn{7}{c}{p = 5}                                   &  & \multicolumn{7}{c}{p = 10}                                  \\ \cline{2-8} \cline{10-16}
        & \multicolumn{3}{c}{Laplace} &  & \multicolumn{3}{c}{Normal} &  & \multicolumn{3}{c}{Laplace} &  & \multicolumn{3}{c}{Normal} \\ \cline{1-16}
        & $Q_1$  & $Q_2$  & $Q_3$  && $Q_1$   & $Q_2$   & $Q_3$&& $Q_1$   & $Q_2$   & $Q_3$   &  & $Q_1$   & $Q_2$   & $Q_3$  \\ \hline
        N = 1000    &        &        &        &&         &         &      &&         &         &         &  &         &         &        \\ \hline
        Bias2       &0.0024  &0.0019  &0.0022  &&0.0014   &0.0013   &0.0010&&0.0033   &0.0020   &0.0034   &  &0.0035   &0.0024   &0.0030  \\
        Var         &0.0274  &0.0207  &0.0280  &&0.0216   &0.0181   &0.0235&&0.0287   &0.0237   &0.0291   &  &0.0221   &0.0200   &0.0237  \\
        MSE         &0.0300  &0.0227  &0.0302  &&0.0231   &0.0193   &0.0246&&0.0320   &0.0258   &0.0325   &  &0.0256   &0.0224   &0.0267  \\
        Cover\_rate &0.9600  &0.9500  &0.9500  &&0.9750   &0.9600   &0.9600&&0.9250   &0.9400   &0.9400   &  &0.9500   &0.9150   &0.9350  \\ \hline
        N = 2000    &        &        &        &&         &         &      &&         &         &         &  &         &         &        \\ \hline
        Bias2       &0.0017  &0.0014  &0.0021  &&0.0012   &0.0009   &0.0009&&0.0022   &0.0015   &0.0027   &  &0.0018   &0.0019   &0.0021  \\
        Var         &0.0168  &0.0122  &0.0179  &&0.0135   &0.0105   &0.0148&&0.0172   &0.0135   &0.0186   &  &0.0146   &0.0104   &0.0151  \\
        MSE         &0.0186  &0.0137  &0.0201  &&0.0147   &0.0114   &0.0157&&0.0193   &0.0150   &0.0214   &  &0.0164   &0.0123   &0.0172  \\
        Cover\_rate &0.9600  &0.9350  &0.9550  &&0.9550   &0.9550   &0.9550&&0.9850   &0.9350   &0.9600   &  &0.9700   &0.9650   &0.9400     \\ \hline
        N = 4000    &        &        &        &&         &         &      &&         &         &         &  &         &         &        \\ \hline
        Bias2       &0.0008  &0.0006  &0.0007  &&0.0006   &0.0006   &0.0006&&0.0012   &0.0011   &0.0012   &  &0.0010   &0.0009   &0.0011  \\
        Var         &0.0116  &0.0078  &0.0132  &&0.0097   &0.0066   &0.0110&&0.0123   &0.0088   &0.0146   &  &0.0106   &0.0078   &0.0116  \\
        MSE         &0.0124  &0.0085  &0.0140  &&0.0103   &0.0073   &0.0116&&0.0136   &0.0098   &0.0158   &  &0.0116   &0.0088   &0.0127  \\
        Cover\_rate &0.9550  &0.9500  &0.9400  &&0.9450   &0.9550   &0.9550&&0.9650   &0.9400   &0.9550   &  &0.9450   &0.9450   &0.9650        \\ \bottomrule
    \end{tabular}

\end{table}

\begin{table}[!htbp]
    \setlength\tabcolsep{4.9pt}
 \caption{The Bias$^2$, Var, MSE, and cover\_rate of our LReLU-LSW estimator and four other estimators under Model 1 with $N=1000$ and $p=5,10,100$.}
 \scriptsize
    \centering
    \begin{tabular}{lcccccccccccccccccccc}
        \toprule
        & \multicolumn{3}{c}{p = 5}   && \multicolumn{3}{c}{p = 10}&& \multicolumn{3}{c}{p = 100} \\
        \cline{2-4} \cline{6-8}\cline{10-12}
        & $Q_1$  & $Q_2$  & $Q_3$   && $Q_1$  & $Q_2$  & $Q_3$  && $Q_1$  & $Q_2$  & $Q_3$    \\ \hline
        LReLU-LSW (Our method)    &        &        &        &&         &                                                                   \\ \hline
        Bias$^2$($\times 10^{-2}$) &0.0583  &0.0491  &0.0831   &&0.0643  &0.0523  &0.0870  &&0.1026  &0.0765  &0.1523                  \\
        Var($\times 10^{-2}$)      &1.1618  &1.0125  &1.1919   &&1.3302  &1.1703  &1.3617  &&1.6761  &1.2986  &1.5435            \\
        MSE($\times 10^{-2}$)      &1.2201  &1.0616  &1.2750   &&1.3944  &1.1950  &1.4487  &&1.7787  &1.3751  &1.6958            \\
        cover\_rate                &0.9600  &0.9550  &0.9450   &&0.9750  &0.9600  &0.9450  &&0.9550  &0.9700  &0.9300     \\ \hline
        IPW\_kernel   &        &        &        &&         &                                                                                                                     \\ \hline
        Bias$^2$($\times 10^{-2}$) & 0.0491&0.0422  &0.0677    && 0.0905&0.0925  &0.1066   && 0.2206&0.1686  &0.2507\\
        Var($\times 10^{-2}$)   & 1.3230&1.1584  &1.3596    && 1.6794&1.5134  &1.7435   && 1.9828&1.5840  &2.1049\\
        MSE($\times 10^{-2}$)   & 1.3722&1.2006  &1.4273    && 1.7700&1.6060  &1.8501   && 2.2034&1.7526  &2.2356\\
        cover\_rate             & 0.9300&0.9400  &0.9550    && 0.9200&0.9150  &0.8950   && 0.9100&0.9050  &0.8950\\
        \hline
        IPW\_MDN    &        &        &        &&         &      \\ \hline
        Bias$^2$($\times 10^{-2}$) &0.0845       &0.0800     &0.1136     &&0.1131  &0.0719 &0.1580    &&0.1058 &0.0779 &0.1670         \\
        Var($\times 10^{-2}$)      &1.5259       &1.3021     &1.5954     &&1.7042  &1.5439 &1.7788    &&2.5324 &2.0804 &2.4121           \\
        MSE($\times 10^{-2}$)      &1.6103       &1.3821     &1.7090     &&1.8173  &1.6158 &1.9368    &&2.6382 &2.1583 &2.5792  \\
        cover\_rate                &0.9550       &0.9500     &0.9000     &&0.9100  &0.9300 &0.8350    &&0.9150 &0.9300 &0.8950                     \\ 
        \hline
        
        ALZ    &        &        &        &&         &      \\ \hline
        Bias$^2$($\times 10^{-2}$)    & 0.1193&0.0585& 0.0509  && 0.1320  &0.0749& 0.1641&&0.2542&0.0780& 0.2235             \\
        Var($\times 10^{-2}$)    &1.3386&1.2073&1.3569  &&  1.8698 &1.6732&1.8658&&2.6474& 2.1515&2.5808                       \\
        MSE($\times 10^{-2}$)   &1.4579&1.2658&1.4078 &&  2.0018 & 1.7481 & 2.0298 && 2.9016& 2.2296&2.8043           \\
        cover\_rate            & 0.9250&0.9300  &0.8950    && 0.8850&0.9350  &0.8450   &&0.9250  &0.9350 & 0.9100                 \\ 
        \hline
        CBGPS    &        &        &        &&         &      \\ \hline
        Bias$^2$($\times 10^{-2}$) &0.1042       &0.0557     &0.1331    &&0.2095  &0.0881 &0.2293    &&0.3081&0.0948&0.3061        \\
        Var($\times 10^{-2}$)      &1.1561       &1.0085     &1.0640    &&1.3532  &1.1970 &1.3965    &&1.7952&1.3998&1.6401          \\
        MSE($\times 10^{-2}$)      &1.2665       &1.0641     &1.3306    &&1.5628  &1.2850 &1.6258    &&2.1034&1.4946&1.9462 \\
        cover\_rate                &0.9100       &0.9600     &0.7700    &&0.8650  &0.9250 &0.7800    &&0.8450&0.9300&0.7200            \\ 

        \bottomrule

    \end{tabular}
    \label{Tab: tab3}
\end{table}

\clearpage
\section{Additional Simulation Experiments for Weighting Function Estimation 
}\label{sec:sim2add_result}

\subsection{Simulation Setting}\label{simu2_setting}

To further investigate the performance of the proposed estimator of the balancing weight function $\pi_t(\cdot)$ as the covariate dimension increases, we consider
$
p=\dim(\boldsymbol{X})\in\{5,10,20,50,100\}.
$
For each value of \(p\), the covariates $\boldsymbol{X}_i$ are generated independently from a multivariate normal distribution $\mathcal{N}(\boldsymbol{0},\boldsymbol{\Sigma})$, where $\Sigma_{jk}=\rho^{|j-k|}$ with $\rho=0.2$, and each component is truncated to the interval $[-3,3]$. The sample size is fixed at $N=1000$.

Let $\sigma(u)=(1+e^{-u})^{-1}$ denote the sigmoid function. Conditional on $\boldsymbol{X}$, the treatment $T\in[0,1]$ is generated from
\[
f_{T\mid X}(t\mid\boldsymbol{X})
=
1+a(\boldsymbol{X})
\sin\!\left(2\pi t+\phi(\boldsymbol{X})\right),
\qquad t\in[0,1],
\]
where
$
a(\boldsymbol{X})
=
0.45\,\sigma(\boldsymbol{w}_a^\top\boldsymbol{X})$, and 
$\phi(\boldsymbol{X})
=
2\pi\,\sigma(\boldsymbol{w}_\phi^\top\boldsymbol{X})$,
with
$
\boldsymbol{w}_a=p^{-1/2}\boldsymbol{1}_p$,
and 
$w_{\phi,j}=p^{-1/2}\cos(\pi j/p),
\quad j=1,\ldots,p.
$ Since the conditional density $f_{T\mid X}(t\mid\boldsymbol{X})$ is uniformly bounded above and below, the balancing weight function
$
\pi_t(\boldsymbol{X})
=
\frac{1}{f_{T\mid X}(t\mid\boldsymbol{X})}
$
is uniformly bounded above and below and belongs to $L^2(\mathcal X)$ on the compact domain $\mathcal{X}$. Moreover, because the functions $a(\cdot)$ and $\phi(\cdot)$ have bounded derivatives of every order on $\mathcal{X}$ and the denominator of $\pi_t$ is uniformly bounded away from zero, all second-order partial derivatives of $\pi_t$ are uniformly bounded and their fractional derivative of order $\delta$ are square integrable for every $\delta \in [0,1].$

For each value of $p$, we report the squared bias, variance, and mean squared error (MSE) based on 200 Monte Carlo replications, following the evaluation procedure in Section~\ref{simu_study}.

\subsection{Results}\label{results}

We evaluate the estimated functions based on the same test set $(t_i^*,x_i^*) ( 1\leq i\leq m )$ with $m=200$ data points generated from the distribution in Section \ref{simu_set}. Let $\hat{f}^{k}(t_i^*,x_i^*)$ be the estimate of the target function $f(t_i^*,x_i^*)$ obtained from the $k^{th}$ simulation replicate, where $f(\cdot)$ can be the balancing weight $\pi_t(\cdot)$ or the $\tau^{th}$ CQDRF $Q_\tau(\cdot)$. We report the following.
\begin{equation*}
\text{Bias}^{2}=m^{-1}\sum\nolimits_{i=1}^{m}\{n_{rep}^{-1}\sum%
\nolimits_{k=1}^{n_{rep}}\hat{f}^{k}(t_{i}^{\ast },x_{i}^{\ast
})-f(t_{i}^{\ast },x_{i}^{\ast })\}^{2},
\end{equation*}%
\begin{equation*}
\text{Var}=m^{-1}\sum\nolimits_{i=1}^{m}\{n_{rep}^{-1}\sum%
\nolimits_{k=1}^{n_{rep}}\hat{f}^{k}(t_{i}^{\ast },x_{i}^{\ast
})^{2}-(n_{rep}^{-1}\sum\nolimits_{k=1}^{n_{rep}}\hat{f}^{k}(t_{i}^{\ast
},x_{i}^{\ast }))^{2}\}.
\end{equation*}%
\begin{equation}
\text{MSE}=m^{-1}\sum\nolimits_{i=1}^{m}n_{rep}^{-1}\sum%
\nolimits_{k=1}^{n_{rep}}\{\hat{f}^{k}(t_{i}^{\ast },x_{i}^{\ast
})-f(t_{i}^{\ast },x_{i}^{\ast })\}^{2},
\label{MSE}
\end{equation}

Table~\ref{tab:compare} reports the Bias$^2$, variance (Var), and mean squared error (MSE) of the proposed ReLU-LS estimator for the balancing weight $\pi_t(\cdot)$, together with four competing methods: ALZ, CBGPS, IPW-NW, and IPW-MDN, described in Section~\ref{simu_result}, as the covariate dimension $p$ increases.

The proposed ReLU-LS estimator demonstrates good stability as the covariate dimension increases. As $p$ increases, its Bias$^2$, variance, and MSE increase only gradually, indicating that the estimator remains well behaved and does not exhibit the explosive deterioration typically associated with the curse of dimensionality. In particular, the variance grows moderately, while the bias remains well controlled across all considered dimensions.

In contrast, IPW-NW, which estimates the conditional density using the NW kernel estimator, deteriorates rapidly as $p$ increases. Both its bias and variance grow substantially with the dimension, resulting in a pronounced increase in MSE. Replacing the kernel density estimator with a mixture density network (IPW-MDN) reduces the bias, reflecting the stronger approximation capability of neural networks for functions in mixed fractional Sobolev spaces. Nevertheless, IPW-MDN continues to exhibit large variance, illustrating the intrinsic instability of inverse probability weighting caused by inverting an estimated conditional density.

The stabilized weighting methods ALZ and CBGPS achieve variance reductions relative to IPW-NW and IPW-MDN. However, when $p \ge 20$, both methods still exhibit substantially larger variances than the proposed ReLU-LS estimator. For smaller dimensions ($p=5$ and $10$), CBGPS attains a smaller variance than ReLU-LS by exploiting its parametric model structure. This advantage, however, comes at the expense of a larger bias due to model misspecification.

Overall, the proposed ReLU-LS estimator consistently achieves the smallest MSE across all competing methods, demonstrating its superior finite-sample accuracy, stability, and robustness in the considered settings.

\begin{table}[h]
\centering
\caption{Bias$^2$, variance, and MSE of $\hat\pi$ for our LReLU-LS estimator and other compared estimators
when $N=1000$}
\label{tab:compare}
\begin{tabular}{l l ccccc}
\toprule
Method & & $p=5$ & $p=10$ & $p=20$ & $p=50$ & $p=100$\\
\midrule
Ours    & Bias$^2$ & 0.0172 & 0.0213 & 0.0334 & 0.0545 & 0.0761\\
        & Var      & 0.0205 & 0.0331 & 0.0489 & 0.1182 & 0.2149\\
        & MSE      & 0.0377 & 0.0544 & 0.0824 & 0.1727 & 0.2911\\
\addlinespace
ALZ     & Bias$^2$ & 0.0215 & 0.0288 & 0.0380 & 0.0851 & 0.1421\\
        & Var      & 0.0282 & 0.0399 & 0.0834 & 0.2876 & 0.5971\\
        & MSE      & 0.0497 & 0.0687 & 0.1214 & 0.3727 & 0.7392\\
\addlinespace
CBGPS   & Bias$^2$ & 0.0646 & 0.0549 & 0.0663 & 0.0932 & 0.1340\\
        & Var      & 0.0052 & 0.0142 & 0.0557 & 0.6448 & 1.0569\\
        & MSE      & 0.0698 & 0.0691 & 0.1220 & 0.7380 & 1.1909\\
\addlinespace
IPW-NW  & Bias$^2$ & 0.0116 & 0.0288 & 0.0576 & 0.2824 & 0.4322\\
        & Var      & 0.0517 & 0.1154 & 0.2164 & 1.4342 & 2.4332\\
        & MSE      & 0.0633 & 0.1442 & 0.2740 & 1.7165 & 2.8654\\
\addlinespace
IPW-MDN & Bias$^2$ & 0.0363 & 0.0403 & 0.0605 & 0.1042 & 0.1778\\
        & Var      & 0.0403 & 0.0480 & 0.1289 & 0.7576 & 2.3997\\
        & MSE      & 0.0766 & 0.0883 & 0.1894 & 0.8618 & 2.5775\\
\bottomrule
\end{tabular}
\end{table}

\clearpage
\section{Additional Numerical Results In Real Data Analysis}\label{sec:realadd_result}

This section provides additional numerical results in the real data analysis section (Section \ref{realdata}).

{\color{black}{Table \ref{Tab: tab5} provides the numerical results for a preliminary analysis by fitting a linear model for the outcome: $Y\sim T,\boldsymbol{X}$ and a linear model for the treatment: $T\sim \boldsymbol{X}$, respectively, to see possible effects of the covariates on the outcome and the treatment.   Table \ref{Tab: tab5} reports the estimated coefficients (Estimate), their standard errors (Std. Error), and the t-value and p-value for testing the significance of each coefficient in the two models. We see that the two continuous variables Agesmoke and Lastage have significant effects on the treatment variable log(\textit{packyear}), and Lastage is significant for the outcome variable log(TOTALEXP).  Sex is significant for both outcome and treatment. On average, men spend less on annual medical care but have larger \textit{packyear} values than women. For other categorical variables, the effects on the outcome and treatment can be significantly different between some groups, if not all of them. For example, the variable Education has four categories: college graduate, some college, high school graduate, or other. We use the college graduate as the reference group. We see that the estimated coefficients for the other three groups are negative for the outcome, while their estimated coefficients are positive for treatment, indicating that on average, people without a college degree spend less on medical care, but have larger \textit{packyear} values than people with a college degree. Given that the relationship between the covariates and the outcome or treatment can be nonlinear, we retain all covariates in our data analysis. }}

\begin{table}[!htbp]
 \caption{Preliminary analysis: summary statistics for the estimated coefficients in the linear models: $Y\sim T,\boldsymbol{X}$ and $T \sim \boldsymbol{X}$}
 \label{Tab: tab5}
 \tiny
    \begin{minipage}[t]{.45\textwidth}
        \vspace{-\topskip}

        \begin{tabular}{l@{\hspace{3pt}}c@{\hspace{8pt}}c@{\hspace{8pt}}c@{\hspace{8pt}}c}
            \toprule \multicolumn{1}{l}{$Y\sim T,\boldsymbol{X}$}&Estimate&Std.Error&t value &p-value   \\
            \midrule
            \multicolumn{1}{l}{T}           & 0.040   &0.020 & 1.947 &  0.051    \\
            \multicolumn{1}{l}{Agesmoke}    &-0.348   &0.213 &-1.638 &  0.101     \\
            \multicolumn{1}{l}{Lastage}     & 2.015   &0.107 &18.834 &  $<$ 2e-16*\\
            \multicolumn{5}{l}{Sex (female as reference group)}\\
            \quad male    &-0.293   &0.038 &-7.712 & 1.39e-14*   \\
            \multicolumn{5}{l}{Race (white as reference group)}     \\
            \quad black   & 0.236   &0.090 & 2.610 &  0.001* \\
            \quad other   & 0.201   &0.079 & 2.524 &  0.011* \\
            \multicolumn{5}{l}{Marital (married as reference group)}\\
            \quad widowed          & 0.025   &0.070 & 0.356 &  0.722 \\
            \quad divorced         & 0.087   &0.058 & 1.488 &  0.136  \\
            \quad separated        & 0.077   &0.099 & 0.777 &  0.436  \\
            \quad never married    & 0.143   &0.059 & 2.391 &  0.016* \\
            \multicolumn{5}{l}{SREGION (Northeast as reference group)}\\
            \quad Midwest    &-0.024   &0.051 &-0.482 &  0.630    \\
            \quad South       &-0.089   &0.049 &-1.817 &  0.069  \\
            \quad West        & 0.165   &0.055 & 2.953 &  0.003*  \\
            \multicolumn{5}{l}{Education (college graduate as reference group)}\\
            \quad some college    &-0.004   &0.063 &-0.075 &  0.940  \\
            \quad high school     &-0.116   &0.055 &-2.082 &  0.037* \\
            \quad other           &-0.144   &0.075 &-1.911 &  0.056  \\
            \multicolumn{5}{l}{Beltuse (rarely as reference group)}\\
            \quad sometimes                & 0.022   &0.051 & 0.439 &  0.660 \\
            \quad always/almost always     & 0.114   &0.043 & 2.631 &  0.008* \\
            \multicolumn{5}{l}{POVSTALB (poor as reference group)}\\
            \quad near poor         &-0.081   &0.098 &-0.832 &  0.405 \\
            \quad low income        &-0.084   &0.072 &-1.166 &  0.243 \\
            \quad middle income     &-0.156   &0.065 &-2.383 &  0.017*  \\
            \quad high income       &-0.100   &0.067 &-1.487 &  0.137  \\      \bottomrule
        \end{tabular}
    \end{minipage}
    \begin{minipage}[t]{.45\textwidth}
        \vspace{-\topskip}

        \begin{tabular}{l@{\hspace{3pt}}c@{\hspace{8pt}}c@{\hspace{8pt}}c@{\hspace{8pt}}c}
            \toprule \multicolumn{1}{l}{$T\sim \boldsymbol{X}$}&Estimate&Std.Error&t value &p-value   \\
                \midrule
                 \\
            \multicolumn{1}{l}{Agesmoke}    & -2.906 & 0.111& -26.145& $<$ 2e-16*\\
            \multicolumn{1}{l}{Lastage}     &  2.408 & 0.051&  46.766& $<$ 2e-16*\\
            \multicolumn{4}{l}{Sex (female as reference group)}\\
            \quad male &  0.141 & 0.020&   6.871&6.88e-12*\\
            \multicolumn{4}{l}{Race (white as reference group)}     \\
            \quad black   &  0.088 & 0.049&   1.799& 0.072 \\
            \quad other   &  0.388 & 0.043&   8.985& $<$ 2e-16* \\
            \multicolumn{4}{l}{Marital (married as reference group)}\\
            \quad widowed    & -0.002 & 0.038&  -0.061&0.951 \\
            \quad divorced    &  0.187 & 0.032&   5.860&4.81e-09* \\
            \quad separated    &  0.064 & 0.053&   1.188&0.234  \\
            \quad never married    & -0.248 & 0.032&  -7.646&2.32e-14* \\
            \multicolumn{4}{l}{SREGION (Northeast as reference group)}\\
            \quad Midwest    &  0.022 & 0.027&   0.813&0.416   \\
            \quad South    &  0.022 & 0.026&   0.849&0.396 \\
            \quad West    &  0.010 & 0.030&   0.356&0.721  \\
            \multicolumn{4}{l}{Education (college graduate as reference group)}\\
            \quad some college    &  0.149 & 0.034&   4.352&1.37e-05* \\
            \quad high school    &  0.188 & 0.030&   6.212&5.49e-10* \\
            \quad other    &  0.111 & 0.041&   2.716&0.006* \\
            \multicolumn{4}{l}{Beltuse (rarely as reference group)}\\
            \quad sometimes    & -0.095 & 0.027&  -3.450&0.001* \\
            \quad always/almost always    & -0.166 & 0.023&  -7.016&2.47e-12* \\
            \multicolumn{4}{l}{POVSTALB (poor as reference group)}\\
            \quad near poor   & -0.092 & 0.053&  -1.725&0.084  \\
            \quad low income   & -0.046 & 0.039&  -1.173&0.240  \\
            \quad middle income   & -0.063 & 0.035&  -1.786&0.074  \\
            \quad high income   & -0.018 & 0.036&  -0.494&0.621  \\      \bottomrule
        \end{tabular}
    \end{minipage}

\end{table}

\clearpage
\endgroup

\markboth{References}{References}
\makeatletter
\def\toclevel@section{0}
\makeatother


\begin{thebibliography}{87}

\bibitem[\protect\citeauthoryear{Ai et~al.}{2021}]{ai2018unified}
\begin{barticle}[author]
\bauthor{\bsnm{Ai},~\bfnm{Chunrong}\binits{C.}},
  \bauthor{\bsnm{Linton},~\bfnm{Oliver}\binits{O.}},
  \bauthor{\bsnm{Motegi},~\bfnm{Kaiji}\binits{K.}} \AND
  \bauthor{\bsnm{Zhang},~\bfnm{Zheng}\binits{Z.}}
(\byear{2021}).
\btitle{A unified framework for efficient estimation of general treatment
  models}.
\bjournal{Quantitative Economics}
\bvolume{12}
\bpages{779--816}.
\end{barticle}
\endbibitem

\bibitem[\protect\citeauthoryear{Bagarello}{2020}]{bagarello2020fourier}
\begin{barticle}[author]
\bauthor{\bsnm{Bagarello},~\bfnm{Fabio}\binits{F.}}
(\byear{2020}).
\btitle{Fourier transforms, fractional derivatives, and a little bit of quantum
  mechanics}.
\bjournal{Rocky Mountain J. Math.}
\bvolume{50}
\bpages{415--428}.
\end{barticle}
\endbibitem

\bibitem[\protect\citeauthoryear{Bang and Robins}{2005}]{BR05}
\begin{barticle}[author]
\bauthor{\bsnm{Bang},~\bfnm{H.}\binits{H.}} \AND
  \bauthor{\bsnm{Robins},~\bfnm{J.~M.}\binits{J.~M.}}
(\byear{2005}).
\btitle{Doubly robust estimation in missing data and causal inference models}.
\bjournal{Biometrics}
\bvolume{61}
\bpages{962--973}.
\end{barticle}
\endbibitem

\bibitem[\protect\citeauthoryear{Barron}{1993}]{barron1993universal}
\begin{barticle}[author]
\bauthor{\bsnm{Barron},~\bfnm{Andrew~R}\binits{A.~R.}}
(\byear{1993}).
\btitle{Universal approximation bounds for superpositions of a sigmoidal
  function}.
\bjournal{IEEE Transactions on Information Theory}
\bvolume{39}
\bpages{930--945}.
\end{barticle}
\endbibitem

\bibitem[\protect\citeauthoryear{Bellman}{1961}]{B61}
\begin{bbook}[author]
\bauthor{\bsnm{Bellman},~\bfnm{Richard}\binits{R.}}
(\byear{1961}).
\btitle{Adaptive Control Processes: A Guided Tour}.
\bpublisher{Princeton University Press}, \baddress{Princeton, NJ}.
\end{bbook}
\endbibitem

\bibitem[\protect\citeauthoryear{Bierens}{1994}]{bierens1994nw}
\begin{bincollection}[author]
\bauthor{\bsnm{Bierens},~\bfnm{Herman~J.}\binits{H.~J.}}
(\byear{1994}).
\btitle{The Nadaraya--Watson Kernel Regression Function Estimator}.
In \bbooktitle{Topics in Advanced Econometrics}
\bpages{212--247}.
\bpublisher{Cambridge University Press}, \baddress{New York}.
\end{bincollection}
\endbibitem

\bibitem[\protect\citeauthoryear{Bishop}{1994}]{Bishop1994MDN}
\begin{btechreport}[author]
\bauthor{\bsnm{Bishop},~\bfnm{Christopher~M.}\binits{C.~M.}}
(\byear{1994}).
\btitle{Mixture Density Networks}
\btype{Technical Report} No. \bnumber{NCRG/94/004},
\bpublisher{Neural Computing Research Group, Aston University},
\baddress{Birmingham, UK}.
\end{btechreport}
\endbibitem

\bibitem[\protect\citeauthoryear{Bondell, Reich and
  Wang}{2010}]{bondell2010noncrossing}
\begin{barticle}[author]
\bauthor{\bsnm{Bondell},~\bfnm{Howard~D}\binits{H.~D.}},
  \bauthor{\bsnm{Reich},~\bfnm{Brian~J}\binits{B.~J.}} \AND
  \bauthor{\bsnm{Wang},~\bfnm{Huixia}\binits{H.}}
(\byear{2010}).
\btitle{Noncrossing quantile regression curve estimation}.
\bjournal{Biometrika}
\bvolume{97}
\bpages{825--838}.
\end{barticle}
\endbibitem

\bibitem[\protect\citeauthoryear{Bonvini and Kennedy}{2022}]{bonvini2022fast}
\begin{barticle}[author]
\bauthor{\bsnm{Bonvini},~\bfnm{Matteo}\binits{M.}} \AND
  \bauthor{\bsnm{Kennedy},~\bfnm{Edward~H}\binits{E.~H.}}
(\byear{2022}).
\btitle{Fast convergence rates for dose-response estimation}.
\bjournal{arXiv preprint arXiv:2207.11825}.
\end{barticle}
\endbibitem

\bibitem[\protect\citeauthoryear{Branson et~al.}{2023}]{branson2023trimming}
\begin{barticle}[author]
\bauthor{\bsnm{Branson},~\bfnm{Zach}\binits{Z.}},
  \bauthor{\bsnm{Kennedy},~\bfnm{Edward~H}\binits{E.~H.}},
  \bauthor{\bsnm{Balakrishnan},~\bfnm{Sivaraman}\binits{S.}} \AND
  \bauthor{\bsnm{Wasserman},~\bfnm{Larry}\binits{L.}}
(\byear{2023}).
\btitle{Causal Effect Estimation after Propensity Score Trimming with
  Continuous Treatments}.
\bjournal{arXiv preprint}.
\end{barticle}
\endbibitem

\bibitem[\protect\citeauthoryear{Bungartz and
  Griebel}{2004}]{bungartz2004sparse}
\begin{barticle}[author]
\bauthor{\bsnm{Bungartz},~\bfnm{Hans-Joachim}\binits{H.-J.}} \AND
  \bauthor{\bsnm{Griebel},~\bfnm{Michael}\binits{M.}}
(\byear{2004}).
\btitle{Sparse grids}.
\bjournal{Acta numerica}
\bvolume{13}
\bpages{147--269}.
\end{barticle}
\endbibitem

\bibitem[\protect\citeauthoryear{Cai, Fan and Li}{2000}]{cai2000efficient}
\begin{barticle}[author]
\bauthor{\bsnm{Cai},~\bfnm{Zongwu}\binits{Z.}},
  \bauthor{\bsnm{Fan},~\bfnm{Jianqing}\binits{J.}} \AND
  \bauthor{\bsnm{Li},~\bfnm{Runze}\binits{R.}}
(\byear{2000}).
\btitle{Efficient estimation and inferences for varying-coefficient models}.
\bjournal{Journal of the American Statistical Association}
\bvolume{95}
\bpages{888--902}.
\end{barticle}
\endbibitem

\bibitem[\protect\citeauthoryear{Cattaneo}{2010}]{cattaneo2010efficient}
\begin{barticle}[author]
\bauthor{\bsnm{Cattaneo},~\bfnm{Matias~D}\binits{M.~D.}}
(\byear{2010}).
\btitle{Efficient semiparametric estimation of multi-valued treatment effects
  under ignorability}.
\bjournal{Journal of Econometrics}
\bvolume{155}
\bpages{138--154}.
\end{barticle}
\endbibitem

\bibitem[\protect\citeauthoryear{Chen}{2007}]{chen2007large}
\begin{barticle}[author]
\bauthor{\bsnm{Chen},~\bfnm{Xiaohong}\binits{X.}}
(\byear{2007}).
\btitle{Large sample sieve estimation of semi-nonparametric models}.
\bjournal{Handbook of Econometrics}
\bvolume{6}
\bpages{5549--5632}.
\end{barticle}
\endbibitem

\bibitem[\protect\citeauthoryear{Chen, Linton and
  Van~Keilegom}{2003}]{chen2003estimation}
\begin{barticle}[author]
\bauthor{\bsnm{Chen},~\bfnm{Xiaohong}\binits{X.}},
  \bauthor{\bsnm{Linton},~\bfnm{Oliver}\binits{O.}} \AND
  \bauthor{\bsnm{Van~Keilegom},~\bfnm{Ingrid}\binits{I.}}
(\byear{2003}).
\btitle{Estimation of semiparametric models when the criterion function is not
  smooth}.
\bjournal{Econometrica}
\bvolume{71}
\bpages{1591--1608}.
\end{barticle}
\endbibitem

\bibitem[\protect\citeauthoryear{Chen and Shen}{1998}]{chen1998sieve}
\begin{barticle}[author]
\bauthor{\bsnm{Chen},~\bfnm{Xiaohong}\binits{X.}} \AND
  \bauthor{\bsnm{Shen},~\bfnm{Xiaotong}\binits{X.}}
(\byear{1998}).
\btitle{Sieve Extremum Estimates for Weakly Dependent Data}.
\bjournal{Econometrica}
\bvolume{66}
\bpages{289--314}.
\bdoi{10.2307/2998568}
\end{barticle}
\endbibitem

\bibitem[\protect\citeauthoryear{Chen et~al.}{2024}]{chen2024causal}
\begin{barticle}[author]
\bauthor{\bsnm{Chen},~\bfnm{Xiaohong}\binits{X.}},
  \bauthor{\bsnm{Liu},~\bfnm{Ying}\binits{Y.}},
  \bauthor{\bsnm{Ma},~\bfnm{Shujie}\binits{S.}} \AND
  \bauthor{\bsnm{Zhang},~\bfnm{Zheng}\binits{Z.}}
(\byear{2024}).
\btitle{Causal inference of general treatment effects using neural networks
  with a diverging number of confounders}.
\bjournal{Journal of Econometrics}
\bvolume{238}
\bpages{105555}.
\end{barticle}
\endbibitem

\bibitem[\protect\citeauthoryear{Chernozhukov, Chetverikov and
  Kato}{2014}]{chernozhukov2014anti}
\begin{barticle}[author]
\bauthor{\bsnm{Chernozhukov},~\bfnm{Victor}\binits{V.}},
  \bauthor{\bsnm{Chetverikov},~\bfnm{Denis}\binits{D.}} \AND
  \bauthor{\bsnm{Kato},~\bfnm{Kengo}\binits{K.}}
(\byear{2014}).
\btitle{{Anti-concentration and honest, adaptive confidence bands}}.
\bjournal{The Annals of Statistics}
\bvolume{42}
\bpages{1787 -- 1818}.
\bdoi{10.1214/14-AOS1235}
\end{barticle}
\endbibitem

\bibitem[\protect\citeauthoryear{Chernozhukov, Fern{\'a}ndez-Val and
  Melly}{2013}]{chernozhukov2013inference}
\begin{barticle}[author]
\bauthor{\bsnm{Chernozhukov},~\bfnm{Victor}\binits{V.}},
  \bauthor{\bsnm{Fern{\'a}ndez-Val},~\bfnm{Iv{\'a}n}\binits{I.}} \AND
  \bauthor{\bsnm{Melly},~\bfnm{Blaise}\binits{B.}}
(\byear{2013}).
\btitle{Inference on Counterfactual Distributions}.
\bjournal{Econometrica}
\bvolume{81}
\bpages{2205--2268}.
\end{barticle}
\endbibitem

\bibitem[\protect\citeauthoryear{Colangelo and Lee}{2026}]{colangelo2022double}
\begin{barticle}[author]
\bauthor{\bsnm{Colangelo},~\bfnm{Kyle}\binits{K.}} \AND
  \bauthor{\bsnm{Lee},~\bfnm{Ying-Ying}\binits{Y.-Y.}}
(\byear{2026}).
\btitle{Double debiased machine learning nonparametric inference with
  continuous treatments}.
\bjournal{Journal of Business \& Economic Statistics}
\bvolume{44}
\bpages{67--79}.
\end{barticle}
\endbibitem

\bibitem[\protect\citeauthoryear{Crump et~al.}{2009}]{crump2009dealing}
\begin{barticle}[author]
\bauthor{\bsnm{Crump},~\bfnm{Richard~K}\binits{R.~K.}},
  \bauthor{\bsnm{Hotz},~\bfnm{V~Joseph}\binits{V.~J.}},
  \bauthor{\bsnm{Imbens},~\bfnm{Guido~W}\binits{G.~W.}} \AND
  \bauthor{\bsnm{Mitnik},~\bfnm{Oscar~A}\binits{O.~A.}}
(\byear{2009}).
\btitle{Dealing with Limited Overlap in Estimation of Average Treatment
  Effects}.
\bjournal{Biometrika}
\bvolume{96}
\bpages{187--199}.
\end{barticle}
\endbibitem

\bibitem[\protect\citeauthoryear{D'Amour et~al.}{2021}]{DDFLS21}
\begin{barticle}[author]
\bauthor{\bsnm{D'Amour},~\bfnm{A.}\binits{A.}},
  \bauthor{\bsnm{Ding},~\bfnm{P.}\binits{P.}},
  \bauthor{\bsnm{Feller},~\bfnm{A.}\binits{A.}},
  \bauthor{\bsnm{Lei},~\bfnm{L.}\binits{L.}} \AND
  \bauthor{\bsnm{Sekhon},~\bfnm{J.}\binits{J.}}
(\byear{2021}).
\btitle{Overlap in observational studies with high-dimensional covariates}.
\bjournal{Journal of Econometrics}
\bvolume{221}
\bpages{644--654}.
\end{barticle}
\endbibitem

\bibitem[\protect\citeauthoryear{Di~Nezza, Palatucci and
  Valdinoci}{2012}]{di2012hitchhiker}
\begin{barticle}[author]
\bauthor{\bsnm{Di~Nezza},~\bfnm{Eleonora}\binits{E.}},
  \bauthor{\bsnm{Palatucci},~\bfnm{Giampiero}\binits{G.}} \AND
  \bauthor{\bsnm{Valdinoci},~\bfnm{Enrico}\binits{E.}}
(\byear{2012}).
\btitle{Hitchhikerʼs guide to the fractional Sobolev spaces}.
\bjournal{Bulletin des sciences math{\'e}matiques}
\bvolume{136}
\bpages{521--573}.
\end{barticle}
\endbibitem

\bibitem[\protect\citeauthoryear{D{\'i}az and van~der
  Laan}{2012}]{diaz2012population}
\begin{barticle}[author]
\bauthor{\bsnm{D{\'i}az},~\bfnm{Iv{\'a}n}\binits{I.}} \AND
  \bauthor{\bparticle{van~der} \bsnm{Laan},~\bfnm{Mark~J}\binits{M.~J.}}
(\byear{2012}).
\btitle{Population Intervention Causal Effects Based on Stochastic
  Interventions}.
\bjournal{Biometrics}
\bvolume{68}
\bpages{541--549}.
\end{barticle}
\endbibitem

\bibitem[\protect\citeauthoryear{D\'{i}az and van~der Laan}{2013}]{diaz2013}
\begin{barticle}[author]
\bauthor{\bsnm{D\'{i}az},~\bfnm{I.}\binits{I.}} \AND
  \bauthor{\bparticle{van~der} \bsnm{Laan},~\bfnm{M.~J.}\binits{M.~J.}}
(\byear{2013}).
\btitle{Targeted data adaptive estimation of the causal dose–response curve}.
\bjournal{Journal of Causal Inference}
\bvolume{1}
\bpages{171–-192}.
\end{barticle}
\endbibitem

\bibitem[\protect\citeauthoryear{Ding and Li}{2018}]{dingli2018}
\begin{barticle}[author]
\bauthor{\bsnm{Ding},~\bfnm{P.}\binits{P.}} \AND
  \bauthor{\bsnm{Li},~\bfnm{F.}\binits{F.}}
(\byear{2018}).
\btitle{Causal inference: A missing data perspective}.
\bjournal{Statistical Science}
\bvolume{33}
\bpages{214--237}.
\end{barticle}
\endbibitem

\bibitem[\protect\citeauthoryear{Donald and Hsu}{2014}]{donald2014estimation}
\begin{barticle}[author]
\bauthor{\bsnm{Donald},~\bfnm{Stephen~G.}\binits{S.~G.}} \AND
  \bauthor{\bsnm{Hsu},~\bfnm{Yu-Chin}\binits{Y.-C.}}
(\byear{2014}).
\btitle{Estimation and Inference for Distribution Functions and Quantile
  Functions in Treatment Effect Models}.
\bjournal{Journal of Econometrics}
\bvolume{178}
\bpages{383--397}.
\end{barticle}
\endbibitem

\bibitem[\protect\citeauthoryear{E, Ma and Wu}{2022}]{EMWU2022}
\begin{barticle}[author]
\bauthor{\bsnm{E},~\bfnm{Weinan}\binits{W.}},
  \bauthor{\bsnm{Ma},~\bfnm{Chao}\binits{C.}} \AND
  \bauthor{\bsnm{Wu},~\bfnm{Lei}\binits{L.}}
(\byear{2022}).
\btitle{The Barron Space and the Flow-Induced Function Spaces for Neural
  Network Models}.
\bjournal{Constructive Approximation}
\bvolume{55}
\bpages{369--406}.
\end{barticle}
\endbibitem

\bibitem[\protect\citeauthoryear{Efromovich}{2010}]{efromovich2010dimension}
\begin{barticle}[author]
\bauthor{\bsnm{Efromovich},~\bfnm{Sam}\binits{S.}}
(\byear{2010}).
\btitle{Dimension reduction and adaptation in conditional density estimation}.
\bjournal{Journal of the American Statistical Association}
\bvolume{105}
\bpages{761--774}.
\end{barticle}
\endbibitem

\bibitem[\protect\citeauthoryear{Fan and Gijbels}{1996}]{fan1996Local}
\begin{barticle}[author]
\bauthor{\bsnm{Fan},~\bfnm{J.}\binits{J.}} \AND
  \bauthor{\bsnm{Gijbels},~\bfnm{I.}\binits{I.}}
(\byear{1996}).
\btitle{Local Polynomial Modelling and Its Applications: Monographs on
  Statistics and Applied Probability 66}.
\end{barticle}
\endbibitem

\bibitem[\protect\citeauthoryear{Fan, Hu and Truong}{1994}]{fan1994robust}
\begin{barticle}[author]
\bauthor{\bsnm{Fan},~\bfnm{Jianqing}\binits{J.}},
  \bauthor{\bsnm{Hu},~\bfnm{Tien-Chung}\binits{T.-C.}} \AND
  \bauthor{\bsnm{Truong},~\bfnm{Young~K}\binits{Y.~K.}}
(\byear{1994}).
\btitle{Robust non-parametric function estimation}.
\bjournal{Scandinavian journal of statistics}
\bpages{433--446}.
\end{barticle}
\endbibitem

\bibitem[\protect\citeauthoryear{Fan and Zhang}{1999}]{fan1999statistical}
\begin{barticle}[author]
\bauthor{\bsnm{Fan},~\bfnm{Jianqing}\binits{J.}} \AND
  \bauthor{\bsnm{Zhang},~\bfnm{Wenyang}\binits{W.}}
(\byear{1999}).
\btitle{Statistical estimation in varying coefficient models}.
\bjournal{The annals of Statistics}
\bvolume{27}
\bpages{1491--1518}.
\end{barticle}
\endbibitem

\bibitem[\protect\citeauthoryear{Fan et~al.}{2021}]{fan2021optimal}
\begin{barticle}[author]
\bauthor{\bsnm{Fan},~\bfnm{Jianqing}\binits{J.}},
  \bauthor{\bsnm{Imai},~\bfnm{Kosuke}\binits{K.}},
  \bauthor{\bsnm{Lee},~\bfnm{Inbeom}\binits{I.}},
  \bauthor{\bsnm{Liu},~\bfnm{Han}\binits{H.}},
  \bauthor{\bsnm{Ning},~\bfnm{Yang}\binits{Y.}} \AND
  \bauthor{\bsnm{Yang},~\bfnm{Xiaolin}\binits{X.}}
(\byear{2021}).
\btitle{Optimal covariate balancing conditions in propensity score estimation}.
\bjournal{Journal of Business \& Economic Statistics}
\bpages{1--14}.
\end{barticle}
\endbibitem

\bibitem[\protect\citeauthoryear{Firpo}{2007}]{Firpo2007Efficient}
\begin{barticle}[author]
\bauthor{\bsnm{Firpo},~\bfnm{Sergio}\binits{S.}}
(\byear{2007}).
\btitle{Efficient semiparametric estimation of quantile treatment effects}.
\bjournal{Econometrica}
\bvolume{75}
\bpages{259-276}.
\end{barticle}
\endbibitem

\bibitem[\protect\citeauthoryear{Fong, Hazlett and
  Imai}{2018}]{fong2018covariate}
\begin{barticle}[author]
\bauthor{\bsnm{Fong},~\bfnm{Christian}\binits{C.}},
  \bauthor{\bsnm{Hazlett},~\bfnm{Chad}\binits{C.}} \AND
  \bauthor{\bsnm{Imai},~\bfnm{Kosuke}\binits{K.}}
(\byear{2018}).
\btitle{Covariate balancing propensity score for a continuous treatment:
  Application to the efficacy of political advertisements}.
\bjournal{The Annals of Applied Statistics}
\bvolume{12}
\bpages{156--177}.
\end{barticle}
\endbibitem

\bibitem[\protect\citeauthoryear{Galvao and Wang}{2015}]{galvao2015uniformly}
\begin{barticle}[author]
\bauthor{\bsnm{Galvao},~\bfnm{Antonio~F}\binits{A.~F.}} \AND
  \bauthor{\bsnm{Wang},~\bfnm{Liang}\binits{L.}}
(\byear{2015}).
\btitle{Uniformly semiparametric efficient estimation of treatment effects with
  a continuous treatment}.
\bjournal{Journal of the American Statistical Association}
\bvolume{110}
\bpages{1528--1542}.
\end{barticle}
\endbibitem

\bibitem[\protect\citeauthoryear{Giessing and
  Wang}{2023}]{giessing2023debiased}
\begin{barticle}[author]
\bauthor{\bsnm{Giessing},~\bfnm{Alexander}\binits{A.}} \AND
  \bauthor{\bsnm{Wang},~\bfnm{Jingshen}\binits{J.}}
(\byear{2023}).
\btitle{Debiased inference on heterogeneous quantile treatment effects with
  regression rank scores}.
\bjournal{Journal of the Royal Statistical Society Series B: Statistical
  Methodology}
\bvolume{85}
\bpages{1561--1588}.
\end{barticle}
\endbibitem

\bibitem[\protect\citeauthoryear{Han et~al.}{2019}]{HanKong2019}
\begin{barticle}[author]
\bauthor{\bsnm{Han},~\bfnm{P.}\binits{P.}},
  \bauthor{\bsnm{Kong},~\bfnm{L.}\binits{L.}},
  \bauthor{\bsnm{Zhao},~\bfnm{J.}\binits{J.}} \AND
  \bauthor{\bsnm{Zhou},~\bfnm{X.}\binits{X.}}
(\byear{2019}).
\btitle{A General Framework for Quantile Estimation with Incomplete Data}.
\bjournal{Journal of the Royal Statistical Society: Series B}
\bvolume{81}
\bpages{305--333}.
\end{barticle}
\endbibitem

\bibitem[\protect\citeauthoryear{H{\"a}rdle
  et~al.}{2004}]{hardle2004nonparametric}
\begin{bbook}[author]
\bauthor{\bsnm{H{\"a}rdle},~\bfnm{Wolfgang}\binits{W.}},
  \bauthor{\bsnm{M{\"u}ller},~\bfnm{Marlene}\binits{M.}},
  \bauthor{\bsnm{Sperlich},~\bfnm{Stefan}\binits{S.}},
  \bauthor{\bsnm{Werwatz},~\bfnm{Axel}\binits{A.}} \betal{et~al.}
(\byear{2004}).
\btitle{Nonparametric and semiparametric models}
\bvolume{1}.
\bpublisher{Springer}.
\end{bbook}
\endbibitem

\bibitem[\protect\citeauthoryear{Hastie and
  Tibshirani}{1993}]{hastie1993varying}
\begin{barticle}[author]
\bauthor{\bsnm{Hastie},~\bfnm{Trevor}\binits{T.}} \AND
  \bauthor{\bsnm{Tibshirani},~\bfnm{Robert}\binits{R.}}
(\byear{1993}).
\btitle{Varying-coefficient models}.
\bjournal{Journal of the Royal Statistical Society Series B: Statistical
  Methodology}
\bvolume{55}
\bpages{757--779}.
\end{barticle}
\endbibitem

\bibitem[\protect\citeauthoryear{He, Ng and Portnoy}{1998}]{he1998bivariate}
\begin{barticle}[author]
\bauthor{\bsnm{He},~\bfnm{Xuming}\binits{X.}},
  \bauthor{\bsnm{Ng},~\bfnm{Pin}\binits{P.}} \AND
  \bauthor{\bsnm{Portnoy},~\bfnm{Stephen}\binits{S.}}
(\byear{1998}).
\btitle{Bivariate quantile smoothing splines}.
\bjournal{Journal of the Royal Statistical Society Series B: Statistical
  Methodology}
\bvolume{60}
\bpages{537--550}.
\end{barticle}
\endbibitem

\bibitem[\protect\citeauthoryear{He and Shao}{1996}]{he1996general}
\begin{barticle}[author]
\bauthor{\bsnm{He},~\bfnm{Xuming}\binits{X.}} \AND
  \bauthor{\bsnm{Shao},~\bfnm{Qi-Man}\binits{Q.-M.}}
(\byear{1996}).
\btitle{A general Bahadur representation of M-estimators and its application to
  linear regression with nonstochastic designs}.
\bjournal{The Annals of Statistics}
\bvolume{24}
\bpages{2608--2630}.
\end{barticle}
\endbibitem

\bibitem[\protect\citeauthoryear{He and Shi}{1996}]{he1996bivariate}
\begin{barticle}[author]
\bauthor{\bsnm{He},~\bfnm{Xuming}\binits{X.}} \AND
  \bauthor{\bsnm{Shi},~\bfnm{Peide}\binits{P.}}
(\byear{1996}).
\btitle{Bivariate tensor-product B-splines in a partly linear model}.
\bjournal{Journal of Multivariate Analysis}
\bvolume{58}
\bpages{162--181}.
\end{barticle}
\endbibitem

\bibitem[\protect\citeauthoryear{He, Tan and Zhou}{2023}]{he2023robust}
\begin{barticle}[author]
\bauthor{\bsnm{He},~\bfnm{Xuming}\binits{X.}},
  \bauthor{\bsnm{Tan},~\bfnm{Kean~Ming}\binits{K.~M.}} \AND
  \bauthor{\bsnm{Zhou},~\bfnm{Wen-Xin}\binits{W.-X.}}
(\byear{2023}).
\btitle{Robust estimation and inference for expected shortfall regression with
  many regressors}.
\bjournal{Journal of the Royal Statistical Society Series B: Statistical
  Methodology}
\bvolume{85}
\bpages{1223--1246}.
\end{barticle}
\endbibitem

\bibitem[\protect\citeauthoryear{Herrmann}{2011}]{herrmann2011fractional}
\begin{bbook}[author]
\bauthor{\bsnm{Herrmann},~\bfnm{Richard}\binits{R.}}
(\byear{2011}).
\btitle{Fractional calculus: an introduction for physicists}.
\bpublisher{World Scientific}.
\end{bbook}
\endbibitem

\bibitem[\protect\citeauthoryear{Hirano, Imbens and Ridder}{2003}]{Hirano03}
\begin{barticle}[author]
\bauthor{\bsnm{Hirano},~\bfnm{K.}\binits{K.}},
  \bauthor{\bsnm{Imbens},~\bfnm{G.~W.}\binits{G.~W.}} \AND
  \bauthor{\bsnm{Ridder},~\bfnm{G.}\binits{G.}}
(\byear{2003}).
\btitle{Efficient estimation of average treatment effects using the estimated
  propensity score}.
\bjournal{Econometrica}
\bvolume{71}
\bpages{1161-1189}.
\end{barticle}
\endbibitem

\bibitem[\protect\citeauthoryear{Hirano and
  Imbens}{2004}]{hirano2004propensity}
\begin{bincollection}[author]
\bauthor{\bsnm{Hirano},~\bfnm{Keisuke}\binits{K.}} \AND
  \bauthor{\bsnm{Imbens},~\bfnm{Guido~W.}\binits{G.~W.}}
(\byear{2004}).
\btitle{The Propensity Score with Continuous Treatments}.
In \bbooktitle{Applied Bayesian Modeling and Causal Inference from
  Incomplete-Data Perspectives: An Essential Journey with Donald Rubin's
  Statistical Family}
\bchapter{7},
\bpages{73--84}.
\bpublisher{John Wiley \& Sons}.
\bdoi{10.1002/0470090456.ch7}
\end{bincollection}
\endbibitem

\bibitem[\protect\citeauthoryear{Hjort and
  Pollard}{2011}]{hjort2011asymptotics}
\begin{barticle}[author]
\bauthor{\bsnm{Hjort},~\bfnm{N.~L}\binits{N.~L.}} \AND
  \bauthor{\bsnm{Pollard},~\bfnm{D.}\binits{D.}}
(\byear{2011}).
\btitle{Asymptotics for minimisers of convex processes}.
\bjournal{arXiv:1107.3806}.
\end{barticle}
\endbibitem

\bibitem[\protect\citeauthoryear{Holmes, Gray and Isbell}{2012}]{holmes2012}
\begin{barticle}[author]
\bauthor{\bsnm{Holmes},~\bfnm{M.~P.}\binits{M.~P.}},
  \bauthor{\bsnm{Gray},~\bfnm{A.~G.}\binits{A.~G.}} \AND
  \bauthor{\bsnm{Isbell},~\bfnm{C.~L.}\binits{C.~L.}}
(\byear{2012}).
\btitle{Fast nonparametric conditional density estimation}.
\bjournal{arXiv preprint arXiv:1206.5278}.
\end{barticle}
\endbibitem

\bibitem[\protect\citeauthoryear{Huang and
  Zhang}{2023}]{huang2023nonparametric}
\begin{barticle}[author]
\bauthor{\bsnm{Huang},~\bfnm{Wei}\binits{W.}} \AND
  \bauthor{\bsnm{Zhang},~\bfnm{Zheng}\binits{Z.}}
(\byear{2023}).
\btitle{Nonparametric estimation of the continuous treatment effect with
  measurement error}.
\bjournal{Journal of the Royal Statistical Society Series B: Statistical
  Methodology}
\bvolume{85}
\bpages{474--496}.
\end{barticle}
\endbibitem

\bibitem[\protect\citeauthoryear{Imai and van Dyk}{2004}]{ImaiDyk2004}
\begin{barticle}[author]
\bauthor{\bsnm{Imai},~\bfnm{Kosuke}\binits{K.}} \AND \bauthor{\bparticle{van}
  \bsnm{Dyk},~\bfnm{David~A}\binits{D.~A.}}
(\byear{2004}).
\btitle{Causal Inference With General Treatment Regimes}.
\bjournal{Journal of the American Statistical Association}
\bvolume{99}
\bpages{854--866}.
\end{barticle}
\endbibitem

\bibitem[\protect\citeauthoryear{Imbens and Rubin}{2015}]{imbens2015causal}
\begin{bbook}[author]
\bauthor{\bsnm{Imbens},~\bfnm{Guido~W.}\binits{G.~W.}} \AND
  \bauthor{\bsnm{Rubin},~\bfnm{Donald~B.}\binits{D.~B.}}
(\byear{2015}).
\btitle{Causal Inference for Statistics, Social, and Biomedical Sciences: An
  Introduction}.
\bpublisher{Cambridge University Press}, \baddress{Cambridge}.
\bdoi{10.1017/CBO9781139025751}
\end{bbook}
\endbibitem

\bibitem[\protect\citeauthoryear{Jiang
  et~al.}{2026}]{JiangLiMaZhang2026Supplement}
\begin{bmisc}[author]
\bauthor{\bsnm{Jiang},~\bfnm{Shuang}\binits{S.}},
  \bauthor{\bsnm{Li},~\bfnm{Runze}\binits{R.}},
  \bauthor{\bsnm{Ma},~\bfnm{Shujie}\binits{S.}} \AND
  \bauthor{\bsnm{Zhang},~\bfnm{Zheng}\binits{Z.}}
(\byear{2026}).
\btitle{Supplement to ``{Causal} inference on quantile dose-response functions
  via {ReLU} least squares weights''}.
\end{bmisc}
\endbibitem

\bibitem[\protect\citeauthoryear{Johnson et~al.}{2003}]{Johnson2003}
\begin{barticle}[author]
\bauthor{\bsnm{Johnson},~\bfnm{E.}\binits{E.}},
  \bauthor{\bsnm{Dominici},~\bfnm{F.}\binits{F.}},
  \bauthor{\bsnm{Griswold},~\bfnm{M.}\binits{M.}} \AND
  \bauthor{\bsnm{Zeger},~\bfnm{S.~L.}\binits{S.~L.}}
(\byear{2003}).
\btitle{Disease Cases and Their Medical Costs Attributable to Smoking: An
  Analysis of the National Medical Expenditure Survey}.
\bjournal{Journal of Econometrics}
\bvolume{112}
\bpages{135--151}.
\end{barticle}
\endbibitem

\bibitem[\protect\citeauthoryear{Kang and Schafer}{2007}]{KS07}
\begin{barticle}[author]
\bauthor{\bsnm{Kang},~\bfnm{J.~D.~Y.}\binits{J.~D.~Y.}} \AND
  \bauthor{\bsnm{Schafer},~\bfnm{J.~L.}\binits{J.~L.}}
(\byear{2007}).
\btitle{Demystifying double robustness: a comparison of alternative strategies
  for estimating a population mean from incomplete data}.
\bjournal{Statistical Science}
\bvolume{22}
\bpages{523--539}.
\end{barticle}
\endbibitem

\bibitem[\protect\citeauthoryear{Kennedy}{2019}]{kennedy2019nonparametric}
\begin{barticle}[author]
\bauthor{\bsnm{Kennedy},~\bfnm{Edward~H}\binits{E.~H.}}
(\byear{2019}).
\btitle{Nonparametric Causal Effects Based on Incremental Propensity Score
  Interventions}.
\bjournal{Journal of the American Statistical Association}
\bvolume{114}
\bpages{645--656}.
\end{barticle}
\endbibitem

\bibitem[\protect\citeauthoryear{Kennedy et~al.}{2017}]{kennedy2017non}
\begin{barticle}[author]
\bauthor{\bsnm{Kennedy},~\bfnm{Edward~H}\binits{E.~H.}},
  \bauthor{\bsnm{Ma},~\bfnm{Zongming}\binits{Z.}},
  \bauthor{\bsnm{McHugh},~\bfnm{Matthew~D}\binits{M.~D.}} \AND
  \bauthor{\bsnm{Small},~\bfnm{Dylan~S}\binits{D.~S.}}
(\byear{2017}).
\btitle{Non-parametric methods for doubly robust estimation of continuous
  treatment effects}.
\bjournal{Journal of the Royal Statistical Society Series B: Statistical
  Methodology}
\bvolume{79}
\bpages{1229--1245}.
\end{barticle}
\endbibitem

\bibitem[\protect\citeauthoryear{Kim}{2007}]{kim2007quantile}
\begin{barticle}[author]
\bauthor{\bsnm{Kim},~\bfnm{Mi-Ok}\binits{M.-O.}}
(\byear{2007}).
\btitle{Quantile Regression with Varying Coefficients}.
\bjournal{The Annals of Statistics}
\bvolume{35}
\bpages{92--108}.
\end{barticle}
\endbibitem

\bibitem[\protect\citeauthoryear{Klusowski and
  Barron}{2018}]{klusowski2018approximation}
\begin{barticle}[author]
\bauthor{\bsnm{Klusowski},~\bfnm{Jason~M}\binits{J.~M.}} \AND
  \bauthor{\bsnm{Barron},~\bfnm{Andrew~R}\binits{A.~R.}}
(\byear{2018}).
\btitle{Approximation by combinations of ReLU and squared ReLU ridge functions
  with L1 and L0 controls}.
\bjournal{IEEE Transactions on Information Theory}
\bvolume{64}
\bpages{7649--7656}.
\end{barticle}
\endbibitem

\bibitem[\protect\citeauthoryear{Le~Cam}{1973}]{lecam1973}
\begin{barticle}[author]
\bauthor{\bsnm{Le~Cam},~\bfnm{Lucien}\binits{L.}}
(\byear{1973}).
\btitle{Convergence of Estimates Under Dimensionality Restrictions}.
\bjournal{The Annals of Statistics}
\bvolume{1}
\bpages{38--53}.
\bdoi{10.1214/aos/1193342380}
\end{barticle}
\endbibitem

\bibitem[\protect\citeauthoryear{Lee}{1996}]{lee1996agnostic}
\begin{bphdthesis}[author]
\bauthor{\bsnm{Lee},~\bfnm{Wee~Sun}\binits{W.~S.}}
(\byear{1996}).
\btitle{Agnostic learning and single hidden layer neural networks},
\btype{PhD thesis},
\bpublisher{Citeseer}.
\end{bphdthesis}
\endbibitem

\bibitem[\protect\citeauthoryear{Li, Qin and Liu}{2023}]{li2023instability}
\begin{barticle}[author]
\bauthor{\bsnm{Li},~\bfnm{Pengfei}\binits{P.}},
  \bauthor{\bsnm{Qin},~\bfnm{Jing}\binits{J.}} \AND
  \bauthor{\bsnm{Liu},~\bfnm{Yukun}\binits{Y.}}
(\byear{2023}).
\btitle{Instability of inverse probability weighting methods and a remedy for
  nonignorable missing data}.
\bjournal{Biometrics}
\bvolume{79}
\bpages{3215--3226}.
\end{barticle}
\endbibitem

\bibitem[\protect\citeauthoryear{Lopez and Gutman}{2017}]{lopez2017estimation}
\begin{barticle}[author]
\bauthor{\bsnm{Lopez},~\bfnm{Michael~J.}\binits{M.~J.}} \AND
  \bauthor{\bsnm{Gutman},~\bfnm{Roee}\binits{R.}}
(\byear{2017}).
\btitle{Estimation of Causal Effects with Multiple Treatments: A Review and New
  Ideas}.
\bjournal{Statistical Science}
\bvolume{32}
\bpages{432--454}.
\bdoi{10.1214/17-STS612}
\end{barticle}
\endbibitem

\bibitem[\protect\citeauthoryear{Ma and Kosorok}{2005}]{makosorok2005bootstrap}
\begin{barticle}[author]
\bauthor{\bsnm{Ma},~\bfnm{Shuangge}\binits{S.}} \AND
  \bauthor{\bsnm{Kosorok},~\bfnm{Michael~R}\binits{M.~R.}}
(\byear{2005}).
\btitle{Robust semiparametric M-estimation and the weighted bootstrap}.
\bjournal{Journal of Multivariate Analysis}
\bvolume{96}
\bpages{190--217}.
\end{barticle}
\endbibitem

\bibitem[\protect\citeauthoryear{Matsushita, Otsu and
  Takahata}{2023}]{matsushita2023estimating}
\begin{barticle}[author]
\bauthor{\bsnm{Matsushita},~\bfnm{Yukitoshi}\binits{Y.}},
  \bauthor{\bsnm{Otsu},~\bfnm{Taisuke}\binits{T.}} \AND
  \bauthor{\bsnm{Takahata},~\bfnm{Keisuke}\binits{K.}}
(\byear{2023}).
\btitle{Estimating density ratio of marginals to joint: Applications to causal
  inference}.
\bjournal{Journal of Business \& Economic Statistics}
\bvolume{41}
\bpages{467--481}.
\end{barticle}
\endbibitem

\bibitem[\protect\citeauthoryear{Park et~al.}{2015}]{park2015varying}
\begin{barticle}[author]
\bauthor{\bsnm{Park},~\bfnm{Byeong~U}\binits{B.~U.}},
  \bauthor{\bsnm{Mammen},~\bfnm{Enno}\binits{E.}},
  \bauthor{\bsnm{Lee},~\bfnm{Young~K}\binits{Y.~K.}} \AND
  \bauthor{\bsnm{Lee},~\bfnm{Eun~Ryung}\binits{E.~R.}}
(\byear{2015}).
\btitle{Varying coefficient regression models: a review and new developments}.
\bjournal{International Statistical Review}
\bvolume{83}
\bpages{36--64}.
\end{barticle}
\endbibitem

\bibitem[\protect\citeauthoryear{Rasamoelina, Adjailia and
  Sincak}{2020}]{Rasamoelina2020}
\begin{barticle}[author]
\bauthor{\bsnm{Rasamoelina},~\bfnm{A.}\binits{A.}},
  \bauthor{\bsnm{Adjailia},~\bfnm{F.}\binits{F.}} \AND
  \bauthor{\bsnm{Sincak},~\bfnm{M.}\binits{M.}}
(\byear{2020}).
\btitle{A Review of Activation Function for Artificial Neural Network}.
\bjournal{IEEE 18th World Symposium on Applied Machine Intelligence and
  Informatics}
\bpages{281--286}.
\end{barticle}
\endbibitem

\bibitem[\protect\citeauthoryear{Rey-Brandariz
  et~al.}{2023}]{Rey-Brandariz2023}
\begin{barticle}[author]
\bauthor{\bsnm{Rey-Brandariz},~\bfnm{J.}\binits{J.}} \betal{et~al.}
(\byear{2023}).
\btitle{Tobacco Patterns and Risk of Chronic Obstructive Pulmonary Disease:
  Results From a Cross-Sectional Study}.
\bjournal{Archivos de Bronconeumolog\'{i}a}
\bvolume{59}
\bpages{717--724}.
\end{barticle}
\endbibitem

\bibitem[\protect\citeauthoryear{Robins, Hern\'{a}n and
  Brumback}{2000}]{RobinsH2000}
\begin{barticle}[author]
\bauthor{\bsnm{Robins},~\bfnm{J.~M.}\binits{J.~M.}},
  \bauthor{\bsnm{Hern\'{a}n},~\bfnm{M.~\'{a}.}\binits{M.~a.}} \AND
  \bauthor{\bsnm{Brumback},~\bfnm{B.}\binits{B.}}
(\byear{2000}).
\btitle{Marginal structural models and causal inference in epidemiology}.
\bjournal{Epidemiology}
\bvolume{11}
\bpages{550--560}.
\end{barticle}
\endbibitem

\bibitem[\protect\citeauthoryear{Rosenbaum and
  Rubin}{1983}]{rosenbaum1983central}
\begin{barticle}[author]
\bauthor{\bsnm{Rosenbaum},~\bfnm{Paul~R}\binits{P.~R.}} \AND
  \bauthor{\bsnm{Rubin},~\bfnm{Donald~B}\binits{D.~B.}}
(\byear{1983}).
\btitle{The central role of the propensity score in observational studies for
  causal effects}.
\bjournal{Biometrika}
\bvolume{70}
\bpages{41--55}.
\end{barticle}
\endbibitem

\bibitem[\protect\citeauthoryear{Schindl, Shen and
  Kennedy}{2024}]{schindl2024incremental}
\begin{barticle}[author]
\bauthor{\bsnm{Schindl},~\bfnm{Jonathan}\binits{J.}},
  \bauthor{\bsnm{Shen},~\bfnm{Peng}\binits{P.}} \AND
  \bauthor{\bsnm{Kennedy},~\bfnm{Edward~H}\binits{E.~H.}}
(\byear{2024}).
\btitle{Incremental Effects for Continuous Exposures}.
\bjournal{arXiv preprint arXiv:2409.11967}.
\end{barticle}
\endbibitem

\bibitem[\protect\citeauthoryear{Schmidt-Hieber}{2020}]{Schmidt2020}
\begin{barticle}[author]
\bauthor{\bsnm{Schmidt-Hieber},~\bfnm{J.}\binits{J.}}
(\byear{2020}).
\btitle{Nonparametric regression using deep neural networks with ReLU
  activation function}.
\bjournal{Annals of Statistics}
\bvolume{48}
\bpages{1875-1897}.
\end{barticle}
\endbibitem

\bibitem[\protect\citeauthoryear{Shen}{1997}]{shen1997methods}
\begin{barticle}[author]
\bauthor{\bsnm{Shen},~\bfnm{Xiaotong}\binits{X.}}
(\byear{1997}).
\btitle{On methods of sieves and penalization}.
\bjournal{Annals of Statistics}
\bvolume{25}
\bpages{2555--2591}.
\end{barticle}
\endbibitem

\bibitem[\protect\citeauthoryear{Stone}{1982}]{stone1982}
\begin{barticle}[author]
\bauthor{\bsnm{Stone},~\bfnm{C.~J.}\binits{C.~J.}}
(\byear{1982}).
\btitle{Optimal global rates of convergence for nonparametric regression}.
\bjournal{Annals of Statistics}
\bvolume{10}
\bpages{1040--1053}.
\end{barticle}
\endbibitem

\bibitem[\protect\citeauthoryear{Stone}{1985}]{stone1985}
\begin{barticle}[author]
\bauthor{\bsnm{Stone},~\bfnm{C.~J.}\binits{C.~J.}}
(\byear{1985}).
\btitle{Additive regression and other nonparametric models}.
\bjournal{Annals of Statistics}
\bvolume{13}
\bpages{689--705}.
\end{barticle}
\endbibitem

\bibitem[\protect\citeauthoryear{Stone}{1994}]{stone1994}
\begin{barticle}[author]
\bauthor{\bsnm{Stone},~\bfnm{C.~J.}\binits{C.~J.}}
(\byear{1994}).
\btitle{The use of polynomial splines and their tensor products in multivariate
  function estimation}.
\bjournal{Annals of Statistics}
\bvolume{22}
\bpages{118--184}.
\end{barticle}
\endbibitem

\bibitem[\protect\citeauthoryear{Tseng, Pei and
  Hsia}{2000}]{tseng2000computation}
\begin{barticle}[author]
\bauthor{\bsnm{Tseng},~\bfnm{Chien-Cheng}\binits{C.-C.}},
  \bauthor{\bsnm{Pei},~\bfnm{Soo-Chang}\binits{S.-C.}} \AND
  \bauthor{\bsnm{Hsia},~\bfnm{Shih-Chang}\binits{S.-C.}}
(\byear{2000}).
\btitle{Computation of fractional derivatives using Fourier transform and
  digital FIR differentiator}.
\bjournal{Signal Processing}
\bvolume{80}
\bpages{151--159}.
\end{barticle}
\endbibitem

\bibitem[\protect\citeauthoryear{Tsybakov}{2009}]{tsybakov2009}
\begin{bbook}[author]
\bauthor{\bsnm{Tsybakov},~\bfnm{Alexandre~B.}\binits{A.~B.}}
(\byear{2009}).
\btitle{Introduction to Nonparametric Estimation}.
\bseries{Springer Series in Statistics}.
\bpublisher{Springer}, \baddress{New York}.
\end{bbook}
\endbibitem

\bibitem[\protect\citeauthoryear{Van Der~Vaart and Wellner}{1996}]{van1996weak}
\begin{bbook}[author]
\bauthor{\bsnm{Van Der~Vaart},~\bfnm{Aad~W}\binits{A.~W.}} \AND
  \bauthor{\bsnm{Wellner},~\bfnm{Jon~A}\binits{J.~A.}}
(\byear{1996}).
\btitle{Weak convergence and empirical processes with applications to
  statistics}.
\bpublisher{Springer}.
\end{bbook}
\endbibitem

\bibitem[\protect\citeauthoryear{Wasserman}{2006}]{wasserman2006all}
\begin{bbook}[author]
\bauthor{\bsnm{Wasserman},~\bfnm{Larry}\binits{L.}}
(\byear{2006}).
\btitle{All of Nonparametric Statistics}.
\bseries{Springer Texts in Statistics}.
\bpublisher{Springer}, \baddress{New York}.
\end{bbook}
\endbibitem

\bibitem[\protect\citeauthoryear{Wu et~al.}{2022}]{wu2022matching}
\begin{barticle}[author]
\bauthor{\bsnm{Wu},~\bfnm{Xiao}\binits{X.}},
  \bauthor{\bsnm{Mealli},~\bfnm{Fabrizia}\binits{F.}},
  \bauthor{\bsnm{Kioumourtzoglou},~\bfnm{Marianthi-Anna}\binits{M.-A.}},
  \bauthor{\bsnm{Dominici},~\bfnm{Francesca}\binits{F.}} \AND
  \bauthor{\bsnm{Braun},~\bfnm{Danielle}\binits{D.}}
(\byear{2022}).
\btitle{Matching on generalized propensity scores with continuous exposures}.
\bjournal{Journal of the American Statistical Association}
\bpages{1--29}.
\end{barticle}
\endbibitem

\bibitem[\protect\citeauthoryear{Yiu and Su}{2018}]{yiu2018covariate}
\begin{barticle}[author]
\bauthor{\bsnm{Yiu},~\bfnm{Sean}\binits{S.}} \AND
  \bauthor{\bsnm{Su},~\bfnm{Li}\binits{L.}}
(\byear{2018}).
\btitle{Covariate association eliminating weights: a unified weighting
  framework for causal effect estimation}.
\bjournal{Biometrika}
\bvolume{105}
\bpages{709--722}.
\end{barticle}
\endbibitem

\bibitem[\protect\citeauthoryear{Zhang}{2018}]{zhang2018extremal}
\begin{barticle}[author]
\bauthor{\bsnm{Zhang},~\bfnm{Yichong}\binits{Y.}}
(\byear{2018}).
\btitle{Extremal quantile treatment effects}.
\bjournal{Annals of Statistics}
\bvolume{46}
\bpages{3707-3740}.
\end{barticle}
\endbibitem

\bibitem[\protect\citeauthoryear{Zhao et~al.}{2020}]{zhaoimai2020}
\begin{barticle}[author]
\bauthor{\bsnm{Zhao},~\bfnm{S.}\binits{S.}}, \bauthor{\bparticle{van}
  \bsnm{Dyk},~\bfnm{D.~A.}\binits{D.~A.}}, \bauthor{} \AND
  \bauthor{\bsnm{Imai},~\bfnm{K.}\binits{K.}}
(\byear{2020}).
\btitle{Propensity score-based methods for causal inference in observational
  studies with non-binary treatments}.
\bjournal{Statistical Methods in Medical Research}
\bvolume{29}
\bpages{709-727}.
\end{barticle}
\endbibitem

\bibitem[\protect\citeauthoryear{Zhong}{2026}]{Zhong2026DeepOL}
\begin{barticle}[author]
\bauthor{\bsnm{Zhong},~\bfnm{Qixian}\binits{Q.}}
(\byear{2026}).
\btitle{Deep Orthogonal Learner for Conditional Quantile Treatment Effect
  Estimation}.
\bjournal{Journal of Business \& Economic Statistics}
\bpages{1--22}.
\bdoi{10.1080/07350015.2025.2569483}
\end{barticle}
\endbibitem

\bibitem[\protect\citeauthoryear{Zhong, Mueller and Wang}{2022}]{zhong2022deep}
\begin{barticle}[author]
\bauthor{\bsnm{Zhong},~\bfnm{Qixian}\binits{Q.}},
  \bauthor{\bsnm{Mueller},~\bfnm{Jonas}\binits{J.}} \AND
  \bauthor{\bsnm{Wang},~\bfnm{Jane-Ling}\binits{J.-L.}}
(\byear{2022}).
\btitle{Deep learning for the partially linear Cox model}.
\bjournal{The Annals of Statistics}
\bvolume{50}
\bpages{1348--1375}.
\end{barticle}
\endbibitem

\bibitem[\protect\citeauthoryear{Zhong and Wang}{2024}]{ZhongWang2024}
\begin{barticle}[author]
\bauthor{\bsnm{Zhong},~\bfnm{Q.}\binits{Q.}} \AND
  \bauthor{\bsnm{Wang},~\bfnm{J.~L.}\binits{J.~L.}}
(\byear{2024}).
\btitle{Neural Networks for Partially Linear Quantile Regression}.
\bjournal{Journal of Business \& Economic Statistics}
\bvolume{42}
\bpages{603--614}.
\end{barticle}
\endbibitem

\end{thebibliography}
\end{document}